\documentclass[aps,prb,final,twocolumn,10pt]{revtex4-2}

\usepackage{xcolor}
\usepackage{amssymb,amsmath}
\usepackage{graphicx}
\usepackage{bm}
\usepackage{physics}
\usepackage{enumitem}
\usepackage[version=4]{mhchem}

\renewcommand{\bra}[1]{{\langle{#1}|}}
\renewcommand{\ket}[1]{{|{#1}\rangle}}

\newcommand{\dimker}[1]{\operatorname{dim}\left(\operatorname{ker} #1 \right)}
\newcommand{\dimim}[1]{\operatorname{dim}\left(\operatorname{im} #1 \right)}

\usepackage[colorlinks=true,
            linkcolor=blue,
            citecolor=blue,
            urlcolor=blue]{hyperref}

\begin{document}

\title{Spin coherent eigenstates in anisotropic Heisenberg models}
\author{Felix Gerken}
\affiliation{I. Institut für Theoretische Physik, Universität Hamburg, Hamburg, Germany}
\author{Thore Posske}
\affiliation{I. Institut für Theoretische Physik, Universität Hamburg, Hamburg, Germany}
\date{\today} 
\begin{abstract}
Eigenstates of quantum magnets are generically highly entangled and evade simple descriptions.
However, certain models accommodate eigenstates that factorize into individual spin states.
We present a classification of such product eigenstates in Heisenberg models with anisotropic exchange, including XXZ and Dzyaloshinskii--Moriya interactions such that the model retains its $U(1)$ rotational symmetry.
We extend earlier results for uniform spin-$1/2$ systems to systems with non-uniform interactions, magnetic fields and mixed representations of arbitrary spin.
Representing spins and their couplings as a graph, and using a product ansatz of spin coherent states, we show that the eigenvalue problem reduces to a combinatorial one.
The spin coherent eigenstates are characterized by Kirchhoff rules for their spin currents, turning their existence and number into a graph-theoretical problem.
They correspond to stationary solutions to the Landau--Lifshitz equations subject to additional quantum constraints on the Bloch angles.
For easy-plane interactions, these states generalize spin helices, Bloch vectors wind along Euler circuits at a fixed canting angle, and all such states share an energy set only by the anisotropy and the number of interaction terms, yielding exact degeneracies.
For easy-axis magnetism, product eigenstates are domain walls interpolating between the two ferromagnetic ground states.
Both cases can be embedded in the framework of Temperley--Lieb algebras.
We review how previously disparate studies of spin chains but also higher-dimensional, non-integrable models fit into this framework and demonstrate its use as a toolbox for quasi-exact solutions of quantum magnets.
Examples include the highly degenerate nullspace of XX models but also frustrated systems, like the triangular and the kagome lattice or the fractal Sierpiński triangle, with product eigenstates in the ground space.
\end{abstract}
\maketitle

\tableofcontents
\clearpage

\section{Introduction}
\label{chap:intro}

Exact solutions for strongly correlated condensed matter systems are scarce~\cite{Baxter1982,Mattis1993}.
Their mere presence indicates unique physical circumstances.
The Heisenberg model of quantum spins \cite{Heisenberg1928} is an archetypal example of strongly correlated matter and quantum magnetism.
This model is exactly solvable in one dimension, as it is integrable, using the Bethe ansatz  \cite{Korepin1993}, or, in certain limits, Jordan--Wigner transformations \cite{Jordan1928,Lieb1961}.
In higher dimensions, by selecting particular types of interactions \cite{Wen2007}, there exist dual descriptions in terms of non-interacting fermions, Majorana particles and lattice gauge fields, e.g., Kitaev's honeycomb model with compass interactions \cite{Kitaev2006}.
Broadly speaking, the existence of simple closed-form eigenstates typically signals additional algebraic or geometric structure within the Hamiltonian, be it an underlying symmetry, a special point in parameter space like a phase transition, or a mapping to a tractable theory.
Understanding when and why such states arise gives insight into the many-body physics of these systems themselves as it allows us to explore the frontier between exactly solvable and generically complex models, touching on questions of their entanglement structure and \mbox{(quasi-)}\allowbreak integrability.
It is the aim of this article to shed light on these circumstances in a new, large class of such models.
The stationary states or eigenstates of the Heisenberg Hamiltonian, are generically strongly entangled, increasingly so mid-spectrum~\cite{Beugeling2015,LeBlond2019}, which makes them hard both to prepare experimentally~\cite{VanDyke2022} and to treat analytically~\cite{SChollwoeck2005,Cirac2021}.
Low-entanglement eigenstates such as quantum many-body scars are an exception~\cite{Serbyn2021,Moudgalya2022}.
For the isotropic Heisenberg model, product states that are fully polarized in an arbitrary direction are known eigenstates~\cite{Tasaki2020}. 
Nonentangled states also exist as exact solutions of anisotropic Heisenberg models.
For infinite systems, the generic solutions are spin helices for easy-plane magnets and domain walls for easy-axis magnets, where the winding is facilitated by the anisotropy of the exchange interactions\cite{Gerken2025}.
They are products of spin coherent states and static solutions to the Schrödinger equation.
For brevity, we refer to these states as spin coherent eigenstates, or simply as product eigenstates.
Note that there are product eigenstates of quantum magnets that are not coherent states~\cite{Schecter2019,Wang2024}. We do not discuss them here.
At fine-tuned easy-plane anisotropies, helices condense and tangle up in higher-dimensional systems, even in finite magnets~\cite{Gerken2025}.
These tangled-up states are frustrated and exist at phase boundaries of the quantum magnet.
It is the aim of this study, to present the conditions for spin coherent eigenstates for a large class of anisotropic quantum magnets and furthermore provide tools for the study of quasi-exactly solvable systems within this class of models.
The sufficient conditions constrain the spin currents of the eigenstates in analogy to Kirchhoff law’s for electrical circuits. 
For this, we go beyond earlier studies \cite{Gerken2025,Zhang2025} in that we consider arbitrary inhomogeneous interactions and mixtures of different spin representations.
As the ansatz has been performed repeatedly in a number of disjoint works over recent decades, we strive to synthesize the existing results in the literature in our framework and identify common threads in these instances.
A key problem in the study of product eigenstates is the degeneracy that comes with them which repeatedly evades simple descriptions in terms of symmetry and shows promising connections to anyonic phenomenology \cite{Batista2009,Zhang2021-2,Hu2025}.

The earliest finding of exact quantum spin helices is due to Baxter in the XYZ chain for spin-$1/2$ in the consequence of the chain’s integrability \cite{Baxter1973}.
Granovskii and Zhedanov generalized this result to arbitrary spin~\cite{Granovskii1985}.
In one-dimensional easy-plane quantum magnets described by the XXZ Heisenberg model, or Heisenberg--Ising model, the very same helix solutions were subject to a number of independent studies \cite{Baxter1973,Granovskii1985,Cao2003,Batista2009,Batista2012,Cerezo2016,Popkov2017-1,Popkov2017-2,Popkov2017-3,Popkov2021,Zhang2021-1,Zhang2021-2,Zhang2022,Ma2022,Popkov2023,Kuehn2023,Shi2023,Cecile2023,Popkov2024,Lange2026,Bhowmick2026} and have been dubbed phantom helices \cite{Popkov2021,Zhang2021-1,Zhang2021-2}.
The integrability of these chains naturally suggests spin helices to play a peculiar role in the Bethe ansatz.
For periodic chains, spin helices evidently fulfill a periodic closure condition \cite{Popkov2021}.
This corresponds to an exchange anisotropy $\Delta /J= (q+ q^{-1})/2$ given by a root of unity $q$ commensurate with the chain length $N$, i.e., $q^N=1$.
At roots of unity, the Bethe ansatz equations acquire singular solutions contributing zero energy \cite{Fabricius2001,Fabricius2001_2,Deguchi2002}.
Special singular solutions are the phantom modes which follow Fabricius-McCoy string solutions shifted to infinite rapidities \cite{Popkov2021}.
These phantom modes, and as a consequence the spin helices which are superpositions of phantom modes, also exist in finite chains with commensurate boundary fields \cite{ Zhang2021-1}.
There, they serve as fully factorized pseudo-vacua in the Bethe ansatz \cite{Cao2003}.
They coincide with homogeneous $T$-$Q$ relations for chains with non-diagonal boundary conditions breaking the $U(1)$ symmetry \cite{Murgan2005}.
They give rise to a chiral reformulation of the coordinate Bethe ansatz due to Zhang, Klümper, and Popkov where the elementary excitations are defect angles in helices \cite{Zhang2021-2,Zhang2023_PedestrianXYZ}.
In the periodic chain, the phantom helices are degenerate with the spanned subspace having dimension $2N$ \cite{Baxter1973,Popkov2021}.
However, the energetic subspace with the product eigenstate energy $\varepsilon$ is exponentially large in the chain length $N$ \cite{Deguchi2002,Gerken2025,Hu2025}.
The excess degeneracy can be explained by superpositions of kink states, i.e., spin helices with defect angles, either via an additional zero-mode construction \cite{Deguchi2002} or a sophisticated mapping between chains with twisted and periodic boundary conditions \cite{Hu2025}.
However, this phenomenon does not rely on integrability.
The Batista chain \cite{Batista2009} is not integrable \cite{Shiraishi2025}, yet it shows similar behavior.
This system is an XXZ Heisenberg model on a zig-zag spin-$1/2$ ladder consisting of elementary triangles such that each sub-Hamiltonian corresponding to a triangle is a projector.
This introduces a parameter constraint in agreement with the Kirchhoff rules and peculiar open boundary conditions.
The ground states are product eigenstates, spin helices, and the excess degeneracy is explained by kink states with characteristics of an anyonic condensate \cite{Batista2012}.
For nonintegrable systems, the spin helices can be interpreted as superpositions of towers of quantum many-body scars \cite{Moudgalya2022,Bhowmick2025}, which evade the eigenstate thermalization hypothesis \cite{Deutsch1991,Srednicki1994}.
This has been investigated in higher-dimensional generalizations of Batista’s chain \cite{Lee2020}, where the triangular sub-Hamiltonians are assembled in arbitrary geometries.
By construction product eigenstates remain ground states at a critical value of the exchange anisotropy of $\Delta = - J / 2$ \cite{Changlani2018,Pal2021}.
Via more general sub-Hamiltonians, similar results are obtained even for quasicrystalline Heisenberg magnets \cite{Chertkov2021}.
A remarkable feature has been observed in the kagome lattice.
In the vicinity of a critical point with macroscopic degeneracy, the kagome quantum magnet possesses a rich phase diagram including a potential spin-liquid phase and a hard-axis ferromagnetic phase that breaks the XXZ model's $\mathbf{Z}_2$ symmetry \cite{Changlani2018}.

The domain wall solutions for easy-axis quantum magnets were, to the best of our knowledge, first mentioned for square and (hyper)cubic lattices by Pokrovskii and Khokhlachev~\cite{Pokrovskii1975}.
An explicit study for an infinite chain was undertaken by Gochev~\cite{Gochev1983,Gochev1984}.
Just like spin helices, domain walls can be stabilized in finite chains by special boundary fields as described by Alcaraz, Salinas and Wreszinski~\cite{Alcaraz1995}.
Yet, unlike for spin helices, the Zeeman splitting due to the boundary fields does not lift the degeneracy as they are connected to representations of the Temperley--Lieb algebra~\cite{Pasquier1990}.
The easy-axis quantum magnets with domain-wall solutions have been studied for their ground state and low-energy properties \cite{Gottstein1995,Koma1997,Bach2000, Contucci2002,Nachtergaele2007,Dijkgraaf2009}.
The most remarkable feature of these domain-wall solutions is their emergent continuous translation symmetry.
This is already unexpected for the infinite chain that possesses a discrete translation symmetry but the emergent translation symmetry of the domain walls persists for the finite chain with Temperley--Lieb boundary fields where there is no translation symmetry of the Hamiltonian whatsoever.

Factorizing fields are closely related to the main topics of this article.
These are carefully engineered magnetic fields for every individual spin.
They allow for a fully factorized ground state of a quantum magnet.
There are trivial solutions to that problem.
Since a constant magnetic field couples to the total magnetization of a spin system via a Zeeman term, a state with maximal magnetization along the field axis is the ground state for sufficiently large field strengths.
This is necessarily a product state, where every individual spin is in its maximum-magnetization state, which is unique.
There are a number of studies over recent decades that consider factorizing fields.
Ground-state conditions for the XYZ chain have been derived in the presence of a uniform magnetic field \cite{Mueller1985,Rossignoli2008}.
These systems give an example where the classical Néel state \cite{Neel1948} is the ground state of a quantum antiferromagnet \cite{Kurmann1982,Taylor1983}.
This has been generalized to higher dimensions \cite{Roscilde2005,Giampaolo2008,Giampaolo2009}, non-uniform fields \cite{Rossignoli2009,Cerezo2015,Cerezo2016,Cerezo2017,Canosa2020}, and systems with additional antisymmetric Dzyaloshinskii--Moriya interaction (DMI) \cite{Yi2019,Thakur2020}.
In addition to single-spin factorization, it is possible to engineer factorized clusters \cite{Petrovich2022}.
These ideas also translate to fermionic systems \cite{Petrovich2024}.
The caveat is that for finite fields, the ground-state degeneracy is (mostly) lifted.
Experimentally, the magnetic-field dependence of entanglement was studied in the quantum magnet \ce{Cs2CoCl4} using inelastic neutron scattering~\cite{Laurell2021}.
Yet it is precisely in the absence of magnetic fields that product eigenstates come with large degeneracies that give rise to rich physics. For easy-axis anisotropy, the fields can be removed from the bulk~\cite{Cerezo2017} but, for uniform couplings, not altogether~\cite{Gerken2025}.
Strictly field-free product eigenstates beyond the fully polarized ones arise in the easy-plane regime and were classified completely, for arbitrary interaction graphs and including Dzyaloshinskii--Moriya interaction, in Ref.~\cite{Gerken2025}.

Recent advances in controlling physical degrees of freedom at the quantum level pave the way for the experimental study of product eigenstates in quantum magnets.
Among the numerous experimental platforms are ultracold atom systems like optical lattices \cite{Bloch2008,Jepsen2022}, in particular, quantum gas microscopes \cite{Bloch2017}, and Rydberg atoms, i.e., arrays of highly excited neutral atoms controlled with optical tweezers \cite{Ebadi2021,Semeghini2021,Chen2023,Sbierski2023, Browaeys2020,Scholl2022,Kunimi2024}, as well as qubit lattices, quantum computers \cite{King2018,Tacchino2020,VanDyke2022}, chains of magnetic atoms on surfaces \cite{Khajetoorians2011,Khajetoorians2013,Chen2022}, and also molecular systems~\cite{Kahn1993}.
Phantom helices were experimentally observed in ultracold atoms in optical lattices and their higher dimensional analogs were proposed to be accessible by similar means \cite{Jepsen2022}.
For bosonic lithium, ${}^7\text{Li}$, an XXZ spin-$1/2$ model is realized for a two-component gas in an optical lattice at unit-filling of the potential wells \cite{ AmatoGrill2019,Jepsen2020,Jepsen2021,Jepsen2022}.
The effective interactions due to $s$-wave scattering~\cite{Jaksch1998} are magnetically tuned via Feshbach resonances as the contact terms depend on different scattering lengths for different pseudo-spin states of the atoms \cite{ Duan2003, Kuklov2003, AmatoGrill2019}.
The control of the anisotropy is crucial to prepare exact spin helix eigenstates since a mismatch between pitch angle and the anisotropy causes a decay of the helix as demonstrated for (nearly) isotropic chains in Bose gases of ${}^{87}\text{Rb}$~\cite{Hild2014} and Fermi gases of ${}^{40}\text{K}$~\cite{Trotzky2015}.
Therefore, Jepsen et al.~\cite{Jepsen2022} prepared quantum spin helices with arbitrary pitch angles and, despite significant deviations from the ideal Heisenberg model due to vacancies and boundary inhomogeneities, observed long-lived helix states at pitch angles $\gamma = \arccos(\Delta / J)$.
Such states may benchmark the quantum simulator \cite{Jepsen2022}.
Thus, optical lattices are well suited to implement product eigenstates.
However, the possible interference patterns of the laser beams constrain the geometry of the spin system.
Just as the lithium gas experiment, any experiment that is able to observe the phantom helices and their generalizations in higher dimensions and for higher spin requires a tunable quantum XXZ Hamiltonian, the ability to prepare arbitrary product states in a definite spatial pattern, site-resolved or wavevector-resolved detection of transverse magnetization, and long enough coherence to see the lifetime difference between product eigenstates and product states that are not eigenstates.
Let us briefly elaborate on optical tweezer arrays of Rydberg atoms and quantum computers as further advanced platforms.
Optical tweezers allow to position individual Rydberg atoms in arbitrary locations in contrast to optical lattices.
Thus, there are particularly relevant platforms to study spin systems without translation symmetry.
Fine-tuning remains a challenge as the dipole-dipole interactions have a significant tail unlike s-wave scattering in optical lattices \cite{Browaeys2020}.
Besides the mentioned examples, engineering of the XXZ model has been achieved on a number of further platforms, e.g., polar molecules in optical lattices, where the anisotropy is electrically tunable through the DC Stark mixing of rotational states \cite{Gorshkov2011,Gorshkov2011_2,Christakis2023,Miller2024}, or trapped-ion chains with Floquet-engineered long-range Heisenberg interactions, where magnon bound states have been resolved spectroscopically \cite{Kranzl2023}.
Quantum computers allow for the approximation of arbitrary unitaries on a system of spin-$1/2$ \cite{NielsenChuang2010}.
However, fault-tolerant logical qubits remain in their infancy exacerbating the controlled simulation of quantum systems \cite{Preskill2018,Acharya2025}.
E.g., the dynamics in the equivalence class of the Heisenberg--Ising model can be studied~\cite{Rosenberg2024}.
Due to their simple structure, exact product eigenstates can be prepared with comparably little effort on quantum computers by single qubit gate operations.
Solid-state platforms currently seem to be less suitable to implement product eigenstates since they lack tunability of the exchange anisotropy except for approaches using uniaxial pressure.
Nevertheless, some rare-earth metals like holmium, erbium, dysprosium and terbium accommodate phases with a helical or conical magnetization \cite{Jensen1991,Tindall1991,Herz1978,Palmer1982}.
However, the underlying mechanism is not a quantum Ising anisotropy but rather the spatial oscillation of an RKKY interaction~\cite{Blundell2001}.
Helical magnetism also occurs in natural minerals, ranging from quantum spin-$1/2$ chains to classical large-spin helimagnets~\cite{Podlesnyak2026}.
In the spin-$1/2$ chain mineral brochantite, \ce{Cu4SO4(OH)6}, a uniform DM interaction causes helical spin dynamics~\cite{Nikitin2023}.
Here, the helices are identified as long-range helical order rather than as exact eigenstates.

This article is structured as follows.
In Sec.~\ref{ch:higherspin}, we derive the classification of all spin coherent eigenstates in $U(1)$-symmetric XXZ models with Dzyaloshinskii--Moriya interaction on general graphs.
We allow for inhomogeneous interactions and spin quantum numbers.
We present the classification problem from different angles.
The direct approach is to solve the problem in a co-rotating basis building on earlier works on factorizing fields by Cerezo et al.~ \cite{Cerezo2015,Cerezo2016,Cerezo2017}.
The role of magnetic fields is covered in Sec.~\ref{sec:MagneticFields}.
As it turns out, product eigenstates are naturally coherent states of a global representation of $SU(2)$.
Its generators are zero-energy modes that can be macroscopically occupied.
In fact, product eigenstates form condensates \cite{Batista2009,Batista2012}.
They are superpositions of all occupations of the zero modes.
We further connect product eigenstates to their classical counterparts following Schliemann and Mertens~\cite{Schliemann1998}.
This connection hints at an applicability to semi-classical and effective studies of quantum spins~\cite{Kim2016,Tserkovnyak2020}, e.g., product states have been used to elucidate the connection between classical and quantum skyrmions \cite{Takashima2016,Sotnikov2022}.
Notably, the central spin of a quantum skyrmion has been argued to decouple in the ground state in certain parameter regimes~\cite{Haller2022,Joshi2023,Joshi2024}.
We further review the classification of XYZ models by Zheng et al.~\cite{Zheng2025} and Bhowmick et al.~\cite{Bhowmick2025_2} based on Ref.~\cite{Gerken2025}.
The hallmark feature of product eigenstates at zero magnetic fields is their large energetic degeneracy at sweet spots of the quantum magnet's parameter space.
We give exact lower and upper bounds in Sec.~\ref{ch:degeneracy}.
An understanding of this `$\varepsilon$-space' is crucial for perturbative treatments of the quantum magnets away from the anisotropy sweet spot as the emergence of product eigenstates generically indicates significant changes in the physics of the models.
Let us note that other quantum spin models with extensive degeneracy have been recently proposed \cite{Changlani2018,Palle2021,Dmitriev2021,Nussinov2023,Fendley2019,Zadnik2021-1,Zadnik2021-2,Pozsgay2021,Jonay2026}.
We thoroughly review the case of spin chains featuring either spin helices or domain wall solutions as product eigenstates as representative examples of the general phenomenology.
This includes the condensation of product eigenstates at special points in parameter space and the exponential degeneracy of the $\varepsilon$-space.
We introduce an investigation of the role of Temperley--Lieb algebras for product eigenstates.
In particular, this paves the way for exact treatments of the exponential degeneracy in one dimension \cite{Deguchi2002,Hu2025}.
Nonintegrable, higher-dimensional models are of particular interest.
We discuss the square and (hyper)cubic lattice as well as three-coloring graphs like the triangular and kagome lattice and show how the exponential degeneracy emerges in these cases.
In the latter examples, product eigenstates even describe ground-state physics \cite{ Changlani2018}.

More broadly, the general theory of product eigenstates in Heisenberg models on graphs highlights the role of graph topology in  entanglement, phase transitions, and exact solvability.
Furthermore it serves as a guidance toward exponentially degenerate models.
The condensate corresponding to the macroscopically degenerate eigenspace should be markedly easier to prepare experimentally at high fidelity than entangled states \cite{Jepsen2022}, placing it within reach of a wide range of platforms \cite{Bloch2017,Chen2023,Sbierski2023,Ebadi2021,Semeghini2021,Jepsen2022,King2018,Tacchino2020,VanDyke2022,Khajetoorians2011,Khajetoorians2013,Chen2022}, cold-atom systems and quantum processors in particular.

\section{Spin coherent eigenstates}
\label{ch:higherspin}

In this section, we present the classification of spin coherent eigenstates.
We generalize our findings for spin-$1/2$ \cite{Gerken2025} to arbitrary irreducible representations of the spin algebra $\mathfrak{su}(2)$.
In addition, we further expand our results to non-uniform interactions.
To that end, we consider arbitrary non-uniform XXZ Heisenberg (symmetric) exchange and Dzyaloshinskii–Moriya (antisymmetric) exchange interactions (DMI).
We get a classification in terms of Kirchhoff orientations fully determining the product eigenstates or spin coherent eigenstates for higher spin quantum numbers.
These graph orientations abide by constraints on spin currents reminiscent of Kirchhoff's rules for electrical currents.
In fact, the classification can be obtained in different ways and it is one purpose of this section to illustrate these approaches in a self-contained and detailed manner.
The first method is to directly solve the eigenvalue problem for an ansatz of a spin coherent state.
This approach relies on the fact that spin coherent states can be locally rotated.
By this transformation, we get a ``co-rotating'' coordinate system where all spins are polarized along the same axis.
Inclusion of local magnetic fields is described in Sec.~\ref{sec:MagneticFields}.
In Sec.~\ref{sec:spincoherent}, we show how to interpret the product eigenstates or spin coherent eigenstates, respectively, as a spin coherent state of a higher-dimensional $\mathfrak{su}(2)$ representation.
A similar result has been obtained by Batista \cite{Batista2009} for the chain discussed in Sec.~\ref{sec:Batista}.
This representation has a spin quantum number linear in the number of spin particles in the system for each Kirchhoff orientation.
Since the spin quantum number grows with system size, it diverges in the thermodynamic limit, and the degenerate product eigenspace is effectively parametrized by a classical spin.
In the special case of uniform interactions, these representations turn out to be formally Fourier transformed spin operators along Euler circuits with a fine-tuned momentum $\gamma$, the anisotropy angle in agreement with one-dimensional Bethe ansatz results \cite{Popkov2021}, see Appendix~\ref{sec:phantom}.
This and the degeneracy of the product eigenstates motivates us to generalize our notion of zero modes acting on the fully polarized spin state.
The zero modes recover Kirchhoff's laws for product eigenstates.
Yet, there are additional zero modes beyond the ones generating the product eigenstates, e.g., acting only on subsystems~\cite{Miao2025}, see Sec.~\ref{sec:ZeroModes}.
Furthermore, we present a connection to classical spin dynamics.
Product eigenstates that are stationary solutions to the Schrödinger equation correspond to static solutions of the Landau--Lifshitz equation.
However, they carry an additional quantum constraint on the relative angles between interacting neighboring spins as can be derived from the energy variance for spin coherent states~\cite{Schliemann1998}.
The quantum constraint becomes negligible in the large-spin limit.
This recovers the familiar result \cite{Lieb1973} that, for large spin, we approach the limit of classical spins.
We conclude by a review of the extension of the XXZ classification scheme to the XYZ model that breaks the $U(1)$ symmetry.

\subsection{XXZ Hamiltonian with Dzyaloshinskii--Moriya interaction on a general graph}

We consider a class of magnets where the magnetic moments are given by localized quantum spins that interact via a Heisenberg exchange interaction.
A priori, we do not assume these Heisenberg magnets to be constrained in the interactions among their spins and their interactions.
Our ambition is rather to identify those spatial configurations that allow for product eigenstates to exist.
To this end, we formally describe the arrangement of quantum spins in the language of graph theory.
We label the spins by elements of a set $V$.
For spin $\ell=0, \frac{1}{2}, 1, \frac{3}{2}, \dots$, the Hilbert space is hence
\begin{equation}
    \mathcal{H} = \bigotimes_{i \in V} \mathbf{C}^{2\ell_i+1},
\end{equation}
where $\abs{V}$ is the cardinality of $V$.
We refer to the labels as sites or vertices.
Note that this also allows for different spin representations on different sites.
E.g., spin-$1/2$ on one site and spin-$42$ on the neighboring site.
Though, we exclude spin-$0$ since its spin representation is trivial, i.e., $S^x = S^y = S^z = 0$, which is equivalent to having no spin at that site.
In this section, we consider the interactions of the spins to be pairwise between two spins, either zero or a term that is rotationally symmetric about a distinguished axis, the $z$-axis.
Spins can be thought to be in proximity when they interact.
Hence, the set of all spin pairs with non-vanishing interaction $E$ defines the geometry of the spin system.
We call a pair of interacting spins an edge.
In particular, they can determine a minimal dimensionality of the system because vicinity cannot be realized in arbitrarily low dimensions.
The data of these two sets defines a graph $\Lambda = (V, E)$.

The most general bilinear interaction term between two spins at sites $i$ and $j$ that is $U(1)$ symmetric, i.e., invariant under rotations about a fixed axis (taken here to be the
$z$-axis), is 
\begin{equation}
\label{eq:interaction}
    h_{ij} = J_{ij} \left( S^x_i S^x_j + S^y_i S^y_j \right) + \Delta_{ij} S^z_i S^z_j - D_{ij} \left( S^x_i S^y_j - S^y_i S^x_j \right),
\end{equation}
with the (symmetric) exchange coupling $J_{ij}$, the anisotropy $\Delta_{ij}$ and the spin operators $S^{x}_i$, $S^{y}_i$ and $S^{z}_i$ acting on site $i$.
The spins obey the typical commutations relations
\begin{align}
\begin{split}
    &\left[ S^{x}_j, S^{y}_k \right] = \mathrm{i} \hbar S^z_j \delta_{jk}, \quad
    \left[ S^{y}_j, S^{z}_k \right] = \mathrm{i} \hbar S^x_j \delta_{jk}, \quad \mathrm{and} \\
    &\left[ S^{z}_j, S^{x}_k \right] = \mathrm{i} \hbar S^y_j \delta_{jk}.
\end{split}
\end{align}
Hence, they form a representation of the direct sum $\bigoplus_{j \in V} \mathfrak{su}(2)$, which is a real Lie algebra whose structure constants are the Levi--Civita symbol within each $\mathfrak{su}(2)$ times a Kronecker delta enforcing that generators on different sites commute.
Heisenberg exchange and Ising anisotropy are essential to the XXZ model but the $U(1)$ rotation symmetry allows for an additional antisymmetric Dzyaloshinskii--Moriya exchange interaction (DMI) term between spin components in the $x$-$y$ plane \cite{Dzyaloshinsky1958,Moriya1960}.
$D_{ij}$ is the strength of the DMI and $\kappa_{ij}= - \kappa_{ji} = \pm1$ is its sign.
The sign equips the graph with an orientation.
For further convenience, we allow only a single interaction term for a pair of sites $i$ and $j$.
The sites have to be different to exclude self interactions.
We also exclude disconnected systems, which can obviously be studied by considering the connected components.
In summary, the graphs that we consider for the spin system are connected, simple (neither loops nor parallel edges) and, depending on the presence of DMI, either oriented or unoriented.

An alternative way to represent the interaction term~\eqref{eq:interaction} is through replacing the Cartesian components of the spin operator $S^{x}_i$, $S^{y}_i$ and $S^{z}_i$ with the spherical components $S^{+}_i = S^{x}_i + \mathrm{i} S^{y}_i$, $S^{-}_i = S^{x}_i - \mathrm{i} S^{y}_i$ and $S^{z}_i$.
In a more formal language, we switch from the real Lie algebra $\mathfrak{su}(2)$ to its complexifictation $\mathfrak{sl}(2)$ with commutation relations
\begin{equation}
\label{eq:sphericalSpinoperators}
    \left[ S^{+}_j, S^{-}_k \right] = 2 \hbar S^z_j \delta_{jk} \quad \mathrm{and} \quad
    \left[ S^{z}_j, S^{\pm}_k \right] = \pm \hbar S^{\pm}_j \delta_{jk}.
\end{equation}
In the following, we may not distinguish rhetorically between the algebras $\bigoplus_{j \in V} \mathfrak{su}(2)$, $\bigoplus_{j \in V} \mathfrak{sl}(2)$, and single copies of $\mathfrak{su}(2)$ or $\mathfrak{sl}(2)$ unless necessary.
We consider every spin to come from an irreducible spin-$\ell_j$ representation.
Recall that irreps are constructed from unique (local) highest weight states $\ket{\uparrow}_j$ in the following way \cite{Fuchs1997}:
We have $S^+_{j} \ket{\uparrow}_j = 0$ and $S^z_j \ket{\uparrow}_j = S_j \ket{\uparrow}_j = \hbar \ell_j \ket{\uparrow}_j$ with the scalar $ S_j = \hbar \ell_j$.
The spin quantum numbers take values $\ell_j \in \{0, \frac{1}{2}, 1, \frac{3}{2}, \dots\}$.
The local representations is of dimension $2\ell_j +1$ with a basis given by $\ket{\uparrow}_j$, $S^-_j \ket{\uparrow}_j$, ..., $\left(S^-_j\right)^{2\ell_j} \ket{\uparrow}_j \neq 0$.

In spherical coordinates, the interaction term reads
\begin{equation}
\label{eq:interactionComplex}
    h_{ij} = \frac{1}{2} \left( \rho_{ij}S^-_i S^+_j + \rho^{*}_{ij} S^+_i S^-_j \right) + \Delta_{ij} S^z_i S^z_j
\end{equation}
with the complex exchange integral $\rho_{ij} = J_{ij} + \mathrm{i} D_{ij}$ 
and $\rho^{*}_{ij} = \rho_{ji}$.
In the spherical basis, it is clear why we can add the DMI as in Eq.~\eqref{eq:interaction}.
Adding the DMI term simply changes the exchange integral from a real to a complex quantity.

Let us make this more explicit by looking at the spin-$1/2$ case.
Here, a representation of the spin operators is given in terms of Pauli matrices as
$S^{x}_i = \hbar \sigma_i^{x} / 2$, $S^{y}_i = \hbar \sigma_i^{y} / 2$ and $S^{z}_i = \hbar \sigma_i^{z} / 2$.
Here, the interaction term reads
\begin{align}
\begin{split}
\label{eq:interactionMatrix}
    h_{ij} &= \frac{\hbar^2}{4}
    \begin{pmatrix}
    \Delta_{ij} & 0 & 0 & 0 \\
    0 & - \Delta_{ij} & 2\rho^{*}_{ij} & 0 \\
    0 & 2\rho_{ij} & - \Delta_{ij} & 0 \\
    0 & 0 & 0 & \Delta_{ij}
    \end{pmatrix}
    \\
    &=
    \frac{\hbar^2}{2}\Delta
    \begin{pmatrix}
    1 & 0 & 0 & 0 \\
    0 & 0 & \rho^{*}_{ij} / \Delta_{ij} & 0 \\
    0 & \rho_{ij} / \Delta_{ij} & 0 & 0 \\
    0 & 0 & 0 & 1
    \end{pmatrix}
    - \frac{\hbar^2}{4}\Delta_{ij}
\end{split}
\end{align}
From the last term, it can be seen that the interaction term is up to scaling and shifting simply a transposition of two spins deformed by a complex parameter $\rho_{ij} / \Delta_{ij}$ ($\Delta_{ij}$ is real) \cite{Faddeev1996}.
This is one way to justify the term exchange interaction.

In total, the dynamics are given in terms of a Hamiltonian constructed by assigning an XXZ spin-exchange interaction term and a Dzyaloshinskii--Moriya interaction (DMI) term to each edge.
\begin{align}
\begin{split}
\label{eq:Hamiltonian}
    H &= \sum_{\{ i,j \} \in E} h_{ij} \\ 
    &= \sum_{\{ i,j \} \in E} \Big[J_{ij} \left( S^x_i S^x_j + S^y_i S^y_j \right) + \Delta_{ij} S^z_i S^z_j  \\ 
    & \hspace{10ex} - D_{ij} \left( S^x_i S^y_j - S^y_i S^x_j \right)\Big] \\
    &= \sum_{\{ i,j \} \in E} \Big[\frac{1}{2} \left( \rho_{ij}S^-_i S^+_j + \rho^{*}_{ij} S^+_i S^-_j \right) + \Delta_{ij} S^z_i S^z_j\Big].
\end{split}
\end{align}
For $J=D=0$, this is the quantum Ising model where an eigenbasis is given by products of eigenvectors of $S^z$.
In this basis, the quantum Ising model is diagonal already.
We exclude this case.
In the following, we assume $J^2 + D^2 \neq 0$.

\subsection{Spin algebra and spin coherent states}
\label{sec:preliminariesDerivation}

Product states are the simplest conceivable states in our Hilbert space because they are fully described in terms of products of ``local" vectors, i.e., elements of $\mathbf{C}^{2\ell+1}$ which is the factors in the tensor product that is our Hilbert space.
They are ``simple" in the sense that they do not posses any (spatial) entanglement.
One might consider these states to be ``classical".
Yet, their dynamics are still governed by a quantum Hamiltonian.
So, these ``classical states" are at best a snapshot in time since they immediately evolve into an entangled quantum state.
This does not happen if the product states are stationary solutions to the Schrödinger equation.
This is equivalent to them being eigenstates of the respective Hamiltonian.
It is our aim to fully classify the product states that can be eigenstates of XXZ+DMI spin systems on arbitrary graphs.
The general form of a product state for spin-$1/2$ is
\begin{equation}
	\label{eq:ProductState}
	\ket{\Psi(\bm{\vartheta}, \bm{\varphi})} = \bigotimes_{i \in V} \left( \cos{\left(\frac{\vartheta_i}{2}\right)} e^{-\mathrm{i} \frac{\varphi_i}{2} } \ket{\uparrow}_i + \sin{\left(\frac{\vartheta_i}{2}\right)} e^{\mathrm{i} \frac{\varphi_i}{2} } \ket{\downarrow}_i\right).
\end{equation}
Here, $\bm{\vartheta} = (\vartheta_1, \dots, \vartheta_\abs{V})$ are the angles of the spin expectation vectors relative to the $z$-axis and $\bm{\varphi} = (\varphi_1, \dots, \varphi_\abs{V})$ are the angles in the $x$-$y$-plane, taking values $\vartheta_i \in (0, \pi)$ and $\varphi_i = [0, 2\pi)$.
We refer to the angles $\varphi_i$ and $\vartheta_i$ as the Bloch angles of the $i^\text{th}$ spin, where $\varphi_i$ is the azimuthal angle and $\vartheta_i$ is the polar angle.

The generalization of product states to higher spins is made more involved by the fact that each local state belongs to $\mathbf{C}P^{2\ell_j}$~\cite{Bengtsson2006}.
For spin-$1/2$, this is the Bloch sphere.
For higher spin quantum numbers, its real dimension is $4\ell_j$.
In principle, one could uniquely generate the product states from the highest-weight state by a transformation in
$SU(N) / U(N-1)$  \cite{Perelomov1972,Gilmore1972,Zhang1990}, i.e., norm-preserving transformations up to redundant rotations in the plane orthogonal to the highest-weight state as well as global phase transformations.
The larger number of parameters in combination with a potentially changing numbers of parameters for mixtures of different spins in the system is a challenge for the classification
However, this can be overcome by constraining ourselves to spin coherent states as the appropriate generalization of the spin-$1/2$ product states in Eqs. \eqref{eq:ProductState} and~\eqref{eq:phantomhelix}.
Here, we preserve the Bloch picture by considering only $SU(2)$ rotations of the local highest-weight state.
Locally, each rotation is generated by $\mathfrak{su}(2)$.
Their actions combine to the algebra $\bigoplus_{j\in V} \mathfrak{su}(2)$ for the many-spin system.
The local $SU(2)$ rotation operators (or $SU(2)$ displacement operators) can be expressed as \cite{Sakurai2020}
\begin{equation}
\label{eq:localrotation}
    U_j(\vartheta_j, \varphi_j) = e^{-i \frac{\varphi_j}{\hbar} S^z_j} e^{-i \frac{\vartheta_j}{\hbar} S^y_j},
\end{equation}
where we ignore the physically irrelevant phase factor generated by an initial rotation about the $z$-axis.
The simultaneous rotation of all spins is then described by
\begin{equation}
\label{eq:corotationTrafo}
    U(\boldsymbol{\vartheta}, \boldsymbol{\varphi})
    = \prod_{j \in V}
    U_j(\vartheta_j, \varphi_j).
\end{equation}
Here, $\boldsymbol{\vartheta} = (\vartheta_j)_{j\in V}$ and $\boldsymbol{\varphi}= (\varphi_j)_{j\in V}$ are tuples containing the Bloch angles.
Spin coherent states are given by the action of that rotation operator on the highest weight state
\begin{equation}
\label{eq:scState}\ket{\Psi(\boldsymbol{\vartheta}, \boldsymbol{\varphi})} = U(\boldsymbol{\vartheta}, \boldsymbol{\varphi}) \ket{\Omega}.
\end{equation}
The highest weight state for the collection of all spin operators is the product of local highest weight states $$\ket{\Omega} = \bigotimes_{j \in V} \ket{\uparrow}_j.$$
The action of the local spin operators on that state is
\begin{align}
\label{eq:sphericalSpin}
    S^+_{j} \ket{\Omega}_j = 0 \quad
    \mathrm{and} \quad
    S^z_j \ket{\uparrow}_j = \hbar \ell_j \ket{\Omega}.
\end{align}
The state $S^-_j \ket{\Omega}$ is a single spin-flipped state at site $j$.
The last state is up to normalization the lowest weight $\ket{\downarrow}_j$ state since $S^-_j \ket{\downarrow}_j \propto \left(S^-_j\right)^{2\ell_j+1} \ket{\uparrow}_j = 0$.
We further introduce the global lowest weight state
$$\ket{\bar{\Omega}} = \bigotimes_{j\in V} \ket{\downarrow}_j.$$
The state $\ket{\Omega}$ is the unique state with highest total $z$-spin $S^z_\mathrm{tot} \ket{\Omega} = \sum_{j \in V} S^z_j \ket{\Omega} = L \ket{\Omega}$ where $L = \sum_{j \in V} \ell_j$.
For spin-$1/2$, Eq.~\eqref{eq:scState} reduces to the product state in Eq.~\eqref{eq:ProductState} up to a phase factor.
Indeed, spin coherent states preserve the Bloch picture for arbitrary spin since the Bloch angles, $\vartheta_j$ and $\varphi_j$, parametrize a sphere of spin expectation values \cite{Radcliffe1971}
\begin{equation}
    \langle \mathbf{S}_j \rangle
    =
    \begin{pmatrix}
        \langle S^x_j \rangle \\
        \langle S^y_j \rangle \\
        \langle S^z_j \rangle
    \end{pmatrix}
    =
    \hbar \ell_j
    \begin{pmatrix}
        \sin{\vartheta_j} \cos{\varphi_j} \\
        \sin{\vartheta_j} \sin{\varphi_j} \\
        \cos{\vartheta_j}
    \end{pmatrix}.
\end{equation}
The expectation value is taken with respect to the state $\ket{\Psi(\boldsymbol{\vartheta}, \boldsymbol{\varphi})}$ in Eq.~\eqref{eq:scState}.
Note that we may drop the distinction between product states and spin coherent states in later sections.
Further, the notion of spin coherent state can be ambiguous as it depends on the underlying Lie group.
Here, we assume $SU(2)^{\times \abs{V}}$ coherent states, i.e.,
the Lie group $SU(2)^{\times \abs{V}} = SU(2) \times \dots \times SU(2)$ of $\abs{V}$ copies of $SU(2)$
generated by the Lie algebra $\bigoplus_{j\in V} \mathfrak{su}(2)$.
In Sec.~\ref{sec:ZeroModes}, we make a distinction between $SU(2)^{\times \abs{V}}$ coherent states and $SU(2)$ coherent states, as the classification of product eigenstates reduces the former to the latter for a global $\mathfrak{su}(2)$ representation generating the product eigenstates.

\subsection{Kirchhoff rules}
\label{ch:overview}

Before we discuss the general solution of the product eigenstate classification problem in Sec.~\ref{ch:higherspin}, let us emphasize the key factor allowing for the classification of these states is their locality.
Transforming to a co-rotating coordinate system allows for an exact solution of the eigenvalue problem $H \ket{\Psi(\bm{\vartheta}, \bm{\varphi})} = \varepsilon(\bm{\vartheta}, \bm{\varphi}) \ket{\Psi(\bm{\vartheta}, \bm{\varphi})}$.
Then, the classification can be deduced from a coupled set of trigonometric equations constraining the angles $\bm{\vartheta}$ and $\bm{\varphi}$, see Eq.~\eqref{eq:corotatingAction}.
We derived and solved these equations in Ref.~\cite{Gerken2025}.

\begin{figure}
	\includegraphics[width=\columnwidth]{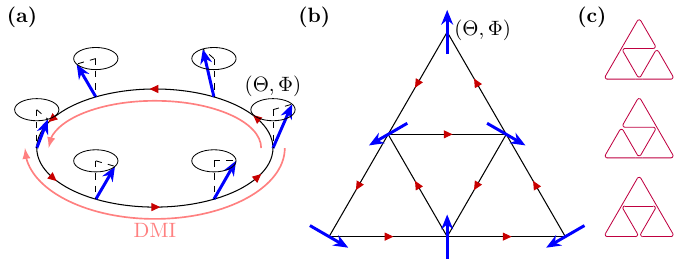}
	\caption{\label{fig:triangle} Graphical solution to the product eigenstate problem, shown by a Heisenberg model on two graphs with spins at the vertices (blue arrows depict spin expectation values $\langle \mathbf{S} \rangle = \left(\langle S^x\rangle, \langle S^y\rangle, \langle S^z\rangle\right)^T$) and edges denote the exchange interaction and the DMI, see Eq.(\ref{eq:Hamiltonian}).
	The change of the azimuthal angle along an edge can take the values $\kappa_{ij} \delta + \sigma_{ij} \gamma$. 	The sign $\sigma_{ij}$ is indicated by the direction of the red arrows. 
	\textbf{(a)} Spin chain with anisotropy and bias angles $\gamma = \pi /3$ and $\delta = \pi /6$.
	The signs of the DMI $\kappa_{ij}$ are indicated by rose arrows giving bias angles of $+\delta$ (top half) and $-\delta$ (bottom half).
	The reference angles are $\Theta=\pi/3$ and $\Phi=\pi/6$.
	\textbf{(b)} Triangular lattice with $\gamma = 2\pi /3$ and $D=0$ with a product eigenstate 
	and the corresponding
	Kirchhoff orientation
	(red arrows)
	for reference angles $\Theta=\Phi=\pi/2$ (top view).
	\textbf{(c)} Euler circuit for the triangular lattice in (b). Reproduced from Ref.~\cite{Gerken2025}. ©2025 American Physical Society.
	}
\end{figure}

As a motivation, we first focus on the a homogeneous spin-$\ell$ case with uniform  interactions, i.e., $\rho_{ij} \equiv J + \mathrm{i}\kappa_{ij} D$ and $\Delta_{ij} \equiv \Delta$ for all edges and work out the essential structure of the classification with this most basic example.
We have a compelling dual description of product eigenstates using the language of graph theory.
Spin coherent states are fully determined by their Bloch angles.
So, the eigenvalue equation results in constraining equations for the Bloch angles.
As is shown in Sec.~\ref{sec:derivation}, 
among the constraining equations there are equations, one for each edge, that constrain the relative angles of pairs of adjacent spins independent of each other.
The remaining equations can then be condensed to very few rules that relate all spins adjacent to a single vertex.
These equations characterize all product eigenstates.
For easy-axis magnetism, $\Delta^2 > J^2 + D^2$,
we find that there are only the trivial product eigenstates $\ket{\uparrow \dots \uparrow}$ and $\ket{\downarrow \dots\downarrow}$ in finite systems.
Additional interactions such as magnetic fields are required to obtain further product eigenstates in this case, see Sec.~\ref{sec:MagneticFields}.
For easy-plane magnetism, $\Delta^2 \leq J^2 + D^2$, let us develop a graphical interpretation of the constraints for the product eigenstates. 
The constraint's first and most simple consequence is that
the polar angle of the spins is constant $\vartheta_j = \Theta$ over the entire graph.
This corresponds to a canted spin configuration.
Every spin has a fixed angle to the anisotropy axis.
Secondly, the exchange interactions constrain the azimuthal angles of adjacent spins to $\varphi_i-\varphi_j = \kappa_{ij} \delta + \sigma_{ij} \gamma$, where the Dzyaloshinskii--Moriya interaction defines a bias angle
$\delta = \arg\left(J + \mathrm{i} D \right)$
and the anisotropy determines the anisotropy angle $\gamma = \arccos\left(\Delta / \sqrt{J^2 + D^2}\right)$. 
This means the anisotropy induces a rotation of the spins in the easy plane, and the rotation sense, unlike for the DMI, is arbitrary.
Hence, each edge has a binary degree of freedom with $\sigma_{ij} = - \sigma_{ji} = \pm 1$.
In total, the degrees of freedom of the product eigenstates are two continuous global angles $\Theta$ and $\Phi$, fixing the orientation of a reference spin $\vartheta_1 \equiv \Theta$ and $\varphi_1 \equiv \Phi$, as well as the discrete degree of freedom of choosing  signs $\sigma_{ij}$ for the edges. 
The latter degree of freedom corresponds to choosing an orientation of the underlying graph described by assigning a direction to each edge $\{i,j\}$ that we depict by an arrow pointing toward vertex $i$ if 
$\varphi_i - \varphi_j = \kappa_{ij} \delta + \gamma$
and in the other direction if
$\varphi_i - \varphi_j = \kappa_{ij} \delta - \gamma$, see Figs.~\ref{fig:triangle}a and~\ref{fig:triangle}b.
This orientation, together with the angles $\Theta$ and $\Phi$, provides an alternative to tabulating the Bloch angles of the product eigenstates.
Yet, the fulfillment of the angle constraints is not a sufficient condition for the existence of product eigenstates.
The choice of the orientation $\sigma$ has to be commensurate with two rules reminiscent of Kirchhoff's laws for electrical currents:
\begin{itemize}[itemindent=4em]
	\item[
	\textbf{Vertex rule}:
	]
	At each vertex $i$, the number of ingoing arrows equals the number of outgoing arrows. $\sum_{j \in V : \{i,j\}\in E} \sigma_{ij}
	= 0$, depicted by, e.g.,  
	$
    \begin{array}{l}
    \includegraphics[width=40pt]{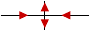}
    \end{array}
    $.
	\item[
	\textbf{Circuit rule}:
	]
	The change of the azimuthal angle along a circuit $\Gamma \subset E$ in the graph must consistently be an integer multiple of $2\pi$. $\sum_{\{i,j\}\in \Gamma} \left(\kappa_{ij} \delta + \sigma_{ij} \gamma\right)
	\equiv 0 \ (\operatorname{mod}  2\pi)$, depicted by, e.g.,  
$
\begin{array}{l}
\includegraphics[width=40pt]{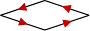}
\end{array}
$.
\end{itemize}
There are two special cases for $\Delta^2 = J^2 + D^2$ at the transition between easy-axis and easy-plane magnetism.
First, for $\gamma=0$, $\sigma$ is not well-defined since $-\gamma \equiv \gamma \ (\operatorname{mod} 2\pi)$.
Yet, the circuit rule remains meaningful and allows for nontrivial product eigenstates only at special values of $\delta$.
By means of local rotations about the anisotropy axis, these Hamiltonians are unitarily equivalent to the XXX Hamiltonian \cite{Perk1976,Alcaraz1990} whose product eigenstates are fully polarized states along an arbitrary direction.
The local rotation angle is simply the bias angle $\kappa_{ij} \delta$.
Second, for $\gamma=\pi$, $\sigma$ is not well-defined either.
Still, like in the previous case, nontrivial product eigenstates exist if the circuit rule can be fulfilled.
The vertex rule is not to be confused with Gauss' law in lattice gauge theories \cite{Chandrasekharan1997}.
In physical terms, the vertex rule corresponds to the local conservation of the $z$-component of the spin, i.e., compensating spin supercurrents $C_{ij} = J_{ij} \langle S_i^y S_{j}^x - S_i^x S_{j}^y \rangle - \kappa_{ij}D= \langle \left( \mathbf{S}_i \times \mathbf{S}_{j} \right)_z \rangle$ at vertex $i$
\begin{equation}
\label{eq:SpinSuperCurrent}
	\langle \dot{S^z_i} \rangle
	=  \hspace*{-1ex} \sum_{\{i, j\} \in E} \hspace*{-1ex} C_{ij} =\frac{\sin^2(\Theta)\sin(\gamma)\hbar^2 J}{4\cos(\delta)} \hspace*{-1ex} \sum_{\{i, j\} \in E} \hspace*{-1ex} \sigma_{ij}
	 = 0.
\end{equation}
In accordance with this interpretation,
the vertex rule can be extended to Hamiltonians including local magnetic fields $\mathbf{B}_i \mathbf{S}_i$ such that the fields act as source and sink terms compensating the difference between ingoing and outgoing arrows, see Sec.~\ref{sec:MagneticFields}.
The circuit rule can be satisfied for arbitrary product states by locally fine-tuning the DMI \cite{Kim2013,Shanavas2014,Zhang2018}, while the vertex rule can be satisfied by applying local magnetic fields.

At this point, we want to establish some terminology.
An orientation $\sigma$ that satisfies the vertex rule at each vertex is called an \textit{Euler orientation}.
Graphs with Euler orientations have at least one closed circuit that travels each edge in the direction of the Euler orientation exactly once.
Such a circuit can be explicitly constructed, e.g., by the Hierholzer algorithm \cite{Euler1741,Hierholzer1873,Gibbons1985}.
To simplify terminology, we refer to an Euler orientation fulfilling the circuit rule for a Hamiltonian of the form in Eq.~\eqref{eq:Hamiltonian} as a \textit{Kirchhoff orientation} of a \textit{Kirchhoff graph}.
This should not be confused with the notion of Kirchhoff graphs in the context of reaction route graphs~\cite{Fehribach2009,Fishtik2004}.
Of course, the existence of a Kirchhoff orientation is tied to the value of the anisotropy angle $\gamma$ and potentially the DM interaction.
Yet, we may suppress this dependence in our nomenclature.
We also note that in the absence of DMI, inverting the direction of arrows in a Kirchhoff orientation generally yields another permissible orientation.
We say that the corresponding product eigenstates have opposite helicity.

The simplest example of a Kirchhoff graph are periodic spin chains.
For appropriate anisotropies there are two Kirchhoff orientations.
One circling the chain clockwise, the other circling counter-clockwise.
The product states are simply helices winding in the easy plane with a fixed canting angle to the hard axis.
A helix with a pitch angle locally distorted by DMI is depicted in Fig.~\ref{fig:triangle}a.
We elaborate on this example in Sec.~\ref{ch:SpinChain}.
In fact, helices are the archetype of a product eigenstate.
Any product state commensurate with the Kirchhoff rules has this appealing interpretation:
When we unravel a Euler circuit as above,
the state looks like a helix with local pitch angles $\gamma$ 
that are distorted by local bias angles $\pm\delta$ in presence of DMI.
In this sense, the product states are a natural extension of the recently discovered phantom helices~\cite{Popkov2021,Zhang2021-1,Zhang2021-2} to arbitrary graphs and dimensions.
This idea is made precise in Sec.~\ref{sec:spincoherent}.

It is not surprising that two continuous degrees of freedom, $\Phi$ and $\Theta$, generate substantial degeneracy.
In fact, all product eigenstates irrespective of $J$ and $D$ share the same energy
\begin{equation}
    \varepsilon = \sum_{\{i, j\} \in E} \Delta_{ij} S_i S_j.
\end{equation}
This reduces to $\varepsilon = \Delta S^2 \abs{E}$ for uniform interactions and spin quantum numbers.
For the most general formulae, we refer to Eqs.~\eqref{eq:energy_easyplane} and~\eqref{eq:EnergyMagnetic}.
Hence, the product eigenstates span a large degenerate eigenspace.
We call this the \textit{product eigenspace}.
For later reference, we also want to call the space of energy $\varepsilon$ that might be larger than the product eigenspace, the \textit{$\varepsilon$-space}.
This energy may not be the ground state energy but generally lies mid-spectrum.

A second example goes beyond the one-dimensionality of chains.
Fig.~\ref{fig:triangle}b depicts the triangular lattice, which also features two Kirchhoff orientations, a pair with opposite helicity.
Unlike for the spin chain, the triangular lattice possesses Kirchhoff orientations only for $\gamma = \frac{2\pi}{3} = 120^\circ$.
Its Euler circuits are given in Fig.~\ref{fig:triangle}c.
Note that Fig.~\ref{fig:triangle} shows open boundary conditions with a triangular frame necessitated by the vertex rule.
Periodic boundary conditions introduce an additional periodic closure condition, cf.~\ref{sec:periodicChain}. 
A special feature of the triangular lattice is that $\varepsilon$ is indeed the ground state energy.
This a generic feature for lattices made from triangular motifs \cite{Changlani2018}.
We elaborate on these examples in Sec.~\ref{sec:frustration}.

\subsection{General classification of spin coherent eigenstates}
\label{sec:derivation}

In this section, we derive the cornerstone that a large part of this article is resting on.
As it turns out spin coherent eigenstates can be fully classified in terms of the existence of Kirchhoff orientations on the interaction graph of the spin model.
This can be done irrespective of the spin quantum number or choice of parameters as long as they are commensurate with Kirchhoff rules analogous to the one's presented in the preceding Sec.~\ref{ch:overview}.

We consider the Hamiltonian in Eq.~\eqref{eq:Hamiltonian} with the following convenient parameterizations
\begin{align}
\label{eq:parametrization}
    \rho_{ij} &= J_{ij} + \mathrm{i} D_{ij} = \abs{\rho_{ij}} e^{\mathrm{i} \delta_{ij}} \in \mathbf{C} \quad
    \text{and} \\
    \label{eq:parametrization2}
    \frac{\Delta_{ij}}{\abs{\rho_{ij}}}
    &= \cos(\gamma_{ij}) = \operatorname{sgn}(\Delta_{ij})\cosh(\eta_{ij}) \in \mathbf{R}.
\end{align}
We introduce the bias angle $\delta_{ij} = - \delta_{ji} \in \mathbf{R}$ and the anisotropy angle $\gamma_{ij} = \gamma_{ji} \in \mathbf{R} \cup \mathrm{i}\mathbf{R} \cup (\mathrm{i}\mathbf{R}+\pi)$.
For positive $\Delta_{ij}$, we introduce the parameterization $\gamma_{ij} = \mathrm{i}\eta_{ij}$, and for negative $\Delta_{ij}$, we have $\gamma_{ij} = \mathrm{i}\eta_{ij} +\pi$.
Since the Hamiltonian $H$ is symmetric under rotations about the $z$-axis, the fully polarized state $\ket{\Omega}$, the only state of total $z$-spin $L$, is an eigenstate of $H$ with energy $\varepsilon = \hbar^2 \sum_{ \{ i, j \} \in E} \Delta_{ij} \ell_i\ell_j$. 
The direct approach to classify all spin coherent eigenstates is to solve the eigenvalue problem
\begin{equation}
\label{eq:eigenvalueProblem}
    H \ket{\Psi(\boldsymbol{\vartheta}, \boldsymbol{\varphi})}
    = \varepsilon \ket{\Psi(\boldsymbol{\vartheta}, \boldsymbol{\varphi})}
\end{equation}
where $\ket{\Psi(\boldsymbol{\vartheta}, \boldsymbol{\varphi})}$ is the spin coherent state in Eq.~\eqref{eq:scState}.
This eigenvalue problem is equivalent to
\begin{equation}
\label{eq:eigenvalueCorotated}
    U^\dagger(\boldsymbol{\vartheta}, \boldsymbol{\varphi}) H  U(\boldsymbol{\vartheta}, \boldsymbol{\varphi}) \ket{\Omega}
    = \varepsilon \ket{\Omega}.
\end{equation}
The unitary transformation $U$ establishes a co-rotating basis for the spin coherent states, see Eq.~\eqref{eq:corotationTrafo}.
In that basis, all spins in the spin coherent state are aligned to the new $z$-axis.
This comes at the expense of a more involved Hamiltonian.
Yet, since $U$ is a purely local transformation, i.e., the spins are merely locally rotated by the Bloch angles $\vartheta_j$ and $\varphi_j$, it is feasible to write down the action of $H$ on the highest-weight state $\ket{\Omega}$ in that basis and solve the eigenvalue problem.
This ansatz has been performed in the literature to varying degrees of generality \cite{Pokrovskii1975,Granovskii1985,Cerezo2015,Cerezo2016,Cerezo2017} and solved for special cases in particular in the context of factorizing fields \cite{Cerezo2015,Cerezo2016,Cerezo2017}.
The novelty of our results lies mainly in the general solution and its underlying graph theoretic framework.
This framework allows us to get a systematic understanding of product eigenstates, also in highly inhomogeneous systems and, in particular, in systems of spins with mixed quantum spin numbers.
As such, our work further provides a unifying description for the partially disconnected works on product eigenstates in the literature.  

Let us compute the action of the Hamiltonian on the highest weight state in the co-rotated basis.
Since the transformation $U$ is local transformation of a single interaction term $U^\dagger h_{ij} U = U_i^\dagger U_j^\dagger h_{ij} U_i U_j$ is computed via the identities for the spin rotations \cite{Tasaki2020}:
\begin{align}
    e^{\mathrm{i}\frac{\vartheta}{\hbar}S^y} S^\pm e^{-\mathrm{i}\frac{\vartheta}{\hbar}S^y}
    =&
    \pm \frac{S^+ - S^-}{2}
    + \cos(\vartheta) \frac{S^+ + S^-}{2}
    \nonumber \\
    &+ \sin(\vartheta) S^z,
    \\
    e^{\mathrm{i} \frac{\varphi}{\hbar}S^z} S^\pm e^{-\mathrm{i} \frac{\varphi}{\hbar}S^z} =& e^{\pm\mathrm{i}\varphi} S^\pm,
    \\
    e^{\mathrm{i}\frac{\vartheta}{\hbar}S^y} S^z e^{-\mathrm{i}\frac{\vartheta}{\hbar}S^y}
    =&
    \cos(\vartheta) S^z
    - \sin(\vartheta) \frac{S^+ + S^-}{2},
    \\
    e^{\mathrm{i} \frac{\varphi}{\hbar}S^z} S^z e^{-\mathrm{i} \frac{\varphi}{\hbar}S^z} =& S^z.
\end{align}
We sum over all interaction terms to get the transformed Hamiltonian and act on the highest-weight state in order to derive the conditions for this state to be an eigenstate.
To evaluate the action, we only make use of the algebra of $\mathfrak{sl}(2)$ and its generators' actions on the spin-flipped states.
We find the action
\begin{widetext}
\begin{align}
\begin{split}
\label{eq:corotatingAction}
     U^\dagger H U \ket{\Omega} =&
     \sum_{\{i, j\} \in E}  \abs{\rho_{ij}} \hbar^2 \ell_i \ell_j
     \left(
     \sin(\vartheta_i) \sin(\vartheta_j) \cos(\delta_{ij} - (\varphi_i - \varphi_j))
     +
     \cos(\vartheta_i) \cos(\vartheta_j) \cos(\gamma_{ij})
     \right)
     \ket{\Omega}
     \\
     &+\sum_{i \in V} \sum_{\{i, j\} \in E} \frac{1}{2} \abs{\rho_{ij}} \hbar \ell_j
     \big(
     \cos(\vartheta_i) \sin(\vartheta_j) \cos(\delta_{ij} - (\varphi_i - \varphi_j))
     - \sin(\vartheta_i) \cos(\vartheta_j) \cos(\gamma_{ij})
     \\
     &\hspace{3.6cm}+ \mathrm{i} \sin(\vartheta_j) \sin(\delta_{ij} - (\varphi_i - \varphi_j))
     \big)
     S^-_i \ket{\Omega}
     \\
     &+\sum_{\{i, j\} \in E}  \frac{1}{4} \abs{\rho_{ij}}
     \big(
     (\cos(\vartheta_i) \cos(\vartheta_j) - 1) \cos(\delta_{ij} - (\varphi_i - \varphi_j))
     +
     \sin(\vartheta_i) \sin(\vartheta_j) \cos(\gamma_{ij})
     \\
     &\hspace{2.6cm}+ \mathrm{i} (\cos(\vartheta_j) - \cos(\vartheta_i)) \sin(\delta_{ij} - (\varphi_i - \varphi_j))
     \big)
     S^-_i S^-_j \ket{\Omega}.
\end{split}
\end{align}
\end{widetext}
Since the states $\ket{\Omega}$,
$S^-_i \ket{\Omega}$ and $S^-_i S^-_j \ket{\Omega}$ ($i\neq j$)
are linearly independent as we deal with irreducible local representations, $S^-_i \ket{\Omega}$ in the helical co-rotated basis is an eigenstate if and only if the prefactors for the states $S^-_i \ket{\Omega}$ and $S^-_i S^-_j \ket{\Omega}$ vanish.
This is the case when at each edge $\{i, j\}$, we have
\begin{align}
\label{eq:edge1}
    0 =& (\cos(\vartheta_j) - \cos(\vartheta_i)) \sin(\delta_{ij} - (\varphi_i - \varphi_j)) \quad \mathrm{and}
    \\
\label{eq:edge2}
    0 =& (\cos(\vartheta_i) \cos(\vartheta_j) - 1) \cos(\delta_{ij} - (\varphi_i - \varphi_j))
    \nonumber \\
     &+
     \sin(\vartheta_i) \sin(\vartheta_j) \cos(\gamma_{ij}).
\end{align}
For each vertex $i$, there are the constraints that
\begin{align}
    0 &= \sum_{\{i, j\} \in E} \hspace*{-1ex}\abs{\rho_{ij}} \ell_j
     \big(
     \cos(\vartheta_i) \sin(\vartheta_j) \cos(\delta_{ij} - (\varphi_i - \varphi_j)) \notag
     \\
     \label{eq:vertex1}
     &\hspace{2.6cm}- \sin(\vartheta_i) \cos(\vartheta_j) \cos(\gamma_{ij})
     \big),
     \\
\label{eq:vertex2}
    0 &= \sum_{\{i, j\} \in E} \hspace*{-1ex} \abs{\rho_{ij}} \ell_j \sin(\vartheta_j) \sin(\delta_{ij} - (\varphi_i - \varphi_j))
\end{align}
Despite the potential complexity, these coupled trigonometric equations possess a closed-form solution.
Let us solve the equations step-by-step starting with the first edge equation Eq.~\eqref{eq:edge1}.
There are two cases to consider.

\paragraph{Easy-plane interactions.}
\label{paragraph:easyPlane}
The first case, $\cos(\vartheta_i) = \cos(\vartheta_j)$, implies that this edge can only have an easy-plane interaction, i.e., $\abs{\Delta_{ij}} \leq \abs{\rho_{ij}}$, and all spins only rotate in the easy plane by fixed angles.
As $\vartheta_{i}$ and $\vartheta_{j}$ take values from $0$ to $\pi$, it follows that $\vartheta_{i} = \vartheta_{j}$.
We set $\Theta \equiv \vartheta_{i} = \vartheta_{j}$ assuming that the graph is connected.
Otherwise, there would be a $\Theta$ for any connected component of the graph.
Inserting this into Eq.~\eqref{eq:edge2} yields $\sin^2(\Theta) (\cos(\delta_{ij} - (\varphi_i - \varphi_j)) - \cos(\gamma_{ij})) = 0$.
The boundary cases $\Theta= 0, \pi$ correspond to the trivial eigenstates $\ket{\Omega}$ and $\ket{\Bar{\Omega}}$.
Note that the $\varphi_j$'s are redundant parameters in these cases.
This is merely a consequence of the chosen parametrization for the spin coherent states and does not contradict any of the constraints in Eqs.~\eqref{eq:edge1}--\eqref{eq:vertex2}.
For other polar angles, the same equation results in a constraint for the relative angles between neighboring spins $\varphi_i - \varphi_j = \delta_{ij} + \sigma_{ij} \gamma_{ij}$.
Where $\sigma_{ij}$ takes values $\pm$ and is antisymmetric $\sigma_{ij} = - \sigma_{ji}$.
Since the angles and $\delta_{ij}$ are real by definition, $\gamma_{ij}$ must be real as well.
This amounts to the edge having an easy-plane interaction, i.e., $\abs{\Delta_{ij}} \leq \abs{\rho_{ij}}$.
With these angle relations, Eq.~\eqref{eq:vertex1} is automatically fulfilled if all interactions are of easy-plane type.
Eq.~\eqref{eq:vertex2} becomes $\sum_{\{i, j\} \in E} \abs{\rho_{ij}} \sin(\gamma_{ij}) \ell_j \sigma_{ij} = 0$.
We can interpret $\sigma_{ij}$ as an orientation of the graph's edge $\{i, j\}$ which can be visualized by an arrow attached to the edge.
In that picture, this last rule requires that the weighted numbers of ingoing and outgoing arrows needs to be balanced.
These weights are essentially spin currents, see Eq.~\eqref{eq:SpinSuperCurrent}.
In the case that all weights $\abs{\rho_{ij}} \ell_j$ are equal, this simplifies to the constraint that the number of ingoing arrows is the number of outgoing arrows reminiscent of Kirchhoff's first law for electrical circuits.
In that picture, we may think about the orientations as voltages and the weights as conductances.
And, in fact, this vertex rule is what makes the orientation $\sigma_{ij}$ an Euler orientation.
Inserting the angle constraints into Eq.~\eqref{eq:corotatingAction} gives the energy of the spin coherent eigenstates
\begin{equation}
\label{eq:energy_easyplane}
    \varepsilon = \hbar^2 \sum_{ \{ j, k \} \in E} \Delta_{jk} \ell_j\ell_k,
\end{equation}
which is independent of both the pitch angle $\varphi_i - \varphi_j$ and canting angle $\Theta$ creating a highly degenerate eigenspace.

\paragraph{Easy-axis interactions.}
\label{paragraph:easyAxis}
Let us go back to the second solution for the first edge equation Eq.~\eqref{eq:edge1}.
This case only allows for easy-axis interactions, i.e., $\abs{\Delta_{ij}} \geq \abs{\rho_{ij}}$, and only the polar angles rotate while the azimuthal angles are fully determined by the bias angles $\delta_{ij}$ and the sign of $\Delta_{ij}$.
Here, the first relation is a constraint on the relative angle resulting in $\varphi_i - \varphi_j = \delta_{ij}$ or $\varphi_i - \varphi_j = \delta_{ij} + \pi$.
I.e., the angle in the $x$-$y$ plane is fixed by the DMI.
Unlike in the easy-plane case, there is no degree of freedom in the plane apart from a global angle since all differences are fixed.
Each constraint admits a solution for only one sign of $\Delta_{ij}$.
For the opposite sign, the constraint is incompatible with the requirement \(0 \leq \vartheta_j \leq \pi\), as we show below.
Note that we may consider arbitrary $\vartheta_j$ but then the parameterization ceases to uniquely describe a Bloch vector amounting to effectively describing a multi-cover of the Bloch sphere.
Excluding other values of $\vartheta$ spares us from the need to identify equivalent angle combinations.
The difference between the two constraints is in the sign of $\cos(\delta_{ij} - (\varphi_i - \varphi_j)) = {\color{blue} \pm} 1$ that we are going to highlight in blue from now on.
A constraint on the polar angles $\vartheta_i$ comes from Eq.~\eqref{eq:edge2}.
First, suppose that either $\vartheta_i$ or $\vartheta_j$ is $0$ or $\pi$.
Without loss of generality, $\vartheta_j = 0, \pi$.
In that instance, $\sin(\vartheta_j) = 0$ and $\cos(\vartheta_j) = \pm 1$.
Eq.~\eqref{eq:edge2} becomes $\cos(\vartheta_i) = \cos(\vartheta_i)^{-1} = \pm 1$ which implies $\vartheta_i = \vartheta_j = 0, \pi$.
These are again the trivial product eigenstates $\ket{\Omega}$ and $\ket{\bar{\Omega}}$.

In the next step, let us turn to the more general case of $\vartheta_i, \vartheta_j \neq 0, \pi$.
Using elemental identities for trigonometric equations, we can write
\begin{align}
    \begin{split}
        {\color{blue} \pm} 2  \cos(\gamma_{ij}) =
        \frac{\tan(\vartheta_j / 2)}{\tan(\vartheta_i / 2)}
        +
        \frac{\tan(\vartheta_i /2 )}{\tan(\vartheta_j / 2)}.
    \end{split}
\end{align}
Note that $\tan(\vartheta / 2)$ is always positive and non-zero for $0<\vartheta<\pi$.
Also, set $x = \tan(\vartheta_j / 2) / \tan(\vartheta_i / 2)$.
Then, ${\color{blue} \pm} \cos(\gamma_{ij}) = (x + x^{-1}) / 2 = x^{-1} (x^2 - 2x + 1 + 2x) / 2 = x^{-1} (x - 1)^2 / 2 + 1 \geq 1$.
This inequality gives us two insights.
First, we find that the constraints are compatible with the allowed range of the polar angles only if ${\color{blue} \pm} \cos(\gamma_{ij}) = \cosh(\eta_{ij})$ and $\varphi_i - \varphi_j = \delta_{ij} + m_{ij} \pi$, where $m_{ij} = (1-\operatorname{sgn}(\Delta_{ij}))/2$.
Second, the definition of $\cos(\gamma_{ij}) = \Delta_{ij} / \abs{\rho_{ij}}$ implies that this case is the easy-axis case where the anisotropy axis has the dominating interaction strength $\abs{\Delta_{ij}} \geq \abs{\rho_{ij}} = \sqrt{J_{ij}^2 + D_{ij}^2}$.
As a consequence $\gamma_{ij}$ ceases to be a real quantity and hence its interpretation as an angle is obscured.
The parameter is purely imaginary.
With $\eta_{ij}$ as defined in Eq.~\eqref{eq:parametrization2}, we have
\begin{equation}
    \cosh(\eta_{ij})
    = \frac{1}{2}
    \left(
    \frac{\tan(\vartheta_j / 2)}{\tan(\vartheta_i / 2)}
    +
    \frac{\tan(\vartheta_i /2 )}{\tan(\vartheta_j / 2)}
    \right).
\end{equation}
This can be further simplified to the constraint
\begin{equation}
    \frac{\tan(\vartheta_j / 2)}{\tan(\vartheta_i / 2)}
    =
    e^{\pm\eta_{ij}}
    \iff
    z_j - z_i = \pm \eta_{ij},
\end{equation}
where we introduce the coordinates 
\begin{equation}
\label{eq:zCoordinates}
    z_j = \log\left(\tan\left( \frac{\vartheta_j}{2} \right)\right).
\end{equation}
This is a one-to-one correspondence for $0 \leq \vartheta_j \leq \pi$ if we set $z_j(0) = - \infty$ and $z_j(\pi) = \infty$.
The parametrization is closely related to the inverse Gudermannian function, expressed in the polar angle, and Lobachevsky's angle of parallelism from hyperbolic geometry that appear in projections of the sphere to a plane \cite{Abramowitz1972_Ch4,Coxeter1989}.

The sign in front of $\eta_{ij}$ can be yet again interpreted as an orientation $\tau_{ij}$.
It is antisymmetric under exchange of indices.
Because of the monotonicity of the tangent, a positive $\tau_{ij}$ corresponds to the spin $j$ tilting further towards the south pole than spin $i$.
Unlike $\varphi_j$, $\vartheta_j$ is not a cyclic variable.
It is bounded by $0$ and $\pi$ and hence takes a maximum and a minimum over a finite graph.
This corresponds to sinks and sources of the arrows given by the orientation $\tau_{ij}$.
We use this observation to proof that the only spin coherent eigenstates in the easy-axis case for a finite spin system are the fully polarized states $\ket{\Omega}$ and $\ket{\Bar{\Omega}}$.
Note that if one $\vartheta_j$ is $0$ or $\pi$, then all polar angles will be the same.
Hence, for the following, we always assume $\vartheta_j\neq 0$.
Consider the vertex Eqs.~\eqref{eq:vertex1} and~\eqref{eq:vertex2} for a system with all interactions being easy-axis.
In the easy-axis case, Eq.~\eqref{eq:vertex2} is obviously fulfilled since the right-hand side vanishes.
Eq.~\eqref{eq:vertex1} becomes
\begin{align}
\begin{split}
    \sin(\vartheta_i) \sum_{\{i, j\} \in E} \abs{\rho_{ij}} \ell_j
      \sinh(\eta_{ij}) \tau_{ij} = 0.
\end{split}
\end{align}
For the given range, $\tau_{ij}$ is negative for $\vartheta_i>\vartheta_j$, positive for $\vartheta_i<\vartheta_j$ and zero else.
The existence of a true local extremum implies that there is a vertex where this sum does not vanish, which contradicts the derived vertex rule.
Yet, there is the possibility of a locally constant polar angle, i.e., $\vartheta_i = \vartheta_j$ on some subgraph.
This implies a locally `quasi-isotropic' interaction since $e^{\pm\eta_{ij}} = \tan(\vartheta_j / 2) / \tan(\vartheta_i / 2) = 1$ or $\eta_{ij} = 0$ and $\Delta_{ij} = \sqrt{J^2_{ij} + D^2_{ij}} $.
This term emphasizes that the interaction strengths in the plane and along the anisotropy axis are balanced.
In conclusion, the only product eigenstates for a finite system with exclusively easy-axis interactions are $\ket{\Omega}$, $\ket{\bar{\Omega}}$ and, in the quasi-isotropic case, any fully uniformly polarized state, i.e., all Bloch vectors are aligned in the same direction or only distorted by the bias angles $\delta_{ij}$.
In an infinite system, $\vartheta_j$ does not have to attain an extremum and hence allows for non-trivial product eigenstates.
We discuss this in Sec.~\ref{ch:DomainWalls}.
Magnetic fields may also allow for non-trivial product eigenstates, see Sec.~\ref{sec:MagneticFields}.

\paragraph{Mixed interactions.}
The results of paragraphs \textit{a.}\ and \textit{b.}\ directly generalize to describe a system with mixed easy-axis, quasi-isotropic and easy-plane interactions.
On the one hand, easy-axis, and quasi-isotropic interactions do not contribute to the vertex equation~\eqref{eq:vertex1}, while on the other hand, easy-plane and quasi-isotropic links do not contribute to  Eq.~\eqref{eq:vertex2}.
Effectively, the interaction graph decomposes into an easy-plane, an easy-axis and a quasi-isotropic graph.
Let us write $E = E_\perp \cup E_\circ \cup E_\|$.
Here, $E_\perp$ is the set of all easy-plane links, $E_\circ$ is the set of all quasi-isotropic links, and $E_\|$ is the set of all easy-axis links.
Then, we can sum up all the rules derived so far.
Let us start with the conditions on neighboring spins.
\begin{widetext}
\begin{align}
\label{eq:easyplane}
    \textrm{(Easy-plane)} \
    &\varphi_i - \varphi_j = \delta_{ij} + \sigma_{ij} \gamma_{ij}
    \ \textrm{and} \
    \vartheta_i = \vartheta_j
    \ \textrm{for all} \ \{i, j\}\in E_\perp.
    \\
    \textrm{(Quasi-isotropic)} \
    &\varphi_i - \varphi_j = \delta_{ij}
    \ \textrm{and} \
    \vartheta_i = \vartheta_j
    \ \textrm{for all} \ \{i, j\}\in E_\circ.
    \\
    \textrm{(Easy-axis)} \
    &\varphi_i - \varphi_j = \delta_{ij} + m_{ij} \pi
    \ \textrm{and} \
    \tan(\vartheta_j / 2)
    =
    e^{\tau_{ij}\eta_{ij}} \tan(\vartheta_i / 2)
    \ \textrm{for all} \ \{i, j\}\in E_\|.
\end{align}
\end{widetext}
The vertex rules apply to each vertex $i$ but decompose into a set of equations for the easy-axis graph and the easy-plane graph.
The quasi-isotropic interactions do not contribute to any of these equations.
\begin{align}
\label{eq:summaryVertexRule1}
    \textrm{(Easy-plane)} \ &\sum_{\{i, j\} \in E_\perp} \abs{\rho_{ij}} \ell_j \sin(\gamma_{ij})  \sigma_{ij} = 0,
    \\
\label{eq:summaryVertexRule2}
    \textrm{(Quasi-isotropic)} \ &\text{--- no additional constraint ---}
    \\
\label{eq:summaryVertexRule3}
    \textrm{(Easy-axis)} \ &\sum_{\{i, j\} \in E_\|} \abs{\rho_{ij}} \ell_j
     \sinh(\eta_{ij}) \tau_{ij}
    = 0.
\end{align}
Note that $\sinh(\eta_{ij}) = \sinh(\mathrm{i} \gamma_{ij}) = \mathrm{i} \sin(\gamma_{ij})$, so the vertex rules in Eq.~\eqref{eq:summaryVertexRule1} and~\eqref{eq:summaryVertexRule2} only differ by the edges they apply to.
As argued above, these equations can only be fulfilled for a finite graph in absence of magnetic fields if and only if $E_\| = \emptyset$ or $\vartheta_i = \mathrm{const} = 0, \pi$ for all vertices.
For infinite graphs, this constraint is circumventable.
We elaborate on this in our discussion of easy-axis domain walls in Sec.~\ref{ch:DomainWalls}.
Yet, even in that case the constraints on $\vartheta_j$ pose a strong limit on the commensurability of the easy-plane and easy-axis interactions for non-trivial spin coherent eigenstates.

Finally, we want to build the bridge to Kirchhoff's laws in Sec.~\ref{ch:overview}.
Both vertex rules in Eqs.~\eqref{eq:summaryVertexRule1}--\eqref{eq:summaryVertexRule3} are clearly reminiscent of Kirchhoff's first law for electrical currents.
If the prefactors in these equations, that correspond to conductances, are uniform, the vertex rules are equivalent to $\sigma$ and $\tau$, that correspond to voltages, being Euler orientations just as in Sec.~\ref{ch:overview}.
Constraints similar to Kirchhoff's second law appear in the form of consistency conditions on the orientations.
The orientations merely represent rotations of Bloch vectors.
So, for a well defined description through the orientations, we need to require that along every closed circuit passing over edges in $E_\|$, the polar angle changes such that the initial and final $\vartheta_j$ coincide or equivalently 
\begin{equation}
    \sum_{\{i, j\} \in \Gamma} \tau_{ij} \eta_{ij} = 0,
\end{equation} for a closed circuit $\Gamma \subset E_\|$.
Note that since this is merely a consistency condition for the angles, there is no dependence on any weights.
For the easy-plane edges the situation is slightly different since $\varphi_j$ is a cyclic variable.
There, it holds that the change of the azimuthal angle in the plane must be an integer multiple of $2\pi$ along a closed circuit, $\Gamma \subset E_\perp$, over the easy plane edges
\begin{equation}
    \sum_{\{i, j\} \in \Gamma} \sigma_{ij} \gamma_{ij} \equiv 0 \ (\operatorname{mod} 2\pi).
\end{equation}
Thus, for the easy-plane case, we get a modular version of Kirchhoff's second law.
In fact, these law's fully classify all spin coherent eigenstates.
We call every orientation $(\sigma, \tau)$ that abides by the Kirchhoff rules a \textit{Kirchhoff orientation}.
Therefore, the algebraic task of solving the eigenvalue problem in Eq.~\eqref{eq:eigenvalueProblem} is reduced to the combinatorial and graph-theoretic problem of finding all Kirchhoff orientations $\sigma$ and $\tau$ for the respective subgraphs.

\subsection{Magnetic fields}
\label{sec:MagneticFields}

A natural extension of the model in Sec.~\ref{sec:derivation} is to consider magnetic fields.
This case has been extensively studied for finding factorizing fields in arbitrary spin systems, e.g., see Refs.~\cite{Cerezo2015,Cerezo2016,Cerezo2017}.
Interactions with external magnetic fields appear in the Hamiltonian as terms linear in the spin operators.
In the co-rotating coordinate system of a product state, these linear interaction terms can only induce a single-spin excitation.
This means, as we have seen earlier, that the angle constraints on the product eigenstates remain unaffected since they stem from double-spin excitations.
There are three ways magnetic fields affect the result.
First, they modify the vertex rules, which, in principle, allows for more ways to realize product eigenstates.
The caveats are that there is an additional constraint that is trivially fulfilled in absence of magnetic fields.
And additionally, magnetic fields introduce a Zeeman term to the energy of the product eigenstates hence lifting the degeneracy due to the emergent $SU(2)$-symmetry, see Sec.~\ref{sec:spincoherent}.
If the fields are not aligned with the anisotropy axis $z$, this will also lift the $U(1)$-symmetry of the Hamiltonian.

Let us make this explicit.
Consider a now extended Hamiltonian with XXZ and DM interactions.
We add on-site magnetic fields and consider the total Hamiltonian
\begin{align}
\begin{split}
\label{eq:HamiltonianMagneticFields}
	H = \sum_{\{ i,j \} \in E} h_{ij} + \sum_{ i \in V} h_i \quad \text{with} \quad h_i &= \mathbf{B}_i \mathbf{S}_i
\end{split}
\end{align}
and $h_{ij}$ as in Eq.~\eqref{eq:Hamiltonian}.
The parameters of the quadratic terms $h_{ij}$ are defined as in Eq.~\eqref{eq:parametrization}.
The linear terms $h_i$ are parametrized by an on-site magnetic field vector $\mathbf{B}_i = \left( B^x_i, B^y_i, B^z_i \right)^T \in \mathbf{R}^3$.
To determine the now expanded rules, we transform the Hamiltonian to the co-rotating coordinate system of a product state $\ket{\Psi(\bm{\vartheta}, \bm{\varphi})}$. 
Since we already know the contributions of the quadratic terms, we focus on the linear terms.
\begin{align}
\begin{split}
	\label{eq:mfield}
	U_i^\dagger h_{i} U_i \ket{\Omega}
    =& \hbar \ell_i ( \sin(\vartheta_i)\cos(\varphi_i) B^x_i + \sin(\vartheta_i)\sin(\varphi_i) B^y_i \\
    &\hspace{0.5cm}+ \cos(\vartheta_i) B^z_i ) \ket{\Omega} \\
	&+ ( \cos(\vartheta_i)\cos(\varphi_i) B^x_i + \cos(\vartheta_i)\sin(\varphi_i) B^y_i \\
    &\hspace{0,5cm} - \sin(\vartheta_i) B^z_i ) \ket{i} 
	\\
    &- \mathrm{i} \left( \sin(\varphi_i) B_x - \cos(\varphi_i) B_y
	\right) \ket{i}.
\end{split}
\end{align}
The first term, proportional to $\ket{\Omega}$, contributes to the energy of the product eigenstate.
This is the Zeeman energy for the spin expectation value $\langle \mathbf{S}_i \rangle \cdot \mathbf{B}_i$ where the expectation value is with respect to $\ket{\Psi(\bm{\vartheta}, \bm{\varphi})}$ in Eq.~\eqref{eq:scState}.
The other terms proportional to $\ket{i}$ can be also represented in terms of spin expectation values.
\begin{align}
\begin{split}
	\label{eq:mfield_BlochForm}
	U_i^\dagger h_{i} U_i \ket{\Omega}
	=& \left( \langle \mathbf{S}_i \rangle \cdot \mathbf{B}_i \right) \ket{\Omega}
	+ \frac{\left( \langle \mathbf{S}_i \rangle \cross \left( \langle \mathbf{S}_i \rangle \cross \mathbf{B}_i \right) \right)_z}{\hbar \ell_i \sqrt{(S_i^x)^2 + (S_i^y)^2}}
    \ket{i}
	\\
    &+ \mathrm{i}  \frac{ \left( \langle \mathbf{S}_i \rangle \cross \mathbf{B}_i \right)_z}{\sqrt{(S_i^x)^2 + (S_i^y)^2}}
    \ket{i}. \\
\end{split}
\end{align}
The last two terms have a compelling geometric interpretation.
For a spin only subject to precession due to a magnetic field, its motion is described by $\langle \dot{\mathbf{S}}_i \rangle = \mathrm{i} / \hbar \langle \left[ h_i, \mathbf{S}_i \right] \rangle = - \langle \mathbf{S}_i \rangle \cross \mathbf{B}_i$.
But, we also have that $\langle\dot{S}^z_i\rangle = - \hbar \ell_i \sin(\vartheta_i) \dot{\vartheta}_i$.
So,
\begin{equation}
    \dot{\vartheta}_i = \frac{ \left( \langle \mathbf{S}_i \rangle \cross \mathbf{B}_i \right)_z}{\sqrt{\langle S_i^x\rangle^2 + \langle S_i^y\rangle^2}} = \sin(\varphi_i) B_x - \cos(\varphi_i) B_y.
\end{equation}
This is the polar velocity of the spin and when multiplied by $\ell_i$ this is the velocity along a meridian on the Bloch sphere.
Similarly for the other term, we want to note that $\langle \mathbf{S}_i \rangle \cross \langle \dot{\mathbf{S}}_i \rangle$ has an interpretation as the vector of angular velocity.
We know that the spin expectation value and its time derivative are orthogonal for a product state ($\langle \mathbf{S}_i \rangle=\mathrm{const}$) since $ d\langle \mathbf{S}_i \rangle^2 / dt = 2 \langle \mathbf{S}_i \rangle \cdot \langle \dot{\mathbf{S}}_i \rangle$ = 0.
This gives way for the interpretation of $\mathbf{\omega} = \langle \mathbf{S}_i \rangle \cross \langle \dot{\mathbf{S}}_i \rangle$ as defining a rotation axis perpendicular to the plane that the spin is precessing in.
The double cross product is related to the azimuthal velocity.
Consider
\begin{equation}
    \tan(\varphi_i) = \frac{\langle S_i^y\rangle}{\langle S_i^x\rangle}.
\end{equation}
Then, differentiation on both sides yields
\begin{align}
    \begin{split}
        &\frac{d}{dt} \tan(\varphi_i)
        = \dot{\varphi}_i \left( 1 + \tan^2(\varphi_i) \right)
        = \dot{\varphi}_i \left( 1 + \left( \frac{\langle S_i^y\rangle}{\langle S_i^x\rangle}\right)^2 \right)
        \\&\stackrel{!}{=} \frac{d}{dt} \frac{\langle S_i^y\rangle}{\langle S_i^x\rangle}
        = \frac{\langle S_i^x\rangle \langle\dot{S}^y_i\rangle - \langle\dot{S}^x_i\rangle \langle S_i^y\rangle}{\langle S_i^x\rangle^2}
        \\
        &\iff \quad \dot{\varphi}_i 
        = \frac{\langle S_i^x\rangle \langle\dot{S}^y_i\rangle - \langle\dot{S}^x_i\rangle \langle S_i^y\rangle}{\langle S_i^x\rangle^2 + \langle S_i^y\rangle^2}
        = \frac{ \left( \langle \mathbf{S}_i \rangle \cross \langle \dot{\mathbf{S}}_i \rangle \right)_z}{\langle S_i^x\rangle^2 + \langle S_i^y\rangle^2}.
    \end{split}
\end{align}
Hence, the second term in Eq.~\eqref{eq:mfield_BlochForm} is the azimuthal velocity times spin length, i.e., the velocity along a parallel on the Bloch sphere.
Note two things.
First, we abused notation here.
The angles are constants in the product state ansatz.
A priori,
they are not time-dependent.
We only identified them with expressions in terms of spin expectation values of spin-coherent states whose time evolution can be computed  by virtue of the Heisenberg equations of motion.
We introduced these expressions only for the purpose of a compelling physical interpretation.
We define
\begin{equation}
    \dot{\varphi}_i 
    \equiv \frac{ \left( \langle \mathbf{S}_i \rangle \cross \langle \dot{\mathbf{S}}_i \rangle \right)_z}{\langle S_i^x\rangle^2 + \langle S_i^y\rangle^2}
    \quad \mathrm{and} \quad
    \dot{\vartheta}_i
    \equiv - \frac{ \langle\dot{S}^z_i \rangle }{\sqrt{\langle S_i^x\rangle^2 + \langle S_i^y\rangle^2}},
\end{equation}
with the expectation values taken for a spin-coherent state.
Second, this result is not confined to product states in magnetic fields.
The expressions for the velocities are linear in their dependence on the Hamiltonian.
Adding additional interaction terms gives an additive contribution to the angular velocities.
In particular, it can be shown that the contribution of the full XXZ+DMI Hamiltonian yields an interpretation similar to the one in Eq.~\eqref{eq:mfield_BlochForm}.
Let us summarize
\begin{align}
\begin{split}
	U_i^\dagger h_{i} U_i \ket{\Omega}
	= \left( \langle \mathbf{S}_i \rangle \cdot \mathbf{B}_i \right) \ket{\Omega}
    +
    \left( - \sin(\vartheta_i) \dot{\varphi}_i
	+ \mathrm{i}  \dot{\vartheta}_i \right)
    \ket{i}.
\end{split}
\end{align}
The vanishing of the second term resembles the classical Landau--Lifshitz equation for a static spin.
Therefore, the total energy for a product eigenstate in a magnetic field becomes
\begin{align}
\begin{split}
	\label{eq:EnergyMagnetic}
	\varepsilon(\bm{\vartheta}, \bm{\varphi}) =&
    \sum_{\{ i,j \} \in E } \langle \mathbf{S}_i \rangle^T \mathbf{J}_{ij} \langle \mathbf{S}_j \rangle
    +
    \sum_{i \in V} \langle \mathbf{S}_i \rangle \cdot \mathbf{B}_i
    \\
    = & \hbar^2 \sum_{\{ i,j \} \in E} \ell_i \ell_j ( \cos(\vartheta_i) \cos(\vartheta_j) \Delta_{ij} \\
    &\hspace{2.1cm}+ \sin(\vartheta_i) \sin(\vartheta_j) ( \cos(\varphi_i - \varphi_j) J_{ij} \\
    &\hspace{2.1cm}+ \sin(\varphi_i - \varphi_j) \kappa_{ij} D_{ij}) ) \\
	&+ \hbar \sum_{i \in V} \ell_i ( \sin(\vartheta_i)\cos(\varphi_i) B^x_i \\
    &\hspace{1.6cm}+ \sin(\vartheta_i)\sin(\varphi_i) B^y_i + \cos(\vartheta_i) B^z_i ).
\end{split}
\end{align}
In the first row, the transpose is the transpose of the spin vector not its components, which are operators.
We introduce the coefficient matrix
\begin{equation}
\label{eq:coefficientMatrix}
    \mathbf{J}_{ij} =
    \begin{pmatrix}
        J_{ij} & - D_{ij} & 0 \\
        D_{ij} & J_{ij} & 0 \\
        0 & 0 & \Delta_{ij}
    \end{pmatrix}.
\end{equation}
Due to the unaltered angular constraints, the first energy term in Eq.~\eqref{eq:EnergyMagnetic} is $\hbar^2 \sum_{\{ i,j \} \in E} \ell_i \ell_j \Delta_{ij}$ for an easy-plane spin system.
For the easy-axis case. the energy is, in general, more involved to compute.
In the special case of a uniform $\mathbf{J}$ this is done in Sec.~\ref{ch:DomainWalls}.
In summary, the vertex rules are altered as
\begin{align}
    \label{eq:EPmagneticCond}
    &\textrm{(Easy-plane)} \nonumber \\ &\sum_{\{i, j\} \in E_\perp} \hspace*{-1.2ex}\abs{\rho_{ij}} \ell_j \sin(\gamma_{ij})  \sigma_{ij}
    =  - \frac{\ell_i \left( \langle \mathbf{S}_i \rangle \cross \mathbf{B}_i \right)_z}{\langle S_i^x\rangle^2 + \langle S_i^y\rangle^2}, 
    \\
    \label{eq:EAmagneticCond}
    &\textrm{(Easy-axis)} \nonumber \\ 
    & \sum_{\{i, j\} \in E_\|} 
    \hspace*{-1.2ex}\abs{\rho_{ij}} \ell_j
     \sinh(\eta_{ij}) \tau_{ij}
     = 
     \frac{
     -\left( \langle \mathbf{S}_i \rangle \cross \left( \langle \mathbf{S}_i \rangle \cross \mathbf{B}_i \right)\right)_z}
     {\hbar \left(\langle S_i^x\rangle^2 + \langle S_i^y\rangle^2 \right)}.
\end{align}
These equations hold simultaneously for mixed even for vertices with both kinds of interactions, easy-plane or easy-axis.
In the absence of easy-plane or easy-axis interaction at a site, the vertex rules still hold.
In that situation, the sums on the left-hand sides are empty, which conventionally means they are zero.
On the right-hand side, the magnetic field terms still constrain the product eigenstates.
The only solution in that case are product states with the spins at such sites parallel or antiparallel to the local magnetic field.
For a $z$-polarized spin, the denominator in Eqs.~\eqref{eq:EPmagneticCond} and~\eqref{eq:EAmagneticCond} vanishes which is merely an artifact of the reformulation in terms of spin expectation values.
The angle constraint still holds and the only product eigenstates with $z$-polarized spins are the fully polarized states $\ket{\Omega}$ or $\ket{\bar{\Omega}}$.
These states are commensurate only with magnetic fields along the $z$-axis, either parallel or antiparallel.

\subsection{Product eigenstates as spin coherent states of a global \texorpdfstring{$SU(2)$}{SU(2)} representation}
\label{sec:spincoherent}

In this section, we demonstrate how the product eigenstates (or spin coherent eigenstates) can be understood as spin coherent states for a particular higher-spin representation of of the Lie algebra $\mathfrak{su}(2)$.
Note that the spin coherent states in the previous sections were defined by a representation of $\bigoplus_{j \in V} \mathfrak{su}(2)$ rather than a single copy of $\mathfrak{su}(2)$.
More precisely, the former are $SU(2)^{\times \abs{V}}$ coherent states, while the latter are $SU(2)$ coherent states.
The global $\mathfrak{su}(2)$ representation that we define in this section is irreducible in the eigenspace spanned by the product states of a single Kirchhoff orientation and has a spin quantum number $L = \sum_{j \in V} \ell_j$ that grows linearly in system size.
This implies that, in the thermodynamic limit, the degenerate space generated by these spin coherent states attains a classical degree of freedom in terms of a global angular momentum vector~\cite{Lieb1973}, see Sec.~\ref{sec:ClassicalInterpretation}.

Recall that the Bloch vectors of the individual spins of the product eigenstates merely rotate in the easy-plane, see Eq.~\eqref{eq:easyplane}.
We define the rotation angle relative to a fixed reference spin at site $j=1$ with Bloch angles $\vartheta_1 = \Theta$ and $\varphi_1 =\Phi$.
The polar angles are constant, $\vartheta_i = \vartheta_j$, see Eq.~\eqref{eq:easyplane}. 
All azimuthal angles are defined relative to the reference spin, i.e., $\varphi_j \to \Phi + \varphi_j(\sigma)$.
The rotation about the anisotropy axis is given by the bias angles $\delta_{ij} = \arg\left(J_{ij} + \mathrm{i}D_{ij}\right)$ and anisotropy angles $\gamma_{ij} = \arccos(\Delta / \abs{\rho_{ij}})$.
The only degree of freedom is the choice of a Kirchhoff orientation $\sigma$.
We may suppress the parametric dependencies if they are clear in context.
We introduce the full set of product eigenstate generating operators for given parameters $\delta_{ij}$ and $\gamma_{ij}$:
\begin{align}
\begin{split}
\label{eq:FourierRepr}
    S^{-}_\sigma &= \sum_{j \in V} e^{\mathrm{i}\varphi_j(\sigma)} S_j^{-}, \quad
    S^{+}_{\sigma} = \sum_{j \in V} e^{-\mathrm{i}\varphi_j(\sigma)} S_j^{+} \quad
    \mathrm{and}
    \\
    S^{z} &= \sum_{j \in V} S_j^{z}.
\end{split}
\end{align}
The raising and lowering operators only depend on the Kirchhoff orientation $\sigma$ and the parameters $\gamma$ and $\delta$.
The total magnetization along the anisotropy axis $S^z$ independent of these two quantities.
These operators have an intriguing interpretation in the case of uniform interactions without DMI.
Given a Kirchhoff orientation, there is at least one associated Euler circuit such that the path follows the direction of the orientation.
Along this path, the operator $S^-_\sigma$ is the ``Fourier transformed" spin flip operator at a distinguished ``momentum" $\gamma$ that is determined by the anisotropy.
Fourier transformed operators have been used to compute the magnon spectrum of isotropic Heisenberg models on (hyper)cubic lattices \cite{Dyson1956}.
They have been first used to describe degenerate eigenspaces for product eigenstates in the special case of a one-dimensional zig-zag spin-$1/2$ ladder and were shown to give an emergent $SU(2)$ symmetry~\cite{Batista2009}.
We demonstrate that these operators generate the product eigenstates for arbitrary spin representations and graphs.

Here, we need to make a few clarifications.
The orientation $-\sigma$ is the inverted orientation of $\sigma$, i.e., all arrows are reversed.
Such an inverted orientation is a valid Kirchhoff orientation if we have a pure XXZ interaction Hamiltonian.
Then, $\varphi_j(-\sigma) = -\varphi_j(\sigma)$.
In this case, the Fourier transform interpretation holds since Fourier transformed spin operators only form an $\mathfrak{sl}(2)$ representation for opposite momenta in the spin lowering and raising operator.
With additional DMI this interpretation potentially does not hold.
Neither is the inverted orientation guaranteed to be a Kirchhoff orientation nor is $\varphi_j(\sigma)$ an odd function like before.
In that case, the Fourier transform interpretation only holds partially as $S^{+}_{-\sigma}$ cannot be interpreted as an opposite momentum excitation.
Yet, the  new operators satisfy the $\mathfrak{sl}(2)$ commutation relations
\begin{align}
    \left[ S^{+}_{\sigma}, S^{-}_{\sigma} \right]
    = 2 \hbar S^z, \quad \text{and} \quad
    \left[ S^{z}, S^{\pm}_\sigma \right]
    = \pm \hbar S^{\pm}_\sigma.
\end{align}
As a consequence, $S^{+}_\sigma$, $S^{-}_\sigma$, and $S^{z}$ form a representation of $\mathfrak{sl}(2)$.
The action of the spin operators $S^+_{-\sigma}$, $S^-_\sigma$ and $S^z_\sigma$ on the fully polarized state $\ket{\Omega} = \otimes_{j\in V} \ket{\uparrow}_j$ is
\begin{align}
\begin{split}
    S^+_{-\sigma} \ket{\Omega} &= 0, \quad
    S^-_\sigma \ket{\Omega} = \sum_{j\in V} e^{\mathrm{i} \varphi_j(\sigma)} S^-_j \ket{\Omega}, \quad \text{and} \\
    S^z_\sigma \ket{\Omega} &= \hbar \sum_{j\in V} \ell_j \ket{\Omega} = \hbar L \ket{\Omega},
\end{split}
\end{align}
with $L = \sum_{j \in V} \ell_j$.
Here, the irreducibility of the local representations $\mathbf{S}_j$ guarantees that non of the states $\left(S_{\sigma}^-\right)^n\ket{\Omega}$ is zero for $n=0,1, \dots, 2L$ and that they are linearly independent.
Note that the highest weight state $\ket{\Omega}$ may cease to be unique for a reducible representation.

Let us demonstrate that product eigenstates in the XXZ+DMI model on a general graph can always be expressed as spin coherent $\mathfrak{su}(2)$ states.
In fact, \cite{Batista2009} has shown for the example of a spin chain with next-nearest neighbor interactions that product eigenstates can be represented in this way.
We expand on this idea and define the $\mathfrak{su}(2)$ operators
\begin{align}
    S^x_\sigma = \frac{S^+_\sigma + S^{-}_\sigma}{2}
    \quad \mathrm{and} \quad
    S^y_\sigma = \frac{S^{+}_\sigma - S^{-}_\sigma}{2\mathrm{i}}.
\end{align}
With these operators, we can introduce the $SU(2)$ displacement operator
\begin{equation}
    D_\sigma(\Theta, \Phi)
    =
    \exp\left(-\frac{\mathrm{i}}{\hbar}\Theta\left(\sin(\Phi) S^x_\sigma - \cos(\Phi) S^y_\sigma \right)\right).
\end{equation}
This operator generates all spin coherent states with respect to that particular spin representation by acting on the highest weight state $\ket{\Omega}$.
The so-defined spin coherent states differ from those defined by consecutive rotations in Eq.~\eqref{eq:localrotation} only by a phase factor.
The $SU(2)$ displacement operator satisfies the disentangling theorem \cite{Glauber1963,Perelomov1986} that allows us to expand the coherent states in powers of $S^-_\sigma$.
\begin{align}
\begin{split}
\label{eq:spindecomposition}
    &e^{- \frac{\mathrm{i}}{\hbar} \Phi S^z } e^{- \frac{\mathrm{i}}{\hbar} \Theta S^y_\sigma } \ket{\Omega}
    \\
    &=
    \sum_{n=0}^{2L}
    \frac{1}{n! \hbar^n}\cos^{2L-n}\left(\frac{\Theta}{2}\right)\sin^n\left(\frac{\Theta}{2}\right)
    e^{-\mathrm{i} \Phi(L-n)}
    \left(S^{-}_\sigma \right)^n
    \ket{\Omega}
    \\
    &=
    \sum_{n=0}^{2L}
    \frac{1}{n! \hbar^n}\cos^{2L-n}\left(\frac{\Theta}{2}\right)\sin^n\left(\frac{\Theta}{2}\right)
    e^{-\mathrm{i} \Phi(L-n)}
    \\
    &\hspace{0.3cm}\times
    \sum_{\sum_{j \in v} n_j = n}
    \frac{n!}{n_1! \dots n_\abs{V}!}
    e^{\mathrm{i} \sum_{j\in V} n_j \varphi_j}
    \prod_{j\in V}
    \left(S^{-}_j \right)^{n_j}
    \ket{\Omega}.
\end{split}    
\end{align}
We compare this to the expansion of the product eigenstates
\begin{align}
\begin{split}
\label{eq:SpinCoherentExpansion}
    &\prod_{j\in V}
    e^{- \frac{\mathrm{i}}{\hbar} \left(\Phi + \varphi_j \right) S^z_j } e^{- \frac{\mathrm{i}}{\hbar} \Theta S^y_j } \ket{\Omega}
    \\
    &=
    \prod_{j\in V}
    \sum_{n_j=0}^{2\ell_j}
    \frac{1}{n_j! \hbar^{n_j}}\cos^{2\ell_j-n_j}\left(\frac{\Theta}{2}\right)\sin^{n_j}\left(\frac{\Theta}{2}\right)
    \\
    &\hspace{1.75cm}\times
    e^{-\mathrm{i} \left(\Phi + \varphi_j \right) (\ell_j-n_j)}
    \left(S^{-}_j \right)^{n_j}
    \ket{\Omega}
    \\
    &=
    e^{-\mathrm{i} \sum_{j\in V} \varphi_j\ell_j}
    e^{- \frac{\mathrm{i}}{\hbar} \Phi S^z } e^{- \frac{\mathrm{i}}{\hbar} \Theta S^y_\sigma } \ket{\Omega}.
\end{split}    
\end{align}
The equivalence is established by ordering terms with respect to the total magnetic spin quantum number $n = \sum_{j \in V} n_j$.

A similar result can be derived for the easy-axis case by assuming
\begin{equation}
\label{eq:repAxis}
    S^-_\tau = \sum_{j\in V} e^{z_j} S^-_j, \quad S^+_\tau = \sum_{j\in V} e^{-z_j} S^+_j \quad \text{and} \quad S^z = \sum_{j\in V} S^z_j.
\end{equation}
Though, the spin representation ceases to be a unitary representation in the sense that it induces a unitary representation on the level of Lie groups.
This is because $(S^-_\tau )^\dagger \neq S^+_\tau$, in general.
For mixed graphs, the exponential factors in the representation Eq.~\eqref{eq:repAxis} would need to be replaced by exponentials with general complex arguments.
The real parts for the easy-axis interaction and imaginary parts for the easy-plane interaction.
In the presence of magnetic fields this does not change in principle.
Yet, the powers of the operators in Eq.~\eqref{eq:repAxis} cease to be eigenstates, in general.

Now, as we have demonstrated that these representations generate the product eigenstates, let us discuss some properties of these representations.
As is shown in the upcoming section~\ref{sec:ZeroModes}, the operators $S^-_\sigma$ act as effective zero modes on the fully polarized state $\ket{\Omega}$,
\begin{equation}
    \left[H, \left(S^{-}_\sigma\right)^n \right] \ket{\Omega} 
    = 0.
\end{equation}
These states have the same energy $\varepsilon = \sum_{ \{ j, k \} \in E} \Delta_{ij} \ell_j\ell_k$.
Though, this is not true for products of spin lowering operators for differing Kirchhoff orientations $\sigma$ and $\sigma^\prime$.
In fact, two zero modes with Kirchhoff orientations $\sigma$ and $\sigma^\prime$ only commute if and only if $\sigma = \sigma^\prime$.
This observation is a serious obstacle in determining the precise degeneracy of the product eigenspace.

In general, the representation $\mathbf{S}_\sigma$ is not irreducible.
But it is irreducible on the space generated by the states $\left(S^{-}_\sigma\right)^n \ket{\Omega}$ and defines an effective $SU(2)$ symmetry on that subspace.
It is evident that such a space forms an irreducible block since it is an invariant subspace and by definition indecomposable.
Let us check the irreducibility by computing the Casimir operator of the $\mathfrak{su}(2)$-representation, i.e., the square of the ``total angular momentum".
\begin{align}
    \mathbf{S}^2_\sigma
    &= \left(S_\sigma^x \right)^2 + \left(S_\sigma^y \right)^2 + \left(S_\sigma^z \right)^2
    \\
    &= \frac{1}{2} \left(S_{-\sigma}^+ S_{\sigma}^- + S_{\sigma}^- S_{-\sigma}^+ \right) + \left(S_\sigma^z \right)^2
    \\
    &= S_{\sigma}^- S_{-\sigma}^+ + \hbar S_0^z + \left(S_0^z \right)^2.
\end{align}
For the maximum spin state, this yields $\mathbf{S}^2_\sigma \ket{\Omega} = \hbar^2 L (L + 1)\ket{\Omega}$.
For any $\mathfrak{su}(2)$ representation, it is $\left[ \mathbf{S}^2_\sigma, S_{\sigma}^- \right] = 0$, as the Casimir operator $\mathbf{S}^2_\sigma$ is a central element in the universal enveloping algebra.
That means the total angular momentum operator is constant on the subspace that is generated by $\left(S_{\sigma}^-\right)^n\ket{\Omega}$, $n=0, 1, 2,..., 2L$, or $P_\sigma \mathbf{S}^2_\sigma P_\sigma = \hbar^2 L(L + 1)$ with the projector onto the aforementioned subspace $P_\sigma$.
Hence, the dimension of that subspace is $2L+1$ and it has no non-trivial invariant subspace.
This proves that $\mathbf{S}_\sigma$ is an irreducible spin-$L$ representation on that subspace.
In fact, we could have deduced that purely by the well-known structure of $\mathfrak{su}(2)$ irreducible representations and the scalar value of the Casimir operator.
Disregarding spin-$0$ in our model, the total angular momentum of this representation is bounded by $\abs{V}\times \operatorname{min}_{j \in V} \{\ell_j\} \leq L \leq \abs{V} \times \operatorname{max}_{j \in V}\{\ell_j\}$.
This implies that this degree of freedom in the degenerate subspace approaches the classical limit for large numbers of spins, i.e., in the thermodynamic limit.

\subsection{Zero-energy magnon modes}
\label{sec:ZeroModes}

Inspired by the result of the previous section, we expand on an approach to product eigenstates that was taken in Ref.~\cite{Batista2009} to describe spin helices in a fine-tuned spin ladder.
There, Batista~\cite{Batista2009} makes an ansatz for a zero mode which is essentially Eq.~\eqref{eq:FourierRepr} for the special case of a one-dimensional spin system.
Following this path, we can generalize the notion of zero modes in spin systems which unifies the product eigenstate zero modes and a recent discovery of zero modes in square lattices with XX interactions \cite{Miao2025}.
In fact, we recover the results in Sec.~\ref{sec:derivation} by different means.
Consider the most general superposition of spin lowering operators
\begin{equation}
    S^-_\Sigma = \sum_{j \in V} a_j S^-_j.
\end{equation}
This operator defines a unitary $\mathfrak{sl}(2)$ representation if $S^+_\Sigma = \sum_{j \in V} a_j^{*} S^+_j$ and $S^z_\Sigma = \sum_{j \in V} \abs{a_j}^2 S^z_j$.
Each coefficient is either $a_j = 0$ or $a_j = e^{\mathrm{i}\varphi_j}$ with $\varphi_j$ real for the $\mathfrak{sl}(2)$ commutation relations to be fulfilled.
If there is at least one site $j$ such that $a_j = 0$, we say that the spin operator is sparse.
Else, it is called dense.
The union of all sites $j$ such that $a_j \neq 0$ is called the support of the operator.
For the product eigenstate generators, we have $a_j = e^{\mathrm{i}\varphi_j(\sigma)}$.
We call such a spin lowering operator a zero mode if it commutes with the Hamiltonian.
The general commutator is
\begin{align}
\begin{split}
    \left[H, S^{-}_\Sigma\right] 
    = \hbar
    \sum_{\{j,l\}\in E}
    \big( &S_j^{-} S^z_l \left( \rho_{jl} a_l - \Delta_{jl} a_j \right) \\
    &+ S_l^{-} S^z_j \left( \rho_{jl}^{*} a_j - \Delta_{jl} a_l \right)\big).
\end{split}
\end{align}
Since $S_j^{-} S^z_l$ are linear independent operators for different links $\{j, l\}$, the spin operator is a zero mode if and only if $\rho_{jl} a_l = \Delta_{jl} a_j$ and $\rho_{jl}^{*} a_j = \Delta_{jl} a_l$ at each link $\{j, l\}$.
Since we always assume that $\rho_{jl}\neq 0$, this combines to $a_l \left( \abs{\rho_{jl}}^2 - \Delta_{jl}^2\right)=0$ and $a_j \left( \abs{\rho_{jl}}^2 - \Delta_{jl}^2\right)=0$.
Hence, either $a_l=0$ or the interactions along the edge are quasi-isotropic.
These true zero modes are only supported on the subgraph spanned by $E_\circ$, see Sec.~\ref{sec:derivation}.
The zero mode condition can be weakened by restricting ourselves to the action on a reference state.
We choose $\ket{\Omega}$.
\begin{align}
    \begin{split}
        \left[H, S^{-}_\Sigma\right] \ket{\Omega}
        &=
        \hbar^2
        \sum_{j\in V}
        \sum_{\{j,l\}\in E}
        \ell_l \left( \rho_{jl} a_l - \Delta_{jl} a_j \right)
        S_j^{-} \ket{\Omega}.
        \end{split}
\end{align}
When this commutator vanishes, we still obtain an effective notion of a zero mode constrained to a certain subspace.
The condition $\sum_{\{j,l\}\in E} \ell_l \left( \rho_{jl} a_l -\Delta_{jl} a_j \right) = 0$ for a fixed spin $j$ is a weakened version of the vertex rule, see Eq.~\eqref{eq:summaryVertexRule1},
because it also allows for sparse spin lowering operators.
For product eigenstates, the generators are always dense.
Recently, sparse operators where used to explain the degeneracy of the XX Heisenberg model on a square lattice \cite{Miao2025}, also cf., Sec.~\ref{ch:square}.
In Ref.~\cite{Miao2025}, these states were further linked to a lattice gauge theory that is a dual to the XX model on the square lattice established by means of a generalized Kramers--Wannier duality.
Sparse zero modes have also been described on three-coloring graphs~\cite{Changlani2019}.
These graphs are discussed in Sec.~\ref{sec:frustration}.

It is natural to ask whether products of effective zero modes are again zero modes.
Consider two of these modes $A$ and $B$ obeying $\left[H, A\right] \ket{\Omega} = 0 = \left[H, B\right] \ket{\Omega}$.
Then,
\begin{align}
    \begin{split}
        \left[H, A B \right] \ket{\Omega}
        = \left[\left[H, A\right], B \right] \ket{\Omega}.
    \end{split}
\end{align}
Therefore, it suffices to compute double commutators to determine if two zero modes are commensurate, i.e., $\left[H, S^{-}_\Sigma S_{\Sigma^\prime}^{-}\right] \ket{\Omega} = 0$ where $\Sigma^\prime$ denotes another set of coefficients $a^\prime_l$.
\begin{align}
\begin{split}
    &\left[\left[H, S^{-}_\Sigma\right], S_{\Sigma^\prime}^{-}\right] 
    \\
    &= \hbar^2 \sum_{\{l,l^\prime\}\in E}
    \left(
    2 \Delta_{l l^\prime} a_l a^\prime_{l^\prime}
    -
    a_l a^\prime_{l} \rho^{*}_{l l^\prime}
    - a_{l^\prime} a^\prime_{l^\prime} \rho_{l l^\prime}
    \right)
    S_l^{-} S_{l^\prime}^{-}.
\end{split}
\end{align}
Again, the operators $S_l^{-} S_{l^\prime}^{-}$ as well as the states $S_l^{-} S_{l^\prime}^{-} \ket{\Omega}$ are linearly independent.
Hence, $2 \Delta_{l l^\prime} a_l a^\prime_{l^\prime} - a_l a^\prime_{l} \rho^{*}_{l l^\prime} - a_{l^\prime} a^\prime_{l^\prime} \rho_{l l^\prime} = 0$ is the necessary and sufficient condition for the commutator to vanish irrespective of this operator being applied to $\ket{\Omega}$ or not.
First, consider a spin lowering operator $S^-_\Sigma$ that is not dense, i.e., there is a spin $l$ such that $a_l = 0$.
In that case, the aforementioned condition states that on the neighboring site either $a_{l^\prime} =0$ or $a^\prime_{l^\prime} =0$.
Continuing this argument shows that two sparse spin operators $S^-_\Sigma$ and $S^-_{\Sigma^\prime}$ can only generate an eigenstate $S^-_\Sigma S^-_{\Sigma^\prime} \ket{\Omega}$ if their supports are disjoint.
For the second case both operators $S^-_\Sigma$ and $S^-_{\Sigma^\prime}$ being dense, i.e., $a_l \neq 0$, the double commutators only vanish if the two operators are identical up to a global phase and fulfill the angle constraints for an easy-plane Heisenberg model.
The vanishing condition becomes 
\begin{equation}
    2\cos(\gamma_{ij}) = e^{\mathrm{i}\left(\delta_{ij} - \left( \varphi_i - \varphi_j\right)\right)}
    + e^{-\mathrm{i}\left(\delta_{ij} - \left( \varphi^\prime_i - \varphi^\prime_j\right)\right)}.
\end{equation}
Since the left-hand side is real, the imaginary part on the right-hand side vanishes, which leads to $\varphi_i - \varphi_j = \varphi^\prime_i - \varphi^\prime_j$.
This shows the assertion that the dense operators $S^-_\Sigma$ and $S^-_{\Sigma^\prime}$ are identical up to a global phase.
The real part of the vanishing condition reproduces the
angle constraint for $\varphi_i - \varphi_j$ in Eq.~\eqref{eq:easyplane}.
In particular, we see that this ansatz requires interactions to be of the easy-plane type since otherwise $\cos(\gamma_{ij})>1$.
The polar angle $\vartheta$ does not play a role in this formulation because in the product state ansatz it only appears in coefficients for the decomposition of a product eigenstate into powers of $S^-_\Sigma$, see Eq.~\eqref{eq:spindecomposition}.
We find that the dense zero modes are precisely the product-eigenstate generators that are the subject of Sec.~\ref{sec:spincoherent}.
As
\begin{equation}
    \left[H, \left( S^{-}_{\sigma}\right)^n \right] \ket{\Omega} = 0,
\end{equation}
we can construct the product eigenstates in the degenerate subspace according to Eq.~\eqref{eq:spindecomposition}.
Finally, note that every dense operator $S^{-}_\sigma$ together with the state $\ket{\Omega}$ defines a spectrum generating algebra~\cite{Moudgalya2022}, i.e.,
\begin{align}
    H \ket{\Omega} &= \varepsilon \ket{\Omega},
    \\
    \left[H, S^{-}_\sigma\right] \ket{\Omega}
    &= \varepsilon^{(1)}S^{-}_\sigma \ket{\Omega},
    \\
    \left[\left[H, S^{-}_\sigma\right], S_{\sigma}^{-}\right] \ket{\Omega} &= 0.
\end{align}
In the absence of magnetic fields, $\varepsilon^{(1)} = 0$.
For a uniform magnetic field along the $z$-axis, $\varepsilon^{(1)}$ is precisely the Zeeman contribution of a single magnon.
This algebra results in a tower of states
\begin{equation}
    \ket{\psi_n} = \left(S^{-}_{\sigma}\right)^n \ket{\Omega}
\end{equation}
with
\begin{equation}
    H\ket{\psi_n} = \left(\varepsilon + n \varepsilon^{(1)}\right)\ket{\psi_n}.
\end{equation}
States with this structure are often examples of quantum scar states, i.e., states that break ergodicity \cite{Moudgalya2020,Moudgalya2022-2,Kaneko2024}.

\subsection{Classical interpretation of product eigenstates}
\label{sec:ClassicalInterpretation}

We next build a bridge to classical spin systems.
A product state may be considered to be itself a ``classical state" due to its lack of (spatial) entanglement which is a key feature of quantum states.
Nevertheless, the dynamics of a product state are still given by a quantum Hamiltonian.
In general, there is no guarantee that the product state remains ``classical" as time passes.
If a product state is stationary, it evidently remains a product state at all times preserving the ``classicality".
In fact, it is possible to draw a connection to truly classical stationary spin states as all product eigenstates are also stationary solutions to the Landau–Lifshitz equations with an additional quantum constraint.
They describe an individual spin's precession in the collective field of all other spins in a spin system \cite{Kim2023}.
In a simplified model, this collective field is approximated by the field generated by every spin's nearest neighbors (NN).
Assuming appropriate units, the spin's motion is governed by equations of motion of the form \cite{Landau1935}
\begin{equation}
\label{eq:LandauLifshitzClassic}
    \frac{d\mathbf{s}_i}{dt} = \mathbf{s}_i \cross \mathbf{B}_\mathrm{eff}
    = \mathbf{s}_i \cross \left( \sum_{j\in \mathrm{NN}} \mathbf{s}_j \right)
    = - \mathbf{s}_i \cross \frac{\delta H}{\delta\mathbf{s}_i}.
\end{equation}
They can be derived variationally from the Heisenberg Hamiltonian
$H = \sum_{\{i, j\} \in E} \mathbf{s}_i \cdot \mathbf{s}_j$ with quantum spin operators replaced by classical spin vectors \cite{Lieb1973}.

We expand on a connection between products of coherent states and their classical equations of motion discovered in Ref.~\cite{Schliemann1998}.
An alternative way of determining eigenvectors is by computing those vectors whose energy variance vanishes, i.e, $\langle (H - \langle H \rangle )^2 \rangle = 0$.
This is equivalent to the eigenvalue equation.
Of course, expectation values are basis independent.
Hence, for a general product state, the variance can be readily computed by employing the action of the Hamiltonian in the co-rotating frame
of the spin system as we have done in Secs.~\ref{sec:derivation} and~\ref{sec:MagneticFields} resulting in Eq.~\eqref{eq:corotatingAction}.
After ordering terms in a suggestive way, the variance decomposes into two physically distinct contributions.
This yields \cite{Schliemann1998}
\begin{widetext}
\begin{align}
\begin{split}
\label{eq:variance}
    \langle \left(H -\langle H \rangle \right)^2 \rangle
    =
    \sum_{i \in V} \left[\frac{2}{\ell_i} \left( \frac{d\langle \mathbf{S}_i\rangle}{dt} \right)^2 \right]
    +
    \sum_{\{i, j\} \in E} \left[\frac{\hbar^4}{4} \ell_i \ell_j \abs{\rho_{ij}}^2
    \frac{\abs{\cosh(z_i - z_j + \mathrm{i} (\varphi_i - \varphi_j)) - \cos(\gamma_{ij})}^2}{\cosh^2(z_i) \cosh^2(z_j)}\right],
\end{split}
\end{align}
\end{widetext}
where we use the reparametrization of the polar angles and
\begin{equation}
    \left(\frac{d\langle \mathbf{S}_i\rangle}{dt} \right)^2
    = \hbar^2 \ell_i^2 \left( \sin^2(\vartheta_i) \Dot{\varphi}_i^2 + \Dot{\vartheta}_i^2\right)
\end{equation}
$z_j(\vartheta_j) = \log\left(\tan\left( \vartheta_j / 2 \right)\right)$ introduced in Eq.~\eqref{eq:zCoordinates}.
The equation for the variance allows for a compelling interpretation.
The first term in Eq.\eqref{eq:variance} is directly related to the Landau--Lifshitz equations of motion \cite{Schliemann1998} which was earlier noted for spin chains by Ref.~\cite{Granovskii1985}.
We use the suggestive shorthand notation ``$d \langle \mathbf{S}_i\rangle / dt$", this represents a number of terms proportional to the right-hand side of the Landau--Lifshitz equation
\begin{equation}
\label{eq:LandauLifshitzQuantum}
    \frac{d\langle\mathbf{S}_i\rangle}{dt} = \langle\mathbf{S}_i\rangle \cross \mathbf{B}_\mathrm{eff}
    = - \langle\mathbf{S}_i\rangle \cross \frac{\delta\langle H\rangle}{\delta\langle\mathbf{S}_i\rangle}.
\end{equation}
Beware, this equation only holds for expectation values of products of spin coherent states, otherwise, the derivatives would not be well-defined.
The ``classical" Hamiltonian is
\begin{equation}
\begin{split}
	\langle H \rangle
    = &\sum_{\{ i,j \} \in E} \langle \mathbf{S}_i\rangle^T \mathbf{J}_{ij} \langle\mathbf{S}_j\rangle + \sum_{i \in V}  \mathbf{B}_i \langle \mathbf{S}_i\rangle,
\end{split}
\end{equation}    
where $\mathbf{J}_{ij}$ is defined by Eq.~\eqref{eq:coefficientMatrix}.
The second term in Eq.~\eqref{eq:variance} does not have an obvious general interpretation at this point.
Note that all terms in the variance are positive.
For the variance to vanish, the condition is hence for all these terms to vanish simultaneously.
The vanishing of the Landau--Lifshitz term is equivalent to the Bloch vectors, or the spin expectation values, of the product states being a static solution to the classical equations of motion~\eqref{eq:LandauLifshitzQuantum}.
This yields the connection to classical spin physics.
But the second sum of terms on the right-hand side of Eq.~\eqref{eq:variance} does not appear in the classical equation of motion.
If this sum of terms vanishes, it is the condition that constrains the angles of neighboring spins.
$\cosh(z_i - z_j + \mathrm{i} (\varphi_i - \varphi_j)) = \cos(\gamma)$ if and only if $z_i - z_j + \mathrm{i} (\varphi_i - \varphi_j) \equiv \pm \mathrm{i} \gamma_{ij} \, \operatorname{mod} \, 2\pi\mathrm{i}$.
Since $\gamma_{ij}$ is real in the easy-plane case and purely imaginary in the easy-axis case, we recover the well-known angular constraints on the product states.
Insertion of the angular constraints in the Landau--Lifshitz term gives the familiar vertex rule derived in Sec.~\ref{sec:derivation}.
The circuit rule reemerges yet again by demanding consistency of the angles over closed circuits in the graph.
By this very condensed argument, we have given an alternative way to recover the Kirchhoff rules for an easy-plane quantum magnet.

The last part of our analysis is taking the classical limit for the product eigenstates of the quantum Hamiltonian~\eqref{eq:HamiltonianMagneticFields}.
The different terms appearing in the variance of the product eigenstates have different dependencies on the spin quantum numbers $\ell_i$.
Consider that all $\ell_i \approx \ell$.
We take the limit $\ell \to \infty$ following Ref.~\cite{Lieb1973}.
This is the classical limit in the sense that quantum fluctuations of the spin components vanish, i.e., for a spin coherent state $\sum_\alpha\langle \Delta (S^\alpha)^2 \rangle / \langle \mathbf{S} \rangle^2 = \sum_\alpha\langle \left( S^\alpha - \langle S^\alpha \rangle \right)^2 \rangle / \langle  \mathbf{S} \rangle^2 \approx 1 / \ell$ asymptotically.
The Hamiltonian shall not scale with $\ell$ to avoid diverging energies in the limit.
To that end, we assume that the products $\rho_{ij} \ell_i \ell_j$ and $B_{i} \ell_i$ remain constant.
This has the consequence that $\langle\Dot{S}_i\rangle$ scales like $1$.
With these choices, the Landau--Lifshitz term is of order $1/\ell$ while the remaining angle constraining terms are of the order $1/ \ell^2$.
For $\ell \to \infty$, the variance becomes sharp and the Landau--Lifshitz term is the dominating contribution to the variance while the quantum.

Thus, in the classical limit, there is a one-to-one correspondence between product eigenstates and static solutions of the Landau--Lifshitz equations.
Away from large $\ell$, in the ``quantum realm", the last term in Eq.~\eqref{eq:variance} is crucial.
The angular constraints from the last term are what truly reflect the quantumness of the system.

\subsection{Extension to the XYZ Heisenberg model}
\label{sec:XYZ}

\begin{figure*}
    \centering
    \includegraphics[width=1\linewidth]{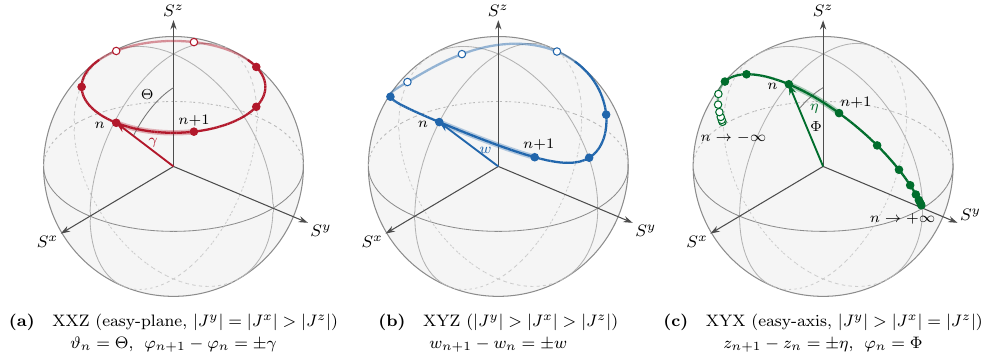}
    \caption{Spin orbits for the XYZ chain. Along the chain, the spin expectation values at successive sites sample an orbit on the Bloch sphere. 
    \textbf{(a)} In the limit of $\kappa=0$, i.e., an easy-plane magnet, the spins of a spin helix follow a parallel of latitude. The spins rotate with a constant azimuthal angle $\gamma$ in the $x$-$y$-plane.
    \textbf{(b)} In a generic XYZ chain ($0 < \kappa < 1$), the spin expectation values follow an orbit that is the intersection of a cone with the Bloch sphere, a spherical conic.
    Unlike the easy-plane magnet, the distance between neighboring spins along this curve is not constant, but decreases as the spins approach the nadir.
    \textbf{(c)} In the limit of easy-axis magnetism ($\kappa \to 1$), the nadir of the orbit approaches the poles along the $y$-axis of the Bloch sphere.
    As the distance of neighboring spins on the sphere approaches zero close to the poles, the spin expectation values never cross the poles onto the other half orbit. In particular the periodicity diverges, $4K(\kappa) \to \infty$. The spin orbit degenerates to a heteroclinic orbit connecting the poles of the sphere.
    The poles themselves are stable points representing the fully polarized eigenstates of the easy-axis magnet.
    Hence the heteroclinic orbit is a domain wall interpolating between these states.
    }
    \label{fig:XYZ}
\end{figure*}

The product eigenstate classification of the XXZ model~\cite{Gerken2025} were generalized to the XYZ model on general graphs by Refs.~\cite{Bhowmick2025_2,Zheng2025}.
We give a brief review of their major findings as they demonstrate that the appearance of product eigenstates and their degeneracy does not rely on the presence of the $U(1)$ rotation symmetry.
In Ref.~\cite{Bhowmick2025_2}, the product eigenstates of the XYZ model are dubbed Granovskii--Zhedanov scars as they first appeared in Ref.~\cite{Granovskii1985} for spin chains of arbitrary spin quantum number.
Baxter first derived the special case of spin-$1/2$ in Ref.~\cite{Baxter1973}.
Consider the generalized easy-plane case $\abs{J^y} \geq \abs{J^x} > \abs{J^z}$.
Then, the XYZ Hamiltonian can be parameterized as
\begin{equation}
    H_\text{XYZ} = J \sum_{\{i, j\} \in E}
    \left(
    \operatorname{dn}(w, \kappa) S^x_i S^x_j
    + S^y_i S^y_j
    + \operatorname{cn}(w, \kappa) S^z_i S^z_j
    \right),
\end{equation}
with the exchange integral $J \equiv J^y$ and the anisotropies parameterized by Jacobi elliptic functions
\begin{align}
\begin{split}
    &\operatorname{dn}(w, \kappa) = \frac{J^x}{J^y}, \quad
    \operatorname{cn}(w, \kappa) = \frac{J^z}{J^y} \quad \text{and} \\
    &\kappa^2 = \frac{(J^y)^2 - (J^x)^2}{(J^y)^2 - (J^z)^2}.
\end{split}
\end{align}
For the elliptic modulus $\kappa$, we have $0 \leq \kappa < 1$.
The anisotropy parameter $q$ remains implicitly defined by these relations.
Recall the definitions of the elliptic sine $\operatorname{sn}(w, \kappa) = \sin(\varphi)$, the elliptic cosine $\operatorname{cn}(w, \kappa) = \cos(\varphi)$ and the delta amplitude $\operatorname{dn}(w, \kappa) = d\varphi / dq$, where the Jacobi amplitude $\varphi(w, \kappa)$ is the inverse of the incomplete elliptic integral of the first kind
\begin{equation}
    F(\varphi, \kappa) = \int_0^\varphi \frac{dx}{\sqrt{1- \kappa^2 \sin^2 x}},
\end{equation}
see Ref.~\cite{Abramowitz1972_Ch16_17}.
Also note the identities $\operatorname{sn}^2(w, \kappa) + \operatorname{cn}^2(w, \kappa) = 1$ and $\kappa^2\operatorname{sn}^2(w, \kappa) + \operatorname{dn}^2(w, \kappa) = 1$ \cite{Abramowitz1972_Ch16_17}.
A similar parametrization for the product states $\ket{\psi}$ in terms of sphero-conical coordinates \cite{Granovskii1985} reads
\begin{equation}
\label{eq:XYZState}
    \langle \mathbf{S}\rangle_\psi = S
    \begin{pmatrix}
        \operatorname{cn}(v, \kappa^\prime) \operatorname{cn}(w_i, \kappa) \\
        \operatorname{dn}(v, \kappa^\prime)\operatorname{sn}(w_i, \kappa) \\
        \operatorname{sn}(v, \kappa^\prime) \operatorname{dn}(w_i, \kappa) \\
    \end{pmatrix}.
\end{equation}
Keep in mind that product states are fully determined by their Bloch vectors.
Here, $w_i$ is a local on-site parameter that needs to be constrained, and $\kappa^\prime= \sqrt{1- \kappa^2}$ is the complementary modulus.
Ref.~\cite{Bhowmick2025_2} finds that differences of the local parameters $w_i$ are given by $w_i - w_j = \sigma_{ij} w$ where $\sigma_{ij} = \pm 1 = - \sigma_{ji}$.
The vertex rule in the uniform XYZ model demands $\sigma$ to be an Euler orientation just like in Sec.~\ref{ch:overview}.
Note that along Euler paths these states can be thought of as helices whose Bloch vectors rotate on the surface of a sphere along a spherical conic \cite{Granovskii1985}, i.e., a curve that is the intersection of the sphere with an elliptic cone.
The semi-major axis of the cones underlying ellipse is parallel to the $y$-axis and of length $\abs{\operatorname{dn}(v, \kappa^\prime) / (\kappa^\prime \operatorname{sn}(v, \kappa^\prime))}$, the semi-minor axis is parallel to the $x$-axis and is of length $\abs{\operatorname{cn}(v, \kappa^\prime) / \operatorname{sn}(v, \kappa^\prime)}$.
The orbit of the spins must close commensurately along closed  paths in the graph, which gives rise to the modified circuit rule \cite{Bhowmick2025_2},
\begin{equation}
     \sum_{\{i,j\}\in \Gamma} \sigma_{ij} w
	\equiv 0 \pmod{4K(\kappa)},
\end{equation}
with a circuit $\Gamma \subset E$ and $K(\kappa)$ the complete elliptic integral of the first kind \cite{Abramowitz1972_Ch16_17},
\begin{equation}
    K(\kappa) = \int_0^{\frac{\pi}{2}} \frac{dx}{\sqrt{1- \kappa^2 \sin^2x}},
\end{equation}
for modulus $\kappa$.
The XXZ case is recovered for $\kappa=0$ and $q$ takes the role of the anisotropy angle.
Since $c$ remains a free parameter, there is degeneracy even in absence of the $U(1)$ symmetry of the XXZ model in the XYZ model.
Ref.~\cite{Bhowmick2025_2} finds that this degeneracy is generically linear in the number of spins and only larger for spin-$1/2$ and certain values of $w$ which can be likely connected to Fabricius-McCoy string solutions to the XYZ Bethe ansatz equations where enhanced degeneracy is observed at roots of unity under certain conditions \cite{Deguchi2002}.

\section{Spectral degeneracy of the product eigenspace}
\label{ch:degeneracy}

One of the most remarkable features of product eigenstates is their degeneracy.
In the easy-plane regime, all product eigenstates of the Hamiltonian in Eq.~\eqref{eq:Hamiltonian} have the same energy independent of the exchange integral $J$ and the DM interaction $D$, 
\begin{equation}
\label{eq:Energy}
	\varepsilon 
	= \sum_{\{i, j\} \in E} \Delta_{ij} S_i S_j,
\end{equation}
with
$S_i = \hbar \ell_i$.
This degeneracy exists irrespective of mixed systems, different spin quantum numbers, or different interaction strengths.
Recall that we refer to the energetically degenerate subspace as the \textit{$\varepsilon$-space} and the space spanned by all product eigenstates as
the \textit{product eigenspace}.
In this section, we aim at making general statements on the degeneracy and its scaling with both the total number of spins $\abs{V}$ and the number of Kirchhoff orientations $\abs{\sigma}$.
This section expands on ideas first described in Ref.~\cite{Gerken2025}.
In the following, we assume $|\sigma |>0$.

\subsection{A lower bound on the degeneracy of the product eigenspace}
\label{sec:lowerbound}

At the current stage, the dimension of the degenerate subspace cannot be determined exactly for general graphs.
Thus, we aim to find lower and upper bounds for the degeneracy of the product eigenspace.
The key idea is that the rotation symmetry about the anisotropy axis helps deriving bounds on the degeneracy.
This $U(1)$ symmetry has the infinitesimal generator $S^z = \sum_{i \in V} S^z_i$,
the total magnetization along the anisotropy axis $z$.
A product eigenstate is generated by a special $\mathfrak{sl}(2)$ representation, see Sec.~\ref{sec:spincoherent}.
In fact, a generic product eigenstate is given by a non-trivial exponential of  $\mathfrak{sl}(2)$ elements acting on the highest weight state $\ket{\Omega}$.
Unless $\Theta=0$ or $\pi$, these states have non-zero weight in every eigenspace of the total magnetization operator $S^z$, see Eq.~\eqref{eq:spindecomposition}, 
since every basis state
\begin{equation}
    \left( \prod_{i \in V} (S_i^-)^{n_i} \right)  \ket{\Omega} \quad \text{with} \quad 0 \leq \sum_{i \in V} n_i \leq 2L + \abs{V}
\end{equation}
appears with a non-zero prefactor in the expansion.

A lower bound on the degeneracy is given by the number of different eigenvalues of $S^z$.
This is because, first, all projections of the product eigenstates onto the magnetization eigenspaces are non-zero and eigenvectors of the Hamiltonian, Eq.~\eqref{eq:Hamiltonian}, with the same energy $\epsilon$ as the product eigenstates.
Second, this projected state is in the product eigenspace, i.e, it can be written as a linear combination of product states.
There are $2L+1 = 2\sum_{i\in V} \ell_i + 1$ different eigenvalues yielding the lower bound. Note that $2L+1 > 2N+1$.
Recall that we assume spin-$0$ to be absent from our treatise.
So the degeneracy is at least linear in the number of spins.
That the projections of eigenstates are again eigenstates of the same energy follows with the spectral decomposition of $S^z$ from $H=\sum_{n\in\operatorname{Spec}(S^z)} P_n H P_n$ for $P_n$ projectors onto the $n$-eigenspace of $S^z$ \cite{Messiah1995,SimonReed1972}.

It remains to be shown that the projected product eigenstates can be written as a linear combination of product eigenstates.
This follows from a closure argument:
The subspace spanned by the product eigenstates in a finite-dimensional Hilbert space is a closed subspace.
That means any converging sequence is an element of that subspace and hence a linear combination of product eigenstates.
Thus, it suffices to describe the projected product eigenstates as a limit of linear combinations of product eigenstates.
With the expansion of the product eigenstate in Eq.~\eqref{eq:spindecomposition}, we can write the projected state as a derivative with respect to the canting angle $\Theta$ evaluated at $\Theta = 0$.
Note that for every power $n$, the state $\left(S^{-}_\sigma \right)^n\ket{\Omega}$ is an eigenstate of $S^z$ with eigenvalue $\hbar (L - n)$.
So the projected state is
\begin{align}
\begin{split}
\label{eq:projectedState}
    P_ n \ket{\Psi(\Theta, \Phi)}
    &=
    \frac{\mathcal{K}_n}{\hbar^n}
    e^{-\mathrm{i} \Phi(L-n)}
    \left(S^{-}_\sigma \right)^n
    \ket{\Omega}.
    \\
    &=
    \mathcal{K}_n
    \frac{\partial^n}{\partial\Theta^n} \Bigr|_{\Theta=0}
    \ket{\Psi(\Theta, \Phi)} \\
    &=
    \lim_{h \to 0}
    \mathcal{K}_n
    \frac{\ket{\Psi^{(n-1)}(h, \Phi)} - \ket{\Psi^{(n-1)}(0, \Phi)}}{h},
\end{split}
\end{align}
where we introduce the shorthand notations $\ket{\Psi^{(n)}(\Theta, \Phi)} = \frac{\partial^n \ket{\Psi(\Theta, \Phi)}}{\partial\Theta^n}$ and $\mathcal{K}_n = \cos^{2L-n}\left(\Theta/2\right)\sin^n\left(\Theta/2\right) / n!$.
Since $\ket{\Psi(\Theta, \Phi)}$ is a smooth function in $\Theta$ and $\Phi$, it follows by induction that the projectors are limits of linear combinations of states in the product eigenspace.
The induction start is that $P_0 \ket{\Psi(\Theta, \Phi)}$ is proportional to $\ket{\Omega}$ and hence a product state.
The next projected state $P_1\ket{\Psi(\Theta, \Phi)}$ is a limit of differential quotients of product states and hence an element in the product eigenspace.
Any further projected state $P_n\ket{\Psi(\Theta, \Phi)}$ is given by limits of higher differential quotients.
With the projected product eigenstates, we have at least
\begin{equation}
\label{eq:lowerbound}
    d_\text{min} = 2L+1
\end{equation}
linear independent states in the product eigenspace.
This justifies a general lower bound of $2L+1$ for any Kirchhoff graph with at least one non-trivial product eigenstate.
In fact, this already follows from the emergent $SU(2)$ symmetry described by the generators in Sec.~\ref{sec:spincoherent}.
The projected product states can be represented by these generators.
Since the product eigenspace is contained in the $\varepsilon$-space, lower bounds obtained for the product eigenspace also constitute lower bounds for the latter.
We further conjecture a lower bound
\begin{equation}
\label{eq:lowerbound_conjecture}
    d^{*}_\text{min} = \abs{\sigma},
\end{equation}
where $\abs{\sigma}$ is the number of Kirchhoff orientations.
The conjecture is consistent with all the examples in this article.
Yet, we can only prove it in special cases.

\subsection{An upper bound on the degeneracy of the product eigenspace}

An upper bound for the product eigenspace degeneracy can also be deduced with the help of the magnetization operator $S^z$.
Note that in Eq.~\eqref{eq:projectedState} the projected state only depends on the angles $\theta$ and $\Phi$ in the form of a prefactor.
The only projected states in the same magnetization subspace that are potentially linearly independent are the ones conceived
by different Kirchhoff orientations.
The uncountability and overcompleteness experienced for the product eigenstates disappears in the individual magnetization sectors.
The projected states are finite up to prefactors.
In general, they remain overcomplete.
However, a finite upper bound can be established based on the number of projected states.
In fact, in every magnetization sector, the number of linearly independent states is bounded either by the number of Kirchhoff orientations $\abs{\sigma}$ or by the dimension of that magnetization subspace.
\begin{equation}
\label{eq:upperbound}
    d_\text{max} = \sum_{M = -L}^L \operatorname{min}\left( \abs{\sigma}, \operatorname{dim}_M\right).
\end{equation}
In this sum, we changed the running index to the magnetization $M$ rather than the counting index $n$.
They are related by $M = L - n$.
The quantities $M\hbar$ are the eigenvalues of $S^z = \sum_{i \in V} S^z_i$, i.e., the magnetization along the anisotropy axis.

Computing $\operatorname{dim}_M$ is a combinatorial problem that can be achieved by considering the generating function $\left( x^{-s} + x^{-s+1} + \dots + x^{s-1} + x^{s} \right)^\abs{V}$ with the uniform spin quantum number $\ell_i = s = S / \hbar = 0, \frac{1}{2}, 1,\dots \in \mathbf{N} / 2 $.
The $M^\text{th}$ coefficient is $\operatorname{dim}_M$ which is a sum of multinomial coefficients \cite{Comtet1974}:
\begin{align}
\begin{split}
    \operatorname{dim}_M &= \sum_{n_{-s} + n_{-s+1} + \dots + n_{s} = \abs{V} }^{-s n_{-s} + (-s+1) n_{-s+1} + \dots + s n_{s} = M }
    \frac{\abs{V} !}{n_{-s}! \dots n_{s}!}.
\end{split}
\end{align}
The summation indices $n_{-s} \dots n_{s}$ can be interpreted as the number of spins in a state with that (local) magnetization quantum number.
Naturally, these indices sum to the total number of spins $\abs{V}$ and their sum weighted by the magnetic spin quantum number is the (total) magnetization $M$.
In the special case of spin-$1/2$, the dimension is~\cite{Karabach1997}
\begin{equation}
    \operatorname{dim}_M=
    \begin{pmatrix}
        \abs{V}
        \\
        M+L
    \end{pmatrix}
    =
    \begin{pmatrix}
        \abs{V}
        \\
        n
    \end{pmatrix}.
\end{equation}
A worse upper bound, yet one easier to understand, can be derived from relaxing Eq.~\eqref{eq:upperbound}.
Let $\ell_\text{max}=\max_{i\in V}(\ell_i)$.
Then, an upper bound is given by $(2\ell_\text{max} \abs{V} + 1 ) \abs{\sigma}$.
So in essence, the degeneracy due to product eigenstates is bounded by the product of the number of spins and the number of possible Kirchhoff orientations.

Let us emphasize that the upper bounds for the product state degeneracy in Eqs.~\eqref{eq:upperbound} are not upper bounds for the $\varepsilon$-space, i.e., the subspace with product energy, see Eq.~\eqref{eq:Energy}.
In many situations, the degeneracy of $\epsilon$ will be larger than our upper bound.
Its scaling with $\abs{V}$ might not even be the same.
For example, in spin chains, the product state degeneracy might be closer to the lower bound but the $\varepsilon$-space degeneracy scales exponentially with $\abs{V}$ rather than linearly like the lower bound, see Sec.~\ref{ch:SpinChain}.
The degeneracy of the product eigenspace of a square lattice model is closer to the upper bound, see Sec.~\ref{ch:square}.
But there is also additional degeneracy in the $\varepsilon$-space that product eigenstates can not account for.
There is numerical evidence for the kagome lattice at $\Delta = - J / 2$ and $J > 0$ with open boundary conditions that product eigenstates fully explain the ground state degeneracy \cite{Changlani2018}, see also Sec.~\ref{sec:frustration}.

\subsection{A special lower bound for \texorpdfstring{$\gamma=\frac{\pi}{2n}$}{gamma=pi/2n}}
\label{sec:specialLowerBound}

A larger lower bound for specific models can be obtained for graphs with uniform anisotropy angles of $\gamma = \pi / (2n)$, see the Appendix to Ref.~\cite{Gerken2025}.
Such graphs include the XX model on appropriate lattices like the square lattice or a hypercubic lattice, see Sec.~\ref{ch:square}.
There, the number of Kirchhoff orientations gives a lower bound on the product eigenspace degeneracy.
Suppose that $\Phi = 0$ and $\Theta = \pi / 2$.
Now given two Kirchhoff orientations $\sigma$ and $\sigma^\prime$, the corresponding product eigenstates $\ket{\Psi}$ and $\ket{\Psi^\prime}$ are orthogonal if and only if there is a vertex $i$ such that $\varphi_i-\varphi_i^\prime \equiv \pi \ (\operatorname{mod} 2\pi)$.
This follows from the factorization of the scalar product of two product states into local scalar product that that vanish if the local spins are antiparallel \cite{Radcliffe1971}.

We show that, for two different Kirchhoff orientations, we always find corresponding product eigenstates with at least one pair of antiparallel spins.
The argument goes as follows:
Since every Kirchhoff orientation is also an Euler orientation, there exists a directed circuit $\Gamma$ that contains all edges in $E$ whose orientation is induced by $\sigma$.
From the circuit rule it follows that $\sum_{\{j,k\} \in \Gamma} \left( \sigma_{jk} - \sigma_{jk}^\prime \right)\gamma \equiv 2m\gamma \equiv 0 \ (\operatorname{mod} 2\pi)$ with $m$ the number of edges where $\sigma$ and $\sigma^\prime$ differ.
Because $\sigma \neq \sigma^\prime$ and $\gamma = \pi / (2n)$, we have $m = 2n k$ for some positive integer $k$. In particular, we can find a vertex $i$ such that there are exactly $n$ edges along $\Gamma$ where $\sigma$ and $\sigma^\prime$ differ between the vertices $1$ and $i$. Then, $\varphi_i-\varphi_i^\prime = 2n \gamma = \pi$ and the assertion follows.

This argument yields an improved lower bound for the special anisotropies $\gamma = \pi / (2n)$,
\begin{equation}
    d_\text{min} = \abs{\sigma},
\end{equation}
in accordance with the conjecture Eq.~\eqref{eq:lowerbound_conjecture}.
Among these models are the XX model on square or (hyper)cubic lattices.
For them, the degeneracy is both bounded from above and below by the number of Kirchhoff orientations $\abs{\sigma}$ multiplied by a constant.

\subsection{Local spin-flip states}

Determining the degeneracy of the systems at hand is an open challenge in general.
Here, we give an alternative point of view that can be helpful in the future.
In the light of possible generalizations, we might be too reliant on the $S^z$ symmetry for determining lower bounds on degeneracy.
For the XYZ chain, the degeneracy of product eigenstates does not rely on this symmetry~\cite{Bhowmick2025_2}, as is reviewed in Sec.~\ref{sec:XYZ}.
In this section, we depart from the constraint of the magnetization sectors and embrace the uncountability and overcompleteness of the product eigenstates.
The degeneracy of the product eigenspace allows for an arbitrary number of bases or generating sets.
An alternative to the approach in the sections before is to acknowledge that the spin coherent states are parametrized by a manifold which is the sphere $\mathbf{S}^2$.
In fact, the product eigenspace is a vector bundle over this manifold.
Instead of considering an (uncountable) infinite number of states parametrized by the spherical coordinates $\Theta$ and $\Phi$,
a finite number of generating vectors is more expedient.
It would be desirable to find a basis applicable to arbitrary systems.
However, it is not yet clear how such a basis is connected to the underlying graph topology. Nevertheless, any generating system contains a basis set.

For a given Kirchhoff orientation $\sigma$, the corresponding product eigenstates $\ket{\Psi(\Theta, \Phi)}$ can be considered to be a section of the fiber bundle.
In fact, the section can be expanded in powers of these coordinates at a single point of the manifold.
Since neither the Hamiltonian nor the eigenenergies depend on the coordinates, every derivative and hence every term in the Taylor expansion is an eigenstate of the Hamiltonian.
More rigorously, this follows from a similar closure argument as in Sec.~\ref{sec:lowerbound}.
It remains to show that the derivatives span the entire space generated by all vectors of the sections $\ket{\Psi(\Theta, \Phi)}$.
This reduces the uncountable set of product eigenstates to a countable set of derivatives.
We show that this is even a finite set.
By computing the first derivatives with respect to the spherical coordinates, we have
\begin{align}
\label{eq:theta_der}
	\partial_\Theta \ket{\Psi(\Theta, \Phi)} &= \frac{\mathrm{i}}{2} \sum_{i \in V} F_i \ket{\Psi(\Theta, \Phi)}, \\
\label{eq:phi_der}
	\partial_\Phi \ket{\Psi(\Theta, \Phi)} &= \frac{1}{2} \sum_{i \in V} 
	e^{-\frac{\mathrm{i}}{\hbar} \pi S_i^z} \ket{\Psi(\Theta, \Phi)}.
\end{align}
The $\Phi$-derivative is essentially a superposition of states locally rotated about the $z$-axis by $180^\circ$.
The $\Theta$-derivative is a superposition of local spin-flip states.
The spin-flip of spin $i$ is denoted by $F_i$ which acts on a product eigenstate as in Eqs.~\eqref{eq:ProductState} and~\eqref{eq:scState} by $\vartheta_i \mapsto \pi - \vartheta_i$ and $\varphi_i \mapsto \varphi_i - \pi$.
The name is justified by the flip in the expectation value of the $i^\text{th}$ spin, i.e., $\langle \mathbf{S}_i \rangle \mapsto -\langle \mathbf{S}_i \rangle$.
Note that every state $F_i \ket{\Psi(\Theta, \Phi)}$ and $e^{-\frac{\mathrm{i}}{\hbar} \pi S_i^z} \ket{\Psi(\Theta, \Phi)}$ is another product state, though not necessarily an eigenstate of the Hamiltonian.
Also note that the derivatives both commute with the spin-flip operators $F_i$ and the local rotation operators $e^{-\frac{\mathrm{i}}{\hbar} \pi S_i^z}$ acting on a product eigenstate.
Thus, higher derivatives read
\begin{align}
\label{eq:theta_der_higher}
	\partial_\Theta^n \ket{\Psi(\Theta, \Phi)}
    &= \frac{\mathrm{i}^n}{2^n} \sum_{i_1, \dots, i_n \in V } F_{i_1} \dots F_{i_n} \ket{\Psi(\Theta, \Phi)}, \\
\label{eq:phi_der_higher}
	\partial_\Phi^n \ket{\Psi(\Theta, \Phi)}
    &=
    \frac{1}{2^n} \sum_{i_1, \dots, i_n \in V } 
	e^{-\frac{\mathrm{i}}{\hbar} \pi \left(S_{i_1}^z + \dots + S_{i_n}^z \right)} \ket{\Psi(\Theta, \Phi)}.
\end{align}
This gives us a physical interpretation in terms of spin-flip operators.
We can interpret the product eigenstates physically in terms of delocalized spin flips.
Be aware that $F_i^2 = 1$, so for $i_a = i_b$ in Eq.~\eqref{eq:theta_der_higher} two flips might result in the null vector, and that the operators $F_i$ do not extend to a linear operator on the entire Hilbert space.
So, the derivatives are a mixed superposition of states with different numbers of spin flips.
Consider the operator
\begin{equation}
    R^{(n)} = \sum_{\{i_1, \dots, i_n \} \subset V } F_{i_1} \dots F_{i_n},
\end{equation}
which generates a superposition of $n$ delocalized spin flips.
Here, spin flips are distinct unlike in Eq.~\eqref{eq:theta_der_higher}.
We see that the $n^\mathrm{th}$ $\Theta$-derivative is essentially given in terms of a superposition of $R^{(1)}, \dots$ and $R^{(n)}$.
We set $R^{(0)} \equiv 1$ and note that $R^{(n)} = 0$ for $n>\abs{V}$ since the sum is empty.
Via induction, we can show that the sum in Eq.~\eqref{eq:theta_der_higher} can be expressed by a sum of the $R^{(n)}$.
\begin{align}
\begin{split}
    &\sum_{i_1, \dots, i_n \in V } F_{i_1} \dots F_{i_n} =\sum_{k=0}^{n} \left( (\abs{V} - k) c_{k+1} + c_{k-1} \right) R^{(k)}.
\end{split}
\end{align}
Furthermore, we show that $c_{n}=1$ and $c_0=c_{n+1}=0$.
The converse statement that
\begin{equation}
    R^{(n)} \ket{\Psi(\Theta, \Phi)} = \left( d_n \partial_\Theta^n + \dots + d_0 \right) \ket{\Psi(\Theta, \Phi)}
\end{equation}
for appropriate coefficients $d_k$ holds as well.

Hence, the space generated by the $\Theta$-derivatives in Eq.~\eqref{eq:theta_der_higher} and the space generated by the spin-flipped states are identical.
In fact, the space generated by the $\Phi$-derivatives in Eq.~\eqref{eq:phi_der_higher} is already contained in that subspace.
To see that, consider the product eigenstates $\ket{\Psi(\Theta, \Phi)}$ in the $x$-$y$ plane, i.e., $\Theta=\pi/2$.
In that case, $\Theta$- and $\Phi$-derivatives coincide, i.e,
$\partial_\Phi^n \ket{\Psi(\pi/2, \Phi)}
=
\partial_\Theta^n \ket{\pi/2, \Phi)}$, since the action of the spin-flip operator on a product state $R^{(1)}\ket{\Psi(\pi/2, \Phi)}$ is equivalent to the superposition of local rotations $\sum_{i \in V} e^{-\frac{\mathrm{i}}{\hbar} \pi S_i^z} \ket{\Psi(\pi/2, \Phi)}$.
Since any state in the product eigenspace is a sum of product eigenstates which have a Taylor expansion with respect to $\Theta$ and $\Phi$, the states $R^{(n)}\ket{\Psi(\pi/2, \Phi; \sigma)}$ span the product eigenspace.
Note that we make the dependence on the Kirchhoff orientation $\sigma$ explicit now.
From this set, we can select a basis of the product eigenspace.
Since the basis states are analytic functions of $\Theta$ and $\Phi$, we can conclude that $R^{(n)}\ket{\Psi(\Theta, \Phi; \sigma)}$ remains an (overcomplete) basis for arbitrary angles.

\section{Spin chains: Helices and domain walls}
\label{ch:SpinChain}

An insightful example of a quantum spin system featuring product eigenstates is the spin chain, for which we thoroughly review product eigenstates in this section.
On the one hand it is paradigmatic in the sense that its product eigenstates are either spin helices or domain walls for easy-plane and easy-axis magnets, respectively.
This interpretation carries over to more general spin systems, as explained in Sec.~\ref{ch:overview}.
On the other hand, one-dimensional systems are much more computationally accessible than higher-dimensional systems.
Analytically, the integrability of the spin-$1/2$ chain is an important access point for exact calculations.
Numerically, one-dimensionality keeps computational cost in check and even allows for the exact diagonalization of chains of modest lengths.
Algorithms based on density-matrix renormalization group \cite{SChollwoeck2005} or matrix product states \cite{Cirac2021} are widely and successfully used. 
This is in contrast to higher-dimensional lattices where exact numerical methods often struggle with simulating even a few unit cells, and approximations are required.
Since many of these approximations are low-energy theories, they are not necessarily suitable for studying product eigenstates that may appear away from the ground-state energy at mid-spectrum.
Product states are an unexpected example of a matrix product state ansatz, with bond dimension one, working at elevated energies \cite{Serbyn2021,Moudgalya2022}.

Product helix solutions were already derived in a number of 
preceding works \cite{Granovskii1985,Cao2003,Batista2009,Batista2012,Cerezo2016,Popkov2021,Zhang2021-1,Zhang2021-2,Zhang2022,Ma2022,Popkov2023,Kuehn2023,Shi2023}.
As discussed in Sec.~\ref{sec:phantom}, spin-$1/2$ helix states act as pseudovacua in the off-diagonal Bethe ansatz for open chains \cite{Cao2003,Cao2013}.
``Off-diagonal'' refers to the $K$-matrices, see Appendix~\ref{sec:phantom}, breaking the rotation symmetry of the XXZ chain.
For diagonal $K$-matrices the usual $U(1)$ symmetry of the XXZ chain is preserved, and
for boundary fields aligned with the anisotropy axis, the fully polarized state serves as the vacuum. When the boundary fields break $U(1)$ symmetry, spin helices naturally take its place, the setting of the so-called chiral Bethe ansatz \cite{Zhang2021-2}.
These helices originate from string solutions of the Bethe equations at infinity.
These are phantom roots that contribute zero energy in the periodic case and generate product states known as phantom helices~\cite{Popkov2021}, see Appendix~\ref{sec:phantom}.
Quantum spin helices also appear as ground states of frustrated spin ladders~\cite{Batista2009}.
Here, they share the same degenerate subspace with anyonic condensates spanning the $\varepsilon$-space completely~\cite{Batista2012}.
Spin helices have been discussed in the context of engineering of fully disentangled ground states via fine-tuned magnetic fields~\cite{Cerezo2016}.
The latter reference also discusses the case of higher spin representations while the former examples were all constrained to spin-$1/2$.
The special case of domain walls in infinite easy-axis ferromagnets was first mentioned by Pokrovskii and Khokhlachev~\cite{Pokrovskii1975}, and more explicitly described by Gorchev~\cite{Gochev1983}.
Finite size chains can also have domain wall solutions as found by Alcaraz et al.~\cite{Alcaraz1995}.
Domain walls can be interpreted as the phantom excitations of the easy-axis ferromagnet \cite{Popkov2021}.

We separate this discussion into four parts.
First, we apply the Kirchhoff rules to a periodic spin chain and determine all its product eigenstates.
Then, we extend this to one of the simplest models including a magnetic field namely the spin chain with an open boundary and magnetic fields at both ends.
The goal is to embed the helix product states that have been the subject of recent research activity \cite{Popkov2021,Zhang2021-1,Zhang2021-2,Jepsen2022} in our framework of Ref.~\cite{Gerken2025}.
Afterwards, we review the Batista chain \cite{Batista2009,Batista2012}, which is a non-integrable spin chain with product ground states.
Last, we discuss the ferromagnetic easy-axis case where product eigenstates are domain walls interpolating between the two fully polarized ground states.

\subsection{Product eigenstates in a periodic chain}
\label{sec:periodicChain}

Let us review the derivation of product  quantum spin helices in our framework.
We restrict ourselves to a periodic chain with uniform easy-plane XXZ interactions and without DMI,
\begin{align}\label{eq:chainHam}
    H = \sum_{j=1}^{N} \left[ J \left( S^x_j S^x_{j+1} + S^y_j S^y_{j+1} \right) + \Delta S^z_j S^z_{j+1} \right],
\end{align}
with $\mathbf{S}_j$ being copies of the same $\mathfrak{su}(2)$ representation and $\mathbf{S}_{N+1} \equiv \mathbf{S}_1$.
The Kirchhoff rules give two constraints on product eigenstates.
First, there is a constraint on the anisotropy angle $\gamma$ due to the circuit rule.
Evidently, there is only one non-trivial circuit, namely, the one going around the entire chain.
This rule can be interpreted as a periodic closure condition \cite{Cerezo2016,Popkov2021} 
\begin{equation}
    \gamma N \equiv 0 \pmod{2\pi}.
\end{equation}
Note that this implies that in the alternative parametrization of the anisotropy $\cos(\gamma) = (q + q^{-1})/2$, the parameter takes the form $q=\exp(2\pi \mathrm{i} k/ N)$, for some integer $k$, i.e., an $N^\text{th}$ root of unity, which is a well-studied point in parameter space in the context of integrable spin chains, see, e.g., Refs.~\cite{Deguchi2001,Deguchi2002}.
For an infinite chain, the periodic closure condition is abandoned and there is no constraint on the anisotropy in order for product eigenstates to exist.
Next, we apply the vertex rule.
Since every vertex has only two neighboring vertices, there are only two options for the flow of the spin current: in one direction or the other.
Making that choice at a single vertex uniquely determines the flow through its neighbors.
In total, there are two Kirchhoff orientations one clockwise and one counter-clockwise circling the spin chain.
The product eigenstates whose angles satisfy these Kirchhoff orientations have the aforementioned simple interpretation.
Looking at their spin expectation values, that fully determine the product states, the product eigenstates indeed become helices with a constant pitch angle $\gamma$ and are canted relative to the anisotropy axis.
The canting angle $\Theta$ is constant but arbitrary and there is a freedom to choose a global rotation angle $\Phi$ in the easy plane.
Including an antisymmetric interaction term that disturbs the pitch angle locally.
The vertex rule is unaffected by DMI.
Yet, the periodic closure condition changes.
Now, the Kirchhoff orientation needs to compensate for the overall rotation $\sum_{i=1}^N \delta_{i, i+1}$ due to the local bias angles $\delta_{i, i+1}$ between adjacent spins.
If this overall rotation is not an integer multiple of $2\pi$, there will be, in general, one rather than two Kirchhoff orientations for a permissible $\gamma$.
An example of such a spatially inhomogeneous spin helix is depicted in Fig.~\ref{fig:triangle}.

We can compute the degeneracy of the space spanned by the two helix solutions exactly.
It is $4L$.
The argument goes by projecting onto magnetization eigenspaces of $S^z =\sum_{j\in V} S_j^z$.
Note that by construction of the phantom helices, there are up to prefactors only two states, one for each Kirchhoff orientation, in every magnetization sector labeled by the number of spin flips $k=1, \dots N-1$ and merely one in the sectors $k=0, N$.
We argue that the two vectors in each sector $k=1, \dots N-1$ are linearly independent.
Up to a prefactor, the product eigenstate components in the magnetization sectors are, using multinomial coefficients,
\begin{align}
\begin{split}
\label{eq:spinHelix_Components}
    \ket{\sigma, \left(M= L - k\right)}
    =&\hspace*{-4ex}
    \sum_{n_1 + \dots + n_\abs{V} = k}
    \begin{pmatrix}
        k \\
        n_1, \dots, n_\abs{V}
    \end{pmatrix}
    \times 
    \nonumber \\ &e^{\mathrm{i} \sum_{j\in V} n_j \varphi_j}
    \prod_{j\in V}
    \left(S^{-}_j \right)^{n_j}
    \ket{\Omega}.
\end{split}
\end{align}
Note that the magnetization is $M$ in units of $\hbar$.
If two vectors are linearly dependent, their projections onto subspaces will be linearly dependent as well.
We project the two states $\ket{\pm, L-k}$ for $k$ fixed onto a subspace spanned by vectors $\ket{n}$ and $\ket{\Bar{n}}$, where we write $\ket{n} = \prod_{j\in V} \left(S^{-}_j \right)^{n_j} \ket{\Omega}$ such that $\sum_{j \in V} n_j  = \sum_{j \in V} \Bar{n}_j = k$.
We identify the Kirchhoff orientation with a global sign $\sigma=\pm 1$ and note that for the two spin chains $\varphi_j = \pm j \gamma +\Phi$.
We evaluate the determinant of the matrix formed by the projections of the two helices onto the space $\operatorname{span}(\ket{n}, \ket{\Bar{n}})$ and obtain as a result
\begin{equation}
    2\mathrm{i} \sin(\gamma \sum_{j \in V} ( n_j -\Bar{n}_j) j) \begin{pmatrix}
        k \\
        n_1, \dots, n_\abs{V}
    \end{pmatrix}
    \begin{pmatrix}
        k \\
        \Bar{n}_1, \dots, \Bar{n}_\abs{V}
    \end{pmatrix}.
\end{equation}
For $\gamma\neq 0, \pi$, we can always find $\ket{n}$ and $\ket{\Bar{n}}$ such that the determinant does not vanish, hence the projected states are linearly independent and so are the states $\ket{\sigma, M= L - k}$.
In combination, this gives the exact degeneracy $4L$ for $\gamma\neq 0, \pi$.
For $\gamma = 0, \pi$, there is a unique solution (up to $\Theta$ and $\Phi$) to the product eigenstate equations~\eqref{eq:easyplane} and~\eqref{eq:summaryVertexRule1}, and only one state in each magnetization sector, confirming a degeneracy of $2L+1$.

Generally, the degeneracy of the $\varepsilon$-space exceeds the degeneracy due to product helices \cite{Gerken2025}.
In part, this is due to additional symmetry like in the XX case of $\Delta=0$.
This model has a chiral (sublattice) unitary symmetry $U$ by rotating in the $x$-$y$-plane on every second site.
This turns $U^\dagger H U = - H$ and implies a symmetric spectrum with product eigenstates in the center.
Additionally, this model can be mapped to a free fermion model by virtue of the Jordan--Wigner transformation \cite{Jordan1928,Lieb1961}.
Beyond this, there appears additional degeneracy when the winding number $w$ of the helix exceeds one~\cite{Gerken2025,Hu2025}.
A more thorough Bethe ansatz analysis using Fabricius--McCoy string solutions to produce additional zero modes uncovers the degeneracy's origin to full extend \cite{Fabricius2001,Fabricius2001_2,Deguchi2001,Hu2025}.
There, it can be conjectured and numerically confirmed~\cite{Hu2025} that the $\varepsilon$-space's degeneracy $d_\varepsilon$ obeys
\begin{equation}
    d_\varepsilon = 2^{\gcd(N, 2 w)} \frac{N}{\gcd(N, 2 w)},
\end{equation}
where the winding number $w$ itself depends on the chain length $N$ via $w = \gamma N / 2\pi$.
Defining the period of the helix $ l = 2\pi / \gamma$, we get for $N = wl$
\begin{equation}
d_\varepsilon = 
\begin{cases}
\label{eq:yongao}
4^{\frac{N}{l}} \frac{l}{2} & l \ \text{even},\\
2^{\frac{N}{l}} l & l \ \text{odd}.\\
\end{cases}
\end{equation}
This result is established as a lower bound, by systematically relating the magnetization sectors of the periodic chain with different magnetization sectors of the twisted chain \cite{Hu2025, Miao2021,Deguchi2002}.
The degeneracy of the $\varepsilon$-space grows exponentially with the length of the quantum spin chain.
The derivation of a lower bound for the degeneracy uses the machinery of Temperley--Lieb algebras and their representations, see Sec.~\ref{ch:TemperleyLieb}.

\subsection{Spin chains with open boundaries}
\label{sec:openchain}

Spin chains with open boundary conditions do not allow for nontrivial product eigenstates except in the (quasi-)isotropic case because the vertex rule, Eqs.~\eqref{eq:summaryVertexRule1} and~\eqref{eq:summaryVertexRule3}, is violated at the ends of the chain.
The vertex rule says that at any vertex the Kirchhoff rules must be such that there is an equal number of ingoing and outgoing arrows.
For the boundary spin with only one neighbor, this is clearly not the case.
Yet, there is the possibility to add an extra term that compensates the mismatch of spin flow at the boundary spins.
One way to achieve this is via magnetic fields at the boundaries in such a way that the Eqs.~\eqref{eq:EPmagneticCond} and~\eqref{eq:EAmagneticCond} can be fulfilled.
Now, fine-tuning the magnetic boundary field allows for product eigenstates for any anisotropy value.
Instead of discussing the whole manifold of fields defined by Eqs.~\eqref{eq:EPmagneticCond} and~\eqref{eq:EAmagneticCond}, we constrain ourselves to a particular model \cite{Posske2019,Tripathi2025}.
Such a Hamiltonian may take the form
\begin{align}\begin{split}\label{eq:symHam}
    H = &\sum_{j=1}^{N-1} \left[ J \left( S^x_j S^x_{j+1} + S^y_j S^y_{j+1} \right) + \Delta S^z_j S^z_{j+1} \right] \\
    &+ J S \left( \cos(\frac{\phi}{2}) S^x_1 - \sin(\frac{\phi}{2}) S^y_1 \right)
    \\
    &+ J S \left( \cos(\frac{\phi}{2}) S^x_N + \sin(\frac{\phi}{2}) S^y_N \right),
\end{split}
\end{align}
where $\phi$ is a parametrization of a boundary field of fixed magnitude $S=\hbar\ell$ in the easy plane.
Adding boundary fields comes with caveats.
They break the $U(1)$ rotation symmetry about the anisotropy axis $z$, and with it the emergent $SU(2)$ symmetry of the product eigenstates.
As a result, the previously free parameters, the azimuthal angle $\Phi$ and the canting angle $\Theta$, are now fixed by the fields, and the degeneracy present in the periodic chain is lifted.
Even a symmetry-preserving field along $z$ would lift much of it, Zeeman-splitting the degenerate magnetization sectors of the product eigenspace.
However, the choice of a Hamiltonian, see Eq.~\eqref{eq:symHam}, comes with its own antiunitary symmetries
\begin{align}
\label{eq:mirrorSym}
    U_1 &= e^{-\mathrm{i}\frac{\pi}{\hbar} S^x_1} \cdots e^{-\mathrm{i}\frac{\pi}{\hbar} S^x_N} \mathcal{K}, \\
\label{eq:inversionChain}
    U_2 &= P_{1,N} P_{2,N-1} P_{3,N-2} \cdots \mathcal{K},
\end{align}
i.e., $U^{-1} H U = H$ and $U$ an antiunitary operator.
Here, $\mathcal{K}$ is the complex conjugation operator in the standard computational basis generated by $\ket{\uparrow}$ and $\ket{\downarrow}$.
The latter itself is a symmetry for $\phi=0$.
The operators $P_{ij}$ are permutations of spins at sites $i$ and $j$.
They exchange the local spin states at those sites.
These operators' action on the open spin chain can be imagined as follows.
The complex conjugation only affects imaginary terms in the Hamiltonian.
In the standard matrix representations of $\mathbf{S}_i$, quadratic interaction terms are always real matrices and the only non-real linear term is the $y$-component of $\mathbf{S}_i$.
Hence, the action of $\mathcal{K}$ mirrors the $B$-field about the $x$-$z$-plane.
The rotation operators in $U_1$ have the same effect by rotating every spin locally by $180^\circ$ about the $x$-axis.
The permutations in $U_2$ achieve this by inverting the order of spins in the chain culminating in the same result.
For spin-$1/2$ these operators can be made more explicit.
For the first symmetry, we have a string of Pauli-$x$ operators with a complex conjugation
\begin{align}
    U_1 = \sigma^x_1 \cdots \sigma^x_N \mathcal{K}.
\end{align}
The permutation in the second symmetry can be expressed as
\begin{align}
\begin{split}
    P_{ij} &= \frac{1 + \bm{\sigma}_i \cdot\bm{\sigma}_j}{2} = \frac{1 + \sigma^x_i \sigma^x_j + \sigma^y_i \sigma^y_j + \sigma^z_i \sigma^z_j}{2}
    \\
    &\mathrel{\widehat{=}}
    \begin{pmatrix}
    1 & 0 & 0 & 0 \\
    0 & 0 & 1 & 0 \\
    0 & 1 & 0 & 0 \\
    0 & 0 & 0 & 1
    \end{pmatrix},
\end{split}
\end{align}
where the latter matrix representation is given in  a two-spin basis $\{\ket{\uparrow\uparrow}, \ket{\uparrow\downarrow}, \ket{\downarrow\uparrow}, \ket{\downarrow\downarrow}\}$ of spins at sites $i$ and $j$.

Despite the lifted degeneracy, this model features interesting physics, nevertheless.
It accommodates a fully disentangled product eigenstate that forms a helix as for the periodic chain if appropriate boundary conditions are met.
The list of all product eigenstate helices with the permissible boundary fields is given in Tab.~\ref{tab:permissibleboundaryfields}.
Most of the permissible fields were found earlier \cite{Cao2003,Popkov2021,Zhang2021-1,Zhang2021-2}.
However, the case $\phi = \pm (N-1) \gamma + \pi \pmod{2\pi}$ has been overlooked in the initial works \cite{Kuehn2023}.
For fixed boundary conditions, the rotation symmetry about the anisotropy axis is broken.
The boundary fields also break the emergent $SU(2)$ symmetry.
The spin spiral is fully contained in the easy plane.
Yet, the pitch angle $\gamma$, given by the anisotropy, remains the same.
The helix eigenstates do not coexist at the same boundary field angle $\phi$ in general.
Only in cases where $\phi=0 \ \text{or} \ \pi$, helices of opposite helicity may exist for appropriate anisotropies and chain lengths.
Not only do the helices have different offset angles, but their energies also differ depending on the last spin's orientation with respect to the boundary fields.
While the bond interactions in the bulk give an energy contribution of $\Delta S^2$, the boundary spins' Zeeman energy is $\pm \Delta S^2$.
The different energies are listed in Tab.~\ref{tab:openBoundaryEnergies}.
Furthermore, the model remains integrable according to modified versions of the algebraic Bethe ansatz, like the off-diagonal Bethe ansatz \cite{Cao2003} or the chiral Bethe ansatz \cite{Zhang2021-2}.
The helical product eigenstate serves as a pseudo vacuum for that approach.

\begin{table}
\caption{Helix product states
$\ket{\Psi^\pm_i} = \prod_{n=1}^{N}
 \exp\!\left(-\tfrac{\mathrm{i}}{\hbar}\left(\pm n\gamma \pm \alpha_i - \tfrac{\phi}{2}\right)S^z_n\right)
 \exp\!\left(-\tfrac{\mathrm{i}}{\hbar}\,\pi S^y_n\right)\ket{\Omega}$
are eigenstates of the Hamiltonian, Eq.~\eqref{eq:symHam}, exactly at $\Delta = \cos(\gamma)J$
for the boundary field angles listed below.
\label{tab:permissibleboundaryfields}}
\begin{ruledtabular}
\begin{tabular}{lccc}
 State & $\alpha_i \pmod{2\pi} $ & \multicolumn{2}{c}{$\phi \pmod{2\pi}$} \\
 \colrule
 $\ket{\Psi_{1}^{+}}$ & $-2\gamma$ & $\phantom{-}(N-3)\gamma$ & $\phantom{-}(N-1)\gamma + \pi$ \\
 $\ket{\Psi_{1}^{-}}$ & $\phantom{-}2\gamma$          & $-(N-3)\gamma$          & $-(N-1)\gamma + \pi$ \\
 $\ket{\Psi_{2}^{+}}$ & $\phantom{-}0$    & $\phantom{-}(N+1)\gamma$ & $\phantom{-}(N-1)\gamma + \pi$ \\
 $\ket{\Psi_{2}^{-}}$ & $\phantom{-}0$              & $-(N+1)\gamma$          & $-(N-1)\gamma + \pi$ \\
\end{tabular}
\end{ruledtabular}
\end{table}

\begin{table*}
\centering
\caption{Eigenenergies of the permissible helix product states, cf.~Tab.~\ref{tab:permissibleboundaryfields}. The contributions to the energy from each bond $E_b$ as well as the energy contributions from the left and right boundary $E_L$ and $E_R$, respectively, are given for each helix state. The (total) eigenenergies $E$ of the helices are listed in the rightmost column. Remarkably, their value does not depend on the exchange integral $J$, which only contributes to $\gamma$ via $\Delta = \cos(\gamma) J$.
\label{tab:openBoundaryEnergies}
}
\begin{ruledtabular}
\begin{tabular}{ llllll }
 State & Boundary field angles $\phi \pmod{2\pi}$ & $E_b$ & $E_L$ & $E_R$ & $E$ \\
 \hline
 $\ket{\Psi_{1}^{+}}$ & $+ (N-3) \gamma$ & $\Delta S^2$ & $-\Delta S^2$ & $-\Delta S^2$ & $(N-3)\Delta S^2$ \\
& $+ (N-1) \gamma + \pi$ & $\Delta S^2$ & $-\Delta S^2$ & $\Delta S^2$ & $(N-1)\Delta S^2$ \\
 $\ket{\Psi_{1}^{-}}$ & $- (N-3) \gamma$ & $\Delta S^2$ & $-\Delta S^2$ & $-\Delta S^2$ & $(N-3)\Delta S^2$ \\
& $- (N-1) \gamma + \pi$ & $\Delta S^2$ & $-\Delta S^2$ & $\Delta S^2$ & $(N-1)\Delta S^2$ \\
 $\ket{\Psi_{2}^{+}}$ & $+ (N+1) \gamma$ & $\Delta S^2$ & $\Delta S^2$ & $\Delta S^2$ & $(N+1)\Delta S^2$ \\
& $+ (N-1) \gamma + \pi$ & $\Delta S^2$ & $\Delta S^2$ & $-\Delta S^2$ & $(N-1)\Delta S^2$ \\
$\ket{\Psi_{2}^{-}}$ & $- (N+1) \gamma$ & $\Delta S^2$ & $\Delta S^2$ & $\Delta S^2$ & $(N+1)\Delta S^2$ \\
& $- (N-1) \gamma + \pi$ & $\Delta S^2$ & $\Delta S^2$ & $-\Delta S^2$ & $(N-1)\Delta S^2$
\end{tabular}
\end{ruledtabular}
\end{table*}

Furthermore, the model shows peculiar behavior under an adiabatic twisting of the boundary spins \cite{Posske2019,Tripathi2025}.
In optical lattices, a product-state helix is created by turning off interactions and individually precessing each spin in a magnetic field gradient \cite{Jepsen2022}.
In atomic systems, this is possible because the interactions are mediated by lasers beams and can be switched off.
In solid-state systems, however, this is a priori not feasible.
Here, spin helices can be created by adiabatic time-evolution of the ground state.
In an open spin chain as before, the ground state for parallel boundary fields is aligned with these fields for ferromagnetic interactions, $J<0$.
Rotating a boundary spin slowly in a classical spin system can create a helical magnetization texture~\cite{Vedmedenko2014}.
Generically, this does not work for quantum spin systems.
Applying a magnetic fields to the boundary spins and slowly rotating one of the fields in the easy-plane does not necessarily wind-up a helix.
The reason is that the spectrum of a spin chain generically contains avoided level crossings.
As the helix winds up, each avoided crossing jeopardizes the continued winding because spin slips occur, the local spin expectation values vanish due to entanglement in the many-body state.
Nevertheless, for special values of the anisotropy, avoided crossings close and helices can be wound up \cite{Posske2019}.
This happens at anisotropies
\begin{equation}
\label{eq:sweetSpot}
    \Delta = - J \cos(\pi/k)
\end{equation}
with odd integer $k < N$ and $J<0$.
At these sweet spots, a slow rotation of the transverse boundary field winds up helices.
Depending on the chain length, the helix can be wound up several times before it unwinds again.
The adiabatically evolved ground state rises in energy and forms a helix after one full rotation of the boundary field.
This continues for several further rotations
until an unwinding occurs, initiated by a spin slip.
The shape of the adiabatic energy curve in the instantaneous spectrum is generic in the large-$N$ limit.
Changing the chain length merely rescales the curve up to neglected finite-size effects, demonstrating the existence of a universal curve after changing the energy scale.
There is, however, an even-odd distinction in the periodicity of the adiabatic energy curve during winding and unwinding of the helix.
Odd-length chains have a periodicity of $N-1$, and even-length chains a periodicity of $N/2$.
In the significantly longer period of odd-length chain, the system first unwinds to a ferromagnetically ordered yet excited state, rather than to the ground state, at half the period.
After further twisting, this state rewinds and only then unwinds back to the ground state.
None of these wound helices are product states.
Nevertheless, product eigenstates appear in the degenerate energetic eigenspaces crossed by the adiabatic energy curve.
Away from the sweet spot anisotropy of Eq.~\eqref{eq:sweetSpot}, the product-state helices remain eigenstates at appropriate boundary angles $\varphi$, but they no longer reside in a degenerate subspace.
Instead, avoided level-crossings open at the product-state energies and prevent the winding of the helix.
It remains an open question what causes the closure of these gaps and how this may be related to the existence of product eigenstates.
For quantum spin chains with special diagonal imaginary boundary fields along the $z$-direction that respect the rotational symmetry of the Hamiltonian, it is known that the Hamiltonian possesses a quantum group symmetry $U_q(\mathfrak{sl}(2))$ \cite{Pasquier1990,Kulish1991}, see Sec.~\ref{ch:TemperleyLieb}.
When the anisotropy $\Delta / J = (q+q^{-1})/2$ is given by a root of unity $q$, the representation theory of $U_q(\mathfrak{sl}(2))$ is known to be exceptional~\cite{kassel1995}.
For generic $q$, as in the undeformed case, $U_q(\mathfrak{sl}(2))$ has irreducible representations of every positive integer dimension~\cite{kassel1995}.
When $q\neq\pm1$ is a root of unity, every finite-dimensional irreducible representation has dimension at most $e$, where $e$ is the smallest positive integer such that $q^e=\pm1$~\cite{kassel1995}.
The spin chain with general boundary fields has evaded such an algebraic interpretation so far.

Last, we highlight that quantum spin helices exhibit a resilience towards external noise \cite{Kuehn2023} which is unexpected for states that are topologically trivial from a quantum perspective~\cite{Chen2013,Wen2013}.
In classical field theories of magnetism, spin helices and skyrmions are sharply defined topological excitations \cite{AltlandSimons2010}.
However, superpositions of spin states jeopardize the topological protection mechanism of classical magnetism as the local magnetization vectors can vanish triggering an unwinding of the supposedly topological states \cite{Posske2019}.
Quantum states' topological protection stems from nontrivial entanglement structures \cite{Chen2013,Wen2013} as observed in topological insulators and superconductors that can be described by effective single-particle theories with well-defined topological invariants such as Chern numbers, Berry phases or Pfaffians, as well as distinguished strongly correlated systems like Kitaev's honeycomb model~\cite{Kitaev2006} or the Affleck–Kennedy–Lieb–Tasaki (AKLT) chain~\cite{Affleck1987}.
Nevertheless, numerical studies of spin helices under external noise have demonstrated that phantom helices, when the periodic closure condition is fulfilled \cite{Popkov2021}, are the most stable states, even exceeding the ferromagnetic ground state \cite{Kuehn2023}.
Even other types of helices, e.g., ones that maximize spin current, trump the ground state for sufficiently large chains \cite{Kuehn2023}.
The cause is a dynamical protection of the helical sectors in the Hilbert space: Inter-sector transitions are suppressed and only have an effect at longer time scales as can be deduced perturbatively \cite{Kuehn2023}.
This is reminiscent of weak ergodicity
breaking~\cite{Moudgalya2022}, and hints at a not-yet-understood protection
mechanism beyond the established topological paradigms.

\subsection{Spin helices in frustrated spin ladders}
\label{sec:Batista}

An example of a spin chain where the excess degeneracy can be exactly computed is the Batista model \cite{Batista2009}.
It is a fine-tuned quantum spin-$1/2$ XXZ Heisenberg chain with nearest and next-nearest neighbor interactions creating a frustrated lattice \cite{Batista2009}.
The product eigenstates appear as ground states and the large ground space degeneracy can be explained by an anyon condensate ansatz \cite{Batista2012}.
The product eigenstates take the same form as the phantom helices in Appendix~\ref{sec:phantom}, see Eqs.~\eqref{eq:phantomhelix} and~\eqref{eq:Blochstate}.
The Batista chain is a particular fine-tuned model but product eigenstates with large degenerate associated eigenspaces are a more general phenomenon, yet still requiring fine-tuning.
Since large degeneracy is common for all systems with spin coherent eigenstates, this raises the question whether the connection to anyons is a generic feature of the degenerate eigenspaces at the product-state energy.
This cannot be answered immediately since Batista and Somma's approach relies on one-dimensional methods that do not obviously translate to higher dimensions \cite{Batista2012}.
Nevertheless, we review their ansatz in this section.
We also note that spin ladders like the Batista chain can be realized as a limiting case of polar molecules in frustrated triangular ladders \cite{Mishra2015}.
This makes it another example where product eigenstates can be studied in experiment.

\begin{figure}
    \centering
    \includegraphics[width=1\linewidth]{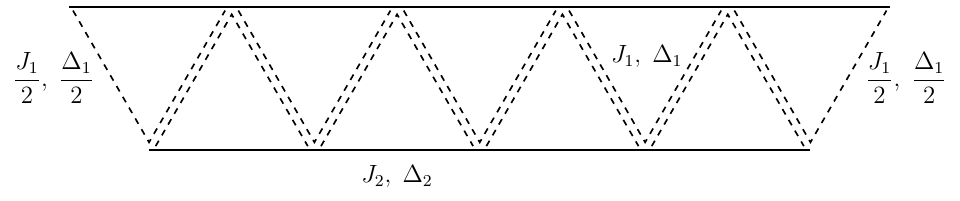}
    \caption{Batista chain. An XXZ spin chain with nearest ($\Delta_1,J_1$) and next-nearest neighbor interactions ($\Delta_2,J_2$). The Batista chain is built from elementary triangles. The solid lines represent XXZ interactions with exchange integrals $J_2$ and $\Delta_2$, dashed lines correspond to $J_1 / 2$ and $\Delta_1 /2$. The double dashed lines in the bulk add up to $J_1$ and $\Delta_1$ while the boundaries remain at halved values. At Batista's sweet spot, $J_1 = - 4 J_2 \cos(\gamma)$, $\Delta_1 = \cos(\gamma) J_1$ and $\Delta_2 = \cos(2 \gamma) J_2$ for some anisotropy angle $\gamma$, the Hamiltonians of the elementary triangles become projectors. \label{fig:BatistaChain}}   
\end{figure}

The Batista Hamiltonian can be written as a sum of projectors.
Each of the projectors corresponds to one of the elementary triangles in Batista's chain, see Fig.~\ref{fig:BatistaChain}.
The projectors are
\begin{equation}
\label{eq:BatistaProjector}
    \Pi_j = \ket{\xi_j^\uparrow} \bra{\xi_j^\uparrow} + \ket{\xi_j^\downarrow} \bra{\xi_j^\downarrow},
\end{equation}
with the orthonormal states
\begin{align}
\begin{split}
    \ket{\xi_j^\uparrow} &= \frac{1}{\hbar^2 \mathcal{N}} \big( 2 \cos{\gamma} S^+_{j-1} S^+_{j+1} - S^+_{j-1} S^+_{j} \\
    &\hspace{3.825cm}- S^+_{j} S^+_{j+1} \big) \ket{\downarrow\downarrow\downarrow}_j,
\end{split}
    \\
    \ket{\xi_j^\downarrow} &= \frac{1}{\hbar \mathcal{N}} \left( 2 \cos{\gamma} S^+_{j} - S^+_{j-1} - S^+_{j+1} \right) \ket{\downarrow\downarrow\downarrow}_j,
\end{align}
with $\ket{\downarrow\downarrow\downarrow}_j$ the state of all spins down in the Hilbert space of three consecutive spins and the normalization $\mathcal{N} = \sqrt{4 + 2 \cos(2\gamma)}$.
The projector acts on the Hilbert space of the entire chain by acting as unity on all other spins.
In fact, every projector is just a sum of XXZ spin-spin Heisenberg interaction terms.
With the projectors, the Batista Hamiltonian can be expressed as
\begin{equation}
    H = \hbar^2 \left( J_2 + \frac{J_1^2}{8 J_2}\right) \sum_{j=2}^{N-1} \Pi_j
\end{equation}
with $J_2 > 0$.
The connection to the XXZ Heisenberg model is apparent from the explicit form
\begin{align}
\label{eq:BatistaHamiltonianOpenBC}
    \begin{split}
        H
        =
        \sum_{j=2}^{N-1}
        \bigg[
        &\frac{J_1}{2}
        \left(
        S^-_j S^+_{j+1} + S^+_j S^-_{j+1} + S^-_j S^+_{j-1} + S^+_j S^-_{j-1}
        \right)
        \\
        &+
        \frac{\Delta_1}{2}
        \left(
        S^z_j S^z_{j+1} + S^z_j S^z_{j-1} - \frac{\hbar^2}{2}
        \right)
        \\
        &+ J_2
        \left(
        S^-_{j-1} S^+_{j+1} + S^+_{j-1} S^-_{j+1}
        \right)
        \\
        &+
        \Delta_2
        \left(
        S^z_{j-1} S^z_{j+1} - \frac{\hbar^2}{4}
        \right)
        \bigg],
    \end{split}
\end{align}
where the parameters are at Batista's sweet spot $|J_1| = - 4 J_2 \cos(\gamma)$, $\Delta_1 = \cos(\gamma) J_1$ and $\Delta_2 = \cos(2 \gamma) J_2$.
Note that this Hamiltonian features unusual boundary conditions:
The nearest-neighbor interaction at the boundaries is only half of the nearest-neighbor interaction in the bulk.
Such an Hamiltonian could be realized in dipolar gases~\cite{Dasgupta2026}.
The Hamiltonian is not integrable in general.
For periodic boundary conditions, it is only integrable in the limit of nearest-neighbor interactions, i.e., $J_2 = \Delta_2 = 0$, and the Ising limit, i.e., $J_1 = J_2 = 0$ \cite{Shiraishi2025}.
For other parameters, there are no $k$-local conserved quantities with $4\leq k \leq N /2$~\cite{Shiraishi2025} in contrast to the nearest-neighbor spin chains and other integrable models~\cite{Luescher1976}.
Note that Batista's ansatz allows one not only to write his spin ladder in terms of projectors but also more complex geometries made from triangular motifs.
Changlani et al.~\cite{Changlani2018} have considered the special case of $J_1 = 2 J_2$ and $\gamma = 2\pi / 3$.
In that case, the projectors $\Pi_j$ are up to a factor Heisenberg Hamiltonians for a three-spin chain with uniform exchange interactions.
We discuss examples like this in Sec.~\ref{sec:frustration}.

Batista's sweet spot is commensurate with the Kirchhoff rules:
The circuit rule is generically fulfilled around the elementary triangles for the two anisotropy angles $\gamma_1 = \gamma$ and $\gamma_2=2\gamma$.
With that choice of anisotropy angles a helix solution fulfills the vertex rule for arbitrary $J_1$ and $J_2$ in the bulk.
Only the boundary condition gives a constraint.
At the very first and last vertex the vertex rule in Eq.~\eqref{eq:summaryVertexRule1} is fulfilled exactly if $ |J_1| = - 4 J_2 \cos(\gamma)$ recovering Batista's result.
There are two helix solutions of opposite helicity spanning a subspace of degeneracy $2N$.

Batista and Somma found that the excess degeneracy (beyond the product state helices) in their spin ladder at the ground state energy can be explained via an anyonic Jordan--Wigner transform \cite{Jordan1928,Lieb1961}.
Following their original work \cite{Batista2012}, we introduce the anyonic Jordan--Wigner transformation
\begin{equation}
    a^\dagger_j = e^{\mathrm{i} \phi \frac{1}{\hbar} \sum_{l=1}^{j-1} \left( S^z_l - \frac{\hbar}{2} \right)} S^+_j.
\end{equation}
With spin-$1/2$ raising and lowering operators $S^\pm$, see Eq.~\eqref{eq:sphericalSpin}.
The usual Jordan--Wigner transform is recovered by setting $\phi=\pi$.
The generalized Jordan--Wigner transform obeys anyonic commutation relations
\begin{align}
    a^\dagger_j a^\dagger_l &= e^{-\mathrm{i} \phi} a^\dagger_l a^\dagger_j \quad \mathrm{for} \quad j< l,
    \\
    \left(a^\dagger_j \right)^2 &= 0,
    \\
    a^\dagger_j a^\dagger_l &= e^{\mathrm{i} \phi} a^\dagger_l a^\dagger_j \quad \mathrm{for} \quad l<j.
\end{align}
Batista and Somma propose that the ground space is spanned by condensates of anyons in $k$-space at two momenta, $\gamma$ and $-\gamma$.
To comprehend this construction, we need to introduce the Fourier transform of anyonic operators.
It reads
\begin{equation}
    \Bar{a}_k^\dagger = \frac{1}{\sqrt{N}} \sum_{j=1}^N e^{\mathrm{i} k j} a_j^\dagger.
\end{equation}
There is a generalized exclusion principle for the Fourier transformed anyons if the phase $\phi$ is a rational multiple of $2\pi$, i.e., $\left(\Bar{a}_k^\dagger\right)^q = 0$ for $\phi = 2\pi \frac{p}{q}$ and $p, q \in \mathbf{Z}$ coprime \cite{Batista2012}.
This exclusion principle constrains the occupancy of the Fourier modes and hence the degeneracy of the anyonic condensates in the ground space, and it does so in a way that is not continuous in the anyonic phase $\phi$.
However, the exclusion principle is merely a consequence of $\Bar{a}_k^\dagger$ not being norm-preserving.
Normalizing for irrational multiples of $2\pi$ and subsequent continuous extension lifts the vanishing of the powers.
This is crucial for Batista's and Somma's computation of the degeneracy of the chain's ground space.
They deform the system's parameters and the anyonic phase $\phi$ to a value where the degeneracy is known and obtain a lower bound for general $\phi$ by analytic continuation.
Without the normalization of the power, the exclusion principle would jeopardize this approach.
To demonstrate this, let us spell out the power explicitly.
\begin{align}
    \begin{split}
    \label{eq:anyonPower}
        \left(\Bar{a}_k^\dagger\right)^n
        &=
        \frac{1}{\sqrt{N^n}} \sum_{j_1, \dots, j_n} e^{\mathrm{i} k \sum_{l=1}^n j_l} a_{j_1}^\dagger \cdots a_{j_n}^\dagger
        \\
        &=
        \frac{\left[ n \right]_{q}!}{\sqrt{N^n}} \sum_{j_1 < \dots < j_n} e^{\mathrm{i} k \sum_{l=1}^n j_l} a_{j_1}^\dagger \cdots a_{j_n}^\dagger,
    \end{split}
\end{align}
where the polynomical $\left[ n \right]_q!$ is the $q$-deformed factorial
\begin{equation}
    \label{eq:MahonianPolynomial2}
    \left[ n \right]_q! = \prod_{k=1}^n \left(1 + q + \dots + q^{k-1}\right) = \prod_{k=1}^n \frac{1 - q^{k}}{1 - q}
\end{equation}
for $q=e^{\mathrm{i} \phi}$.
The polynomial results from the reordering of the anyon creation operators such that the site indices are in ascending order.
The generalized exclusion principle follows from determining the roots.
The roots of this polynomial are precisely the $k^\mathrm{th}$ roots of unity different from 1 up to $k=n$, i.e., $q=\exp(2\pi \mathrm{i} \kappa / k)$ with $1\leq k \leq n$ and $1\leq \kappa < k$.
Now, we see that the zero in Eq.~\ref{eq:anyonPower} can be lifted and thus the generalized exclusion principle is avoided.
Note that this computation is implicit in the original Ref.~\cite{Batista2012}.
Set
\begin{equation}
\label{eq:dividedAnyon}
    \left(\Bar{a}_k^\dagger\right)^{(n)} \equiv \frac{\left(\Bar{a}_k^\dagger\right)^n}{[n]_{e^{\mathrm{i} \phi}}!}.
\end{equation}
Remarkably, this is analogous to Lusztig's divided powers that provide a hidden symmetry of the periodic XXZ quantum spin chain \cite{Lusztig1988,Pasquier1990,Deguchi2001}.
We expand on the importance of divided powers in Ch.~\ref{ch:TemperleyLieb}.

The ground space of the Batista model is spanned by the anyonic condensate states
\begin{equation}
\label{eq:anyonCondensate}
    \ket{\psi_{nm} (\gamma)} = \lim_{\phi \to -4\gamma} c_\phi \left( \Bar{a}_\gamma^\dagger \right)^{(n)} \left( \Bar{a}_{-\gamma}^\dagger \right)^{(m)} \ket{\Bar{\Omega}},
\end{equation}
with $0\leq n, m \leq N /2$ and the normalization constant $c_\phi$.
This state is a condensate of anyonic excitations.
Batista and Somma~\cite{Batista2012} found that in the limit $\phi \to -4\gamma$ every projector, Eq.~\eqref{eq:BatistaProjector}, annihilates this state.
As such these states are ground states of the Batista Hamiltonian that is a sum of these projectors.
The same holds for the fully polarized states.
Similar to the phantom helices in Eq.~\eqref{eq:phantomhelix}, the states can be combined to form product eigenstates by taking only the states with $n=0$ or $m=0$.

The degeneracy is determined in the following way \cite{Batista2012}.
At $\gamma=\pi/2$, the Batista chain decouples into two isolated chains because $J_1=\Delta_1=0$ in this case.
The remaining chains are unitarily equivalent to XXX Heisenberg models.
In this case $\Delta_2 = - J_2$.
The chains are bipartite so we can use the chiral symmetry in Sec.~\ref{sec:Inversion} to relate the Hamiltonian to an XXX model.
The ground space degeneracy in this case is a known result \cite{Tasaki2020,Batista2012}.
For even $N$, it is $(N/2 + 1)^2$.
For odd $N$, it is $(N + 1)(N+3)/4$.
For even $N$, the anyon condensates with $0\leq n,m\leq N/2$ are linearly independent and span this subspace.
Batista and Somma \cite{Batista2012} argue that this holds for general $\gamma$ since all eigenstates are analytic functions in $\gamma$ that do not vanish at any value of $\gamma$ as guaranteed by the normalization in Eq.~\eqref{eq:anyonCondensate}.
Due to the analycity, the eigenvectors are linearly independent except for a discrete set of isolated values of $\gamma$.
It is due to a theorem by Kato and Rellich~\cite{Kato1966,Rellich1942} that this extends to all values of $\gamma$.
Numerical evidence suggests that the lower bounds exhaust the ground space degeneracy of the Batista chain~\cite{Batista2012}.

This analysis illustrates that not only are product eigenstates interesting phenomena to study on their own  but they coincide with even even richer physical phenomena.

\subsection{Domain walls in easy-axis ferromagnets}
\label{ch:DomainWalls}

Thus far, we have considered only finite spin systems.
In such systems, boundary conditions play a crucial role in constraining which product eigenstates exist.
For open boundaries, the vertex rule imposes stringent constraints on the spins at the boundaries: reduced vertex degree restricts the number of permissible orientations.
In the spin chain there are no Kirchhoff orientations in absence of stabilizing boundary fields.
For two-dimensional systems, the permissible Kirchhoff orientations are determined by the boundary, see Sec.~\ref{ch:square}.
In contrast, periodic boundary conditions modify the topological properties of the spin lattice, introducing new global circuits into the underlying graph structure. 
The intuition is that any circuit in an (oriented) graph can be decomposed into elementary ones, so the elementary circuits generate all circuits, and we only need to check the circuit rules for them in the spirit of Stokes' theorem.

\begin{figure}
    \centering
    \includegraphics[width=\linewidth]{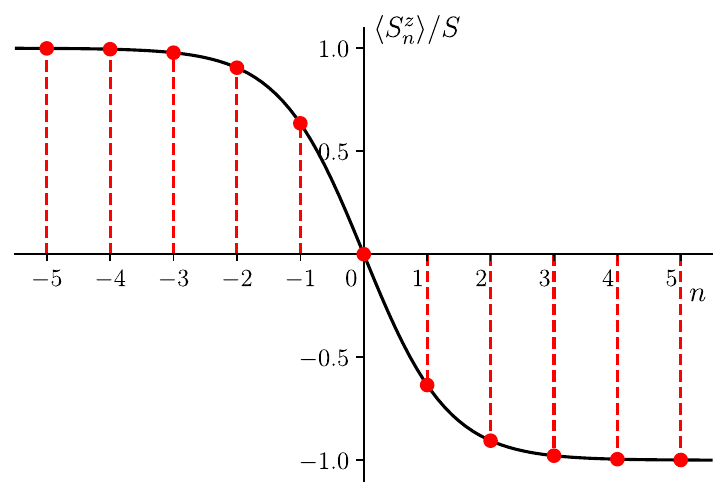}
    \caption{Easy-axis magnetization of a domain wall centered at $0$ with $\eta= 3 / 4$. The domain wall is depicted as a lattice sampling a continuous envelope function. The domain wall interpolates between the two different ground states of an easy-axis ferromagnet.}
    \label{fig:DomainWall}
\end{figure}

However, by considering the limit of infinite graphs, we can circumvent the topological constraints on finite graphs.
This is particularly useful for analyzing easy-axis ferromagnets, in which such product eigenstates form soliton excitations above the ground state that are domain walls interpolating between the two polarized ground states.
As we have seen in Sec.~\ref{sec:derivation}, there are no nontrivial product eigenstates in finite easy-axis Heisenberg quantum magnets.
As an example of an easy-axis quantum spin system that supports product eigenstates, let us have a look at the homogeneous, infinite one-dimensional chain
\begin{equation}
\label{eq:infiniteEA}
    H = \sum_{n=-\infty}^\infty \left[ J \left( S^x_n S^x_{n+1} + S^y_n S^y_{n+1} \right) + \Delta \left( S^z_n S^z_{n+1} - S^2\right)  \right],
\end{equation}
where we have subtracted the product state energy.
For the easy-axis ferromagnetic chain, i.e., $\Delta< -\abs{J}$, the ground states are product states, namely $\ket{\Omega}$ and $\ket{\Bar{\Omega}}$.
Domain walls are the only other product eigenstate solutions to this Hamiltonian.
This result was first obtained in Ref.~\cite{Pokrovskii1975}.
We saw in Sec.~\ref{sec:derivation} that the easy-axis ferromagnet has product eigenstates that rotate in a fixed but arbitrary plane including the anisotropy axis.
The plane is fixed by an arbitrary global azimuthal angle $\Phi$.
The rotation in this plane is given by a polar angle $\vartheta_n$ labeled by integers $n\in\mathbf{Z}$ for each site.
The vertex rule, Eq.~\eqref{eq:summaryVertexRule3}, leads to two permissible orientations: one following the chain in one direction, the other in the opposed direction, i.e., $\tau_{n+1, n} = +1$ or $\tau_{n+1, n} = -1$ for all $n\in\mathbf{Z}$.
Let us abbreviate that sign as $\tau$.
The polar angle is determined by
\begin{equation}
    \frac{\tan\left(\frac{\vartheta_{n+1}}{2}\right)}{\tan\left(\frac{\vartheta_{n}}{2}\right)} = e^{\tau\eta}
    \iff
    z_{n+1} - z_{n} = \tau \eta,
\end{equation}
with
\begin{equation}
    z_n = \log\left(\tan\left( \frac{\vartheta_n}{2}\right)\right)
\end{equation}
as introduced in Eq.~\eqref{eq:zCoordinates}.
Note that this is a bijection and hence unambiguous because of the domain of $\vartheta_n$ taking values between $0$ and $\pi$.
With this parametrization, the solution to the product eigenstate equations is
\begin{equation}
    z_n = z_0 + \tau n \eta
    \iff
    \vartheta_n = 2 \arctan\left( e^{\tau n \eta} \tan\left(\frac{\theta_0}{2}\right)\right).
\end{equation}
$\varphi_n = \Phi$ is constant over the entire chain and $\vartheta_0$ (or equivalently $z_0$) can be chosen arbitrarily.
The limits give rise to the domain wall interpretation:
\begin{equation}
    \lim_{n\to + \tau\infty} \vartheta_n = \pi
    \quad
    \mathrm{and}
    \quad
    \lim_{n\to - \tau\infty} \vartheta_n = 0.
\end{equation}
The product eigenstate is interpolating between the two different ground states of the easy-axis ferromagnet, one with all spins down and one with all spins up.
Since the domain wall has only a finite width, the energy per spin of the domain wall solution converges to the ground state energy at large $N$,
\begin{equation}
    \frac{E}{N} = \mathcal{O}\left(\frac{1}{N}\right).
\end{equation}
The domain wall's energy contribution is finite and can be exactly evaluated from Eq.~\eqref{eq:EnergyMagnetic} as it is a telescoping sum via the indentity
\begin{align}
\begin{split}
\label{eq:auxDWidentity}
    &\frac{1+ \sinh(z_n) \sinh(z_n + \tau\eta) \cosh(\eta)}{\cosh(z_0 + \tau n \eta) \cosh(z_n + \tau \eta)} - \cosh(\eta)
    \\
    &= - \tau \sinh(\eta) \left( \tanh(z_n + \tau \eta) - \tanh(z_n) \right).
\end{split}
\end{align}
The domain wall carries an excitation energy of
\begin{equation}
\label{eq:domainwallenergy}
    E_\mathrm{DW} =
    -2 J S^2 \sinh(\eta) = 2 S^2  \sqrt{\Delta^2 - J^2}.
\end{equation}
This result for the energy of the domain wall was first made explicit in Ref.~\cite{Gochev1983}.
Remarkably, the position of the domain wall is given by a continuous parameter $z_0$, which is a reparameterization of $\vartheta_0$, and not a discrete parameter as one might expect for a lattice.
The domain wall's excitation energy is independent of position, no matter the width of the domain wall $1 / \eta$.
This is common for domain walls in continuum theories \cite{Kosevich1990}, as long as the Hamiltonian is translationally invariant.
Yet, the discrete lattice (see Fig.~\ref{fig:DomainWall}) only requires the energy of the domain wall to be periodic with the lattice constant rather than strictly constant.
This can introduce an effective pinning potential with a preferred position of the domain wall within a unit cell \cite{Kimoleg2013}.
Surprisingly, this is not the case here.
As a consequence, we may observe interesting domain wall dynamics in this quantum model.

The domain wall's spin expectation values are
\begin{equation}
    \langle \mathbf{S}_n \rangle =
    \begin{pmatrix}
        \langle S_n^x \rangle \\
        \langle S_n^y \rangle \\
        \langle S_n^z \rangle
    \end{pmatrix}
    =
    S
    \begin{pmatrix}
        \sech(z_0 + \tau n\eta) \cos(\Phi) \\
        \sech(z_0 + \tau n\eta) \sin(\Phi) \\
        - \tanh(z_0 + \tau n\eta)
    \end{pmatrix}
\end{equation}
for $\tau = \pm 1$ and $\sech(x) = 1 / \cosh(x)$.
The domain wall carries a finite magnetization in the hard plane.

The domain wall solutions remain eigenstates for finite chains with appropriate boundary conditions~\cite{Alcaraz1995}.
These can be dissipative boundaries \cite{Popkov2017-1} or fine-tuned boundary fields along the anisotropy axis \cite{Alcaraz1995,Popkov2023}.
In the latter case, the boundary fields are $B_\pm^z = \pm S J \sinh(\eta)$, where the $\pm$ stands for the left ($-$) and right ($+$) boundary fields as first considered in Ref.~\cite{Alcaraz1987}.
The signs can be inverted.
This selects one of the two domain wall solutions.
In the former case, the solution interpolates between the ground states $\ket{\Bar{\Omega}}$ on the left and $\ket{\Omega}$ on the right.
For spin-$1/2$, these boundary fields are the fields generated by the Temperley--Lieb representations \cite{Pasquier1990,Alcaraz1995,Korff2007}, Eq.~\eqref{eq:TL-Chain} in the upcoming Sec.~\ref{ch:TemperleyLieb}.
In fact, the Temperley--Lieb representation becomes hermitian and the generators are represented by projectors, see Eq.~\eqref{eq:TL_matrix}.
The domain wall solutions lie in the kernel of all these projectors.
Hence, the boundary fields' Zeeman contributions to the energy of the domain wall restore its degeneracy with the ferromagnetic ground state.
For spin-$1/2$, domain walls are the easy-axis analog to phantom helices and can be treated in the same Bethe ansatz framework \cite{Popkov2023}.
In fact, domain walls can be considered to be the limit of an XYZ helix by taking the limit $J^x \to J^z$ leaving the generalized easy-plane regime, see Fig.~\ref{fig:XYZ}.
As can be deduced from the product eigenstate equations for magnetic fields, Eq.~\eqref{eq:EAmagneticCond}, the domain walls are eigenstates for arbitrary spin quantum numbers and are degenerate with the fully polarized states.
Note that both Hamiltonians, for infinite chain in Eq.~\ref{eq:infiniteEA} and the finite chain with fine-tuned antiparallel boundary fields, induce the same dynamics on local observables in the thermodynamic limit~\cite{Matsui1996,Koma1998}.
In fact, it can be shown that, in the sense of local stability~\cite{Bratteli1978}, the fully polarized states and the domain-wall states are the only pure ground states in that limit and exhibit a nonzero spectral gap above them~\cite{Gottstein1995,Matsui1996,Koma1997,Koma1998,Koma2001}.
Despite the boundary fields that break the discrete translation symmetry of the spin chain, the domain wall solutions retain their effective continuous translation symmetry.
An example of a finite spin chain without boundary fields that possesses domain wall solutions is the frustrated spin ladder of Sec.~\ref{sec:Batista}.

To conclude, let us note that these quantum domain walls have attracted attention as a realization of domain wall qubits \cite{Qu2025}.
The rotation symmetry in the hard plane spans a degenerate subspace localized around the center of the domain wall.
The size of the degenerate subspace depends on the domain wall's width and, as such, on the anisotropy which is a tunable parameter in optical lattices of cold atoms \cite{Jepsen2022}.
The smaller the width, i.e., the larger the anisotropy, the smaller is the degeneracy.
Quantum gate operations may be realized by manipulating the dynamics of the domain walls \cite{Qu2025}.

\section{Temperley--Lieb algebras: an algebraic access to product eigenstates}
\label{ch:TemperleyLieb}

Independent of Ref.~\cite{Gerken2025}, Ref.~\cite{Zhang2025} has constructed  product eigenstates by joining graphs from easily understandable building blocks featuring quantum spin helices as eigenstates.
This building block method is constrained precisely by the Kirchhoff rules.
The simplest building blocks are dimer operators.
We further develop this approach using the language of Temperley--Lieb algebras and show that, for spin-$1/2$, product eigenstates are precisely those states that are simultaneously annihilated by all Temperley--Lieb generators.
Such an observation has been made in spin chains by Ref.~\cite{Wang2024} and exploited to construct further non-integrable spin chains with spin-helix eigenstates.
Furthermore, we elaborate on an exponential lower bound for the $\varepsilon$-space degeneracy encountered for the periodic chain in Sec.~\ref{sec:periodicChain}~\cite{Deguchi2002,Hu2025}.

It is known that spin chain Hamiltonians can be expressed in terms of generators of Temperley--Lieb algebras \cite{TemperleyLieb1971,Pasquier1990}.
Temperley--Lieb algebras originate from statistical mechanics \cite{TemperleyLieb1971} and are linked to knot theory \cite{Jones1985}, hence they are also known as Temperley--Lieb--Jones algebras.
This is a lesser known connection of knot polynomials to physics than its appearance as descriptions of Wilson loops in Chern--Simons topological field theories \cite{Witten1989}.
The periodic Temperley--Lieb algebra $\operatorname{TL}_N$ has $N$ generators $e_i$ with $i=1,\dots N$ and $e_{N+1}=e_1$.
They obey the relations
\begin{align}
    e_i^2 &= (-q - q^{-1}) e_i, \\
    e_i e_{i\pm1} e_i &= e_i, \\
    e_i e_j &= e_j e_i \quad \mathrm{for} \operatorname{dist}(i, j)>1.
\end{align}
with $q\in\mathbf{C}\setminus\{0\}$ fixed.
The function $\operatorname{dist}(-, -)$ in the last row is the distance on a circle, i.e., $\operatorname{dist}(1, N)=1$.
Two common representations of Temperley--Lieb generators in terms of spin-$1/2$ operators are
\begin{align}
\begin{split}
\label{eq:TL-Chain}
    e^\pm_i = \frac{2}{\hbar^2} \bigg(&S^x_i S_{i+1}^x + S^y_i S_{i+1}^y + \frac{q + q^{-1}}{2} \left(S^z_i S_{i+1}^z - \frac{\hbar^2}{4}\right) \\
    &\pm \frac{\hbar}{2} \frac{q-q^{-1}}{2} \left(S^z_{i+1} - S^z_i\right)\bigg)
\end{split}
\end{align}
or in explicit matrix representation
\begin{equation}
\label{eq:TL_matrix}
    e^\pm_i =
    \begin{pmatrix}
    0 & 0 & 0 & 0 \\
    0 & -q^{\pm 1} & 1 & 0 \\
    0 & 1 & -q^{\mp 1} & 0 \\
    0 & 0 & 0 & 0
    \end{pmatrix},
\end{equation}
where we used the usual Kronecker product with the tensor product in the order $(\mathbf{C}^2)_i \otimes (\mathbf{C}^2)_{i+1}$.
We choose a $q$ on the unit circle which leads to the identifications $q=e^{i\gamma}$, and $\Delta = J (q + q^{-1}) / 2$.
Note that we can also find representations for higher spin but these cease to be quadratic in the spin operators \cite{Batchelor1990}.
The sum of generators is up to a factor and a shift in energy equal to the $XXZ$ Heisenberg Hamiltonian.
\begin{equation}
\label{eq:TL_ham}
    H_{XXZ} = \sum_{i=1}^N e_i^+ = \sum_{i=1}^N e_i^-.
\end{equation}
The generators $e^\pm_i$ are ``oriented" as can be seen from the term proportional to $q-q^{-1}$.
The sum is a telescoping sum (i.e., the latter terms cancel pairwise) as long as the orientation is chosen such at every vertex there is an ``ingoing" and an ``outgoing" generator.
This already foreshadows a generalization to Euler graphs.
Introducing these seemingly superfluous imaginary magnetic fields in every interaction term comes with an advantage.
The kernel of these operators is at the energy of the product eigenstates.
Unlike the normal interaction term with a kernel of dimension $2$ that is spanned by $\ket{\uparrow\uparrow}$ and $\ket{\downarrow\downarrow}$, the Temperly--Lieb operator has a nullspace of dimension three with the additional basis vector $\ket{\uparrow\downarrow} + q^{\pm 1} \ket{\downarrow\uparrow}$ \cite{Pasquier1990}.

A generalization to higher dimensional models is as follows. Given a graph $(V, E)$ with orientation $\sigma: E \rightarrow \{1, -1\}, \{i, j\} \mapsto \sigma_{ij} = - \sigma_{ji}$, the extended Temperley--Lieb operators are defined as
\begin{align}
\begin{split}
    e^\sigma_{ij} = \frac{2}{\hbar^2} \bigg(&S^x_i S_{j}^x + S^y_i S_{j}^y + \frac{q + q^{-1}}{2} \left(S^z_i S_{j}^z - \frac{\hbar^2}{4}\right) \\
    &+ \sigma_{ij} \frac{\hbar}{2} \frac{q-q^{-1}}{2} \left(S^z_{j} - S^z_i\right)\bigg)
\end{split}
\end{align}
and in matrix representation on $(\mathbf{C})_i \otimes (\mathbf{C})_j$
\begin{equation}
    e^\sigma_{ij} =
    \begin{pmatrix}
    0 & 0 & 0 & 0 \\
    0 & -q^{\sigma_{ij}} & 1 & 0 \\
    0 & 1 & -q^{- \sigma_{ij}} & 0 \\
    0 & 0 & 0 & 0
    \end{pmatrix}.
\end{equation}
The extended Temperley--Lieb generators do not obey the usual ``one-dimensional" Temperley--Lieb relations but rather
\begin{align}
    \left(e^\sigma_{ij}\right)^2 &= (-q - q^{-1}) e^\sigma_{ij}, \\
    e^\sigma_{ij} e^\sigma_{jk} e^\sigma_{ij} &= e^\sigma_{ij} q^{(\sigma_{ij}+\sigma_{jk}) \sigma^z_k}, \\
    e^\sigma_{ij} e^\sigma_{kl} &= e^\sigma_{kl} e^\sigma_{ij} \quad \mathrm{for} \operatorname{dist}(\{i, j\}, \{k, l\})>0,
\end{align}
with $\sigma^z_k$ the Pauli-$z$ matrix acting on $(\mathbf{C})_k$.
The distance function in the last relation is the minimal number of edges in the graph that separates the vertices of the two edges along any path connecting them.
For edges in disconnected components of the graph take $\infty$ as the distance.
For an Euler orientation, the linear terms in the expression for the generators vanish in a sum over all edges resulting in the usual $XXZ$ Heisenberg Hamiltonian merely shifted in and scaled in energy
\begin{equation}
    H_{XXZ} = \sum_{\{i, j\}\in E} e^\sigma_{ij}.
\end{equation}
Next, we show that product eigenstates can be constructed from an emergent $SU(2)$ symmetric model via the generalized Temperley--Lieb generators.
For every Euler orientation, there is one representation of the same Hamiltonian in terms of the Temperley--Lieb generators.
The nullspace of every generator as a linear map on $(\mathbf{C})_i \otimes (\mathbf{C})_j$ is three-dimensional rather than two-dimensional like the product eigenspace of a single Heisenberg interaction term.
The projector onto that nullspace is
\begin{equation}
    P^\sigma_{ij} =
    \frac{1}{\hbar^2} \left( \frac{1}{2} \left( q^{\sigma_{ij}} S^+_i S_{j}^- + q^{-\sigma_{ij}} S^-_i S_{j}^+ \right) + S^z_i S_{j}^z + \frac{3}{4} \hbar^2 \right).
\end{equation}
Let us look for all states that are simultaneously in the kernel of the operators $e^\sigma_{ij}$ for a fixed Euler orientation $\sigma$.
This is equivalent to all states being in the images of $P^\sigma_{ij}$ or in the kernels of $1 - P^\sigma_{ij}$.
The latter is equivalent to the state being in the kernel of
\begin{equation}
    H_{P} = \sum_{\{i, j\}\in E} \left(1 - P^\sigma_{ij}\right).
\end{equation}
This follows from the positive-semidefiniteness of projectors.
This auxiliary Hamiltonian has the interpretation of having both Heisenberg and Dzyaloshinskii–Moriya (DMI) interactions.
For $q = e^{\mathrm{i}\gamma}$ on the unit circle, the spin basis can be locally rotated to eliminate the DMI terms if and only if the graph orientation, for any closed path $\Gamma \subset E$, obeys
\begin{equation}
    \sum_{{ij} \in \Gamma} \sigma_{ij} \gamma \equiv 0 \pmod{2\pi}.
\end{equation}
Which is just the second Kirchhoff rule from Sec.~\ref{ch:overview}.
Then the transformed Hamiltonian reads
\begin{equation}
    H_{XXX} = U^\dagger H_{P} U = \frac{1}{\hbar^2} \sum_{\{i, j\}\in E} \left(  \frac{\hbar^2}{4} - \mathbf{S}_i \mathbf{S}_j \right).
\end{equation}
Here, $\mathbf{S}_i = \left( S^x_i, S^y_i, S^z_i \right)^T$ the vector of spin operators acting on the local Hilbert space $(\mathbf{C})_i$.
The solutions are the well-known ferromagnetic ground states of the spin-$1/2$ XXX Heisenberg model with a degeneracy of $\abs{V} + 1$.
These are all the ground states as can be shown by applying the Perron--Frobenius theorem in every magnetization sector \cite{Tasaki2020}.
The transformation back to the original spin basis shows that these states are just the product eigenstates derived in Sec.~\ref{ch:higherspin}.

The Temperley--Lieb representation of the spin chain Hamiltonian is deeply intertwined with the ``hidden" $U_q\left( \mathfrak{sl}(2)\right)$ symmetry of the spin chain with non-hermitian boundaries~\cite{Korff2007}.
This algebra is a $q$-analog of the $\mathfrak{sl}(2)$ Lie algebra and is constructed from a deformation of the universal enveloping algebra $U(\mathfrak{sl}(2))$ ~\cite{kassel1995}.
The detour over the enveloping algebra is necessary as semisimple Lieb algebras are too rigid to be deformed \cite{NijenhuisRichardson1967}.
The $q$-analog relations for the $U_q\left( \mathfrak{sl}(2)\right)$ generators $S^+_q$, $S^-_q$, $S^z_q$ and $\left(S^z_q\right)^{-1}$ are
\begin{align}
    S^z_q \left(S^z_q\right)^{-1} &= \left(S^z_q\right)^{-1} S^z_q = 1,
    \\
    S^z_q S^+_q \left(S^z_q\right)^{-1} &= q^2 S^+_q,
    \\
    S^z_q S^-_q \left(S^z_q\right)^{-1} &= q^{-2} S^-_q,
    \\
    S^+_q S^-_q - S^-_q S^+_q
    &=
    \frac{S^z_q - \left(S^z_q\right)^{-1}}{q - q^{-1}}.
\end{align}
Note that the algebraic relations are written for $\hbar=1$, following the predominant convention in the literature.
A representation on $\mathbf{C}^2$ is given in terms of Pauli matrices $\rho\left(S^\pm_q\right) = \sigma^\pm / 2 = \left(\sigma^x \pm i \sigma^y\right)/2$ and $\rho\left(S^z_q\right) = q^{\sigma^z}$.
A representation on $\left(\mathbf{C}^2\right)^{\otimes N}$ can be constructed from the coproduct \cite{Nett2015} of the Hopf algebra and yields
\begin{align}
\label{eq:deformedSGenerators}
    \rho^{\otimes N}\left(S^+_q\right) 
    &=
    \frac{1}{2} \sum_{i=1}^N \sigma^+_i q^{\sigma_{i+1}^z} \dots q^{\sigma_{N}^z}
    \\
    \label{eq:deformedSGenerators2}
    \rho^{\otimes N}\left(S^-_q\right)
    &=
    \frac{1}{2} \sum_{i=1}^N q^{-\sigma_{1}^z} \dots q^{-\sigma_{i-1}^z} \sigma^-_i,
    \\
    \label{eq:deformedSGenerators3}
    \rho^{\otimes N}\left(S^z_q\right) 
    &=
    q^{\sigma_{1}^z} \dots q^{\sigma_{N}^z}.
\end{align}
Note the formal analogy of the string operators to the Jordan--Wigner transformation, though with the difference that in the Jordan--Wigner case $q=-1=e^{i\pi}$ while these string operators can have any phase reminiscent of the anyonic Jordan--Wigner operators in Sec.~\ref{sec:Batista}.

The representation in Eqs.~\eqref{eq:deformedSGenerators}--\eqref{eq:deformedSGenerators3} commutes with the first $N-1$ Temperley--Lieb generators in the spin chain representation in Eq.~\eqref{eq:TL-Chain} and gives a hidden quantum group symmetry of the $XXZ$ Heisenberg spin chain with non-hermitian open boundary conditions \cite{Pasquier1990}.
For the Hamiltonian with periodic boundary conditions formed from the full set of $N$ generators, the symmetry is more subtle.
The lowering and raising operator in Eqs.~\eqref{eq:deformedSGenerators} and \eqref{eq:deformedSGenerators2} both change the magnetization of a state and rotate the spins on one side of the created spin flips.
In an open chain, the non-hermitian boundary terms account for this.
For the periodic spin chain, these operators only commute with the Hamiltonian on certain magnetization subspaces and only if special commensurability conditions are fulfilled \cite{Deguchi2001,Deguchi2007}.
These conditions are generalizations of the periodic closure conditions for quantum spin helices \cite{Popkov2021}.
The periodic closure condition is $q^N = 1$.
Consider $n$ the smallest positive integer such that $q^{n} = \pm 1$.
This quantity is related to the periodicity $l$ of a spin helix (see Sec.~\ref{sec:periodicChain}):
For odd periods, $n$ equals the period of the helix.
For even periods, $n$ is only half the period.
The symmetry algebra, the $\mathfrak{sl}(2)$ loop algebra, is generated by divided powers \cite{Lusztig1988,Deguchi2001} of the generators in Eqs.~\eqref{eq:deformedSGenerators} and~\eqref{eq:deformedSGenerators2},
\begin{equation}
\label{eq:loopalebra}
    \left(S_q^-\right)^{(n)} \equiv \frac{1}{\left[n \right]_q !} \left(S_q^-\right)^{n}
    \quad \text{and} \quad
    \left(S_q^+\right)^{(n)} \equiv \frac{1}{\left[n \right]_q !} \left(S_q^+\right)^{n},
\end{equation}
as well as the same generators of opposite helicity $\left(T_q^-\right)^{(n)}$ and $\left(T_q^+\right)^{(n)}$, i.e., the signs of the exponents in Eqs.~\eqref{eq:deformedSGenerators} and~\eqref{eq:deformedSGenerators2} are reversed.
Here, $\left[n \right]_q !$ is the $q$-deformed factorial, see Sec.~\ref{sec:Batista}.
Notice the similarity to the anyon generators in Eq.~\eqref{eq:dividedAnyon} in Sec.~\ref{sec:Batista}.
Acting on $\ket{\Omega}$, this algebra generates $2^{N/n}$ degenerate eigenstates that lie in the subspaces with magnetization of integer multiples of $\hbar n / 2$ \cite{Deguchi2001}.
Note that this loop symmetry already gives an exponential lower bound of the $\varepsilon$-space degeneracy.
However, it does not exhaust all of the degeneracy of the subspace accommodating the product eigenstates \cite{Gerken2025,Hu2025}.
It is conjectured~\cite{Deguchi2002,Hu2025} that the $\varepsilon$-space degeneracy is
\begin{equation}
    d_\varepsilon = n 2^\frac{N}{n},
\end{equation}
for $0 < \abs{\Delta}< \abs{J}$.
This is numerically confirmed for chain lengths up to $N=20$~\cite{Hu2025}.

\section{Product eigenstates in two dimensions and beyond}
\label{ch:square}

In this section, we discuss product eigenstates in two dimensions and higher with a particular emphasize on exponential degeneracy of the product eigenspace.
Unlike many one-dimensional systems, higher dimensional quantum spin models are generically non-integrable~\cite{Shiraishi2026}.
Also many techniques that can be successfully applied to even non-integrable spin chains, like the generalized Jordan--Wigner transform to the Batista chain, are not applicable in higher dimension without caveats \cite{Fradkin1989,Batista2004}.
Therefore partial solutions, in our case in terms of spin coherent eigenstates, may elucidate some aspects of these models, for instance ground states or phase diagrams \cite{Momoi1992,Changlani2018}.
We review two classes of models in this section.
For once, we give lower bounds on the degeneracy from the full description of all Kirchhoff orientations on the square and similar lattice.
The nullspace, which accommodates the product eigenstates, has an exponential degeneracy.
beyond square lattices, other geometries for the XX model allow for engineering of graphs with an exponential number of Kirchhoff orientations.
However, the $\varepsilon$-space of the XX model is mid-spectrum.
Therefore, we also review a class of frustrated systems that feature product eigenstates in the ground space.
Examples include the triangular and kagome lattice as well as the fractal Sierpiński triangle.

\subsection{XX model}

The XX model is the XXZ model in Eq.~\eqref{eq:Hamiltonian} with an anisotropy of $\Delta=0$.
We also assume no DM interaction in this section, i.e., $D=0$.
Thus, the anisotropy angle is $\gamma=\frac{\pi}{2}$ and there is no bias angle to consider, $\delta=0$.
We assume a uniform Hamiltonian for a graph $(V, E)$ with uniform quantum spin number
\begin{equation}
    H = J \sum_{\{i, j\} \in E} \left( S^x_i S^x_j + S^y_i S^y_j \right).
\end{equation}
A convenient feature of the one-dimensional XX model is its exact mapping, via the Jordan--Wigner transformation, to a non-interacting fermion model.
Consequently, the Hamiltonian admits an eigenmode decomposition \cite{Jordan1928,Lieb1961}.

There are some general statements that can be made about the XX model with respect to the existence of product eigenstates.
First, the circuit rule enforces that the graph is bipartite, i.e., we can partition the set of vertices $V=A \cup B$ such that there are no edges connecting vertices within $A$ or within $B$.
If that was not the case, the circuit rule would be violated for some circuit in the graph since $\gamma= 90 ^\circ$ enforces all circuits to be of even length.
We also know that the energy for the eigenstates is
\begin{equation}
    \varepsilon= \Delta S^2 \abs{E} = 0,
\end{equation}
following the more general Eq.~\eqref{eq:Energy}.
In fact, the product eigenstates' energy is precisely in the middle of the energy spectrum and all other energies are symmetric about it following from chiral symmetry.
As the graph is bipartite, we can define a rotation $U$ about the anisotropy axis by an angle of $180^\circ$ only for the spins on one sublattice, say sublattice $A$.
The unitary transformation $U$ shall rotate the spins in sublattice $A$ in the easy-plane by an angle of $180^\circ$.
This results in the transformations $U^\dagger S^x_i U = - S_i^x$, $ U^\dagger S_i^y U = - S_i^y $ and $U^\dagger S_i^z U = S_i^z$ for $i\in A$.
On the other sublattice $B$, the transformation $U$ shall act as the identity.
The total Hamiltonian anticommutes with $U$
\begin{equation}
    U^\dagger H U = - H.
\end{equation}
As a consequence, for every eigenstate $H\ket{\psi} = \varepsilon \ket{\psi}$ there is an eigenstate with energy $-\varepsilon$, i.e., $H U \ket{\psi} = -\varepsilon U \ket{\psi}$.
Note that every product eigenstate gives under the action of the symmetry another product eigenstate both with the energy $\varepsilon=0$.
Indeed, this energy eigenspace is highly populated.
In the following sections, we discuss some lattices that feature spin coherent eigenstates for the XX model and give bounds on the degeneracy.

\subsubsection{Square lattice with open boundaries}
\label{sec:jaeger}

\begin{figure*}
	\includegraphics[width=\linewidth]{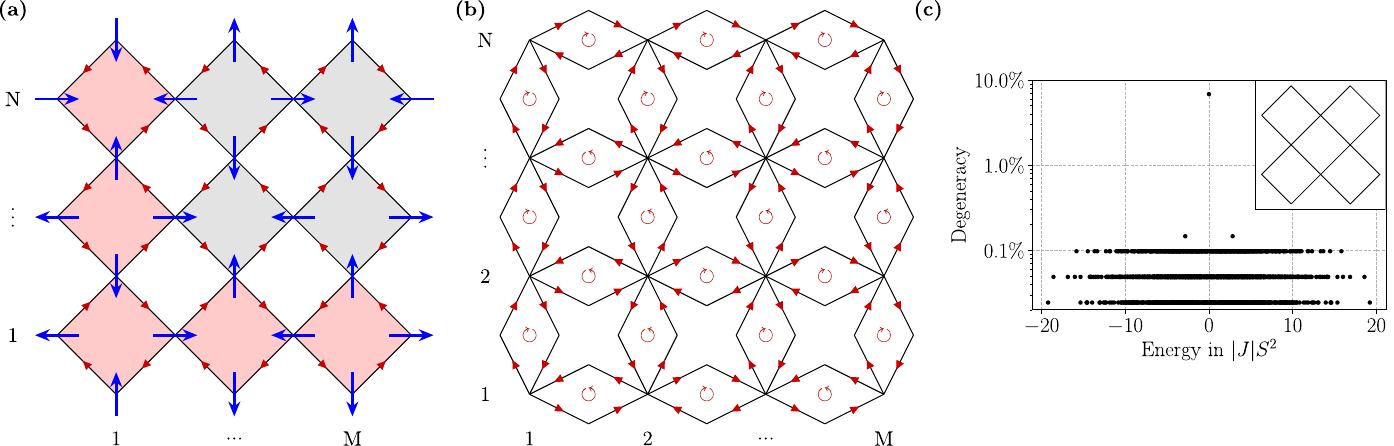}
	\caption{\label{fig:jaeger}
	\textbf{(a)} $XX$ model ($\Delta = D = 0$) on a square lattice with zig-zag edge and its product eigenstates.
	Fixing $\Theta=\pi/2$, the spins align row- and column-wise in a Néel pattern determined by the boundary spins for the $N$ rows and $M$ columns resulting in $2^{N+M-1}$ Kirchhoff orientations.
	\textbf{(b)} 
	The replacement of edges by ``diamond" squares allows for a number of Kirchhoff orientations that grows exponentially in the number of diamonds with a lower bound of $2^{2NM+N+M}$ Kirchhoff orientations.
	\textbf{(c)} Degeneracy of the eigenspaces of the $XX$ model ($S=\hbar /2$) on a square lattice, see inset,
	as a fraction of the total Hilbert space dimension.
	The eigenspace that accommodates the product eigenstates has energy zero commensurate with Eq.~\eqref{eq:Energy}, and is two orders of magnitude more degenerate than typical eigenspaces.
    Reproduced from Ref.~\cite{Gerken2025}. \textcopyright\,2025 American Physical Society.
	}
\end{figure*}

The paradigmatic example for the XX model is the square lattice.
It is bipartite and has only even-degree vertices in the bulk.
By that it is a candidate to have product eigenstates for XX interactions between the spins.
For exact product eigenstates the choice of boundary conditions is crucial.
We postpone periodic boundary conditions for now since they introduce non-trivial circuits across the lattice enforcing generalized periodicity constraints on the torus.
A rectangular boundary has vertices of odd degrees violating the vertex rule.
We rather choose a zig-zag boundary with only even degree vertices, see Fig.~\ref{fig:jaeger}a.
Let us describe all permissible Kirchhoff orientations for such a graph.

\begin{figure}
\centering
    \includegraphics[width=1\columnwidth]{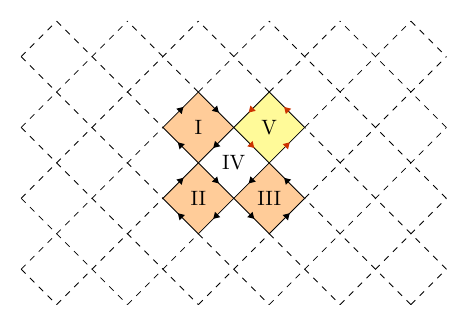}
	\caption{\label{fig:saltorel}
    XX model on a square lattice with zig-zag boundary. For an elementary Saint Andrew's cross of five squares I--V, the vortex orientations on plaquettes I–III uniquely determine the vortex orientation of plaquette V via Kirchhoff's rules. The Kirchhoff orientation of plaquette IV is likewise fixed, but need not form a vortex.
	}
\end{figure}

Due to the zig-zag boundary, the Kirchhoff orientations form checkerboard patterns of vortices, as illustrated in Fig.~\ref{fig:jaeger}a, where arrows circulate clockwise or counterclockwise around the colored plaquettes.
We show that choosing the orientations (clockwise or counterclockwise) of the $M$ bottom and $N-1$ left boundary plaquettes (rose in Fig.~\ref{fig:jaeger}a) uniquely determines all inner vortices (gray).
This can be understood by considering the minimal $(2,2)$ lattice shown in Fig.~\ref{fig:saltorel}:
For a graph shaped as a Saint Andrew's cross consisting of five plaquettes, the circular orientations of three corners fix the fourth via Kirchhoff’s rules.
The boundary plaquettes all have vortex-like orientations.
This can be seen by applying the Kirchhoff rules to a corner plaquette.
Subsequent applications of the rules to neighboring boundary plaquettes shows that they always have vortex orientations.
The vortex orientations can be chosen freely.
By iteratively applying that a three vortices around an elementary Saint Andrew's cross fully determines the fourth, the Kirchhoff orientations for the full lattice is determined starting from one of the corners.
One finds that there are $2^{N+M-1}$ distinct Kirchhoff orientations in total, each factor of $2$ reflecting the choice of a boundary plaquette's vorticity \cite{Gerken2025}.

To every Kirchhoff orientation belongs a set of product eigenstates parametrized by two global angles: the azimuthal angle $\Phi$ and the canting angle $\Theta$, see Sec.~\ref{ch:overview}.
The product states generated from the Kirchhoff orientations possess the following interpretation.
Let us fix the global angles $\Phi$ and $\Theta$, e.g., $\Phi = 0$ and $\Theta = \pi / 2$, for the bottommost spin on the left boundary, i.e., it points in the horizontal $x$-direction, see Fig.~\ref{fig:jaeger}a
This fixes the pattern in the horizontal direction along the $x$-axis.
Since the boundary plaquette has a vortex, the angle difference $\delta\varphi$ for opposing corners of the plaquette is $2\gamma = \pi$.
That means, for a plaquette with a vortex configuration of the Kirchhoff orientation spins along opposing corners are anti-aligned.
Note that this does not fix the two spins at the neighboring corners that directly interact with the initial spin.
Depending on the vorticity at the plaquette, they are at a $90^\circ$ angle relative to the initial spin with both spins pointing either inwards or outwards, cf.\ Fig.~\ref{fig:jaeger}a.
Thus, while the initial spin determines the next horizontal spin across the plaquette, and consequently in every following horizontal plaquette with a vortex, the vertical spins remain independent, apart from the fact that they are oriented along the $y$-axis vertically.
Just as in the horizontal direction, fixing a vertical spin determines all spins in the following plaquettes with a vortex.
We showed that there is a checkerboard pattern of vortices (Fig.~\ref{fig:jaeger}a), and such a product state with a fixed initial spin is determined column-wise and row-wise by a binary choice of the boundary spins' directions.
The result is a product eigenstate with an in-plane Néel order of anti-aligned spins in each row and each column.

Also, since two product states are orthogonal if and only if there is a site where the spins point in opposite directions (cf.\ Sec.~\ref{ch:degeneracy}), the constructed product eigenstates with a fixed initial spin are all orthogonal.
This gives a lower bound for the eigenspace degeneracy of $2^{N+M-1}$, which is exponential in the length of the boundary and coincides with the total number of Kirchhoff orientations.
The total Hilbert space's dimension is $(2s+1)^{N(M+1) + (N+1)M}$ given uniform spin quantum numbers $s\equiv \ell_i$.
Thus, the Hilbert space grows exponentially in the ``area" of the lattice.
However, it can be shown that the $\varepsilon$-space's dimension is also exponential in the system size.

\subsubsection{Analysis of degeneracy}

The so far constructed product eigenstates do not span the full $\varepsilon$-space, we have yet to consider the continuous degrees of freedom $\Phi$ and $\Theta$.
This eigenspace is spanned either by varying the global angles $\Phi$ and $\Theta$, or by the $\Theta$- and $\Phi$-derivatives of the product states in a single point $(\Phi, \Theta)$, or by projected states onto the different magnetization sectors of $S^z$, see Sec.~\ref{ch:degeneracy}.
Since the projected states yield a finite number of states spanning the $\varepsilon$-space, we may deduce the dimension by counting linear independent projected product eigenstates.
Since any nontrivial product eigenstate has nonzero weight in any magnetization sector, the degeneracy is at least $2L + 1$ with $L=\sum_{i \in V} \ell_i$.
A rough upper bound is $\abs{\sigma}(2L+1)$, cf. Eq.~\eqref{eq:upperbound}.
Hence, the product eigenspace degeneracy is at least linear in the number of spins and at most exponential in the size of the boundary.
In fact, the degeneracy of the spin-$1/2$ model, for $(N, M) = (1, 1), (1,2), (1, 3)$, and $(2, 2)$, is numerically consistent with the numerically consistent expression~\cite{Gerken2025}
\begin{equation}
    (M N + 1) 2^{N + M}.
\end{equation}

However, there is again further degeneracy of the $\varepsilon$-space neither stemming from product eigenstates nor derived states.
Also, the degeneracy of the nullspace is orders of magnitudes larger than the degeneracy of any other eigenspace \cite{Gerken2025}.
In the case of $(N,M)=(2,2)$, it makes up almost $10\%$ of the entire Hilbert space, see Fig.~\ref{fig:jaeger}c.
Deviating from the sweet spot, the $\varepsilon$-space splits into smaller eigenspaces \cite{Gerken2025}.
There is some residual degeneracy, certainly because of the spatial symmetries.
Yet, the essential part of the excess degeneracy coincides with the appearance of product eigenstates.
Thus, we surmise that there is a hidden connection to product eigenstates.
The excess degeneracy of the $\varepsilon$-space currently is a puzzle in the study of product eigenstates.
For spin chains, there are algebraic explanations, see Sec.~\ref{ch:SpinChain}.
Though higher dimensional systems have evaded an explanation so far.
E.g., the same excess degeneracy was observed for the kagome lattice on a torus in \cite{Changlani2018}, see also Sec.~\ref{sec:frustration}.
But there is no obvious pattern, as for the kagome lattice with open boundaries, the ground space degeneracy is fully explained by product eigenstates and any excess is absent \cite{Changlani2018}.
Sometimes the degeneracy is readily explainable by additional symmetries.
In other cases, there is no obvious symmetry associated to this excess degeneracy.
The diamond chain is a special case of the square lattice with zig-zag boundary that is only one plaquette in thickness.
There, we have a well-known non-abelian symmetry group given by the individual mirroring of every single plaquette along the chain's main axis plus a global inversion of the squares' order in the chain.
In fact, the total spin of the spins on opposing vertices of degree two is a conserved quantity in the case of isotropic XXX interactions.
This gives rise to a local $\mathbf{Z}_2$ gauge invariance \cite{Alcaraz1997}:
The Hilbert space of these pairs of two spins can be decomposed as $\mathbf{\frac{1}{2}}\otimes \mathbf{\frac{1}{2}} = \mathbf{0} \oplus \mathbf{1}$.
Hence the total Hilbert space decomposes into direct sums of sectors with either singlet or triplet states on the paired sites giving rise to superstable states \cite{Sutherland1983,MendezCordoba2025}.
As singlet states do not interact via Heisenberg exchange (the representation of spin-$0$ is trivial, i.e., all spin operators are zero), the spin chain effectively separates within these sectors into isolated chains with alternating spins-$1/2$ and spins-$1$ where the open boundaries are always spins-$1/2$.
It is not clear if such a chain is exactly solvable yet such a simplification may pave the way for approximate treatments of the diamond chain \cite{Alcaraz1997}.
For half-integer spin and an odd number of vertices, there is even degeneracy as a consequence of the formation of Kramers pairs.
This is due to the anti-unitary time-reversal symmetry $\mathcal{T} =\prod_{i\in V} \exp\left(-\frac{\mathrm{i}}{\hbar} \pi S_i^y \right) \mathcal{K}$ squaring to $\mathcal{T}^2=-1$~\cite{Kramers1930,Wigner1932}.

We do not achieve a full explanation of the degeneracy here.
However, we can derive an exponential lower bound for the $\varepsilon$-degeneracy, from the interplay of inversion and sublattice symmetry.
This goes back to an argument by Lieb and Mattis~\cite{LiebMattis1962}.
We follow the approach taken in Ref.~\cite{Karle2021} and generalize their results to general spin and general bipartite and inversion-symmetric graphs, see Appendix~\ref{sec:Nullspace}.
Assuming that the inversion symmetry has at most one fixed point, we get a general lower bound
\begin{equation}
    \operatorname{null} (H)
    \geq (2s+1)^{\operatorname{min}(\abs{A}, \abs{B})},
\end{equation}
for uniform spin $\ell_i =s$, where $\abs{A}$ and $\abs{B}$ are the numbers of vertices in the two parts of the bipartition of $\Lambda = (V, E)$.
For even $\abs{V}$, this improves to 
\begin{equation}
    \operatorname{null} (H)
    \geq (2s+1)^{\frac{\abs{V}}{2}}.
\end{equation}
For integer spin, a slightly superior lower bound is 
\begin{equation}
    \operatorname{null} (H)
    \geq (2s+1)^{\operatorname{max}(\abs{A}, \abs{B})}.
\end{equation}
As we show in Eq.~\eqref{eq:chiralLowerBound} of Appendix~\ref{sec:Nullspace}, this bound  does not rely on inversion symmetry and can be derived from the sublattice symmetry alone.
However, numeric results on the degeneracy of small system's suggests that these lower bounds are not saturated for the square lattice with zig-zag boundaries \cite{Gerken2025}.
Often, the non-saturation of such a lower bound is characteristic for integrable models \cite{HeilmannLieb1971,Yuzbashyan2002}.
Though this is not the case here, it suggests more refined symmetry-enforced degeneracy bounds exist.

\subsubsection{Periodic boundary conditions: hypercubic lattices on hypertori}

In the previous subsections, the existence of product eigenstates in the square lattice relies on the special zig-zag boundary.
Product eigenstates with similar phenomenology can appear for a square lattice with periodic boundary conditions, i.e., where the lattice is on a torus.
Periodic boundary conditions introduce new ``global" circuits in addition to the ``local" ones of the planar square lattice with zig-zag boundary.
This enforces a periodic closure condition for the product eigenstates~\cite{Popkov2021}.
Remarkably, the periodic boundary conditions allow for completely new product eigenstates,
namely helices winding around the torus.
Jepsen et al.~\cite{Jepsen2022} found that there are always product state helices winding around the circumference of the tori, even for higher dimensional lattices, hypercubic lattices, that are embedded on hypertori.
These helices wind around one of the diagonals of the hypercubic lattice, i.e., in directions $(\pm1, \dots, \pm1)$, corresponding to primitive translations of the square lattice, and can have two helicities, clockwise or counter-clockwise.
These states do not require vanishing $\Delta$.
This is because the elemental loops in that graph are still squares and for the helices winding along diagonals, the underlying Kirchhoff orientations are such that the relative angles along the square sum to zero irrespective of the anisotropy angle.
The only constraint is a periodic closure condition similar to the case of a one-dimensional chain which can be seen as a special case, see Sec.~\ref{ch:SpinChain}.
The anisotropy angles hence take the form $\gamma = 2\pi r / (N_1 \cdot ... \cdot N_k)$ where the $N_i$ give the circumferences of the lattice dimensions of the $k$-Torus and $0\leq r < N_1 \cdot ... \cdot N_k$ is an integer.
Thus, this exemplifies that product eigenstates can exist for almost any anisotropy, in any dimensional lattice and for any spin quantum number.

\subsubsection{Engineering exponentially degenerate systems}

In the special case of either $N=1$ or, equivalently, $M=1$, the degeneracy of the product eigenspace, not just the $\varepsilon$-space, scales exponentially with the system's size, and is hence an extensive quantity.
Such diamond chains have been studied among other reasons for their degeneracy in the context of exactly solvable systems \cite{Sutherland1983,Takano1996} and spin ladders \cite{Ishii2000}. 
We can engineer systems with an extensively degenerate product eigenspace through a motif-substitution procedure, where edges are replaced by smaller graphs sharing the original edge vertices \cite{Gerken2025}, similar to earlier graph constructions \cite{Changlani2018,Chertkov2021}.
For a given graph,
we replace each edge of the graph by a subgraph
in a way that respects the Kirchhoff rules, e.g., for graphs with all circuits of even length like the square lattice, we substitute the edges by a single diamond square oriented clockwise or anticlockwise, see Fig.~\ref{fig:jaeger}b.
The construction respects the vertex and the circuit rule for $\gamma=\pi/2$.
And we are free to choose a vortex orientation in each diamond independent from any other diamond.
Thus, this procedure yields extensive degeneracy.
As derived in Sec.~\ref{ch:degeneracy}, the number of permissible Kirchhoff orientations gives a lower bound for the degeneracy of the product eigenspace and hence the $\varepsilon$-space.
In the case of the square lattice of spin-$1/2$ with $N$ and $M$ the number of rows and columns of the square lattice before the edge-replacement, respectively, it is $2^{2NM+N+M}$.
A variety of systems with an extensive number of Kirchhoff orientations can be constructed by removing arbitrary vertices and corresponding edges from the square lattice before substituting the diamonds.
There are also other permissible choices of motifs like trapezoids that yield the same degeneracy~\cite{Gerken2025}.

\subsection{Frustrated lattices}
\label{sec:frustration}

Contrasting the previous discussion of product eigenstates deep in the spectrum, we discuss a class of models where product eigenstates are ground states in absence of external magnetic fields.
Uniform easy-plane models that have product ground states share common features:
There is a balance of easy-plane antiferromagnetism and hard-axis ferromagnetism resulting in frustration meaning that the ground states fail to minimize all local bond energies simultaneously~\cite{Nachtergaele2022}.
For instance, the lowest bond energy $E_{ij}$, cf. Eq.~\eqref{eq:interaction}, for spin-$1/2$ is 
\begin{equation}
    \label{eq:localMinimalEnergy}
    E_{ij} = - \frac{\hbar^2}{4} \left( 2\abs{\rho} +\Delta \right) = - \frac{\hbar^2}{4} \left( 2\sqrt{J^2+D^2} +\Delta \right).
\end{equation}
Product states do not minimize the energy locally since their energy is $\hbar^2 \Delta / 4$ per edge.
The local energy-minimizing states cannot be expanded to global eigenstates due to the graph topology.
Whereas easy-plane XXZ models are generally frustrated in the above sense, easy-axis spin-$1/2$ XXZ ferromagnets exemplify the general result that frustration-free two-body qubit Hamiltonians admit a ground state that is a product of single-qubit states and possibly entangled two-qubit states~\cite{Bravyi2006,Beaudrap2010,Chen2011,Ji2011}, see Sec.~\ref{ch:DomainWalls}.

Note that frustration encompasses a large class of models ranging from simple hard-axis ferromagnets to quantum spin liquids that feature long-range entanglement, fractionalized excitations, and, for gapped spin liquids, potential topological order all in the absence of spontaneous magnetization or other magnetic order \cite{Balents2010}.
For general frustrated systems, exactly solvable models are scarce as their intricate entanglement properties thwart exact treatments.
Hence, our analysis opens a path to partial exact solutions.

Changlani et al.\ introduced a large class of systems that feature product ground states in graphs that are composed of triangular motifs \cite{Changlani2018}.
We have seen in Sec.~\ref{sec:Batista} that the Heisenberg model on a triangle, i.e., a system of three spins-$1/2$, can be a projector~\cite{Batista2009}.
In fact, for uniform interactions (and $D=0$), the only two anisotropies that turn the Heisenberg Hamiltonian into a projector are $\Delta=J$ and $\Delta = - J / 2$.
The entire ground space of the triangle is spanned by product eigenstates.
The triangle can serve as a building block to construct larger graphs that have product states in the ground space.
However, the product eigenstates cannot be guaranteed to exhaust the entire ground-space degeneracy.
Of course, the triangles cannot be arbitrarily connected.
Matching conditions need to be fulfilled.
Changlani et al.~\cite{Changlani2018} have shown that this condition can be expressed as a three coloring of the graph.
A three-coloring is an assignment of one of three colors, e.g., red, blue or green, to every vertex such that two vertices neighboring each other never share the same color.
There is a one-to-one correspondence between Kirchhoff orientations and three-colorings for this class of graphs:
Let us fix an initial spin and assign the color red to its vertex.
The azimuthal angle of the neighboring spin differs by $\pm \gamma = \pm 120^\circ$.
We may assign the color blue for a change of $+ 120^\circ$ and green for $- 120^\circ$.
Along a triangular motif, we have
\begin{equation}
    \text{red} \xrightarrow[]{+120^\circ} \text{blue} \xrightarrow[]{+120^\circ} \text{green} \xrightarrow[]{+120^\circ} \text{red}.
\end{equation}
We exemplified this for the kagome lattice in Fig.~\ref{fig:kagome3color}a.
Note that the one-to-one correspondence is only up to permutations of the three colors.
Clearly, the choice of colors is arbitrary.
While these states are frustrated in that they do not minimize bond energies, it is evident that the frustration is truly confined to the triangular motifs.
If we relaxed our definition to include smaller sub-Hamiltonians on small subgraphs instead of only the two-particle interaction terms, we would get a notion of local frustration that renders these $\gamma=120^\circ$-models frustration-free.
In fact, it is common in the field of quantum information to define frustration-free systems as having Hamiltonians $H=\sum_i a_i P_i$ that are sums of local projection operators $P_i$ with non-negative real coefficients $a_i$ and at least one state that is in the common nullspace of all the projectors, i.e., it is a frustration-free ground state \cite{Fendley2019}.
Other classes of models whose Hamiltonians are sums of local projectors include the Majumdar--Ghosh model~\cite{MajumdarGhosh1969,Majumdar1970} and the Affleck--Kennedy--Lieb--Tasaki (AKLT) model \cite{Affleck1987}. 
The idea of building graphs from simple motifs supporting product eigenstates can be further generalized using $n$-colorings and is connected to the emergence of quantum scar states \cite{Lee2020,Pal2021}.

\begin{figure}
    \centering
    \includegraphics[width=1\linewidth]{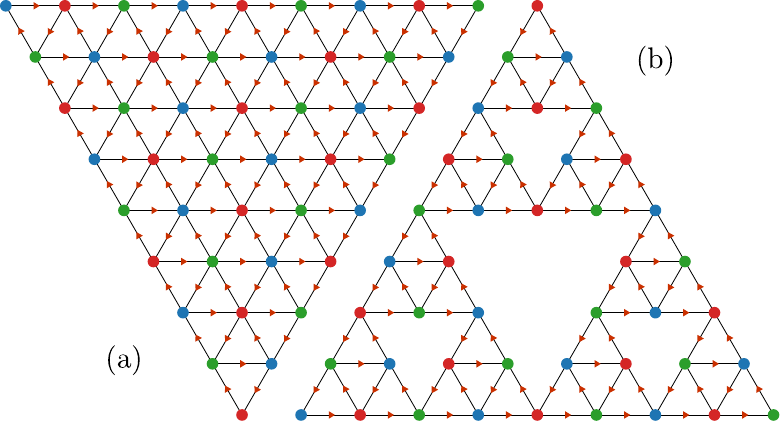}
    \caption{Three-coloring graphs at $\Delta=-J/2$.
    \textbf{(a)} The triangular lattice possesses two permissible Kirchhoff orientations (red arrows) and hence two possible three-colorings up to permutations of colors \cite{Changlani2018}.
    Every color red, blue or green corresponds to the spin pointing in one of three directions that differ by the anisotropy angle $\gamma=2\pi /3 = 120^\circ$.
    \textbf{(b)} The Sierpiński triangle
    Just as the triangular lattice there are only two Kirchhoff orientations and two three-colorings.
    After appropriate rescaling of the interaction parameters in the thermodynamic limit, the Sierpiński triangle has product eigenstates as ground states for spin-$1/2$.
    }
    \label{fig:triangle3color}
\end{figure}

\subsubsection{The triangular lattice and the Sierpiński triangle}

There are many possibilities for building graphs from elemental triangles.
For instance, we can construct a triangular lattice with a triangle-shaped boundary.
Periodic boundary conditions can be realized as well \cite{Jepsen2022}.
This graph only allows for two Kirchhoff orientations that are connected by inversion of arrows.
As a consequence, there are two three-colorings.
An example is depicted in Fig.~\ref{fig:triangle3color}a.
We have seen in Sec.~\ref{ch:degeneracy} that the upper and lower bounds imply that the degeneracy of the product eigenspace is linear in the number of sites $\abs{V}$.
In fact, it can be shown just like for the periodic spin chain that the product eigenspace degeneracy is $2\abs{V}$ for spin-$1/2$.
In this case, the product eigenstates are in the ground space \cite{Changlani2018}.
There are two different ways to think about the product eigenstates.
For one, they are the classically frustrated ground state (cf.\ Sec.~\ref{sec:ClassicalInterpretation}) where around every triangle, the spins form a three-pointed star pattern.
This is true for any spin quantum number.
An alternative is to consider it as a spin helix not only along an Euler path but also along a straight direction in the plane \cite{Jepsen2022}.
The triangular lattice with product eigenstates in the ground space was first described by Momoi and Suzuki~\cite{Momoi1992}.
They studied the system away from the sweet spot $\Delta = - J /2$ and identified a phase transition:
For smaller $\Delta$ there is a hard-axis ferromagnet, and for larger $\Delta$, there is a chiral phase with zero spontaneous magnetization.
Note that this behavior is generic for all uniform easy-plane systems with product ground states.
Also the chiral phase defies the weaker projector-based definition of frustration-free while the hard-axis ferromagnet remains frustration-free.
In fact, another way to identify frustration is by fluctuations of the bond energies.
For product eigenstates, we have 
\begin{equation}
    \langle \left( h_{ij} - \langle h_{ij}\rangle \right)^2\rangle
    = \left( \abs{\rho} - \abs{\Delta}\right)^2 \sin^2(\theta) \hbar^2 / 4,
\end{equation}
which can be derived in the corotated frame as in Sec.~\ref{sec:derivation}.
The variance vanishes for the hard-axis ferromagnet and is non-zero in the other phase.
So, we may describe only the latter as truly frustrated.

A seemingly more exotic but in reality quite similar example of a three-coloring graph is the Sierpiński triangle.
It is constructed from an iterative procedure.
We start from a simple triangle as the first iteration.
Now, for any subsequent iteration take the previous iteration of the graph and connect it to the right and to the top as depicted in Fig.~\ref{fig:triangle3color}b.
Note that every iteration can also be obtained from removing vertices in a triangular lattice.
After infinite iterations and rescaling, this results in an example of a fractal, the Sierpiński triangle.
Just like for the triangular lattice, there are two three-colorings and the ground state is classically frustrated.
For spin-$1/2$, the product eigenstates are in the ground space by construction.
Thus, we get an example of a simple ground state of a quantum magnet on a fractal lattice.

\subsubsection{Kagome lattice and its extensive ground-state degeneracy}

\begin{figure}
    \centering
    \includegraphics[width=1\linewidth]{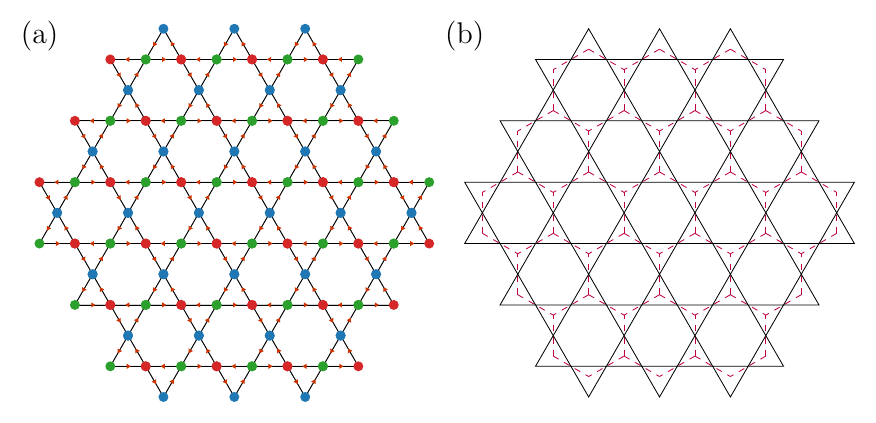}
    \caption{Kagome Lattice at $\Delta=-J/2$. \textbf{(a)} Not only do product eigenstates correspond to Kirchhoff orientations (red arrows), they equivalently correspond to three-colorings of the vertices of a graph for $\gamma=2\pi /3 = 120^\circ$.
    Every one of the three directions in the easy-plane that is given by an initial spin as well as the spins rotated by $\pm120^\circ$ corresponds to a color red, blue or green \cite{Changlani2018}.
    \textbf{(b)} The number of three-colorings of the kagome lattice can be estimated by understanding the kagome lattice as a dual graph of the honeycomb lattice and the colors as Boltzmann weights of a statistical mechanical model.
    Asymptotically this yields $\approx 1.46099^\abs{V}$ permissible three-colorings exist, where $\abs{V}$ is the number of sites~\cite{Baxter1970}.
    }
    \label{fig:kagome3color}
\end{figure}

Changlani et al.~\cite{Changlani2018} showed that the kagome lattice is an example of a three-coloring graph with a product eigenspace whose degeneracy is exponential in the number of spins $\abs{V}$.
This stems from a large number of possible three-colorings since the kagome lattice has a much less restrictive topology than the triangular lattice.
Baxter has shown that the number of three-colorings scales exponentially with the number of sites~\cite{Baxter1970}.
To that end, he considers the kagome lattice to be the dual of a honeycomb lattice, see Fig.~\ref{fig:kagome3color}b.
That means, the vertices of the kagome lattice correspond to edges of a honeycomb lattice and for every edge in the honeycomb meeting at the same vertex there is an edge in the kagome connecting the respective vertices.
The colors can be considered to be Boltzmann weights of a statistical mechanics model.
By invoking the transfer matrix method, an estimate of the number of three-colorings can be derived.
Baxter finds an asymptotic scaling of $\approx 1.46099^\abs{V}$ \cite{Baxter1970}.
For spin-$1/2$, the abundance of three-colorings yields an extensively degenerate ground space, i.e., for this family of systems, the degeneracy grows exponentially in the number of spins.
The importance of the term extensive is justified by the fact that degeneracy enters thermodynamic quantities in logarithmic form.
Any sub-exponential degeneracy would be insignificant for thermodynamic properties in the thermodynamic limit.

An exact diagonalization study by Changlani et al.~\cite{Changlani2018} maps out the phase diagram of the model for a 36-site cluster (36d), a standard reference geometry for the kagome Heisenberg model~\cite{Leung1993,Lauchli2011}.
While the exact ground state just below $\Delta=-J/2$ is the fully polarized hard-axis ferromagnet, their computation of spin structure factors and ground-state fidelity indicates that for $\Delta>-J/2$ the system enters a disordered zero-magnetization phase, potentially a quantum spin liquid~\cite{Changlani2018}.
At $\Delta=-J/2$ itself, the ground state is exponentially degenerate, which gives rise to an even richer phase diagram when, e.g., a next-nearest-neighbor interaction is added to the Hamiltonian~\cite{Changlani2018}.
The point $\Delta=-J/2$, which has been proposed to be an unconventional quantum critical point~\cite{Changlani2019}, then lies in close proximity to several ordered phases as well as to the suggested quantum spin liquid phases, although finite-size effects in its vicinity are large~\cite{Changlani2018}.

We further note that, while the ground-state analysis is only known to apply to spin-$1/2$, the exponential degeneracy is generic for any spin quantum number because the Kirchhoff rules derived in Sec.~\ref{sec:derivation} and the three-coloring interpretation \cite{Changlani2018} remain to hold.

\section{Summary \& outlook}
\label{ch:conclusions}

In this review, we have surveyed product eigenstates of quantum Heisenberg models which are the simplest conceivable eigenstates and an island of simplicity in the notoriously difficult field of strongly correlated matter.
Results obtained in rather different contexts, such as phantom helices in integrable XXZ chains~\cite{Popkov2021,Zhang2021-1,Zhang2021-2,Jepsen2022}, domain walls~\cite{Pokrovskii1975,Gochev1983,Alcaraz1995,Popkov2021}, three-coloring states of the frustrated antiferromagnets~\cite{Changlani2018} and frustrated spin ladders~\cite{Batista2009,Batista2012}, fit into one common framework.
For XXZ exchange with Dzyaloshinskii--Moriya interaction on general graphs, product eigenstates are completely characterized by Kirchhoff rules for spin currents~\cite{Gerken2025}.
The classification largely carries over to XYZ models of quantum magnets~\cite{Baxter1973,Granovskii1985,Bhowmick2025_2,Zheng2025}.
Two conclusions stand out.
First, neither symmetry nor integrability is required.
The relevant constraints are local conditions on bonds and vertices.
Neither frustrated chains~\cite{Shiraishi2025}, nor higher-dimensional spin models~\cite{Shiraishi2026}, nor models of higher spin are integrable in general.
Second, where Kirchhoff orientations are abundant, product eigenstates are only the easily accessible part of the macroscopically degenerate eigenspace containing them, the $\varepsilon$-space.
The degeneracy due to the entangled states often exceeds the contribution of the product eigenstates, pointing to hidden algebraic structures.
In one dimension, the representation theory of Temperley--Lieb algebras at roots of unity uncovers hidden twisted sectors~\cite{Hu2025}.
Based on this finding, we have proposed that many known results on product eigenstates can be approached with Temperley--Lieb operators in higher-dimensional systems of spin-$1/2$.

Another path to these structures is provided by spectrum-generating algebras.
In $U(1)$-symmetric models, the projections of a product eigenstate onto fixed magnetization form a tower of degenerate eigenstates generated by zero-energy delocalized spin-flip excitations.
In nonintegrable models, mid-spectrum product eigenstates and their towers are interpreted as quantum many-body scars~\cite{Moudgalya2020,Moudgalya2022,Lee2020}.

In some systems, like the Batista chain,  the entangled states of the $\varepsilon$-space form anyon condensates \cite{Batista2012}, which indicates that special points in the parameter space of quantum magnets create not only zero-entanglement states but also more exotic states.
Macroscopic degeneracy can be found in spin systems in any spatial dimension from integrable spin chains to hypercubic lattices.
This suggests that exotic zero-energy excitations might be generic at the sweet spots of these quantum magnets.
The degeneracy of the $\varepsilon$-space is reduced when moving away from the critical value of the anisotropy angle $\gamma$.
Because of the singular nature of the degeneracy of the $\varepsilon$-space, the degeneracy cannot be attributed to symmetries present at generic $\gamma$.
Rather, these extensive degeneracies are associated with hidden algebraic structures.
For spin-$1/2$, product eigenstates, both helices and domain walls, are in the common null space of all Temperley--Lieb generators.
In one dimension, the spin chain's degeneracy can be explained in terms of certain kink states very much reminiscent of the anyonic condensates of the Batista chain \cite{Hu2025,Batista2012}.
Further studies of these structures could elucidate some of the long-standing difficulties in dealing with strongly correlated matter in higher dimensions.
As such, the product eigenstate classification is a step towards a partial solution of XXZ Heisenberg models in more than one dimension at the critical values of $\gamma$.
Another route to achieve this goal might stem from the observation that product eigenstates, in easy-plane magnets, can be interpreted as spin helices along a one-dimensional Euler circuit.
Product eigenstates can be viewed as tangled up helices, i.e., effectively one-dimensional objects in higher-dimensional spin systems.
Thus, it is tempting to apply ideas from well-established one-dimensional techniques like Jordan--Wigner transformations \cite{Jordan1928,Lieb1961,Fradkin1989,Batista2004} and bosonization approaches \cite{Delft1998} to higher-dimensional models at special anisotropies, although the Euler circuit passes several times through vertices of degree larger than two.

Another possibility to explore is going beyond the $U(1)$-symmetric model to arbitrary (anti)symmetric exchange interactions.
In fact, the Kirchhoff rules of Ref.~\cite{Gerken2025} can be generalized to the XYZ model on general graphs, see Refs.~\cite{Bhowmick2025_2,Zheng2025} and our review of their findings in Sec.~\ref{sec:XYZ}.
Even in the absence of the $U(1)$ symmetry, the XYZ model exhibits a degeneracy of the $\varepsilon$-space that is generically linear in the number of spins and only larger for spin-$1/2$ and certain values of the anisotropy parameter $q$ \cite{Bhowmick2025_2}, which might be connected to Fabricius--McCoy string solutions to the XYZ Bethe ansatz equations where enhanced degeneracy is observed at roots of unity under certain conditions \cite{Fabricius2001,Fabricius2001_2,Deguchi2002}.
XYZ spin helices were first discovered in integrable models \cite{Baxter1973}, but the generalization to higher dimensions is clearly not reliant on integrability \cite{Bhowmick2025_2,Zheng2025}.
Yet, a systematic study of the XYZ model's degeneracy and its potential connection to its phase diagram remains an open research direction.
Furthermore, a complete classification of all spin coherent eigenstates is still lacking, as Refs.~\cite{Bhowmick2025_2,Zheng2025} restrict themselves either to particular lattices or to a subset of product eigenstates.
Kirchhoff-type rules may also transfer to spin systems with three-spin and higher-order interactions.

The highly degenerate $\varepsilon$-space is of particular relevance.
This is because any perturbative treatment of the quantum magnet near the sweet spot requires an understanding of the degeneracy at the critical values of the anisotropy.
If the $\varepsilon$-space is the ground space, it can indicate a phase transition in frustrated systems, as discussed, e.g., in Refs.~\cite{Momoi1992,Changlani2018,Zhang2026}, or particular susceptibility to boundary-induced effects~\cite{Alcaraz1995}.
This is due to the massive number of level-crossings at the critical value of $\gamma$ indicating a quantum phase transition if non-differentiability of the ground-state energy persists in the thermodynamic limit.
Even if the $\varepsilon$-space is mid-spectrum, it is physically relevant, e.g., in excited-state quantum phase transitions \cite{Cejnar2021}. 
Also, the degenerate $\varepsilon$-space may be especially accessible by optically driving the system.
The extensive degeneracy 
results in transition rates that are a macroscopic observable.
Experimental investigations could unveil exotic quasiparticles which are not accessible by analytical techniques for higher-dimensional systems.
Phantom helices have been observed in optical lattices where anisotropies are tuned by Feshbach resonances~\cite{Jepsen2022}.
It is also possible to engineer XYZ models \cite{Luo2025} and 
frustrated systems in this setup \cite{Struck2011,Mongkolkiattichai2023}.
Also dipolar molecules allow for studying spin systems like the Batista chain \cite{Mishra2015,DominguezCastro2024,Dasgupta2026}.
A rapidly developing alternative are arrays of Rydberg atoms held in optical tweezers \cite{Browaeys2020}, which allow for far less constrained geometries than optical lattices, albeit with long-range couplings.
Also solid-state systems that are candidates for quantum spin liquids on frustrated lattices such as organic salts or herbertsmithites \cite{Broholm2020} may be potential platforms if ways to tune the exchange anisotropy exist.
We note that not only do these optical platforms serve to study product eigenstates, but the product eigenstates themselves can be used to benchmark these platforms.
They are typically easier to prepare than entangled eigenstates and are sensitive to any experimental deviation from the Heisenberg model Hamiltonian.
In fact, this is one of the motivations to study long-lived spin helices in optical lattices \cite{Jepsen2022}.

Quantum computers offer yet another route to studying product eigenstates via digital quantum simulation of the Heisenberg dynamics.
The domain walls we described may even serve as domain-wall qubits themselves as studies on related domain walls in XYZ chains indicate~\cite{Qu2025}.
To that end, a better understanding of the dynamics of the domain-wall solution described in Sec.~\ref{ch:DomainWalls} as microscopic control is required for gate operations.
Therefore, the study of domain walls under external perturbations and dissipation, potentially on realistic platforms, may be a promising research direction.

The study of product eigenstates also motivates novel mathematical structures.
For one, there are Kirchhoff graphs which are a subset of Euler graphs.
A natural task is to determine all possible Kirchhoff orientations for a given graph and anisotropy, which poses a non-trivial combinatorial and graph-theoretic problem.
Counting all Euler orientations of a given graph is already a $\sharp P$-complete problem~\cite{Mihail1996}.
There are also the generalized Temperley--Lieb algebras encountered for product eigenstates in higher-dimensional spin systems.
The properties of these algebras have not yet been studied.
An understanding of these algebras may give an explanation for the $\varepsilon$-space degeneracy similar to the one-dimensional case.
The generalized Kramers–Wannier duality for the square lattice, recently discovered by Miao et al.~\cite{Miao2025}, is another intriguing development.
Potentially, the $\varepsilon$-space degeneracy is linked to generalized notions of symmetry, such as latent symmetries \cite{Roentgen2021}.

Spin coherent states are useful as a tool of approximation in computational studies of more involved quantum magnetic phases.
They play a crucial role in the formulation of the spin path integral \cite{Auerbach1994}.
They are also used in semi-classical studies of quantum magnets \cite{Schliemann1998}.
Matrix product states are a well-established computational tool \cite{Cirac2021} and the performance of simple product states has been recently investigated \cite{Sornsaeng2025}.
The fact that spin coherent states are eigenstates at special points in parameter space might allow for enhanced performance in studying magnetic phases in the neighborhood of these special points.
Exact matrix product states appear at a Lifshitz tricritical point in the phase diagram of  antiferromagnetic spin-$1/2$ chains with nearest- and next-nearest-neighbor interactions and a $\Gamma$-anisotropy, i.e., a symmetric interaction of non-identical spin components, e.g., $S^x_i S^y_j + S^y_i S^x_j$ \cite{Saito2024}.
Further examples of matrix product states as exact quantum many-body scars in spin systems have been described in Refs.~\cite{Gehrmann2026,Karevski2013,Popkov2020}.
This suggests that classifying matrix product states, or subsets thereof, is a promising research direction to generalize the findings for product eigenstates.
Furthermore, product states of larger clusters of spin, e.g., dimers or trimers, may show similar rich physics \cite{Petrovich2024,MendezCordoba2025}.

Even the simplest conceivable eigenstates thus lead directly to central themes of quantum many-body physics, such as hidden symmetries, macroscopic degeneracies, and weak ergodicity breaking.
At the same time, they single out points in parameter space at which quantum magnets become partially solvable, and they provide exact reference states for numerical and experimental studies.
Thus, quantum magnets with product eigenstates may be a leverage point for exact studies of strongly correlated matter.

\begin{acknowledgments}
The authors are thankful to Cristian Batista, Balázs Pozsgay, Fabio M{\'e}ndez-C{\'o}rdoba and Martin Bonkhoff for valuable discussions and insights on the matter.
We thank Malte Röntgen for making us aware of Eqs.~\eqref{eq:mirrorSym} and~\eqref{eq:inversionChain}.
FG and TP acknowledge funding by the European Union (ERC, QUANTWIST, Project number 101039098) and the Cluster of Excellence
‘Advanced Imaging of Matter’ (EXC 2056, project ID 390715994).
The views and opinions expressed
are however those of the authors only and do not
necessarily reflect those of the European Union or
the European Research Council, Executive Agency. 
\end{acknowledgments}

\appendix

\section{Spin helices and integrability}
\label{ch:preliminaries}

In this Appendix, we aim to demonstrate how product eigenstates emerge from the Bethe ansatz as a condensate of zero modes.
In this context, these states are known as phantom helices \cite{Popkov2021,Zhang2021-1,Zhang2021-2}.
To that end, we briefly review the Bethe ansatz for the XXZ chain.

\subsection{Coordinate Bethe ansatz}

Let us summarize the Bethe's ansatz for a periodic XXZ chain of spin-$1/2$ following the exposition in Ref.~\cite{Karabach1997} and the original work~\cite{Orbach1958}.
The presentation in this section is adapted from Ref.~\cite{Hu2025}.
The coordinate Bethe ansatz showcases the general structure of the eigenstates of a one-dimensional chain as a set of interacting magnons.
The many-particle energy is given as a sum of single-particle energies with a common single-particle dispersion relation.
The XXZ chain is symmetric with respect to rotations about the $z$-axis.
Hence, the magnetization $S^z=\sum_{i=1}^N S^z_i$ is conserved.
We continue in subspaces of fixed magnetization.
For spin-$1/2$, this is also the space of a fixed number of spin flips.
We may colloquially refer to these states as $K$-magnon states.
The general form of such a state is
\begin{equation}
\label{eq:XXZGeneralState}
    \ket{\Psi}=\sum_{1\leq n_1<\dots<n_K\leq N}a(n_1,\dots,n_K)\ket{n_1,\dots,n_K}.
\end{equation}
Inserting this general ansatz in the eigenvalue equation of the XXZ model,
\begin{equation}
    H_\text{XXZ} \ket{\Psi} = E \ket{\Psi},
\end{equation}
gives a recurrence relation for the amplitudes.
Bethe's hypothesis \cite{Bethe1931} for the amplitudes was to consider superpositions of plane waves of $K$ magnons where their quasi-momenta $k_j$ are permuted.
There are $K!$ permutations $p$ of $K$ momenta.
The Bethe ansatz reads
\begin{equation}
\label{eq:BetheAnsatz}
a(n_1,\cdots,n_K)=\sum_{p \in \mathfrak{S}_K}A_p\exp\left(\mathrm{i} \sum_{j=1}^K k_{p(j)}n_j\right).
\end{equation}
Here, we have the symmetric group $\mathfrak{S}_K$.
We solve for the coefficients $A_p$.
It is convenient to parameterize $k_j$ in terms of rapidities, or spectral parameters \cite{Faddeev1996}, $v_j$
\begin{equation}
    \label{eq:rapidity}
e^{\mathrm{i} k_j}=\frac{\sinh{(v_j+\mathrm{i}\gamma/2)}}{\sinh{(v_j-\mathrm{i}\gamma/2)}},
\end{equation}
where we parametrize the anisotropy $\Delta=\cos{\gamma} J$ with the anisotropy angle $\gamma$.
If $p$ and $p^\prime$ differ by a transposition of two momenta $k_i$ and $k_j$ then their associated coefficients obey \cite{Orbach1958}
\begin{align}
    \label{eq:xxz_phase}
&\frac{A_{p^\prime}}{A_p} = -\frac{e^{\mathrm{i}(k_i+k_j)}+1-2\cos(\gamma) e^{\mathrm{i}k_i}}{e^{\mathrm{i}(k_i+k_j)}+1-2\cos(\gamma) e^{\mathrm{i}k_j}} = e^{\mathrm{i}\zeta_{ij}}.
\end{align}
Indeed, the ratio between the coefficients is merely a phase factor $\exp(\mathrm{i}\zeta_{ij})$.
The eigenvalue problem results in constraints on the spectral parameters $v_j$.
For periodic boundary conditions, these Bethe ansatz equations (BAE) are \cite{Orbach1958}
\begin{align}
\label{eq:xxz_bae}
\left(\frac{\sinh{(v_j+\mathrm{i}\gamma/2)}}{\sinh{(v_j-\mathrm{i}\gamma/2)}}\right)^N=\prod_{k\neq j}^K \frac{\sinh{(v_j-v_k+\mathrm{i}\gamma)}}{\sinh{(v_j-v_k-\mathrm{i}\gamma)}}.
\end{align}
Solutions to these equations are called Bethe roots.
Given a set of $K$ Bethe roots $\{v_1,\dots,v_K\}$, the energy of the corresponding eigenstate is \cite{Miao2021}
\begin{align}
\begin{split}
\label{eq:xxz_bae_ener}
E&= \frac{\hbar^2}{4}\Delta N - J\sum_{j=1}^K\frac{\hbar^2\sin^2{\gamma}}{2\sinh{(v_j+i\gamma/2)}\sinh{(v_j-i\gamma/2)}}
\\
&=
\frac{\hbar^2}{4}\Delta N - \hbar^2 \sum_{j=1}^K\frac{J^2 - \Delta^2}{\cosh(2v_j) J - \Delta}
.
\end{split}
\end{align}

\subsection{Phantom modes and phantom helices}
\label{sec:phantom}

From the structure of the energy expression in Eq.~\eqref{eq:xxz_bae_ener}, we see that the energy is formally additive in the Bethe roots.
Of course adding a Bethe root has an effect on all other roots due to the nonlinear nature of the Bethe ansatz equations.
Nevertheless, we can entertain the idea of adding zero-energy modes to the fully polarized state, i.e., $B(v)\ket{\Omega}$ where $B$ generates a one-magnon Bethe state.
This is the case if and only if the real part of the rapidity $v$ is $\pm \infty$.
For the XXZ chain at roots of unity, Ref.~\cite{Popkov2021} found a string solution of zero modes to the Bethe ansatz equations~\eqref{eq:xxz_bae}.
``At roots of unity" refers to anisotropies of the form
$\Delta = \frac{1}{2} (q + q^{-1})$ with $q = e^{\mathrm{i}\gamma} \in \mathbf{C} \setminus \{ 0 \}$ being a root of unity.
In the case of Ref.~\cite{Popkov2021}, this is $\gamma = 2\pi n / N$.
Their string solution reads
\begin{equation}
\label{eq:phatomroots}
    \mu_p = \pm \infty + \mathrm{i} \pi \frac{m}{K} \quad \text{for } m =1,2,\dots K.
\end{equation}
This string solves the Bethe ansatz equations~\eqref{eq:xxz_bae}, which remain well-defined despite the infinite real parts, and the state $B(\mu_{1})\dots B(\mu_{M})\ket{\Omega}$ is degenerate with the reference state $\ket{\Omega}$.
In fact, superpositions of the form
\begin{equation}
\label{eq:phantomhelix}
    \ket{\vartheta_1, \varphi_1} \otimes \dots \otimes \ket{\vartheta_N, \varphi_N}
    =
    \sum_{K=0}^N c_K  B(\mu_{1})\dots B(\mu_{K})\ket{\Omega}
\end{equation}
are product states for appropriate non-zero choices of the coefficients $c_K$ \cite{Popkov2021}.
Here,
\begin{equation}
\label{eq:Blochstate}
    \ket{\vartheta_i, \varphi_i} = \cos\left(\frac{\vartheta_i}{2}\right) e^{-\mathrm{i} \frac{\varphi_i}{2}}\ket{\uparrow} + \sin\left(\frac{\vartheta_i}{2}\right) e^{\mathrm{i} \frac{\varphi_i}{2}}\ket{\downarrow},
\end{equation}
with $\Theta \equiv \vartheta_i$ and $\varphi_{i+1}-\varphi_{i} = \pm \gamma$ for all $i=1,\dots N$ ($N+1 \equiv 1$).
The roots in Eq.~\eqref{eq:phatomroots} have been dubbed phantom roots and the product eigenstate in Eq.~\eqref{eq:phantomhelix} is called a phantom helix since it rotates in the easy-plane with a fixed pitch angle.
Also note that the phantom modes all carry the same momentum $\pm\gamma$ which is unusual since for regular Bethe modes there typically is a generalized exclusion principle \cite{Korepin1993}.
The zero modes condense at the same momentum in the spirit of Sec.~\ref{sec:spincoherent}.
In that light, the condition $\gamma = 2\pi n / N$ can be interpreted as a periodic closure condition of the helix.
Indeed, it can be checked that the phantom roots in Eq.~\eqref{eq:phatomroots} give the spin helix projected onto the $K^\text{th}$ magnetization sector when inserted into Eq.~\eqref{eq:BetheAnsatz}.
The exponential loses the dependence on the permutation.
Hence, the coefficient $a(n_1,\cdots,n_K)$ factorizes.
As $A_p$ does not depend on $n_1,\cdots,n_K$, the sum $\sum_{p \in \mathfrak{S}_K}A_p$ is merely a prefactor.
Though, care is needed as this term might vanish in the root-of-unity case.
Nevertheless, the normalized state takes the form
\begin{equation}
\label{eq:ExplicitPhantomState}
    \ket{\Psi} \propto\sum_{1\leq n_1<\dots<n_K\leq N}\exp\left(\mathrm{i} \gamma \sum_{j=1}^K n_j \right)\ket{n_1,\dots,n_K},
\end{equation}
which corresponds to Eq.~\eqref{eq:projectedState} in the case of spin-$1/2$.

We can also consider mixtures of $r$ regular Bethe roots $v_i$ and $K-r$ phantom roots $\mu_m$.
This requires the modified closure condition $\gamma = 2\pi n / (N-2r)$ and with the same ansatz as in Eq.~\eqref{eq:phatomroots} for $m =1, \dots K-r$, we get the reduced Bethe ansatz equations \cite{Popkov2021}
\begin{align}
\begin{split}
\label{eq:xxz_bae_reduced}
&\left(\frac{\sinh{(v_j+\mathrm{i}\gamma/2)}}{\sinh{(v_j-\mathrm{i}\gamma/2)}}\right)^N
\\
&=
e^{\pm 2\mathrm{i}\gamma(K-r)}
\prod_{k\neq j}^r\frac{\sinh{(v_j-v_k+\mathrm{i}\gamma)}}{\sinh{(v_j-v_k-\mathrm{i}\gamma)}}.
\end{split}
\end{align}
As noted by Ref.~\cite{Popkov2021}, this equation is structurally similar to the Bethe ansatz equations for 
twisted boundary conditions.
Based on the findings of Ref.~\cite{Pinet_2022}, we were able to make this connection precise and employ this to determine the degeneracy of root-of-unity XXZ chains at the product state energy $E=\hbar^2 \Delta N /4$.

We conclude by making some comments on the case of open boundary conditions.
In addition to the bulk Bethe equations, the Bethe states need to fulfill certain reflection equations.
Boundary fields can be included in the Bethe ansatz following an approach by Sklyanin \cite{Sklyanin1988}.
This approach uses reflection matrices $K_\pm$, one for each end, to represent the boundary conditions.
Within the algebraic Bethe ansatz \cite{Faddeev1996}, Bethe states and eigenenergies are derived from a monodromy matrix and a transfer matrix constructed from a solution to the Yang--Baxter equation, the $R$-matrix~\cite{Yang1967}.
The reflection matrices give integrable boundary conditions if certain commutation relations with the $R$-matrix are fulfilled \cite{Sklyanin1988}.
The remainder of the algebraic Bethe ansatz remains similar with the exception that the choice of a reference state to construct the Bethe states requires more care.
Also, there is no $U(1)$ symmetry in general.
Hence, the construction forces us to always consider $N$ Bethe roots which makes both analytic and numerical computations less feasible.
The transfer matrix derived from the new monodromy matrix is also known as the double-row transfer matrix.
Ref.~\cite{Sklyanin1988} derived the Bethe ansatz equations for boundary fields along the anisotropy axis.
For a subset of off-diagonal boundary fields, i.e., for the reflection matrix $K_\pm $ having non-zero off-diagonal matrix elements, which break the $U(1)$ symmetry (diagonal terms produce boundary fields along the anisotropy axis).
Ref.~\cite{Cao2003} uses a gauge transformation to obtain a Bethe ansatz solution.
Considering the following parametrization of the boundary fields
\begin{align}
    \mathbf{B}_1 &=
    \mathrm{i} JS \sin(\gamma)
    \begin{pmatrix}
        \csch(\alpha_-) \sech(\beta_-) \cosh(\theta_-) \\
        \mathrm{i} \csch(\alpha_-) \sech(\beta_-) \sinh(\theta_-) \\
        \coth(\alpha_-) \tanh(\beta_-)
    \end{pmatrix},
    \\
    \mathbf{B}_N &=
    \mathrm{i} JS \sin(\gamma)
    \begin{pmatrix}
        \csch(\alpha_+) \sech(\beta_+) \cosh(\theta_+) \\
        \mathrm{i} \csch(\alpha_+) \sech(\beta_+) \sinh(\theta_+) \\
        \coth(\alpha_+) \tanh(\beta_+)
    \end{pmatrix},
\end{align}
there exists Bethe ansatz solutions for the boundary parameters constrained by
\begin{equation}
\label{eq:boundaryConstraint}
	\alpha_+ + \alpha_- + \beta_+ + \beta_- \equiv \pm (\theta_- - \theta_+) + \mathrm{i} k \gamma \quad (\operatorname{mod} \ 2\pi \mathrm{i})
\end{equation}
with $k \in \{-N+1, ..., N-1\}$ and $k$ is odd/even when $N$ is odd/even.
Solutions for precisely these boundary fields have been obtained by a number of different methods \cite{Cao2003,Nepomechie2002,Nepomechie2003,Nepomechie2004,Cao2013}.
In fact, these conditions are also permissible fields for the existence of product eigenstates, see Sec.~\ref{sec:MagneticFields}.
Ref.~\cite{Popkov2021} expands the idea of phantom roots to this case as well, thereby finding some of the solutions presented in Sec.~\ref{sec:openchain}.

For general boundary fields, the algebraic Bethe ansatz does not construct the eigenstates due to the absence of a reference state.
Nevertheless, the system remains integrable for arbitrary boundary fields, i.e., its transfer matrix still generates an infinite number of local conserved charges~\cite{Sklyanin1988}.
There are two alternative approaches to obtain exact solutions.
The ideas of Ref.~\cite{Cao2003} have been expanded to the off-diagonal Bethe ansatz~\cite{Wang2015} that does not necessitate the constraint~\eqref{eq:boundaryConstraint}.
Another method that does not rely on fine-tuned boundary fields is the functional Bethe ansatz and the separation of variables method~\cite{Sklyanin1992,Sklyanin1995}.
These methods were applied to the open XXX~\cite{Frahm2008,Frahm2011} and the XXZ chain~\cite{Niccoli2012,Faldella2014,Kitanine2014}.

\section{Lower bounds on the nullspace degeneracy in XX models}
\label{sec:Nullspace}

In the particular case of the XX model, the $\varepsilon$-space is its nullspace.
Lower bounds on the nullspace degeneracy of these models are known to originate from an interplay between sublattice symmetry and inversion symmetry \cite{Sutherland1986,Lieb1989,Schecter2018,Karle2021}.
The XX models that we discussed are both bipartite and centrosymmetric, so both symmetries are present.
Sublattice symmetries are also called chiral symmetries.
In this section, we derive lower bounds for general spin-$s$ and show that the degeneracy scales exponentially with the system size.
This is an improvement over the lower bound due to the presence of product eigenstates.
Their degeneracy scales with the boundary circumference rather than the area of the model.
We further find that for integer spin, the lower bound does not rely on the inversion symmetry but stems from the sublattice symmetry alone.
In our calculation, we follow Sec.~I in the Supplemental Material to Ref.~\cite{Karle2021}, which derives the result for the special case of spin-$1/2$, and generalize the approach to arbitrary spin quantum numbers.
Note that the counting argument in Sec.~\ref{sec:Inversion} adapts an idea going back to Ref.~\cite{Sutherland1986}.

\subsection{Sublattice symmetry}
\label{sec:Sublattice}

Consider a bipartite graph $(V, E)$, i.e., the set of vertices decomposes into two disjoint sets $V=A\cup B$ such that there are no edges in $E$ that connect any vertices within $A$ or within $B$.
We assume $V$, $A$ and $B$ to be all non-empty.
For a spin-$s$ XX Hamiltonian
\begin{equation}
    H = J \sum_{\{i,j\} \in E} \left( S^x_i S^x_j + S^y_i S^y_j \right)
\end{equation}
with interaction constant $J\in\mathbf{R}$, there is a sublattice symmetry, also called chiral symmetry, given by rotations on sublattice $A$ (equivalently $B$) by $180^\circ$ in the $x$-$y$-plane.
That is 
\begin{equation}
    \Gamma = \prod_{i \in A} e^{- \frac{\mathrm{i}}{\hbar} \pi \left(S^z_i - \hbar s\right)},
\end{equation}
and $\Gamma$ acts like
\begin{align}
\begin{split}
   &\Gamma^\dagger S_i^x \Gamma = - S^x_i, \quad \Gamma^\dagger S_i^y \Gamma = - S^y_i, \quad \Gamma^\dagger S_i^z \Gamma = S^z_i \\
   &\text{for } i \in A \text{ and}
   \\
   &\Gamma^\dagger S_i^x \Gamma = S^x_i, \quad \Gamma^\dagger S_i^y \Gamma =  S^y_i, \quad \Gamma^\dagger S_i^z \Gamma = S^z_i \\
   &\text{for } i \in B.
\end{split}
\end{align}
Note that $\Gamma$ is both unitary, i.e., $\Gamma^\dagger \Gamma = \Gamma \Gamma^\dagger = 1$, and hermitian, i.e., $\Gamma=\Gamma^\dagger$.
It is a sublattice symmetry since it anticommutes with the Hamiltonian
\begin{equation}
    \{H, \Gamma\} = 0 \quad \iff \quad \Gamma^\dagger H \Gamma = - H.
\end{equation}
A consequence is that for every eigenvector $\ket{\psi}$ with eigenvalue $\varepsilon$, there is an eigenvector $\Gamma\ket{\psi}$ with an eigenvalue of opposite sign $-\varepsilon$.
As a side remark, the product eigenstates of the XX model transform under the sublattice symmetry to another product eigenstate with inverted Kirchhoff orientation.
The sublattice symmetry operator $\Gamma$ squares to one, $\Gamma^2=1$.
Hence, it has eigenvalues $\pm1$ and the projectors onto eigenspaces are
\begin{equation}
    P_\pm = \frac{1 \pm \Gamma}{2}.
\end{equation}
This is directly derived from the spectral decomposition $\Gamma= P_+ - P_-$ and the projector properties $P_\pm ^2 = P_\pm = P_\pm^\dagger$ as well as $1= P_+ + P_-$.
The sublattice symmetry anti-block-diagonalizes the Hamiltonian, i.e.,
\begin{equation}
    H = P_+ H P_- + P_-H P_+ =
    \begin{pmatrix}
        0 & W^\dagger \\
        W & 0
    \end{pmatrix}.
\end{equation}
This follows from
\begin{equation}
    P_\pm H P_\pm = \frac{1 \pm \Gamma}{2} H \frac{1 \pm \Gamma}{2} = \frac{1}{4} (H \pm \{H, \Gamma\} + \Gamma H\Gamma) = 0.
\end{equation}
We next make an estimate for the dimension of the nullspace of $H$.
Consider
\begin{align}
\begin{split}
    &H v =
    \begin{pmatrix}
        0 & W^\dagger \\
        W & 0
    \end{pmatrix}
    \begin{pmatrix}
        x \\
        y
    \end{pmatrix}
    = 0
    \\
    &\iff
    \quad
    Wx = 0 \text{ and } W^\dagger y = 0.
\end{split}
\end{align}
By that, we have
\begin{equation}
    \dimker{H} = \dimker{W} + \dimker{W^\dagger}.
\end{equation}
Introduce the notation
\begin{align}
    \label{eq:nullity}
    \dimker{K} &= \operatorname{null}(K),
    \\
    \label{eq:rank}
    \dimim{K} &= \operatorname{rk}(K),
    \\
    \dimim{P_\pm} &= d_\pm.
\end{align}
The dimension of the kernel in Eq.~\eqref{eq:nullity} is the nullity, and the dimension of the image in Eq.~\eqref{eq:rank} is the rank of the matrix $K$.
They are connected to the dimension of the domain $D(K)$ of $K$ via the rank-nullity theorem
\begin{equation}
    \operatorname{dim} D(K) = \operatorname{rk} (K) + \operatorname{null} (K).
\end{equation}
In the case of $K=H$, its domain is the entire Hilbert space $\mathcal{H} = \mathbf{C}^{(2s+1)\abs{V}}$.
Note that
\begin{align}
    W:& \quad \operatorname{im} P_+ \to \operatorname{im} P_- \quad \text{and}
    \\
    W^\dagger:& \quad \operatorname{im} P_- \to \operatorname{im} P_+.
\end{align}
Using $\operatorname{ker}W^\dagger = (\operatorname{im} W)^\perp$ with the orthogonal complement $\perp$, we have
\begin{align}
\begin{split}
\label{eq:chiralLowerboundestimate}
    \operatorname{null} (H) &= \operatorname{null}(W) + \operatorname{null} (W^\dagger)
    \\
    &= \operatorname{null}(W) + \operatorname{dim}(\operatorname{im} W)^\perp
    \\
    &= \operatorname{null}(W) + d_- - \operatorname{rk} (W)
    \\
    &=
    d_+ - \operatorname{rk} (W) + d_- - \operatorname{rk} (W)
    \\
    &\geq d_+ + d_- -(d_+ + d_- - \abs{d_+ - d_-})
    \\
    &= \abs{d_+ - d_-}.
\end{split}
\end{align}
We have used
\begin{equation}
    2\operatorname{rk}(W)\leq 2\operatorname{min}(d_+, d_-) = d_+ + d_- - \abs{d_+ - d_-}.
\end{equation}
This means that a lower bound of the nullspace dimension is given by the difference in the number of positive and negative eigenvalues of $\Gamma$~\cite{Sutherland1986,Lieb1989}.
Now, consider the basis states
\begin{equation}
\label{eq:computationalbasis}
    \ket{n_1, \dots ,n_\abs{V}} \propto \left( S_1^-\right)^{n_1} \cdots \left( S_\abs{V}^-\right)^{n_\abs{V}} \ket{\Omega}
\end{equation}
with $\ket{\Omega}$ the maximal-spin state and $0\leq n_i \leq 2s$.
This is an eigenbasis of $\Gamma$
\begin{equation}
    \Gamma \ket{n_1, \dots ,n_\abs{V}} = (-1)^{\sum_{i\in A} n_i} \ket{n_1, \dots ,n_\abs{V}}.
\end{equation}
We get positive eigenvalues if the sum $\sum_{i\in A} n_i$ is even, and negative eigenvalues if the sum is odd.
Thus, we only need to count the number of possibilities for odd and even sums, $c_-$ and $c_+$, respectively.
Since the exponents for the $B$ spins do not affect the prefactor, we get as the dimension of the eigenspaces $d_\pm = c_\pm (2s+1)^\abs{B}$.
The exponent $n_i$ can take $2s+1$ values, $g$ are even, $u$ are odd.
For integer spin $s$, $g=u +1 =s +1$.
And for half-integer spin $s$, $g=u =s+\frac{1}{2}$.
For two odd numbers the sum is even, the same is true for two even numbers.
Mixed odd-even sums are odd.
For two exponents the number of even sums $n_1+n_2$ is $g^2 + u^2$, the first term is the number of combinations for both $n_i$ even, the second term is the number of combinations for both odd.
Similarly, the number of odd sums is $gu+ug=2ug$.
In fact, consider the generating functions
\begin{equation}
    f(X) = (g+uX)^\abs{A}.
\end{equation}
The coefficients for even powers of $X$ sum to the number of even sums $\sum_{i\in A} n_i$, and for odd powers, we obtain the number of odd sums.
We get
\begin{align}
\begin{split}
    c_\pm &= \frac{f(1) \pm f(-1)}{2} = \frac{(g+u)^\abs{A} \pm (g-u)^\abs{A}}{2} \\
    &= \frac{(2s+1)^\abs{A} \pm \delta(s)}{2}.
\end{split}
\end{align}
The function $\delta(s)$ is $0$ for half-integer spin and $1$ for integer spin.
In total, we obtain for the lower bound
\begin{equation}
\label{eq:chiralLowerBound}
    \operatorname{null} (H) \geq \delta(s) (2s+1)^\abs{B}.
\end{equation}
For integer spin, the nullspace dimension is exponential in the size of sublattice $B$.
For half-integer spin, the sublattice symmetry does not yield a non-trivial lower bound.
We need additional symmetry for that.

\subsection{Inversion symmetry}
\label{sec:Inversion}

We can define an inversion symmetry in the following way.
Consider a permutation of the vertices $p$ that only  exchanges pairs of vertices and respects the interactions in the graph, i.e., for two interacting spins $\{i, j\}$ the permuted pair $\{p(i), p(j)\}$ has the same interaction term, $h_{ij} = h_{p(i)p(j)}$.
Such a permutation is called an inversion and satisfies $p^2 =\operatorname{id}$.
The inversion defines an operator $I$ via
\begin{equation}
    I \ket{n_1, \dots ,n_\abs{V}} = \ket{n_{p(1)}, \dots ,n_{p(\abs{V})}}.
\end{equation}
Note that $I =I^\dagger$ and $I^2 = 1$.
By construction, inversion leaves the Hamiltonian invariant
\begin{align}
\begin{split}
    &I^\dagger H I = J \sum_{\{i,j\} \in E} \left( S^x_{p(i)} S^x_{p(j)} + S^y_{p(i)} S^y_{p(j)} \right) = H
    \\
    &\iff \quad [H, I] = 0.
\end{split}
\end{align}
Yet again, there are only two eigenvalues $\pm1$ with projectors
\begin{equation}
    \Pi_\pm = \frac{1\pm I}{2}.
\end{equation}
This time the Hamiltonian is block-diagonalized, i.e.,
\begin{equation}
    H = \Pi_+ H \Pi_+ + \Pi_- H \Pi_-
    =
    \begin{pmatrix}
        H_\text{even} & 0 \\  0 & H_\text{odd} 
    \end{pmatrix}.
\end{equation}
We make two further assumptions.
First, we assume that the inversion is maximal in the sense that, for an even number of vertices, all vertices are transposed with a partner and, for an odd number of vertices, at most one vertex is not transposed.
This is crucial to maximize the lower bound.
The second assumption is that the inversion only happens within sublattices, i.e., only pairs from the same sublattice get transposed.
This implies that the sublattice and inversion symmetry commute
\begin{equation}
    [S, I] =0.
\end{equation}
Hence, there is a common basis of eigenvectors and the Hamiltonian can be written as
\begin{equation}
    H =
    \begin{pmatrix}
        0 & W_\text{even}^\dagger & 0 & 0 \\
        W_\text{even} & 0 & 0 & 0 \\
        0 & 0 & 0 & W_\text{odd}^\dagger \\
        0 & 0 & W_\text{odd} & 0 \\
    \end{pmatrix}.
\end{equation}
Similar to Eq.~\eqref{eq:chiralLowerboundestimate} in Sec.~\ref{sec:Sublattice}, we obtain a lower bound
\begin{equation}
\label{eq:InversionLowerBound}
    \operatorname{null} (H) \geq \abs{d_+^\text{even} - d_-^\text{even}} +  \abs{d_+^\text{odd} - d_-^\text{odd}}.
\end{equation}
The key to computing this lower bound is to understand the number of states that is invariant under inversion, i.e.,
\begin{equation}
    I \ket{n_1, \dots ,n_\abs{V}} = \ket{n_{p(1)}, \dots ,n_{p(\abs{V})}} \stackrel{!}{=} \ket{n_1, \dots ,n_\abs{V}}.
\end{equation}
Such states have even parity.
What is their eigenvalue for $S$?
If $\abs{A}$ is even, all exponents appear twice in  $\sum_{i \in A}n_i$.
Hence, the sum is an even number and has eigenvalue $+1$.
For an odd number $\abs{A}$, it can be $\pm 1$ depending on the parity of the unpaired exponent.
Let us concentrate first on the even $\abs{A}$ case.
There are $\nu =(2s+1)^\frac{\abs{V}}{2}$ $I$-invariant basis states for even $\abs{V}$, and $\nu =(2s+1)^\frac{\abs{V}+1}{2}$ for odd $\abs{V}$.
Note that $I$ maps basis states to basis states.
Hence, all states with
\begin{equation}
    I \ket{n_1, \dots ,n_\abs{V}} \neq \ket{n_1, \dots ,n_\abs{V}}
\end{equation}
can be decomposed to non-vanishing even and odd parity states
\begin{equation}
    \ket{n_1, \dots ,n_\abs{V}} = \frac{1+I}{2} \ket{n_1, \dots ,n_\abs{V}} + \frac{1-I}{2} \ket{n_1, \dots ,n_\abs{V}}.
\end{equation}
Note that the basis state $I \ket{n_1, \dots ,n_\abs{V}}$ has the decomposition
\begin{equation}
    I\ket{n_1, \dots ,n_\abs{V}} = \frac{1+I}{2} \ket{n_1, \dots ,n_\abs{V}} - \frac{1-I}{2} \ket{n_1, \dots ,n_\abs{V}}.
\end{equation}
The non-invariant states give rise to equal numbers of additional even and odd parity states.
The total numbers only differ by the number of invariant states, we have
\begin{align}
\label{eq:paritychiralityconstrains}
    \begin{matrix}
        d_+ = d_+^\text{even} + d_+^\text{odd}, & \nu = d_+^\text{even} - d_+^\text{odd}, \\
        d_- = d_-^\text{even} + d_-^\text{odd}, & 0 = d_-^\text{even} - d_-^\text{odd}.
    \end{matrix}
\end{align}
This results in the lower bound
\begin{align}
\begin{split}
    \operatorname{null} (H)
    &\geq
    \abs{d_+^\text{even} - d_-^\text{even}} +  \abs{d_+^\text{odd} - d_-^\text{odd}}
    \\
    &= \abs{\frac{d_+ + \nu}{2} - \frac{d_-}{2}} + \abs{\frac{d_+ - \nu}{2} - \frac{d_-}{2}}
    \\
    &= \operatorname{max}\left(\abs{d_+ - d_-}, \nu\right)
    \\
    &= \operatorname{max}\left(\delta(s) (2s+1)^\abs{B}, (2s+1)^\frac{\abs{V}+\delta(\abs{V})}{2}\right)
    \\
    &= (2s+1)^{\operatorname{max}\left(\frac{\abs{V}+\delta(\abs{V})}{2}, \delta(s) \abs{B}\right)}.
\end{split}
\end{align}
Here, $\delta(\abs{V})$ is $0$ for even $\abs{V}$ and $1$ for odd $\abs{V}$, and $\delta(s)$ remains as in the previous section.
In any case, the degeneracy of the nullspace is exponential in the number of spins and hence an extensive quantity.

Finally, let us discuss the case of $\abs{A}$ odd.
There, the $I$-invariant states can be of any chirality.
In fact, there are $\nu_g = g (2s+1)^\frac{\abs{V}-1}{2}$ even parity states and $\nu_u = u (2s+1)^\frac{\abs{V}-1}{2}$ odd parity states, where $g+u = 2s+1$ and $g-u = \delta(s)$.
Note that before, we assumed for the inversion that there is at most one unpaired spin.
Hence, $\abs{V}$ is odd in this case.
Similar to Eq.~\eqref{eq:paritychiralityconstrains}, we obtain
\begin{align}
    \begin{matrix}
        d_+ = d_+^\text{even} + d_+^\text{odd}, & \nu_g = d_+^\text{even} - d_+^\text{odd}, \\
        d_- = d_-^\text{even} + d_-^\text{odd}, & \nu_u = d_-^\text{even} - d_-^\text{odd}.
    \end{matrix}
\end{align}
And therefore,
\begin{align}
\begin{split}
    \operatorname{null} (H)
    &\geq
    \abs{d_+^\text{even} - d_-^\text{even}} +  \abs{d_+^\text{odd} - d_-^\text{odd}}
    \\
    &= \abs{\frac{d_+ + \nu_g}{2} - \frac{d_- + \nu_u}{2}} + \abs{\frac{d_+ - \nu_g}{2} - \frac{d_- - \nu_u}{2}}
    \\
    &= \operatorname{max}\left(\abs{d_+ - d_-}, \abs{\nu_g - \nu_u}\right)
    \\
    &= \operatorname{max}\left(\delta(s) (2s+1)^\abs{B}, \abs{g-u}(2s+1)^\frac{\abs{V}-1}{2}\right)
    \\
    &= \delta(s) (2s+1)^{\operatorname{max}\left(\frac{\abs{V}-1}{2}, \abs{B}\right)}.
\end{split}
\end{align}
This does not improve the lower bound.
Recall that similar to Sec.~\ref{sec:Sublattice}, there is also a sublattice symmetry for $B$ and hence another lower bound.
Noting that $\abs{A} +\abs{B} =\abs{V}$ and by the assumptions we made on the inversion symmetry, one sublattice needs to be of even cardinality.
This is because the inversion exchanges spins only within the sublattice and we required there to be at most one spin that is a fix point of the inversion.
We always have a lower bound from the even sublattice.
Thus, we get a general lower bound
\begin{equation}
    \operatorname{null} (H)
    \geq (2s+1)^{\operatorname{min}(\abs{A}, \abs{B})},
\end{equation}
and for even $\abs{V}$, this improves to 
\begin{equation}
    \operatorname{null} (H)
    \geq (2s+1)^{\frac{\abs{V}}{2}}.
\end{equation}
For integer spin, a superior lower bound is 
\begin{equation}
    \operatorname{null} (H)
    \geq (2s+1)^{\operatorname{max}(\abs{A}, \abs{B})},
\end{equation}
which is the same as Eq.~\eqref{eq:chiralLowerBound} and, hence,
 does not rely on inversion symmetry.

Let us note that this lower bound is far from saturated in numerical results of the degeneracy \cite{Gerken2025}.
One reason for this are additional spatial symmetries.
In fact, we can obtain improved lower bounds by dropping the maximality condition on $I$ that there is at most one spin unaffected by the transpositions.
E.g., the square lattice with zig-zag boundary has a mirror symmetry.
This is again a combination of pairwise transpositions.
Yet, there are many unchanged spins along the mirroring axis.
 Such involutions yield larger degeneracy.
 The diamond chain is an extreme example.
 It has an inversion symmetry for the individual diamonds mirroring the unsuspended spins on the sides of the diamond.
 So, let us consider a general involution $I$ again only acting by pairwise transposition within the sublattices.
 There are $\abs{F}$ fixed spins under this involution, their vertices form the set $F$, and there are $P = (\abs{V} - \abs{F} )/2$ transposition invariant pairs.
 The invariant states are of the form
 \begin{equation}
     \ket{n_1, \dots ,n_P,n_P, \dots, n_1, m_1, \dots m_F},
 \end{equation}
 where $0\leq n_i, m_i\leq 2s$.
 There are $\nu = (2s+1)^{P+\abs{F}} = (2s+1)^{(\abs{V}+\abs{F}) /2}$ states of this form.
 They have the $S$-eigenvalues $(-1)^{\sum_{i\in A\cap F} m_i}$.
 The number of states with eigenvalue $\pm 1$ is $\nu_\pm = \frac{1}{2}((2s+1)^\abs{A\cap F} \pm \delta(s)) (2s+1)^{\abs{B\cap F} + (\abs{V} - \abs{F} )/2}$.
 Applying the inequality Eq.~\eqref{eq:InversionLowerBound}, we obtain the bound
 \begin{align}
\begin{split}
    \operatorname{null} (H)
    &\geq
    \abs{d_+^\text{even} - d_-^\text{even}} +  \abs{d_+^\text{odd} - d_-^\text{odd}}
    \\
    &= \abs{\frac{d_+ + \nu_+}{2} - \frac{d_- + \nu_-}{2}} + \abs{\frac{d_+ - \nu_+}{2} - \frac{d_- - \nu_-}{2}}
    \\
    &= \operatorname{max}\left(\abs{d_+ - d_-}, \abs{\nu_+ - \nu_-}\right)
    \\
    &= \delta(s)(2s+1)^{\operatorname{max}\left( \abs{B\cap F} + \frac{\abs{V} -\abs{F}}{2}, \abs{B}\right)}.
\end{split}
\end{align}
Taking into account that there are two sublattice symmetries for $A$ and $B$, the lower bound is
\begin{align}
\begin{split}
    &\operatorname{null} (H)
    \\
    &\geq \delta(s)(2s+1)^{\operatorname{max}\left( \abs{A}, \abs{B}, \abs{B\cap F} + \frac{\abs{V} -\abs{F}}{2}, \abs{A\cap F} + \frac{\abs{V} -\abs{F}}{2} \right)}
    \\
    &=\delta(s)(2s+1)^{\frac{\abs{V}}{2} + \frac{1}{2} \operatorname{max}\left( \abs{\abs{A} - \abs{B}},  \abs{\abs{B\cap F} -\abs{A\cap F}}\right)}.
\end{split}
\end{align}
For integer spin, we see that inversion symmetric systems with a large number of fixed points $\abs{F}$ concentrated in one sublattice are generally more degenerate.

Exact diagonalization for small square lattices shows that these lower bounds are not saturated \cite{Gerken2025}.
Product eigenstates also do not make up for the discrepancy.
This hints at an algebraic origin of the degeneracy beyond sublattice and inversion symmetry.
Often, the non-saturation of such a lower bound is characteristic for integrable models \cite{HeilmannLieb1971,Yuzbashyan2002}.
Though finding such a structure is beyond the scope of this article.
Another factor is the degeneracy when going away from the XX limit, $\Delta=0$.
There, some degeneracy remains despite a broken sublattice symmetry \cite{Gerken2025}.
This degeneracy may be due to additional spatial symmetries of the underlying lattice.
Especially for the diamond chain, this is significant and is a leverage point for exact studies \cite{Sutherland1983}.


\begin{thebibliography}{275}%
\makeatletter
\providecommand \@ifxundefined [1]{%
 \@ifx{#1\undefined}
}%
\providecommand \@ifnum [1]{%
 \ifnum #1\expandafter \@firstoftwo
 \else \expandafter \@secondoftwo
 \fi
}%
\providecommand \@ifx [1]{%
 \ifx #1\expandafter \@firstoftwo
 \else \expandafter \@secondoftwo
 \fi
}%
\providecommand \natexlab [1]{#1}%
\providecommand \enquote  [1]{``#1''}%
\providecommand \bibnamefont  [1]{#1}%
\providecommand \bibfnamefont [1]{#1}%
\providecommand \citenamefont [1]{#1}%
\providecommand \href@noop [0]{\@secondoftwo}%
\providecommand \href [0]{\begingroup \@sanitize@url \@href}%
\providecommand \@href[1]{\@@startlink{#1}\@@href}%
\providecommand \@@href[1]{\endgroup#1\@@endlink}%
\providecommand \@sanitize@url [0]{\catcode `\\12\catcode `\$12\catcode
  `\&12\catcode `\#12\catcode `\^12\catcode `\_12\catcode `\%12\relax}%
\providecommand \@@startlink[1]{}%
\providecommand \@@endlink[0]{}%
\providecommand \url  [0]{\begingroup\@sanitize@url \@url }%
\providecommand \@url [1]{\endgroup\@href {#1}{\urlprefix }}%
\providecommand \urlprefix  [0]{URL }%
\providecommand \Eprint [0]{\href }%
\providecommand \doibase [0]{https://doi.org/}%
\providecommand \selectlanguage [0]{\@gobble}%
\providecommand \bibinfo  [0]{\@secondoftwo}%
\providecommand \bibfield  [0]{\@secondoftwo}%
\providecommand \translation [1]{[#1]}%
\providecommand \BibitemOpen [0]{}%
\providecommand \bibitemStop [0]{}%
\providecommand \bibitemNoStop [0]{.\EOS\space}%
\providecommand \EOS [0]{\spacefactor3000\relax}%
\providecommand \BibitemShut  [1]{\csname bibitem#1\endcsname}%
\let\auto@bib@innerbib\@empty
\bibitem [{\citenamefont {Baxter}(1982)}]{Baxter1982}%
  \BibitemOpen
  \bibfield  {author} {\bibinfo {author} {\bibfnamefont {R.~J.}\ \bibnamefont
  {Baxter}},\ }\href@noop {} {\emph {\bibinfo {title} {Exactly Solved Models in
  Statistical Mechanics}}}\ (\bibinfo  {publisher} {Academic Press},\ \bibinfo
  {address} {London},\ \bibinfo {year} {1982})\ \bibinfo {note}
  {{C}h.~1}\BibitemShut {NoStop}%
\bibitem [{\citenamefont {Mattis}(1993)}]{Mattis1993}%
  \BibitemOpen
  \bibfield  {author} {\bibinfo {author} {\bibfnamefont {D.~C.}\ \bibnamefont
  {Mattis}},\ }\href {https://doi.org/10.1142/1666} {\emph {\bibinfo {title}
  {The Many-Body Problem: An Encyclopedia of Exactly Solved Models in One
  Dimension}}}\ (\bibinfo  {publisher} {World Scientific},\ \bibinfo {address}
  {Singapore},\ \bibinfo {year} {1993})\BibitemShut {NoStop}%
\bibitem [{\citenamefont {Heisenberg}(1928)}]{Heisenberg1928}%
  \BibitemOpen
  \bibfield  {author} {\bibinfo {author} {\bibfnamefont {W.}~\bibnamefont
  {Heisenberg}},\ }\bibfield  {title} {\bibinfo {title} {{Zur Theorie des
  Ferromagnetismus}},\ }\href {https://doi.org/10.1007/BF01328601} {\bibfield
  {journal} {\bibinfo  {journal} {Z. Phys.}\ }\textbf {\bibinfo {volume}
  {49}},\ \bibinfo {pages} {619} (\bibinfo {year} {1928})}\BibitemShut
  {NoStop}%
\bibitem [{\citenamefont {Korepin}\ \emph {et~al.}(1993)\citenamefont
  {Korepin}, \citenamefont {Bogoliubov},\ and\ \citenamefont
  {Izergin}}]{Korepin1993}%
  \BibitemOpen
  \bibfield  {author} {\bibinfo {author} {\bibfnamefont {V.~E.}\ \bibnamefont
  {Korepin}}, \bibinfo {author} {\bibfnamefont {N.~M.}\ \bibnamefont
  {Bogoliubov}},\ and\ \bibinfo {author} {\bibfnamefont {A.~G.}\ \bibnamefont
  {Izergin}},\ }\href@noop {} {\emph {\bibinfo {title} {Quantum Inverse
  Scattering Method and Correlation Functions}}}\ (\bibinfo  {publisher}
  {Cambridge University Press, Cambridge},\ \bibinfo {year} {1993})\ \bibinfo
  {note} {{C}h.~2}\BibitemShut {NoStop}%
\bibitem [{\citenamefont {Jordan}\ and\ \citenamefont
  {Wigner}(1928)}]{Jordan1928}%
  \BibitemOpen
  \bibfield  {author} {\bibinfo {author} {\bibfnamefont {P.}~\bibnamefont
  {Jordan}}\ and\ \bibinfo {author} {\bibfnamefont {E.}~\bibnamefont
  {Wigner}},\ }\bibfield  {title} {\bibinfo {title} {{\"U}ber das {P}aulische
  {{\"A}}quivalenzverbot},\ }\href {https://doi.org/10.1007/BF01331938}
  {\bibfield  {journal} {\bibinfo  {journal} {Z. Phys.}\ }\textbf {\bibinfo
  {volume} {47}},\ \bibinfo {pages} {631} (\bibinfo {year} {1928})}\BibitemShut
  {NoStop}%
\bibitem [{\citenamefont {Lieb}\ \emph {et~al.}(1961)\citenamefont {Lieb},
  \citenamefont {Schultz},\ and\ \citenamefont {Mattis}}]{Lieb1961}%
  \BibitemOpen
  \bibfield  {author} {\bibinfo {author} {\bibfnamefont {E.}~\bibnamefont
  {Lieb}}, \bibinfo {author} {\bibfnamefont {T.}~\bibnamefont {Schultz}},\ and\
  \bibinfo {author} {\bibfnamefont {D.}~\bibnamefont {Mattis}},\ }\bibfield
  {title} {\bibinfo {title} {Two soluble models of an antiferromagnetic
  chain},\ }\href
  {https://doi.org/https://doi.org/10.1016/0003-4916(61)90115-4} {\bibfield
  {journal} {\bibinfo  {journal} {Ann. Phys.}\ }\textbf {\bibinfo {volume}
  {16}},\ \bibinfo {pages} {407} (\bibinfo {year} {1961})}\BibitemShut
  {NoStop}%
\bibitem [{\citenamefont {Wen}(2007)}]{Wen2007}%
  \BibitemOpen
  \bibfield  {author} {\bibinfo {author} {\bibfnamefont {X.-G.}\ \bibnamefont
  {Wen}},\ }\href@noop {} {\emph {\bibinfo {title} {Quantum Field Theory of
  Many-Body Systems: {F}rom the Origin of Sound to an Origin of Light and
  Electrons}}}\ (\bibinfo  {publisher} {Oxford University Press},\ \bibinfo
  {address} {Oxford},\ \bibinfo {year} {2007})\ \bibinfo {note}
  {{C}h.~10}\BibitemShut {NoStop}%
\bibitem [{\citenamefont {Kitaev}(2006)}]{Kitaev2006}%
  \BibitemOpen
  \bibfield  {author} {\bibinfo {author} {\bibfnamefont {A.}~\bibnamefont
  {Kitaev}},\ }\bibfield  {title} {\bibinfo {title} {Anyons in an exactly
  solved model and beyond},\ }\href
  {https://doi.org/https://doi.org/10.1016/j.aop.2005.10.005} {\bibfield
  {journal} {\bibinfo  {journal} {Ann. Phys.}\ }\textbf {\bibinfo {volume}
  {321}},\ \bibinfo {pages} {2} (\bibinfo {year} {2006})}\BibitemShut {NoStop}%
\bibitem [{\citenamefont {Beugeling}\ \emph {et~al.}(2015)\citenamefont
  {Beugeling}, \citenamefont {Andreanov},\ and\ \citenamefont
  {Haque}}]{Beugeling2015}%
  \BibitemOpen
  \bibfield  {author} {\bibinfo {author} {\bibfnamefont {W.}~\bibnamefont
  {Beugeling}}, \bibinfo {author} {\bibfnamefont {A.}~\bibnamefont
  {Andreanov}},\ and\ \bibinfo {author} {\bibfnamefont {M.}~\bibnamefont
  {Haque}},\ }\bibfield  {title} {\bibinfo {title} {Global characteristics of
  all eigenstates of local many-body {H}amiltonians: participation ratio and
  entanglement entropy},\ }\href
  {https://doi.org/10.1088/1742-5468/2015/02/P02002} {\bibfield  {journal}
  {\bibinfo  {journal} {J. Stat. Mech.: Theor. Exp.}\ }\textbf {\bibinfo
  {volume} {2015}},\ \bibinfo {pages} {P02002} (\bibinfo {year}
  {2015})}\BibitemShut {NoStop}%
\bibitem [{\citenamefont {LeBlond}\ \emph {et~al.}(2019)\citenamefont
  {LeBlond}, \citenamefont {Mallayya}, \citenamefont {Vidmar},\ and\
  \citenamefont {Rigol}}]{LeBlond2019}%
  \BibitemOpen
  \bibfield  {author} {\bibinfo {author} {\bibfnamefont {T.}~\bibnamefont
  {LeBlond}}, \bibinfo {author} {\bibfnamefont {K.}~\bibnamefont {Mallayya}},
  \bibinfo {author} {\bibfnamefont {L.}~\bibnamefont {Vidmar}},\ and\ \bibinfo
  {author} {\bibfnamefont {M.}~\bibnamefont {Rigol}},\ }\bibfield  {title}
  {\bibinfo {title} {Entanglement and matrix elements of observables in
  interacting integrable systems},\ }\href
  {https://doi.org/10.1103/PhysRevE.100.062134} {\bibfield  {journal} {\bibinfo
   {journal} {Phys. Rev. E}\ }\textbf {\bibinfo {volume} {100}},\ \bibinfo
  {pages} {062134} (\bibinfo {year} {2019})}\BibitemShut {NoStop}%
\bibitem [{\citenamefont {{Van Dyke}}\ \emph {et~al.}(2022)\citenamefont {{Van
  Dyke}}, \citenamefont {Barnes}, \citenamefont {Economou},\ and\ \citenamefont
  {Nepomechie}}]{VanDyke2022}%
  \BibitemOpen
  \bibfield  {author} {\bibinfo {author} {\bibfnamefont {J.~S.}\ \bibnamefont
  {{Van Dyke}}}, \bibinfo {author} {\bibfnamefont {E.}~\bibnamefont {Barnes}},
  \bibinfo {author} {\bibfnamefont {S.~E.}\ \bibnamefont {Economou}},\ and\
  \bibinfo {author} {\bibfnamefont {R.~I.}\ \bibnamefont {Nepomechie}},\
  }\bibfield  {title} {\bibinfo {title} {Preparing exact eigenstates of the
  open {XXZ} chain on a quantum computer},\ }\href
  {https://doi.org/10.1088/1751-8121/ac4640} {\bibfield  {journal} {\bibinfo
  {journal} {J. Phys. A: Math. Theor.}\ }\textbf {\bibinfo {volume} {55}},\
  \bibinfo {pages} {055301} (\bibinfo {year} {2022})}\BibitemShut {NoStop}%
\bibitem [{\citenamefont {Schollw\"ock}(2005)}]{SChollwoeck2005}%
  \BibitemOpen
  \bibfield  {author} {\bibinfo {author} {\bibfnamefont {U.}~\bibnamefont
  {Schollw\"ock}},\ }\bibfield  {title} {\bibinfo {title} {The density-matrix
  renormalization group},\ }\href {https://doi.org/10.1103/RevModPhys.77.259}
  {\bibfield  {journal} {\bibinfo  {journal} {Rev. Mod. Phys.}\ }\textbf
  {\bibinfo {volume} {77}},\ \bibinfo {pages} {259} (\bibinfo {year}
  {2005})}\BibitemShut {NoStop}%
\bibitem [{\citenamefont {Cirac}\ \emph {et~al.}(2021)\citenamefont {Cirac},
  \citenamefont {P\'erez-Garc\'{\i}a}, \citenamefont {Schuch},\ and\
  \citenamefont {Verstraete}}]{Cirac2021}%
  \BibitemOpen
  \bibfield  {author} {\bibinfo {author} {\bibfnamefont {J.~I.}\ \bibnamefont
  {Cirac}}, \bibinfo {author} {\bibfnamefont {D.}~\bibnamefont
  {P\'erez-Garc\'{\i}a}}, \bibinfo {author} {\bibfnamefont {N.}~\bibnamefont
  {Schuch}},\ and\ \bibinfo {author} {\bibfnamefont {F.}~\bibnamefont
  {Verstraete}},\ }\bibfield  {title} {\bibinfo {title} {Matrix product states
  and projected entangled pair states: Concepts, symmetries, theorems},\ }\href
  {https://doi.org/10.1103/RevModPhys.93.045003} {\bibfield  {journal}
  {\bibinfo  {journal} {Rev. Mod. Phys.}\ }\textbf {\bibinfo {volume} {93}},\
  \bibinfo {pages} {045003} (\bibinfo {year} {2021})}\BibitemShut {NoStop}%
\bibitem [{\citenamefont {Serbyn}\ \emph {et~al.}(2021)\citenamefont {Serbyn},
  \citenamefont {Abanin},\ and\ \citenamefont {Papi{\'{c}}}}]{Serbyn2021}%
  \BibitemOpen
  \bibfield  {author} {\bibinfo {author} {\bibfnamefont {M.}~\bibnamefont
  {Serbyn}}, \bibinfo {author} {\bibfnamefont {D.~A.}\ \bibnamefont {Abanin}},\
  and\ \bibinfo {author} {\bibfnamefont {Z.}~\bibnamefont {Papi{\'{c}}}},\
  }\bibfield  {title} {\bibinfo {title} {Quantum many-body scars and weak
  breaking of ergodicity},\ }\href {https://doi.org/10.1038/s41567-021-01230-2}
  {\bibfield  {journal} {\bibinfo  {journal} {Nat. Phys.}\ }\textbf {\bibinfo
  {volume} {17}},\ \bibinfo {pages} {675} (\bibinfo {year} {2021})}\BibitemShut
  {NoStop}%
\bibitem [{\citenamefont {Moudgalya}\ \emph {et~al.}(2022)\citenamefont
  {Moudgalya}, \citenamefont {Bernevig},\ and\ \citenamefont
  {Regnault}}]{Moudgalya2022}%
  \BibitemOpen
  \bibfield  {author} {\bibinfo {author} {\bibfnamefont {S.}~\bibnamefont
  {Moudgalya}}, \bibinfo {author} {\bibfnamefont {B.~A.}\ \bibnamefont
  {Bernevig}},\ and\ \bibinfo {author} {\bibfnamefont {N.}~\bibnamefont
  {Regnault}},\ }\bibfield  {title} {\bibinfo {title} {Quantum many-body scars
  and {Hilbert} space fragmentation: a review of exact results},\ }\href
  {https://doi.org/10.1088/1361-6633/ac73a0} {\bibfield  {journal} {\bibinfo
  {journal} {Rep. Prog. Phys.}\ }\textbf {\bibinfo {volume} {85}},\ \bibinfo
  {pages} {086501} (\bibinfo {year} {2022})}\BibitemShut {NoStop}%
\bibitem [{\citenamefont {Tasaki}(2020)}]{Tasaki2020}%
  \BibitemOpen
  \bibfield  {author} {\bibinfo {author} {\bibfnamefont {H.}~\bibnamefont
  {Tasaki}},\ }\href {https://doi.org/10.1007/978-3-030-41265-4} {\emph
  {\bibinfo {title} {Physics and Mathematics of Quantum Many-Body Systems}}},\
  Graduate Texts in Physics\ (\bibinfo  {publisher} {Springer International
  Publishing},\ \bibinfo {address} {Cham},\ \bibinfo {year} {2020})\ \bibinfo
  {note} {{C}h.~2}\BibitemShut {NoStop}%
\bibitem [{\citenamefont {Gerken}\ \emph {et~al.}(2025)\citenamefont {Gerken},
  \citenamefont {Runkel}, \citenamefont {Schweigert},\ and\ \citenamefont
  {Posske}}]{Gerken2025}%
  \BibitemOpen
  \bibfield  {author} {\bibinfo {author} {\bibfnamefont {F.}~\bibnamefont
  {Gerken}}, \bibinfo {author} {\bibfnamefont {I.}~\bibnamefont {Runkel}},
  \bibinfo {author} {\bibfnamefont {C.}~\bibnamefont {Schweigert}},\ and\
  \bibinfo {author} {\bibfnamefont {T.}~\bibnamefont {Posske}},\ }\bibfield
  {title} {\bibinfo {title} {All product eigenstates in {H}eisenberg models
  from a graphical construction},\ }\href
  {https://doi.org/10.1103/PhysRevResearch.7.L012008} {\bibfield  {journal}
  {\bibinfo  {journal} {Phys. Rev. Res.}\ }\textbf {\bibinfo {volume} {7}},\
  \bibinfo {pages} {L012008} (\bibinfo {year} {2025})}\BibitemShut {NoStop}%
\bibitem [{\citenamefont {Schecter}\ and\ \citenamefont
  {Iadecola}(2019)}]{Schecter2019}%
  \BibitemOpen
  \bibfield  {author} {\bibinfo {author} {\bibfnamefont {M.}~\bibnamefont
  {Schecter}}\ and\ \bibinfo {author} {\bibfnamefont {T.}~\bibnamefont
  {Iadecola}},\ }\bibfield  {title} {\bibinfo {title} {Weak ergodicity breaking
  and quantum many-body scars in spin-1 {XY} magnets},\ }\href
  {https://doi.org/10.1103/PhysRevLett.123.147201} {\bibfield  {journal}
  {\bibinfo  {journal} {Phys. Rev. Lett.}\ }\textbf {\bibinfo {volume} {123}},\
  \bibinfo {pages} {147201} (\bibinfo {year} {2019})}\BibitemShut {NoStop}%
\bibitem [{\citenamefont {Wang}\ and\ \citenamefont {Yuan}(2024)}]{Wang2024}%
  \BibitemOpen
  \bibfield  {author} {\bibinfo {author} {\bibfnamefont {H.-R.}\ \bibnamefont
  {Wang}}\ and\ \bibinfo {author} {\bibfnamefont {D.}~\bibnamefont {Yuan}},\
  }\href {https://arxiv.org/abs/2403.14755} {\bibinfo {title} {Generalized spin
  helix states as quantum many-body scars in partially integrable models}}
  (\bibinfo {year} {2024}),\ \Eprint {https://arxiv.org/abs/2403.14755}
  {arXiv:2403.14755 [quant-ph]} \BibitemShut {NoStop}%
\bibitem [{\citenamefont {Zhang}\ \emph {et~al.}(2025)\citenamefont {Zhang},
  \citenamefont {Shi},\ and\ \citenamefont {Song}}]{Zhang2025}%
  \BibitemOpen
  \bibfield  {author} {\bibinfo {author} {\bibfnamefont {C.~H.}\ \bibnamefont
  {Zhang}}, \bibinfo {author} {\bibfnamefont {Y.~B.}\ \bibnamefont {Shi}},\
  and\ \bibinfo {author} {\bibfnamefont {Z.}~\bibnamefont {Song}},\ }\bibfield
  {title} {\bibinfo {title} {Generalized spin helix states in quantum spin
  graphs},\ }\href {https://doi.org/10.1088/1402-4896/adaf80} {\bibfield
  {journal} {\bibinfo  {journal} {Phys. Scripta}\ }\textbf {\bibinfo {volume}
  {100}},\ \bibinfo {pages} {035912} (\bibinfo {year} {2025})}\BibitemShut
  {NoStop}%
\bibitem [{\citenamefont {Batista}(2009)}]{Batista2009}%
  \BibitemOpen
  \bibfield  {author} {\bibinfo {author} {\bibfnamefont {C.~D.}\ \bibnamefont
  {Batista}},\ }\bibfield  {title} {\bibinfo {title} {Canted spiral: An exact
  ground state of {XXZ} zigzag spin ladders},\ }\href
  {https://doi.org/10.1103/PhysRevB.80.180406} {\bibfield  {journal} {\bibinfo
  {journal} {Phys. Rev. B}\ }\textbf {\bibinfo {volume} {80}},\ \bibinfo
  {pages} {180406} (\bibinfo {year} {2009})}\BibitemShut {NoStop}%
\bibitem [{\citenamefont {Zhang}\ \emph
  {et~al.}(2021{\natexlab{a}})\citenamefont {Zhang}, \citenamefont
  {Kl\"umper},\ and\ \citenamefont {Popkov}}]{Zhang2021-2}%
  \BibitemOpen
  \bibfield  {author} {\bibinfo {author} {\bibfnamefont {X.}~\bibnamefont
  {Zhang}}, \bibinfo {author} {\bibfnamefont {A.}~\bibnamefont {Kl\"umper}},\
  and\ \bibinfo {author} {\bibfnamefont {V.}~\bibnamefont {Popkov}},\
  }\bibfield  {title} {\bibinfo {title} {Chiral coordinate {B}ethe ansatz for
  phantom eigenstates in the open {XXZ} spin-$\frac{1}{2}$ chain},\ }\href
  {https://doi.org/10.1103/PhysRevB.104.195409} {\bibfield  {journal} {\bibinfo
   {journal} {Phys. Rev. B}\ }\textbf {\bibinfo {volume} {104}},\ \bibinfo
  {pages} {195409} (\bibinfo {year} {2021}{\natexlab{a}})}\BibitemShut
  {NoStop}%
\bibitem [{\citenamefont {Hu}\ \emph {et~al.}(2026)\citenamefont {Hu},
  \citenamefont {Gerken},\ and\ \citenamefont {Posske}}]{Hu2025}%
  \BibitemOpen
  \bibfield  {author} {\bibinfo {author} {\bibfnamefont {Y.}~\bibnamefont
  {Hu}}, \bibinfo {author} {\bibfnamefont {F.}~\bibnamefont {Gerken}},\ and\
  \bibinfo {author} {\bibfnamefont {T.}~\bibnamefont {Posske}},\ }\href@noop {}
  {\bibinfo {title} {Hidden twisted sectors and exponential degeneracy in
  root-of-unity {XXZ} {H}eisenberg chains}} (\bibinfo {year} {2026}),\ \Eprint
  {https://arxiv.org/abs/2602.15098} {arXiv:2602.15098 [cond-mat.stat-mech]}
  \BibitemShut {NoStop}%
\bibitem [{\citenamefont {Baxter}(1973)}]{Baxter1973}%
  \BibitemOpen
  \bibfield  {author} {\bibinfo {author} {\bibfnamefont {R.}~\bibnamefont
  {Baxter}},\ }\bibfield  {title} {\bibinfo {title} {Eight-vertex model in
  lattice statistics and one-dimensional anisotropic {H}eisenberg chain. {I}.
  {S}ome fundamental eigenvectors},\ }\href
  {https://doi.org/https://doi.org/10.1016/0003-4916(73)90439-9} {\bibfield
  {journal} {\bibinfo  {journal} {Ann. Phys.}\ }\textbf {\bibinfo {volume}
  {76}},\ \bibinfo {pages} {1} (\bibinfo {year} {1973})}\BibitemShut {NoStop}%
\bibitem [{\citenamefont {Granovskii}\ and\ \citenamefont
  {Zhedanov}(1985)}]{Granovskii1985}%
  \BibitemOpen
  \bibfield  {author} {\bibinfo {author} {\bibfnamefont {Y.~I.}\ \bibnamefont
  {Granovskii}}\ and\ \bibinfo {author} {\bibfnamefont {A.~S.}\ \bibnamefont
  {Zhedanov}},\ }\bibfield  {title} {\bibinfo {title} {Periodic structures on a
  quantum spin chain},\ }\href
  {https://jetp.ras.ru/cgi-bin/e/index/e/62/6/p1244?a=list} {\bibfield
  {journal} {\bibinfo  {journal} {Sov. Phys. JETP}\ }\textbf {\bibinfo {volume}
  {62}},\ \bibinfo {pages} {1244} (\bibinfo {year} {1985})}\BibitemShut
  {NoStop}%
\bibitem [{\citenamefont {Cao}\ \emph {et~al.}(2003)\citenamefont {Cao},
  \citenamefont {Lin}, \citenamefont {Shi},\ and\ \citenamefont
  {Wang}}]{Cao2003}%
  \BibitemOpen
  \bibfield  {author} {\bibinfo {author} {\bibfnamefont {J.}~\bibnamefont
  {Cao}}, \bibinfo {author} {\bibfnamefont {H.~Q.}\ \bibnamefont {Lin}},
  \bibinfo {author} {\bibfnamefont {K.~J.}\ \bibnamefont {Shi}},\ and\ \bibinfo
  {author} {\bibfnamefont {Y.}~\bibnamefont {Wang}},\ }\bibfield  {title}
  {\bibinfo {title} {Exact solution of {XXZ} spin chain with unparallel
  boundary fields},\ }\href {https://doi.org/10.1016/S0550-3213(03)00372-9}
  {\bibfield  {journal} {\bibinfo  {journal} {Nucl. Phys. B}\ }\textbf
  {\bibinfo {volume} {663}},\ \bibinfo {pages} {487} (\bibinfo {year}
  {2003})}\BibitemShut {NoStop}%
\bibitem [{\citenamefont {Batista}\ and\ \citenamefont
  {Somma}(2012)}]{Batista2012}%
  \BibitemOpen
  \bibfield  {author} {\bibinfo {author} {\bibfnamefont {C.~D.}\ \bibnamefont
  {Batista}}\ and\ \bibinfo {author} {\bibfnamefont {R.~D.}\ \bibnamefont
  {Somma}},\ }\bibfield  {title} {\bibinfo {title} {Condensation of anyons in
  frustrated quantum magnets},\ }\href
  {https://doi.org/10.1103/PhysRevLett.109.227203} {\bibfield  {journal}
  {\bibinfo  {journal} {Phys. Rev. Lett.}\ }\textbf {\bibinfo {volume} {109}},\
  \bibinfo {pages} {227203} (\bibinfo {year} {2012})}\BibitemShut {NoStop}%
\bibitem [{\citenamefont {Cerezo}\ \emph {et~al.}(2016)\citenamefont {Cerezo},
  \citenamefont {Rossignoli},\ and\ \citenamefont {Canosa}}]{Cerezo2016}%
  \BibitemOpen
  \bibfield  {author} {\bibinfo {author} {\bibfnamefont {M.}~\bibnamefont
  {Cerezo}}, \bibinfo {author} {\bibfnamefont {R.}~\bibnamefont {Rossignoli}},\
  and\ \bibinfo {author} {\bibfnamefont {N.}~\bibnamefont {Canosa}},\
  }\bibfield  {title} {\bibinfo {title} {Factorization in spin systems under
  general fields and separable ground-state engineering},\ }\href
  {https://doi.org/https://doi.org/10.1103/PhysRevA.94.042335} {\bibfield
  {journal} {\bibinfo  {journal} {Phys. Rev. A}\ }\textbf {\bibinfo {volume}
  {94}},\ \bibinfo {pages} {042335} (\bibinfo {year} {2016})}\BibitemShut
  {NoStop}%
\bibitem [{\citenamefont {Popkov}\ and\ \citenamefont
  {Sch\"utz}(2017)}]{Popkov2017-1}%
  \BibitemOpen
  \bibfield  {author} {\bibinfo {author} {\bibfnamefont {V.}~\bibnamefont
  {Popkov}}\ and\ \bibinfo {author} {\bibfnamefont {G.~M.}\ \bibnamefont
  {Sch\"utz}},\ }\bibfield  {title} {\bibinfo {title} {Solution of the
  {L}indblad equation for spin helix states},\ }\href
  {https://doi.org/10.1103/PhysRevE.95.042128} {\bibfield  {journal} {\bibinfo
  {journal} {Phys. Rev. E}\ }\textbf {\bibinfo {volume} {95}},\ \bibinfo
  {pages} {042128} (\bibinfo {year} {2017})}\BibitemShut {NoStop}%
\bibitem [{\citenamefont {Popkov}\ \emph
  {et~al.}(2017{\natexlab{a}})\citenamefont {Popkov}, \citenamefont
  {Presilla},\ and\ \citenamefont {Schmidt}}]{Popkov2017-2}%
  \BibitemOpen
  \bibfield  {author} {\bibinfo {author} {\bibfnamefont {V.}~\bibnamefont
  {Popkov}}, \bibinfo {author} {\bibfnamefont {C.}~\bibnamefont {Presilla}},\
  and\ \bibinfo {author} {\bibfnamefont {J.}~\bibnamefont {Schmidt}},\
  }\bibfield  {title} {\bibinfo {title} {Targeting pure quantum states by
  strong noncommutative dissipation},\ }\href
  {https://doi.org/10.1103/PhysRevA.95.052131} {\bibfield  {journal} {\bibinfo
  {journal} {Phys. Rev. A}\ }\textbf {\bibinfo {volume} {95}},\ \bibinfo
  {pages} {052131} (\bibinfo {year} {2017}{\natexlab{a}})}\BibitemShut
  {NoStop}%
\bibitem [{\citenamefont {Popkov}\ \emph
  {et~al.}(2017{\natexlab{b}})\citenamefont {Popkov}, \citenamefont {Schmidt},\
  and\ \citenamefont {Presilla}}]{Popkov2017-3}%
  \BibitemOpen
  \bibfield  {author} {\bibinfo {author} {\bibfnamefont {V.}~\bibnamefont
  {Popkov}}, \bibinfo {author} {\bibfnamefont {J.}~\bibnamefont {Schmidt}},\
  and\ \bibinfo {author} {\bibfnamefont {C.}~\bibnamefont {Presilla}},\
  }\bibfield  {title} {\bibinfo {title} {Spin-helix states in the {XXZ} spin
  chain with strong boundary dissipation},\ }\href
  {https://doi.org/10.1088/1751-8121/aa86cb} {\bibfield  {journal} {\bibinfo
  {journal} {J. Phys. A: Math. Theor.}\ }\textbf {\bibinfo {volume} {50}},\
  \bibinfo {pages} {435302} (\bibinfo {year} {2017}{\natexlab{b}})}\BibitemShut
  {NoStop}%
\bibitem [{\citenamefont {Popkov}\ \emph {et~al.}(2021)\citenamefont {Popkov},
  \citenamefont {Zhang},\ and\ \citenamefont {Kl\"umper}}]{Popkov2021}%
  \BibitemOpen
  \bibfield  {author} {\bibinfo {author} {\bibfnamefont {V.}~\bibnamefont
  {Popkov}}, \bibinfo {author} {\bibfnamefont {X.}~\bibnamefont {Zhang}},\ and\
  \bibinfo {author} {\bibfnamefont {A.}~\bibnamefont {Kl\"umper}},\ }\bibfield
  {title} {\bibinfo {title} {Phantom {B}ethe excitations and spin helix
  eigenstates in integrable periodic and open spin chains},\ }\href
  {https://doi.org/10.1103/PhysRevB.104.L081410} {\bibfield  {journal}
  {\bibinfo  {journal} {Phys. Rev. B}\ }\textbf {\bibinfo {volume} {104}},\
  \bibinfo {pages} {L081410} (\bibinfo {year} {2021})}\BibitemShut {NoStop}%
\bibitem [{\citenamefont {Zhang}\ \emph
  {et~al.}(2021{\natexlab{b}})\citenamefont {Zhang}, \citenamefont
  {Kl\"umper},\ and\ \citenamefont {Popkov}}]{Zhang2021-1}%
  \BibitemOpen
  \bibfield  {author} {\bibinfo {author} {\bibfnamefont {X.}~\bibnamefont
  {Zhang}}, \bibinfo {author} {\bibfnamefont {A.}~\bibnamefont {Kl\"umper}},\
  and\ \bibinfo {author} {\bibfnamefont {V.}~\bibnamefont {Popkov}},\
  }\bibfield  {title} {\bibinfo {title} {Phantom {B}ethe roots in the
  integrable open spin-$\frac{1}{2}$ {XXZ} chain},\ }\href
  {https://doi.org/10.1103/PhysRevB.103.115435} {\bibfield  {journal} {\bibinfo
   {journal} {Phys. Rev. B}\ }\textbf {\bibinfo {volume} {103}},\ \bibinfo
  {pages} {115435} (\bibinfo {year} {2021}{\natexlab{b}})}\BibitemShut
  {NoStop}%
\bibitem [{\citenamefont {Zhang}\ \emph {et~al.}(2022)\citenamefont {Zhang},
  \citenamefont {Kl\"umper},\ and\ \citenamefont {Popkov}}]{Zhang2022}%
  \BibitemOpen
  \bibfield  {author} {\bibinfo {author} {\bibfnamefont {X.}~\bibnamefont
  {Zhang}}, \bibinfo {author} {\bibfnamefont {A.}~\bibnamefont {Kl\"umper}},\
  and\ \bibinfo {author} {\bibfnamefont {V.}~\bibnamefont {Popkov}},\
  }\bibfield  {title} {\bibinfo {title} {Invariant subspaces and elliptic
  spin-helix states in the integrable open spin-$\frac{1}{2}$ {XYZ} chain},\
  }\href {https://doi.org/10.1103/PhysRevB.106.075406} {\bibfield  {journal}
  {\bibinfo  {journal} {Phys. Rev. B}\ }\textbf {\bibinfo {volume} {106}},\
  \bibinfo {pages} {075406} (\bibinfo {year} {2022})}\BibitemShut {NoStop}%
\bibitem [{\citenamefont {Ma}\ \emph {et~al.}(2022)\citenamefont {Ma},
  \citenamefont {Zhang},\ and\ \citenamefont {Song}}]{Ma2022}%
  \BibitemOpen
  \bibfield  {author} {\bibinfo {author} {\bibfnamefont {E.~S.}\ \bibnamefont
  {Ma}}, \bibinfo {author} {\bibfnamefont {K.~L.}\ \bibnamefont {Zhang}},\ and\
  \bibinfo {author} {\bibfnamefont {Z.}~\bibnamefont {Song}},\ }\bibfield
  {title} {\bibinfo {title} {Steady helix states in a resonant {XXZ}
  {H}eisenberg model with {D}zyaloshinskii-{M}oriya interaction},\ }\href
  {https://doi.org/10.1103/PhysRevB.106.245122} {\bibfield  {journal} {\bibinfo
   {journal} {Phys. Rev. B}\ }\textbf {\bibinfo {volume} {106}},\ \bibinfo
  {pages} {245122} (\bibinfo {year} {2022})}\BibitemShut {NoStop}%
\bibitem [{\citenamefont {Popkov}\ \emph {et~al.}(2023)\citenamefont {Popkov},
  \citenamefont {\ifmmode \check{Z}\else~\v{Z}\fi{}nidari\ifmmode
  \check{c}\else\v{c}\fi{}},\ and\ \citenamefont {Zhang}}]{Popkov2023}%
  \BibitemOpen
  \bibfield  {author} {\bibinfo {author} {\bibfnamefont {V.}~\bibnamefont
  {Popkov}}, \bibinfo {author} {\bibfnamefont {M.}~\bibnamefont {\ifmmode
  \check{Z}\else~\v{Z}\fi{}nidari\ifmmode \check{c}\else\v{c}\fi{}}},\ and\
  \bibinfo {author} {\bibfnamefont {X.}~\bibnamefont {Zhang}},\ }\bibfield
  {title} {\bibinfo {title} {Universality in the relaxation of spin helices
  under {XXZ} spin-chain dynamics},\ }\href
  {https://doi.org/10.1103/PhysRevB.107.235408} {\bibfield  {journal} {\bibinfo
   {journal} {Phys. Rev. B}\ }\textbf {\bibinfo {volume} {107}},\ \bibinfo
  {pages} {235408} (\bibinfo {year} {2023})}\BibitemShut {NoStop}%
\bibitem [{\citenamefont {K\"uhn}\ \emph {et~al.}(2023)\citenamefont {K\"uhn},
  \citenamefont {Gerken}, \citenamefont {Funcke}, \citenamefont {Hartung},
  \citenamefont {Stornati}, \citenamefont {Jansen},\ and\ \citenamefont
  {Posske}}]{Kuehn2023}%
  \BibitemOpen
  \bibfield  {author} {\bibinfo {author} {\bibfnamefont {S.}~\bibnamefont
  {K\"uhn}}, \bibinfo {author} {\bibfnamefont {F.}~\bibnamefont {Gerken}},
  \bibinfo {author} {\bibfnamefont {L.}~\bibnamefont {Funcke}}, \bibinfo
  {author} {\bibfnamefont {T.}~\bibnamefont {Hartung}}, \bibinfo {author}
  {\bibfnamefont {P.}~\bibnamefont {Stornati}}, \bibinfo {author}
  {\bibfnamefont {K.}~\bibnamefont {Jansen}},\ and\ \bibinfo {author}
  {\bibfnamefont {T.}~\bibnamefont {Posske}},\ }\bibfield  {title} {\bibinfo
  {title} {Quantum spin helices more stable than the ground state: Onset of
  helical protection},\ }\href {https://doi.org/10.1103/PhysRevB.107.214422}
  {\bibfield  {journal} {\bibinfo  {journal} {Phys. Rev. B}\ }\textbf {\bibinfo
  {volume} {107}},\ \bibinfo {pages} {214422} (\bibinfo {year}
  {2023})}\BibitemShut {NoStop}%
\bibitem [{\citenamefont {Shi}\ and\ \citenamefont {Song}(2023)}]{Shi2023}%
  \BibitemOpen
  \bibfield  {author} {\bibinfo {author} {\bibfnamefont {Y.~B.}\ \bibnamefont
  {Shi}}\ and\ \bibinfo {author} {\bibfnamefont {Z.}~\bibnamefont {Song}},\
  }\bibfield  {title} {\bibinfo {title} {Robust unidirectional phantom helix
  states in the {XXZ} {H}eisenberg model with {D}zyaloshinskii-{M}oriya
  interaction},\ }\href {https://doi.org/10.1103/PhysRevB.108.085108}
  {\bibfield  {journal} {\bibinfo  {journal} {Phys. Rev. B}\ }\textbf {\bibinfo
  {volume} {108}},\ \bibinfo {pages} {085108} (\bibinfo {year}
  {2023})}\BibitemShut {NoStop}%
\bibitem [{\citenamefont {Cecile}\ \emph {et~al.}(2023)\citenamefont {Cecile},
  \citenamefont {Gopalakrishnan}, \citenamefont {Vasseur},\ and\ \citenamefont
  {De~Nardis}}]{Cecile2023}%
  \BibitemOpen
  \bibfield  {author} {\bibinfo {author} {\bibfnamefont {G.}~\bibnamefont
  {Cecile}}, \bibinfo {author} {\bibfnamefont {S.}~\bibnamefont
  {Gopalakrishnan}}, \bibinfo {author} {\bibfnamefont {R.}~\bibnamefont
  {Vasseur}},\ and\ \bibinfo {author} {\bibfnamefont {J.}~\bibnamefont
  {De~Nardis}},\ }\bibfield  {title} {\bibinfo {title} {Hydrodynamic relaxation
  of spin helices},\ }\href {https://doi.org/10.1103/PhysRevB.108.075135}
  {\bibfield  {journal} {\bibinfo  {journal} {Phys. Rev. B}\ }\textbf {\bibinfo
  {volume} {108}},\ \bibinfo {pages} {075135} (\bibinfo {year}
  {2023})}\BibitemShut {NoStop}%
\bibitem [{\citenamefont {Popkov}\ \emph {et~al.}(2024)\citenamefont {Popkov},
  \citenamefont {Zhang}, \citenamefont {G{\"o}hmann},\ and\ \citenamefont
  {Kl{\"u}mper}}]{Popkov2024}%
  \BibitemOpen
  \bibfield  {author} {\bibinfo {author} {\bibfnamefont {V.}~\bibnamefont
  {Popkov}}, \bibinfo {author} {\bibfnamefont {X.}~\bibnamefont {Zhang}},
  \bibinfo {author} {\bibfnamefont {F.}~\bibnamefont {G{\"o}hmann}},\ and\
  \bibinfo {author} {\bibfnamefont {A.}~\bibnamefont {Kl{\"u}mper}},\
  }\bibfield  {title} {\bibinfo {title} {Chiral basis for qubits and spin-helix
  decay},\ }\href {https://doi.org/10.1103/PhysRevLett.132.220404} {\bibfield
  {journal} {\bibinfo  {journal} {Phys. Rev. Lett.}\ }\textbf {\bibinfo
  {volume} {132}},\ \bibinfo {pages} {220404} (\bibinfo {year}
  {2024})}\BibitemShut {NoStop}%
\bibitem [{\citenamefont {Lange}\ \emph {et~al.}(2026)\citenamefont {Lange},
  \citenamefont {Göhmann}, \citenamefont {Wellein},\ and\ \citenamefont
  {Fehske}}]{Lange2026}%
  \BibitemOpen
  \bibfield  {author} {\bibinfo {author} {\bibfnamefont {F.}~\bibnamefont
  {Lange}}, \bibinfo {author} {\bibfnamefont {F.}~\bibnamefont {Göhmann}},
  \bibinfo {author} {\bibfnamefont {G.}~\bibnamefont {Wellein}},\ and\ \bibinfo
  {author} {\bibfnamefont {H.}~\bibnamefont {Fehske}},\ }\href
  {https://arxiv.org/abs/2512.08421} {\bibinfo {title} {Decay of spin helices
  in {XXZ} quantum spin chains with single-ion anisotropy}} (\bibinfo {year}
  {2026}),\ \Eprint {https://arxiv.org/abs/2512.08421} {arXiv:2512.08421
  [cond-mat.str-el]} \BibitemShut {NoStop}%
\bibitem [{\citenamefont {Bhowmick}(2026)}]{Bhowmick2026}%
  \BibitemOpen
  \bibfield  {author} {\bibinfo {author} {\bibfnamefont {D.}~\bibnamefont
  {Bhowmick}},\ }\bibfield  {title} {\bibinfo {title} {Stabilization of
  {G}ranovskii--{Z}hedanov scars of the {XYZ} quantum spin chain via
  non-{H}ermitian spin relaxation},\ }\href {https://doi.org/10.1103/cjvx-xt6s}
  {\bibfield  {journal} {\bibinfo  {journal} {Phys. Rev. B}\ }\textbf {\bibinfo
  {volume} {113}},\ \bibinfo {pages} {174306} (\bibinfo {year}
  {2026})}\BibitemShut {NoStop}%
\bibitem [{\citenamefont {Fabricius}\ and\ \citenamefont
  {McCoy}(2001{\natexlab{a}})}]{Fabricius2001}%
  \BibitemOpen
  \bibfield  {author} {\bibinfo {author} {\bibfnamefont {K.}~\bibnamefont
  {Fabricius}}\ and\ \bibinfo {author} {\bibfnamefont {B.~M.}\ \bibnamefont
  {McCoy}},\ }\bibfield  {title} {\bibinfo {title} {Bethe's equation is
  incomplete for the {XXZ} model at roots of unity},\ }\href
  {https://doi.org/10.1023/A:1010380116927} {\bibfield  {journal} {\bibinfo
  {journal} {J. Stat. Phys.}\ }\textbf {\bibinfo {volume} {103}},\ \bibinfo
  {pages} {647} (\bibinfo {year} {2001}{\natexlab{a}})}\BibitemShut {NoStop}%
\bibitem [{\citenamefont {Fabricius}\ and\ \citenamefont
  {McCoy}(2001{\natexlab{b}})}]{Fabricius2001_2}%
  \BibitemOpen
  \bibfield  {author} {\bibinfo {author} {\bibfnamefont {K.}~\bibnamefont
  {Fabricius}}\ and\ \bibinfo {author} {\bibfnamefont {B.~M.}\ \bibnamefont
  {McCoy}},\ }\bibfield  {title} {\bibinfo {title} {Completing {B}ethe's
  equations at roots of unity},\ }\href
  {https://doi.org/10.1023/A:1010372504158} {\bibfield  {journal} {\bibinfo
  {journal} {J. Stat. Phys.}\ }\textbf {\bibinfo {volume} {104}},\ \bibinfo
  {pages} {573} (\bibinfo {year} {2001}{\natexlab{b}})}\BibitemShut {NoStop}%
\bibitem [{\citenamefont {Deguchi}(2002)}]{Deguchi2002}%
  \BibitemOpen
  \bibfield  {author} {\bibinfo {author} {\bibfnamefont {T.}~\bibnamefont
  {Deguchi}},\ }\bibfield  {title} {\bibinfo {title} {Construction of some
  missing eigenvectors of the {XYZ} spin chain at the discrete coupling
  constants and the exponentially large spectral degeneracy of the transfer
  matrix},\ }\href {https://doi.org/10.1088/0305-4470/35/4/303} {\bibfield
  {journal} {\bibinfo  {journal} {J. Phys. A: Math. Gen.}\ }\textbf {\bibinfo
  {volume} {35}},\ \bibinfo {pages} {879} (\bibinfo {year} {2002})}\BibitemShut
  {NoStop}%
\bibitem [{\citenamefont {Murgan}\ and\ \citenamefont
  {Nepomechie}(2005)}]{Murgan2005}%
  \BibitemOpen
  \bibfield  {author} {\bibinfo {author} {\bibfnamefont {R.}~\bibnamefont
  {Murgan}}\ and\ \bibinfo {author} {\bibfnamefont {R.~I.}\ \bibnamefont
  {Nepomechie}},\ }\bibfield  {title} {\bibinfo {title} {{Generalized $T$-$Q$
  relations and the open {XXZ} chain}},\ }\href
  {https://doi.org/10.1088/1742-5468/2005/08/P08002} {\bibfield  {journal}
  {\bibinfo  {journal} {J. Stat. Mech.}\ }\textbf {\bibinfo {volume} {0508}},\
  \bibinfo {pages} {P08002} (\bibinfo {year} {2005})}\BibitemShut {NoStop}%
\bibitem [{\citenamefont {Zhang}\ \emph {et~al.}(2024)\citenamefont {Zhang},
  \citenamefont {Kl{\"u}mper},\ and\ \citenamefont
  {Popkov}}]{Zhang2023_PedestrianXYZ}%
  \BibitemOpen
  \bibfield  {author} {\bibinfo {author} {\bibfnamefont {X.}~\bibnamefont
  {Zhang}}, \bibinfo {author} {\bibfnamefont {A.}~\bibnamefont {Kl{\"u}mper}},\
  and\ \bibinfo {author} {\bibfnamefont {V.}~\bibnamefont {Popkov}},\
  }\bibfield  {title} {\bibinfo {title} {Pedestrian's way to baxter's bethe
  ansatz for the periodic xyz chain},\ }\href
  {https://doi.org/10.1103/PhysRevB.109.115411} {\bibfield  {journal} {\bibinfo
   {journal} {Phys. Rev. B}\ }\textbf {\bibinfo {volume} {109}},\ \bibinfo
  {pages} {115411} (\bibinfo {year} {2024})}\BibitemShut {NoStop}%
\bibitem [{\citenamefont {Shiraishi}(2025)}]{Shiraishi2025}%
  \BibitemOpen
  \bibfield  {author} {\bibinfo {author} {\bibfnamefont {N.}~\bibnamefont
  {Shiraishi}},\ }\bibfield  {title} {\bibinfo {title} {Complete classification
  of integrability and non-integrability of s=1/2 spin chains with symmetric
  next-nearest-neighbor interaction},\ }\href
  {https://doi.org/10.1007/s10955-025-03551-5} {\bibfield  {journal} {\bibinfo
  {journal} {J. Stat. Phys.}\ }\textbf {\bibinfo {volume} {192}},\ \bibinfo
  {pages} {170} (\bibinfo {year} {2025})}\BibitemShut {NoStop}%
\bibitem [{\citenamefont {Bhowmick}\ \emph {et~al.}(2025)\citenamefont
  {Bhowmick}, \citenamefont {Bulchandani},\ and\ \citenamefont
  {Ho}}]{Bhowmick2025}%
  \BibitemOpen
  \bibfield  {author} {\bibinfo {author} {\bibfnamefont {D.}~\bibnamefont
  {Bhowmick}}, \bibinfo {author} {\bibfnamefont {V.~B.}\ \bibnamefont
  {Bulchandani}},\ and\ \bibinfo {author} {\bibfnamefont {W.~W.}\ \bibnamefont
  {Ho}},\ }\href {https://arxiv.org/abs/2505.05435} {\bibinfo {title}
  {Asymmetric decay of quantum many-body scars in {XYZ} quantum spin chains}}
  (\bibinfo {year} {2025}),\ \Eprint {https://arxiv.org/abs/2505.05435}
  {arXiv:2505.05435 [quant-ph]} \BibitemShut {NoStop}%
\bibitem [{\citenamefont {Deutsch}(1991)}]{Deutsch1991}%
  \BibitemOpen
  \bibfield  {author} {\bibinfo {author} {\bibfnamefont {J.~M.}\ \bibnamefont
  {Deutsch}},\ }\bibfield  {title} {\bibinfo {title} {Quantum statistical
  mechanics in a closed system},\ }\href
  {https://doi.org/10.1103/PhysRevA.43.2046} {\bibfield  {journal} {\bibinfo
  {journal} {Phys. Rev. A}\ }\textbf {\bibinfo {volume} {43}},\ \bibinfo
  {pages} {2046} (\bibinfo {year} {1991})}\BibitemShut {NoStop}%
\bibitem [{\citenamefont {Srednicki}(1994)}]{Srednicki1994}%
  \BibitemOpen
  \bibfield  {author} {\bibinfo {author} {\bibfnamefont {M.}~\bibnamefont
  {Srednicki}},\ }\bibfield  {title} {\bibinfo {title} {Chaos and quantum
  thermalization},\ }\href {https://doi.org/10.1103/PhysRevE.50.888} {\bibfield
   {journal} {\bibinfo  {journal} {Phys. Rev. E}\ }\textbf {\bibinfo {volume}
  {50}},\ \bibinfo {pages} {888} (\bibinfo {year} {1994})}\BibitemShut
  {NoStop}%
\bibitem [{\citenamefont {Lee}\ \emph {et~al.}(2020)\citenamefont {Lee},
  \citenamefont {Melendrez}, \citenamefont {Pal},\ and\ \citenamefont
  {Changlani}}]{Lee2020}%
  \BibitemOpen
  \bibfield  {author} {\bibinfo {author} {\bibfnamefont {K.}~\bibnamefont
  {Lee}}, \bibinfo {author} {\bibfnamefont {R.}~\bibnamefont {Melendrez}},
  \bibinfo {author} {\bibfnamefont {A.}~\bibnamefont {Pal}},\ and\ \bibinfo
  {author} {\bibfnamefont {H.~J.}\ \bibnamefont {Changlani}},\ }\bibfield
  {title} {\bibinfo {title} {Exact three-colored quantum scars from geometric
  frustration},\ }\href {https://doi.org/10.1103/PhysRevB.101.241111}
  {\bibfield  {journal} {\bibinfo  {journal} {Phys. Rev. B}\ }\textbf {\bibinfo
  {volume} {101}},\ \bibinfo {pages} {241111} (\bibinfo {year}
  {2020})}\BibitemShut {NoStop}%
\bibitem [{\citenamefont {Changlani}\ \emph {et~al.}(2018)\citenamefont
  {Changlani}, \citenamefont {Kochkov}, \citenamefont {Kumar}, \citenamefont
  {Clark},\ and\ \citenamefont {Fradkin}}]{Changlani2018}%
  \BibitemOpen
  \bibfield  {author} {\bibinfo {author} {\bibfnamefont {H.~J.}\ \bibnamefont
  {Changlani}}, \bibinfo {author} {\bibfnamefont {D.}~\bibnamefont {Kochkov}},
  \bibinfo {author} {\bibfnamefont {K.}~\bibnamefont {Kumar}}, \bibinfo
  {author} {\bibfnamefont {B.~K.}\ \bibnamefont {Clark}},\ and\ \bibinfo
  {author} {\bibfnamefont {E.}~\bibnamefont {Fradkin}},\ }\bibfield  {title}
  {\bibinfo {title} {Macroscopically degenerate exactly solvable point in the
  spin-$1/2$ kagome quantum antiferromagnet},\ }\href
  {https://doi.org/10.1103/PhysRevLett.120.117202} {\bibfield  {journal}
  {\bibinfo  {journal} {Phys. Rev. Lett.}\ }\textbf {\bibinfo {volume} {120}},\
  \bibinfo {pages} {117202} (\bibinfo {year} {2018})}\BibitemShut {NoStop}%
\bibitem [{\citenamefont {Pal}\ \emph {et~al.}(2021)\citenamefont {Pal},
  \citenamefont {Sharma}, \citenamefont {Changlani},\ and\ \citenamefont
  {Pujari}}]{Pal2021}%
  \BibitemOpen
  \bibfield  {author} {\bibinfo {author} {\bibfnamefont {S.}~\bibnamefont
  {Pal}}, \bibinfo {author} {\bibfnamefont {P.}~\bibnamefont {Sharma}},
  \bibinfo {author} {\bibfnamefont {H.~J.}\ \bibnamefont {Changlani}},\ and\
  \bibinfo {author} {\bibfnamefont {S.}~\bibnamefont {Pujari}},\ }\bibfield
  {title} {\bibinfo {title} {Colorful points in the {XY} regime of {XXZ}
  quantum magnets},\ }\href {https://doi.org/10.1103/PhysRevB.103.144414}
  {\bibfield  {journal} {\bibinfo  {journal} {Phys. Rev. B}\ }\textbf {\bibinfo
  {volume} {103}},\ \bibinfo {pages} {144414} (\bibinfo {year}
  {2021})}\BibitemShut {NoStop}%
\bibitem [{\citenamefont {Chertkov}\ and\ \citenamefont
  {Clark}(2021)}]{Chertkov2021}%
  \BibitemOpen
  \bibfield  {author} {\bibinfo {author} {\bibfnamefont {E.}~\bibnamefont
  {Chertkov}}\ and\ \bibinfo {author} {\bibfnamefont {B.~K.}\ \bibnamefont
  {Clark}},\ }\bibfield  {title} {\bibinfo {title} {Motif magnetism and quantum
  many-body scars},\ }\href {https://doi.org/10.1103/PhysRevB.104.104410}
  {\bibfield  {journal} {\bibinfo  {journal} {Phys. Rev. B}\ }\textbf {\bibinfo
  {volume} {104}},\ \bibinfo {pages} {104410} (\bibinfo {year}
  {2021})}\BibitemShut {NoStop}%
\bibitem [{\citenamefont {Pokrovskii}\ and\ \citenamefont
  {Khokhlachev}(1975)}]{Pokrovskii1975}%
  \BibitemOpen
  \bibfield  {author} {\bibinfo {author} {\bibfnamefont {V.~L.}\ \bibnamefont
  {Pokrovskii}}\ and\ \bibinfo {author} {\bibfnamefont {S.~B.}\ \bibnamefont
  {Khokhlachev}},\ }\bibfield  {title} {\bibinfo {title} {Inhomogeneous
  stationary states in the {H}eisenberg model},\ }\href
  {http://jetpletters.ru/ps/0/article_23344.shtml} {\bibfield  {journal}
  {\bibinfo  {journal} {JETP Lett.}\ }\textbf {\bibinfo {volume} {22}},\
  \bibinfo {pages} {176} (\bibinfo {year} {1975})}\BibitemShut {NoStop}%
\bibitem [{\citenamefont {Gochev}(1983)}]{Gochev1983}%
  \BibitemOpen
  \bibfield  {author} {\bibinfo {author} {\bibfnamefont {I.~G.}\ \bibnamefont
  {Gochev}},\ }\bibfield  {title} {\bibinfo {title} {Contribution to the theory
  of plane domain walls in a ferromagnet},\ }\href
  {https://www.jetp.ras.ru/cgi-bin/e/index/e/58/1/p115?a=list} {\bibfield
  {journal} {\bibinfo  {journal} {JETP}\ }\textbf {\bibinfo {volume} {58}},\
  \bibinfo {pages} {115} (\bibinfo {year} {1983})}\BibitemShut {NoStop}%
\bibitem [{\citenamefont {Gochev}(1984)}]{Gochev1984}%
  \BibitemOpen
  \bibfield  {author} {\bibinfo {author} {\bibfnamefont {I.}~\bibnamefont
  {Gochev}},\ }\bibfield  {title} {\bibinfo {title} {Quantum domain wall and
  coherent states for the heisenberg--ising spin $1/2$ chain},\ }\href
  {https://doi.org/https://doi.org/10.1016/0375-9601(84)90583-8} {\bibfield
  {journal} {\bibinfo  {journal} {Phys. Lett. A}\ }\textbf {\bibinfo {volume}
  {104}},\ \bibinfo {pages} {36} (\bibinfo {year} {1984})}\BibitemShut
  {NoStop}%
\bibitem [{\citenamefont {Alcaraz}\ \emph {et~al.}(1995)\citenamefont
  {Alcaraz}, \citenamefont {Salinas},\ and\ \citenamefont
  {Wreszinski}}]{Alcaraz1995}%
  \BibitemOpen
  \bibfield  {author} {\bibinfo {author} {\bibfnamefont {F.~C.}\ \bibnamefont
  {Alcaraz}}, \bibinfo {author} {\bibfnamefont {S.~R.}\ \bibnamefont
  {Salinas}},\ and\ \bibinfo {author} {\bibfnamefont {W.~F.}\ \bibnamefont
  {Wreszinski}},\ }\bibfield  {title} {\bibinfo {title} {Anisotropic
  ferromagnetic quantum domains},\ }\href
  {https://doi.org/10.1103/PhysRevLett.75.930} {\bibfield  {journal} {\bibinfo
  {journal} {Phys. Rev. Lett.}\ }\textbf {\bibinfo {volume} {75}},\ \bibinfo
  {pages} {930} (\bibinfo {year} {1995})}\BibitemShut {NoStop}%
\bibitem [{\citenamefont {Pasquier}\ and\ \citenamefont
  {Saleur}(1990)}]{Pasquier1990}%
  \BibitemOpen
  \bibfield  {author} {\bibinfo {author} {\bibfnamefont {V.}~\bibnamefont
  {Pasquier}}\ and\ \bibinfo {author} {\bibfnamefont {H.}~\bibnamefont
  {Saleur}},\ }\bibfield  {title} {\bibinfo {title} {Common structures between
  finite systems and conformal field theories through quantum groups},\ }\href
  {https://doi.org/https://doi.org/10.1016/0550-3213(90)90122-T} {\bibfield
  {journal} {\bibinfo  {journal} {Nucl. Phys. B}\ }\textbf {\bibinfo {volume}
  {330}},\ \bibinfo {pages} {523} (\bibinfo {year} {1990})}\BibitemShut
  {NoStop}%
\bibitem [{\citenamefont {Gottstein}\ and\ \citenamefont
  {Werner}(1995)}]{Gottstein1995}%
  \BibitemOpen
  \bibfield  {author} {\bibinfo {author} {\bibfnamefont {C.~T.}\ \bibnamefont
  {Gottstein}}\ and\ \bibinfo {author} {\bibfnamefont {R.~F.}\ \bibnamefont
  {Werner}},\ }\href {https://arxiv.org/abs/cond-mat/9501123} {\bibinfo {title}
  {Ground states of the infinite q-deformed {H}eisenberg ferromagnet}}
  (\bibinfo {year} {1995}),\ \Eprint {https://arxiv.org/abs/cond-mat/9501123}
  {arXiv:cond-mat/9501123 [cond-mat]} \BibitemShut {NoStop}%
\bibitem [{\citenamefont {Koma}\ and\ \citenamefont
  {Nachtergaele}(1997)}]{Koma1997}%
  \BibitemOpen
  \bibfield  {author} {\bibinfo {author} {\bibfnamefont {T.}~\bibnamefont
  {Koma}}\ and\ \bibinfo {author} {\bibfnamefont {B.}~\bibnamefont
  {Nachtergaele}},\ }\bibfield  {title} {\bibinfo {title} {The spectral gap of
  the ferromagnetic {XXZ}-chain},\ }\href
  {https://doi.org/10.1023/A:1007351803403} {\bibfield  {journal} {\bibinfo
  {journal} {Lett. Math. Phys.}\ }\textbf {\bibinfo {volume} {40}},\ \bibinfo
  {pages} {1} (\bibinfo {year} {1997})}\BibitemShut {NoStop}%
\bibitem [{\citenamefont {Bach}\ and\ \citenamefont {Macris}(2000)}]{Bach2000}%
  \BibitemOpen
  \bibfield  {author} {\bibinfo {author} {\bibfnamefont {K.-T.}\ \bibnamefont
  {Bach}}\ and\ \bibinfo {author} {\bibfnamefont {N.}~\bibnamefont {Macris}},\
  }\bibfield  {title} {\bibinfo {title} {On kink states of ferromagnetic
  chains},\ }\href
  {https://doi.org/https://doi.org/10.1016/S0378-4371(99)00532-4} {\bibfield
  {journal} {\bibinfo  {journal} {Physica A}\ }\textbf {\bibinfo {volume}
  {279}},\ \bibinfo {pages} {386} (\bibinfo {year} {2000})}\BibitemShut
  {NoStop}%
\bibitem [{\citenamefont {Contucci}\ \emph {et~al.}(2002)\citenamefont
  {Contucci}, \citenamefont {Nachtergaele},\ and\ \citenamefont
  {Spitzer}}]{Contucci2002}%
  \BibitemOpen
  \bibfield  {author} {\bibinfo {author} {\bibfnamefont {P.}~\bibnamefont
  {Contucci}}, \bibinfo {author} {\bibfnamefont {B.}~\bibnamefont
  {Nachtergaele}},\ and\ \bibinfo {author} {\bibfnamefont {W.~L.}\ \bibnamefont
  {Spitzer}},\ }\bibfield  {title} {\bibinfo {title} {Ferromagnetic heisenberg
  $\mathrm{XXZ}$ chain in a pinning field},\ }\href
  {https://doi.org/10.1103/PhysRevB.66.064429} {\bibfield  {journal} {\bibinfo
  {journal} {Phys. Rev. B}\ }\textbf {\bibinfo {volume} {66}},\ \bibinfo
  {pages} {064429} (\bibinfo {year} {2002})}\BibitemShut {NoStop}%
\bibitem [{\citenamefont {Nachtergaele}\ \emph {et~al.}(2007)\citenamefont
  {Nachtergaele}, \citenamefont {Spitzer},\ and\ \citenamefont
  {Starr}}]{Nachtergaele2007}%
  \BibitemOpen
  \bibfield  {author} {\bibinfo {author} {\bibfnamefont {B.}~\bibnamefont
  {Nachtergaele}}, \bibinfo {author} {\bibfnamefont {W.}~\bibnamefont
  {Spitzer}},\ and\ \bibinfo {author} {\bibfnamefont {S.}~\bibnamefont
  {Starr}},\ }\bibfield  {title} {\bibinfo {title} {Droplet excitations for the
  spin-1/2 {XXZ} chain with kink boundary conditions},\ }\href
  {https://doi.org/10.1007/s00023-006-0304-6} {\bibfield  {journal} {\bibinfo
  {journal} {Ann. Henri Poincar{\'e}}\ }\textbf {\bibinfo {volume} {8}},\
  \bibinfo {pages} {165} (\bibinfo {year} {2007})}\BibitemShut {NoStop}%
\bibitem [{\citenamefont {Dijkgraaf}\ \emph {et~al.}(2009)\citenamefont
  {Dijkgraaf}, \citenamefont {Orlando},\ and\ \citenamefont
  {Reffert}}]{Dijkgraaf2009}%
  \BibitemOpen
  \bibfield  {author} {\bibinfo {author} {\bibfnamefont {R.}~\bibnamefont
  {Dijkgraaf}}, \bibinfo {author} {\bibfnamefont {D.}~\bibnamefont {Orlando}},\
  and\ \bibinfo {author} {\bibfnamefont {S.}~\bibnamefont {Reffert}},\
  }\bibfield  {title} {\bibinfo {title} {Quantum crystals and spin chains},\
  }\href {https://doi.org/https://doi.org/10.1016/j.nuclphysb.2008.11.027}
  {\bibfield  {journal} {\bibinfo  {journal} {Nucl. Phys. B}\ }\textbf
  {\bibinfo {volume} {811}},\ \bibinfo {pages} {463} (\bibinfo {year}
  {2009})}\BibitemShut {NoStop}%
\bibitem [{\citenamefont {M\"uller}\ and\ \citenamefont
  {Shrock}(1985)}]{Mueller1985}%
  \BibitemOpen
  \bibfield  {author} {\bibinfo {author} {\bibfnamefont {G.}~\bibnamefont
  {M\"uller}}\ and\ \bibinfo {author} {\bibfnamefont {R.~E.}\ \bibnamefont
  {Shrock}},\ }\bibfield  {title} {\bibinfo {title} {Implications of
  direct-product ground states in the one-dimensional quantum {XYZ} and {XY}
  spin chains},\ }\href {https://doi.org/10.1103/PhysRevB.32.5845} {\bibfield
  {journal} {\bibinfo  {journal} {Phys. Rev. B}\ }\textbf {\bibinfo {volume}
  {32}},\ \bibinfo {pages} {5845} (\bibinfo {year} {1985})}\BibitemShut
  {NoStop}%
\bibitem [{\citenamefont {Rossignoli}\ \emph {et~al.}(2008)\citenamefont
  {Rossignoli}, \citenamefont {Canosa},\ and\ \citenamefont
  {Matera}}]{Rossignoli2008}%
  \BibitemOpen
  \bibfield  {author} {\bibinfo {author} {\bibfnamefont {R.}~\bibnamefont
  {Rossignoli}}, \bibinfo {author} {\bibfnamefont {N.}~\bibnamefont {Canosa}},\
  and\ \bibinfo {author} {\bibfnamefont {J.~M.}\ \bibnamefont {Matera}},\
  }\bibfield  {title} {\bibinfo {title} {Entanglement of finite cyclic chains
  at factorizing fields},\ }\href {https://doi.org/10.1103/PhysRevA.77.052322}
  {\bibfield  {journal} {\bibinfo  {journal} {Phys. Rev. A}\ }\textbf {\bibinfo
  {volume} {77}},\ \bibinfo {pages} {052322} (\bibinfo {year}
  {2008})}\BibitemShut {NoStop}%
\bibitem [{\citenamefont {{N\'eel, Louis}}(1948)}]{Neel1948}%
  \BibitemOpen
  \bibfield  {author} {\bibinfo {author} {\bibnamefont {{N\'eel, Louis}}},\
  }\bibfield  {title} {\bibinfo {title} {Propri\'et\'es magn\'etiques des
  ferrites; ferrimagn\'etisme et antiferromagn\'etisme},\ }\href
  {https://doi.org/10.1051/anphys/194812030137} {\bibfield  {journal} {\bibinfo
   {journal} {Ann. Phys.}\ }\textbf {\bibinfo {volume} {12}},\ \bibinfo {pages}
  {137} (\bibinfo {year} {1948})}\BibitemShut {NoStop}%
\bibitem [{\citenamefont {Kurmann}\ \emph {et~al.}(1982)\citenamefont
  {Kurmann}, \citenamefont {Thomas},\ and\ \citenamefont
  {Müller}}]{Kurmann1982}%
  \BibitemOpen
  \bibfield  {author} {\bibinfo {author} {\bibfnamefont {J.}~\bibnamefont
  {Kurmann}}, \bibinfo {author} {\bibfnamefont {H.}~\bibnamefont {Thomas}},\
  and\ \bibinfo {author} {\bibfnamefont {G.}~\bibnamefont {Müller}},\
  }\bibfield  {title} {\bibinfo {title} {Antiferromagnetic long-range order in
  the anisotropic quantum spin chain},\ }\href
  {https://doi.org/https://doi.org/10.1016/0378-4371(82)90217-5} {\bibfield
  {journal} {\bibinfo  {journal} {Physica A}\ }\textbf {\bibinfo {volume}
  {112}},\ \bibinfo {pages} {235} (\bibinfo {year} {1982})}\BibitemShut
  {NoStop}%
\bibitem [{\citenamefont {Taylor}\ and\ \citenamefont
  {M\"uller}(1983)}]{Taylor1983}%
  \BibitemOpen
  \bibfield  {author} {\bibinfo {author} {\bibfnamefont {J.~H.}\ \bibnamefont
  {Taylor}}\ and\ \bibinfo {author} {\bibfnamefont {G.}~\bibnamefont
  {M\"uller}},\ }\bibfield  {title} {\bibinfo {title} {Limitations of spin-wave
  theory in $t=0$ spin dynamics},\ }\href
  {https://doi.org/10.1103/PhysRevB.28.1529} {\bibfield  {journal} {\bibinfo
  {journal} {Phys. Rev. B}\ }\textbf {\bibinfo {volume} {28}},\ \bibinfo
  {pages} {1529} (\bibinfo {year} {1983})}\BibitemShut {NoStop}%
\bibitem [{\citenamefont {Roscilde}\ \emph {et~al.}(2005)\citenamefont
  {Roscilde}, \citenamefont {Verrucchi}, \citenamefont {Fubini}, \citenamefont
  {Haas},\ and\ \citenamefont {Tognetti}}]{Roscilde2005}%
  \BibitemOpen
  \bibfield  {author} {\bibinfo {author} {\bibfnamefont {T.}~\bibnamefont
  {Roscilde}}, \bibinfo {author} {\bibfnamefont {P.}~\bibnamefont {Verrucchi}},
  \bibinfo {author} {\bibfnamefont {A.}~\bibnamefont {Fubini}}, \bibinfo
  {author} {\bibfnamefont {S.}~\bibnamefont {Haas}},\ and\ \bibinfo {author}
  {\bibfnamefont {V.}~\bibnamefont {Tognetti}},\ }\bibfield  {title} {\bibinfo
  {title} {Entanglement and factorized ground states in two-dimensional quantum
  antiferromagnets},\ }\href {https://doi.org/10.1103/PhysRevLett.94.147208}
  {\bibfield  {journal} {\bibinfo  {journal} {Phys. Rev. Lett.}\ }\textbf
  {\bibinfo {volume} {94}},\ \bibinfo {pages} {147208} (\bibinfo {year}
  {2005})}\BibitemShut {NoStop}%
\bibitem [{\citenamefont {Giampaolo}\ \emph {et~al.}(2008)\citenamefont
  {Giampaolo}, \citenamefont {Adesso},\ and\ \citenamefont
  {Illuminati}}]{Giampaolo2008}%
  \BibitemOpen
  \bibfield  {author} {\bibinfo {author} {\bibfnamefont {S.~M.}\ \bibnamefont
  {Giampaolo}}, \bibinfo {author} {\bibfnamefont {G.}~\bibnamefont {Adesso}},\
  and\ \bibinfo {author} {\bibfnamefont {F.}~\bibnamefont {Illuminati}},\
  }\bibfield  {title} {\bibinfo {title} {Theory of ground state factorization
  in quantum cooperative systems},\ }\href
  {https://doi.org/10.1103/PhysRevLett.100.197201} {\bibfield  {journal}
  {\bibinfo  {journal} {Phys. Rev. Lett.}\ }\textbf {\bibinfo {volume} {100}},\
  \bibinfo {pages} {197201} (\bibinfo {year} {2008})}\BibitemShut {NoStop}%
\bibitem [{\citenamefont {Giampaolo}\ \emph {et~al.}(2009)\citenamefont
  {Giampaolo}, \citenamefont {Adesso},\ and\ \citenamefont
  {Illuminati}}]{Giampaolo2009}%
  \BibitemOpen
  \bibfield  {author} {\bibinfo {author} {\bibfnamefont {S.~M.}\ \bibnamefont
  {Giampaolo}}, \bibinfo {author} {\bibfnamefont {G.}~\bibnamefont {Adesso}},\
  and\ \bibinfo {author} {\bibfnamefont {F.}~\bibnamefont {Illuminati}},\
  }\bibfield  {title} {\bibinfo {title} {Separability and ground-state
  factorization in quantum spin systems},\ }\href
  {https://doi.org/10.1103/PhysRevB.79.224434} {\bibfield  {journal} {\bibinfo
  {journal} {Phys. Rev. B}\ }\textbf {\bibinfo {volume} {79}},\ \bibinfo
  {pages} {224434} (\bibinfo {year} {2009})}\BibitemShut {NoStop}%
\bibitem [{\citenamefont {Rossignoli}\ \emph {et~al.}(2009)\citenamefont
  {Rossignoli}, \citenamefont {Canosa},\ and\ \citenamefont
  {Matera}}]{Rossignoli2009}%
  \BibitemOpen
  \bibfield  {author} {\bibinfo {author} {\bibfnamefont {R.}~\bibnamefont
  {Rossignoli}}, \bibinfo {author} {\bibfnamefont {N.}~\bibnamefont {Canosa}},\
  and\ \bibinfo {author} {\bibfnamefont {J.~M.}\ \bibnamefont {Matera}},\
  }\bibfield  {title} {\bibinfo {title} {Factorization and entanglement in
  general $xyz$ spin arrays in nonuniform transverse fields},\ }\href
  {https://doi.org/10.1103/PhysRevA.80.062325} {\bibfield  {journal} {\bibinfo
  {journal} {Phys. Rev. A}\ }\textbf {\bibinfo {volume} {80}},\ \bibinfo
  {pages} {062325} (\bibinfo {year} {2009})}\BibitemShut {NoStop}%
\bibitem [{\citenamefont {Cerezo}\ \emph {et~al.}(2015)\citenamefont {Cerezo},
  \citenamefont {Rossignoli},\ and\ \citenamefont {Canosa}}]{Cerezo2015}%
  \BibitemOpen
  \bibfield  {author} {\bibinfo {author} {\bibfnamefont {M.}~\bibnamefont
  {Cerezo}}, \bibinfo {author} {\bibfnamefont {R.}~\bibnamefont {Rossignoli}},\
  and\ \bibinfo {author} {\bibfnamefont {N.}~\bibnamefont {Canosa}},\
  }\bibfield  {title} {\bibinfo {title} {Nontransverse factorizing fields and
  entanglement in finite spin systems},\ }\href
  {https://doi.org/10.1103/PhysRevB.92.224422} {\bibfield  {journal} {\bibinfo
  {journal} {Phys. Rev. B}\ }\textbf {\bibinfo {volume} {92}},\ \bibinfo
  {pages} {224422} (\bibinfo {year} {2015})}\BibitemShut {NoStop}%
\bibitem [{\citenamefont {Cerezo}\ \emph {et~al.}(2017)\citenamefont {Cerezo},
  \citenamefont {Rossignoli}, \citenamefont {Canosa},\ and\ \citenamefont
  {Ríos}}]{Cerezo2017}%
  \BibitemOpen
  \bibfield  {author} {\bibinfo {author} {\bibfnamefont {M.}~\bibnamefont
  {Cerezo}}, \bibinfo {author} {\bibfnamefont {R.}~\bibnamefont {Rossignoli}},
  \bibinfo {author} {\bibfnamefont {N.}~\bibnamefont {Canosa}},\ and\ \bibinfo
  {author} {\bibfnamefont {E.}~\bibnamefont {Ríos}},\ }\bibfield  {title}
  {\bibinfo {title} {Factorization and criticality in finite {XXZ} systems of
  arbitrary spin},\ }\href {https://doi.org/10.1103/PhysRevLett.119.220605}
  {\bibfield  {journal} {\bibinfo  {journal} {Phys. Rev. Lett.}\ }\textbf
  {\bibinfo {volume} {119}},\ \bibinfo {pages} {220605} (\bibinfo {year}
  {2017})}\BibitemShut {NoStop}%
\bibitem [{\citenamefont {Canosa}\ \emph {et~al.}(2020)\citenamefont {Canosa},
  \citenamefont {Mothe},\ and\ \citenamefont {Rossignoli}}]{Canosa2020}%
  \BibitemOpen
  \bibfield  {author} {\bibinfo {author} {\bibfnamefont {N.}~\bibnamefont
  {Canosa}}, \bibinfo {author} {\bibfnamefont {R.}~\bibnamefont {Mothe}},\ and\
  \bibinfo {author} {\bibfnamefont {R.}~\bibnamefont {Rossignoli}},\ }\bibfield
   {title} {\bibinfo {title} {Separability and parity transitions in {XYZ} spin
  systems under nonuniform fields},\ }\href
  {https://doi.org/10.1103/PhysRevA.101.052103} {\bibfield  {journal} {\bibinfo
   {journal} {Phys. Rev. A}\ }\textbf {\bibinfo {volume} {101}},\ \bibinfo
  {pages} {052103} (\bibinfo {year} {2020})}\BibitemShut {NoStop}%
\bibitem [{\citenamefont {Yi}\ \emph {et~al.}(2019)\citenamefont {Yi},
  \citenamefont {You}, \citenamefont {Wu},\ and\ \citenamefont
  {Ole\'{s}}}]{Yi2019}%
  \BibitemOpen
  \bibfield  {author} {\bibinfo {author} {\bibfnamefont {T.-C.}\ \bibnamefont
  {Yi}}, \bibinfo {author} {\bibfnamefont {W.-L.}\ \bibnamefont {You}},
  \bibinfo {author} {\bibfnamefont {N.}~\bibnamefont {Wu}},\ and\ \bibinfo
  {author} {\bibfnamefont {A.~M.}\ \bibnamefont {Ole\'{s}}},\ }\bibfield
  {title} {\bibinfo {title} {Criticality and factorization in the {H}eisenberg
  chain with {D}zyaloshinskii-{M}oriya interaction},\ }\href
  {https://doi.org/10.1103/PhysRevB.100.024423} {\bibfield  {journal} {\bibinfo
   {journal} {Phys. Rev. B}\ }\textbf {\bibinfo {volume} {100}},\ \bibinfo
  {pages} {024423} (\bibinfo {year} {2019})}\BibitemShut {NoStop}%
\bibitem [{\citenamefont {Thakur}\ and\ \citenamefont
  {Durganandini}(2020)}]{Thakur2020}%
  \BibitemOpen
  \bibfield  {author} {\bibinfo {author} {\bibfnamefont {P.}~\bibnamefont
  {Thakur}}\ and\ \bibinfo {author} {\bibfnamefont {P.}~\bibnamefont
  {Durganandini}},\ }\bibfield  {title} {\bibinfo {title} {Factorization,
  coherence, and asymmetry in the {H}eisenberg spin-$\frac{1}{2}$ {XXZ} chain
  with {D}zyaloshinskii-{M}oriya interaction in transverse magnetic field},\
  }\href {https://doi.org/10.1103/PhysRevB.102.064409} {\bibfield  {journal}
  {\bibinfo  {journal} {Phys. Rev. B}\ }\textbf {\bibinfo {volume} {102}},\
  \bibinfo {pages} {064409} (\bibinfo {year} {2020})}\BibitemShut {NoStop}%
\bibitem [{\citenamefont {Petrovich}\ \emph {et~al.}(2022)\citenamefont
  {Petrovich}, \citenamefont {Canosa},\ and\ \citenamefont
  {Rossignoli}}]{Petrovich2022}%
  \BibitemOpen
  \bibfield  {author} {\bibinfo {author} {\bibfnamefont {F.}~\bibnamefont
  {Petrovich}}, \bibinfo {author} {\bibfnamefont {N.}~\bibnamefont {Canosa}},\
  and\ \bibinfo {author} {\bibfnamefont {R.}~\bibnamefont {Rossignoli}},\
  }\bibfield  {title} {\bibinfo {title} {Ground-state separability and
  criticality in interacting many-particle systems},\ }\href
  {https://doi.org/10.1103/PhysRevA.105.032212} {\bibfield  {journal} {\bibinfo
   {journal} {Phys. Rev. A}\ }\textbf {\bibinfo {volume} {105}},\ \bibinfo
  {pages} {032212} (\bibinfo {year} {2022})}\BibitemShut {NoStop}%
\bibitem [{\citenamefont {Petrovich}\ \emph {et~al.}(2024)\citenamefont
  {Petrovich}, \citenamefont {Rossignoli},\ and\ \citenamefont
  {Canosa}}]{Petrovich2024}%
  \BibitemOpen
  \bibfield  {author} {\bibinfo {author} {\bibfnamefont {F.}~\bibnamefont
  {Petrovich}}, \bibinfo {author} {\bibfnamefont {R.}~\bibnamefont
  {Rossignoli}},\ and\ \bibinfo {author} {\bibfnamefont {N.}~\bibnamefont
  {Canosa}},\ }\bibfield  {title} {\bibinfo {title} {Covariance-based method
  for eigenstate factorization and generalized singlets},\ }\href
  {https://doi.org/10.1103/PhysRevA.110.052213} {\bibfield  {journal} {\bibinfo
   {journal} {Phys. Rev. A}\ }\textbf {\bibinfo {volume} {110}},\ \bibinfo
  {pages} {052213} (\bibinfo {year} {2024})}\BibitemShut {NoStop}%
\bibitem [{\citenamefont {Laurell}\ \emph {et~al.}(2021)\citenamefont
  {Laurell}, \citenamefont {Scheie}, \citenamefont {Mukherjee}, \citenamefont
  {Koza}, \citenamefont {Enderle}, \citenamefont {Tylczynski}, \citenamefont
  {Okamoto}, \citenamefont {Coldea}, \citenamefont {Tennant},\ and\
  \citenamefont {Alvarez}}]{Laurell2021}%
  \BibitemOpen
  \bibfield  {author} {\bibinfo {author} {\bibfnamefont {P.}~\bibnamefont
  {Laurell}}, \bibinfo {author} {\bibfnamefont {A.}~\bibnamefont {Scheie}},
  \bibinfo {author} {\bibfnamefont {C.~J.}\ \bibnamefont {Mukherjee}}, \bibinfo
  {author} {\bibfnamefont {M.~M.}\ \bibnamefont {Koza}}, \bibinfo {author}
  {\bibfnamefont {M.}~\bibnamefont {Enderle}}, \bibinfo {author} {\bibfnamefont
  {Z.}~\bibnamefont {Tylczynski}}, \bibinfo {author} {\bibfnamefont
  {S.}~\bibnamefont {Okamoto}}, \bibinfo {author} {\bibfnamefont
  {R.}~\bibnamefont {Coldea}}, \bibinfo {author} {\bibfnamefont {D.~A.}\
  \bibnamefont {Tennant}},\ and\ \bibinfo {author} {\bibfnamefont
  {G.}~\bibnamefont {Alvarez}},\ }\bibfield  {title} {\bibinfo {title}
  {Quantifying and controlling entanglement in the quantum magnet
  ${\mathrm{cs}}_{2}{\mathrm{cocl}}_{4}$},\ }\href
  {https://doi.org/10.1103/PhysRevLett.127.037201} {\bibfield  {journal}
  {\bibinfo  {journal} {Phys. Rev. Lett.}\ }\textbf {\bibinfo {volume} {127}},\
  \bibinfo {pages} {037201} (\bibinfo {year} {2021})}\BibitemShut {NoStop}%
\bibitem [{\citenamefont {Bloch}\ \emph {et~al.}(2008)\citenamefont {Bloch},
  \citenamefont {Dalibard},\ and\ \citenamefont {Zwerger}}]{Bloch2008}%
  \BibitemOpen
  \bibfield  {author} {\bibinfo {author} {\bibfnamefont {I.}~\bibnamefont
  {Bloch}}, \bibinfo {author} {\bibfnamefont {J.}~\bibnamefont {Dalibard}},\
  and\ \bibinfo {author} {\bibfnamefont {W.}~\bibnamefont {Zwerger}},\
  }\bibfield  {title} {\bibinfo {title} {Many-body physics with ultracold
  gases},\ }\href {https://doi.org/10.1103/RevModPhys.80.885} {\bibfield
  {journal} {\bibinfo  {journal} {Rev. Mod. Phys.}\ }\textbf {\bibinfo {volume}
  {80}},\ \bibinfo {pages} {885} (\bibinfo {year} {2008})}\BibitemShut
  {NoStop}%
\bibitem [{\citenamefont {Jepsen}\ \emph {et~al.}(2022)\citenamefont {Jepsen},
  \citenamefont {Lee}, \citenamefont {Lin}, \citenamefont {Dimitrova},
  \citenamefont {Margalit}, \citenamefont {Ho},\ and\ \citenamefont
  {Ketterle}}]{Jepsen2022}%
  \BibitemOpen
  \bibfield  {author} {\bibinfo {author} {\bibfnamefont {P.~N.}\ \bibnamefont
  {Jepsen}}, \bibinfo {author} {\bibfnamefont {Y.~K.~E.}\ \bibnamefont {Lee}},
  \bibinfo {author} {\bibfnamefont {H.}~\bibnamefont {Lin}}, \bibinfo {author}
  {\bibfnamefont {I.}~\bibnamefont {Dimitrova}}, \bibinfo {author}
  {\bibfnamefont {Y.}~\bibnamefont {Margalit}}, \bibinfo {author}
  {\bibfnamefont {W.~W.}\ \bibnamefont {Ho}},\ and\ \bibinfo {author}
  {\bibfnamefont {W.}~\bibnamefont {Ketterle}},\ }\bibfield  {title} {\bibinfo
  {title} {Long-lived phantom helix states in {H}eisenberg quantum magnets},\
  }\href {https://doi.org/10.1038/s41567-022-01651-7} {\bibfield  {journal}
  {\bibinfo  {journal} {Nat. Phys.}\ }\textbf {\bibinfo {volume} {18}},\
  \bibinfo {pages} {899} (\bibinfo {year} {2022})}\BibitemShut {NoStop}%
\bibitem [{\citenamefont {Gross}\ and\ \citenamefont
  {Bloch}(2017)}]{Bloch2017}%
  \BibitemOpen
  \bibfield  {author} {\bibinfo {author} {\bibfnamefont {C.}~\bibnamefont
  {Gross}}\ and\ \bibinfo {author} {\bibfnamefont {I.}~\bibnamefont {Bloch}},\
  }\bibfield  {title} {\bibinfo {title} {Quantum simulations with ultracold
  atoms in optical lattices},\ }\href {https://doi.org/10.1126/science.aal3837}
  {\bibfield  {journal} {\bibinfo  {journal} {Science}\ }\textbf {\bibinfo
  {volume} {357}},\ \bibinfo {pages} {995} (\bibinfo {year}
  {2017})}\BibitemShut {NoStop}%
\bibitem [{\citenamefont {Ebadi}\ \emph {et~al.}(2021)\citenamefont {Ebadi},
  \citenamefont {Wang}, \citenamefont {Levine}, \citenamefont {Keesling},
  \citenamefont {Semeghini}, \citenamefont {Omran}, \citenamefont {Bluvstein},
  \citenamefont {Samajdar}, \citenamefont {Pichler}, \citenamefont {Ho},
  \citenamefont {Choi}, \citenamefont {Sachdev}, \citenamefont {Greiner},
  \citenamefont {Vuletić},\ and\ \citenamefont {Lukin}}]{Ebadi2021}%
  \BibitemOpen
  \bibfield  {author} {\bibinfo {author} {\bibfnamefont {S.}~\bibnamefont
  {Ebadi}}, \bibinfo {author} {\bibfnamefont {T.~T.}\ \bibnamefont {Wang}},
  \bibinfo {author} {\bibfnamefont {H.}~\bibnamefont {Levine}}, \bibinfo
  {author} {\bibfnamefont {A.}~\bibnamefont {Keesling}}, \bibinfo {author}
  {\bibfnamefont {G.}~\bibnamefont {Semeghini}}, \bibinfo {author}
  {\bibfnamefont {A.}~\bibnamefont {Omran}}, \bibinfo {author} {\bibfnamefont
  {D.}~\bibnamefont {Bluvstein}}, \bibinfo {author} {\bibfnamefont
  {R.}~\bibnamefont {Samajdar}}, \bibinfo {author} {\bibfnamefont
  {H.}~\bibnamefont {Pichler}}, \bibinfo {author} {\bibfnamefont {W.~W.}\
  \bibnamefont {Ho}}, \bibinfo {author} {\bibfnamefont {S.}~\bibnamefont
  {Choi}}, \bibinfo {author} {\bibfnamefont {S.}~\bibnamefont {Sachdev}},
  \bibinfo {author} {\bibfnamefont {M.}~\bibnamefont {Greiner}}, \bibinfo
  {author} {\bibfnamefont {V.}~\bibnamefont {Vuletić}},\ and\ \bibinfo
  {author} {\bibfnamefont {M.~D.}\ \bibnamefont {Lukin}},\ }\bibfield  {title}
  {\bibinfo {title} {Quantum phases of matter on a 256-atom programmable
  quantum simulator},\ }\href {https://doi.org/10.1038/s41586-021-03582-4}
  {\bibfield  {journal} {\bibinfo  {journal} {Nature}\ }\textbf {\bibinfo
  {volume} {595}},\ \bibinfo {pages} {227} (\bibinfo {year}
  {2021})}\BibitemShut {NoStop}%
\bibitem [{\citenamefont {Semeghini}\ \emph {et~al.}(2021)\citenamefont
  {Semeghini}, \citenamefont {Levine}, \citenamefont {Keesling}, \citenamefont
  {Ebadi}, \citenamefont {Wang}, \citenamefont {Bluvstein}, \citenamefont
  {Verresen}, \citenamefont {Pichler}, \citenamefont {Kalinowski},
  \citenamefont {Samajdar}, \citenamefont {Omran}, \citenamefont {Sachdev},
  \citenamefont {Vishwanath}, \citenamefont {Greiner}, \citenamefont
  {Vuletić},\ and\ \citenamefont {Lukin}}]{Semeghini2021}%
  \BibitemOpen
  \bibfield  {author} {\bibinfo {author} {\bibfnamefont {G.}~\bibnamefont
  {Semeghini}}, \bibinfo {author} {\bibfnamefont {H.}~\bibnamefont {Levine}},
  \bibinfo {author} {\bibfnamefont {A.}~\bibnamefont {Keesling}}, \bibinfo
  {author} {\bibfnamefont {S.}~\bibnamefont {Ebadi}}, \bibinfo {author}
  {\bibfnamefont {T.~T.}\ \bibnamefont {Wang}}, \bibinfo {author}
  {\bibfnamefont {D.}~\bibnamefont {Bluvstein}}, \bibinfo {author}
  {\bibfnamefont {R.}~\bibnamefont {Verresen}}, \bibinfo {author}
  {\bibfnamefont {H.}~\bibnamefont {Pichler}}, \bibinfo {author} {\bibfnamefont
  {M.}~\bibnamefont {Kalinowski}}, \bibinfo {author} {\bibfnamefont
  {R.}~\bibnamefont {Samajdar}}, \bibinfo {author} {\bibfnamefont
  {A.}~\bibnamefont {Omran}}, \bibinfo {author} {\bibfnamefont
  {S.}~\bibnamefont {Sachdev}}, \bibinfo {author} {\bibfnamefont
  {A.}~\bibnamefont {Vishwanath}}, \bibinfo {author} {\bibfnamefont
  {M.}~\bibnamefont {Greiner}}, \bibinfo {author} {\bibfnamefont
  {V.}~\bibnamefont {Vuletić}},\ and\ \bibinfo {author} {\bibfnamefont
  {M.~D.}\ \bibnamefont {Lukin}},\ }\bibfield  {title} {\bibinfo {title}
  {Probing topological spin liquids on a programmable quantum simulator},\
  }\href {https://doi.org/10.1126/science.abi8794} {\bibfield  {journal}
  {\bibinfo  {journal} {Science}\ }\textbf {\bibinfo {volume} {374}},\ \bibinfo
  {pages} {1242} (\bibinfo {year} {2021})}\BibitemShut {NoStop}%
\bibitem [{\citenamefont {Chen}\ \emph
  {et~al.}(2023{\natexlab{a}})\citenamefont {Chen}, \citenamefont {Bornet},
  \citenamefont {Bintz}, \citenamefont {Emperauger}, \citenamefont {Leclerc},
  \citenamefont {Liu}, \citenamefont {Scholl}, \citenamefont {Barredo},
  \citenamefont {Hauschild}, \citenamefont {Chatterjee}, \citenamefont
  {Schuler}, \citenamefont {L{\"a}uchli}, \citenamefont {Zaletel},
  \citenamefont {Lahaye}, \citenamefont {Yao},\ and\ \citenamefont
  {Browaeys}}]{Chen2023}%
  \BibitemOpen
  \bibfield  {author} {\bibinfo {author} {\bibfnamefont {C.}~\bibnamefont
  {Chen}}, \bibinfo {author} {\bibfnamefont {G.}~\bibnamefont {Bornet}},
  \bibinfo {author} {\bibfnamefont {M.}~\bibnamefont {Bintz}}, \bibinfo
  {author} {\bibfnamefont {G.}~\bibnamefont {Emperauger}}, \bibinfo {author}
  {\bibfnamefont {L.}~\bibnamefont {Leclerc}}, \bibinfo {author} {\bibfnamefont
  {V.~S.}\ \bibnamefont {Liu}}, \bibinfo {author} {\bibfnamefont
  {P.}~\bibnamefont {Scholl}}, \bibinfo {author} {\bibfnamefont
  {D.}~\bibnamefont {Barredo}}, \bibinfo {author} {\bibfnamefont
  {J.}~\bibnamefont {Hauschild}}, \bibinfo {author} {\bibfnamefont
  {S.}~\bibnamefont {Chatterjee}}, \bibinfo {author} {\bibfnamefont
  {M.}~\bibnamefont {Schuler}}, \bibinfo {author} {\bibfnamefont {A.~M.}\
  \bibnamefont {L{\"a}uchli}}, \bibinfo {author} {\bibfnamefont {M.~P.}\
  \bibnamefont {Zaletel}}, \bibinfo {author} {\bibfnamefont {T.}~\bibnamefont
  {Lahaye}}, \bibinfo {author} {\bibfnamefont {N.~Y.}\ \bibnamefont {Yao}},\
  and\ \bibinfo {author} {\bibfnamefont {A.}~\bibnamefont {Browaeys}},\
  }\bibfield  {title} {\bibinfo {title} {Continuous symmetry breaking in a
  two-dimensional {R}ydberg array},\ }\href
  {https://doi.org/10.1038/s41586-023-05859-2} {\bibfield  {journal} {\bibinfo
  {journal} {Nature}\ }\textbf {\bibinfo {volume} {616}},\ \bibinfo {pages}
  {691} (\bibinfo {year} {2023}{\natexlab{a}})}\BibitemShut {NoStop}%
\bibitem [{\citenamefont {Sbierski}\ \emph {et~al.}(2024)\citenamefont
  {Sbierski}, \citenamefont {Bintz}, \citenamefont {Chatterjee}, \citenamefont
  {Schuler}, \citenamefont {Yao},\ and\ \citenamefont {Pollet}}]{Sbierski2023}%
  \BibitemOpen
  \bibfield  {author} {\bibinfo {author} {\bibfnamefont {B.}~\bibnamefont
  {Sbierski}}, \bibinfo {author} {\bibfnamefont {M.}~\bibnamefont {Bintz}},
  \bibinfo {author} {\bibfnamefont {S.}~\bibnamefont {Chatterjee}}, \bibinfo
  {author} {\bibfnamefont {M.}~\bibnamefont {Schuler}}, \bibinfo {author}
  {\bibfnamefont {N.~Y.}\ \bibnamefont {Yao}},\ and\ \bibinfo {author}
  {\bibfnamefont {L.}~\bibnamefont {Pollet}},\ }\bibfield  {title} {\bibinfo
  {title} {Magnetism in the two-dimensional dipolar {XY} model},\ }\href
  {https://doi.org/10.1103/PhysRevB.109.144411} {\bibfield  {journal} {\bibinfo
   {journal} {Phys. Rev. B}\ }\textbf {\bibinfo {volume} {109}},\ \bibinfo
  {pages} {144411} (\bibinfo {year} {2024})}\BibitemShut {NoStop}%
\bibitem [{\citenamefont {Browaeys}\ and\ \citenamefont
  {Lahaye}(2020)}]{Browaeys2020}%
  \BibitemOpen
  \bibfield  {author} {\bibinfo {author} {\bibfnamefont {A.}~\bibnamefont
  {Browaeys}}\ and\ \bibinfo {author} {\bibfnamefont {T.}~\bibnamefont
  {Lahaye}},\ }\bibfield  {title} {\bibinfo {title} {Many-body physics with
  individually controlled {R}ydberg atoms},\ }\href
  {https://doi.org/10.1038/s41567-019-0733-z} {\bibfield  {journal} {\bibinfo
  {journal} {Nat. Phys.}\ }\textbf {\bibinfo {volume} {16}},\ \bibinfo {pages}
  {132} (\bibinfo {year} {2020})}\BibitemShut {NoStop}%
\bibitem [{\citenamefont {Scholl}\ \emph {et~al.}(2022)\citenamefont {Scholl},
  \citenamefont {Williams}, \citenamefont {Bornet}, \citenamefont {Wallner},
  \citenamefont {Barredo}, \citenamefont {Henriet}, \citenamefont {Signoles},
  \citenamefont {Hainaut}, \citenamefont {Franz}, \citenamefont {Geier},
  \citenamefont {Tebben}, \citenamefont {Salzinger}, \citenamefont {Z\"urn},
  \citenamefont {Lahaye}, \citenamefont {Weidem\"uller},\ and\ \citenamefont
  {Browaeys}}]{Scholl2022}%
  \BibitemOpen
  \bibfield  {author} {\bibinfo {author} {\bibfnamefont {P.}~\bibnamefont
  {Scholl}}, \bibinfo {author} {\bibfnamefont {H.~J.}\ \bibnamefont
  {Williams}}, \bibinfo {author} {\bibfnamefont {G.}~\bibnamefont {Bornet}},
  \bibinfo {author} {\bibfnamefont {F.}~\bibnamefont {Wallner}}, \bibinfo
  {author} {\bibfnamefont {D.}~\bibnamefont {Barredo}}, \bibinfo {author}
  {\bibfnamefont {L.}~\bibnamefont {Henriet}}, \bibinfo {author} {\bibfnamefont
  {A.}~\bibnamefont {Signoles}}, \bibinfo {author} {\bibfnamefont
  {C.}~\bibnamefont {Hainaut}}, \bibinfo {author} {\bibfnamefont
  {T.}~\bibnamefont {Franz}}, \bibinfo {author} {\bibfnamefont
  {S.}~\bibnamefont {Geier}}, \bibinfo {author} {\bibfnamefont
  {A.}~\bibnamefont {Tebben}}, \bibinfo {author} {\bibfnamefont
  {A.}~\bibnamefont {Salzinger}}, \bibinfo {author} {\bibfnamefont
  {G.}~\bibnamefont {Z\"urn}}, \bibinfo {author} {\bibfnamefont
  {T.}~\bibnamefont {Lahaye}}, \bibinfo {author} {\bibfnamefont
  {M.}~\bibnamefont {Weidem\"uller}},\ and\ \bibinfo {author} {\bibfnamefont
  {A.}~\bibnamefont {Browaeys}},\ }\bibfield  {title} {\bibinfo {title}
  {Microwave engineering of programmable $xxz$ {H}amiltonians in arrays of
  {R}ydberg atoms},\ }\href {https://doi.org/10.1103/PRXQuantum.3.020303}
  {\bibfield  {journal} {\bibinfo  {journal} {PRX Quantum}\ }\textbf {\bibinfo
  {volume} {3}},\ \bibinfo {pages} {020303} (\bibinfo {year}
  {2022})}\BibitemShut {NoStop}%
\bibitem [{\citenamefont {Kunimi}\ \emph {et~al.}(2024)\citenamefont {Kunimi},
  \citenamefont {Tomita}, \citenamefont {Katsura},\ and\ \citenamefont
  {Kato}}]{Kunimi2024}%
  \BibitemOpen
  \bibfield  {author} {\bibinfo {author} {\bibfnamefont {M.}~\bibnamefont
  {Kunimi}}, \bibinfo {author} {\bibfnamefont {T.}~\bibnamefont {Tomita}},
  \bibinfo {author} {\bibfnamefont {H.}~\bibnamefont {Katsura}},\ and\ \bibinfo
  {author} {\bibfnamefont {Y.}~\bibnamefont {Kato}},\ }\bibfield  {title}
  {\bibinfo {title} {Proposal for simulating quantum spin models with the
  dzyaloshinskii-moriya interaction using rydberg atoms and the construction of
  asymptotic quantum many-body scar states},\ }\href
  {https://doi.org/10.1103/PhysRevA.110.043312} {\bibfield  {journal} {\bibinfo
   {journal} {Phys. Rev. A}\ }\textbf {\bibinfo {volume} {110}},\ \bibinfo
  {pages} {043312} (\bibinfo {year} {2024})}\BibitemShut {NoStop}%
\bibitem [{\citenamefont {King}\ \emph {et~al.}(2018)\citenamefont {King},
  \citenamefont {Carrasquilla}, \citenamefont {Raymond}, \citenamefont
  {Ozfidan}, \citenamefont {Andriyash}, \citenamefont {Berkley}, \citenamefont
  {Reis}, \citenamefont {Lanting}, \citenamefont {Harris}, \citenamefont
  {Altomare}, \citenamefont {Boothby}, \citenamefont {Bunyk}, \citenamefont
  {Enderud}, \citenamefont {Fr{\'e}chette}, \citenamefont {Hoskinson},
  \citenamefont {Ladizinsky}, \citenamefont {Oh}, \citenamefont
  {Poulin-Lamarre}, \citenamefont {Rich}, \citenamefont {Sato}, \citenamefont
  {Smirnov}, \citenamefont {Swenson}, \citenamefont {Volkmann}, \citenamefont
  {Whittaker}, \citenamefont {Yao}, \citenamefont {Ladizinsky}, \citenamefont
  {Johnson}, \citenamefont {Hilton},\ and\ \citenamefont {Amin}}]{King2018}%
  \BibitemOpen
  \bibfield  {author} {\bibinfo {author} {\bibfnamefont {A.~D.}\ \bibnamefont
  {King}}, \bibinfo {author} {\bibfnamefont {J.}~\bibnamefont {Carrasquilla}},
  \bibinfo {author} {\bibfnamefont {J.}~\bibnamefont {Raymond}}, \bibinfo
  {author} {\bibfnamefont {I.}~\bibnamefont {Ozfidan}}, \bibinfo {author}
  {\bibfnamefont {E.}~\bibnamefont {Andriyash}}, \bibinfo {author}
  {\bibfnamefont {A.}~\bibnamefont {Berkley}}, \bibinfo {author} {\bibfnamefont
  {M.}~\bibnamefont {Reis}}, \bibinfo {author} {\bibfnamefont {T.}~\bibnamefont
  {Lanting}}, \bibinfo {author} {\bibfnamefont {R.}~\bibnamefont {Harris}},
  \bibinfo {author} {\bibfnamefont {F.}~\bibnamefont {Altomare}}, \bibinfo
  {author} {\bibfnamefont {K.}~\bibnamefont {Boothby}}, \bibinfo {author}
  {\bibfnamefont {P.~I.}\ \bibnamefont {Bunyk}}, \bibinfo {author}
  {\bibfnamefont {C.}~\bibnamefont {Enderud}}, \bibinfo {author} {\bibfnamefont
  {A.}~\bibnamefont {Fr{\'e}chette}}, \bibinfo {author} {\bibfnamefont
  {E.}~\bibnamefont {Hoskinson}}, \bibinfo {author} {\bibfnamefont
  {N.}~\bibnamefont {Ladizinsky}}, \bibinfo {author} {\bibfnamefont
  {T.}~\bibnamefont {Oh}}, \bibinfo {author} {\bibfnamefont {G.}~\bibnamefont
  {Poulin-Lamarre}}, \bibinfo {author} {\bibfnamefont {C.}~\bibnamefont
  {Rich}}, \bibinfo {author} {\bibfnamefont {Y.}~\bibnamefont {Sato}}, \bibinfo
  {author} {\bibfnamefont {A.~Y.}\ \bibnamefont {Smirnov}}, \bibinfo {author}
  {\bibfnamefont {L.~J.}\ \bibnamefont {Swenson}}, \bibinfo {author}
  {\bibfnamefont {M.~H.}\ \bibnamefont {Volkmann}}, \bibinfo {author}
  {\bibfnamefont {J.}~\bibnamefont {Whittaker}}, \bibinfo {author}
  {\bibfnamefont {J.}~\bibnamefont {Yao}}, \bibinfo {author} {\bibfnamefont
  {E.}~\bibnamefont {Ladizinsky}}, \bibinfo {author} {\bibfnamefont {M.~W.}\
  \bibnamefont {Johnson}}, \bibinfo {author} {\bibfnamefont {J.}~\bibnamefont
  {Hilton}},\ and\ \bibinfo {author} {\bibfnamefont {M.~H.}\ \bibnamefont
  {Amin}},\ }\bibfield  {title} {\bibinfo {title} {Observation of topological
  phenomena in a programmable lattice of 1,800 qubits},\ }\href
  {https://doi.org/10.1038/s41586-018-0410-x} {\bibfield  {journal} {\bibinfo
  {journal} {Nature}\ }\textbf {\bibinfo {volume} {560}},\ \bibinfo {pages}
  {456} (\bibinfo {year} {2018})}\BibitemShut {NoStop}%
\bibitem [{\citenamefont {Tacchino}\ \emph {et~al.}(2020)\citenamefont
  {Tacchino}, \citenamefont {Chiesa}, \citenamefont {Carretta},\ and\
  \citenamefont {Gerace}}]{Tacchino2020}%
  \BibitemOpen
  \bibfield  {author} {\bibinfo {author} {\bibfnamefont {F.}~\bibnamefont
  {Tacchino}}, \bibinfo {author} {\bibfnamefont {A.}~\bibnamefont {Chiesa}},
  \bibinfo {author} {\bibfnamefont {S.}~\bibnamefont {Carretta}},\ and\
  \bibinfo {author} {\bibfnamefont {D.}~\bibnamefont {Gerace}},\ }\bibfield
  {title} {\bibinfo {title} {Quantum computers as universal quantum simulators:
  State-of-the-art and perspectives},\ }\href
  {https://doi.org/https://doi.org/10.1002/qute.201900052} {\bibfield
  {journal} {\bibinfo  {journal} {Adv. Quant. Tech.}\ }\textbf {\bibinfo
  {volume} {3}},\ \bibinfo {pages} {1900052} (\bibinfo {year}
  {2020})}\BibitemShut {NoStop}%
\bibitem [{\citenamefont {Khajetoorians}\ \emph {et~al.}(2011)\citenamefont
  {Khajetoorians}, \citenamefont {Wiebe}, \citenamefont {Chilian},\ and\
  \citenamefont {Wiesendanger}}]{Khajetoorians2011}%
  \BibitemOpen
  \bibfield  {author} {\bibinfo {author} {\bibfnamefont {A.~A.}\ \bibnamefont
  {Khajetoorians}}, \bibinfo {author} {\bibfnamefont {J.}~\bibnamefont
  {Wiebe}}, \bibinfo {author} {\bibfnamefont {B.}~\bibnamefont {Chilian}},\
  and\ \bibinfo {author} {\bibfnamefont {R.}~\bibnamefont {Wiesendanger}},\
  }\bibfield  {title} {\bibinfo {title} {Realizing all-spin\textendash based
  logic operations atom by atom},\ }\href
  {https://doi.org/10.1126/science.1201725} {\bibfield  {journal} {\bibinfo
  {journal} {Science}\ }\textbf {\bibinfo {volume} {332}},\ \bibinfo {pages}
  {1062} (\bibinfo {year} {2011})}\BibitemShut {NoStop}%
\bibitem [{\citenamefont {Khajetoorians}\ \emph {et~al.}(2013)\citenamefont
  {Khajetoorians}, \citenamefont {Baxevanis}, \citenamefont {Hübner},
  \citenamefont {Schlenk}, \citenamefont {Krause}, \citenamefont {Wehling},
  \citenamefont {Lounis}, \citenamefont {Lichtenstein}, \citenamefont
  {Pfannkuche}, \citenamefont {Wiebe},\ and\ \citenamefont
  {Wiesendanger}}]{Khajetoorians2013}%
  \BibitemOpen
  \bibfield  {author} {\bibinfo {author} {\bibfnamefont {A.~A.}\ \bibnamefont
  {Khajetoorians}}, \bibinfo {author} {\bibfnamefont {B.}~\bibnamefont
  {Baxevanis}}, \bibinfo {author} {\bibfnamefont {C.}~\bibnamefont {Hübner}},
  \bibinfo {author} {\bibfnamefont {T.}~\bibnamefont {Schlenk}}, \bibinfo
  {author} {\bibfnamefont {S.}~\bibnamefont {Krause}}, \bibinfo {author}
  {\bibfnamefont {T.~O.}\ \bibnamefont {Wehling}}, \bibinfo {author}
  {\bibfnamefont {S.}~\bibnamefont {Lounis}}, \bibinfo {author} {\bibfnamefont
  {A.}~\bibnamefont {Lichtenstein}}, \bibinfo {author} {\bibfnamefont
  {D.}~\bibnamefont {Pfannkuche}}, \bibinfo {author} {\bibfnamefont
  {J.}~\bibnamefont {Wiebe}},\ and\ \bibinfo {author} {\bibfnamefont
  {R.}~\bibnamefont {Wiesendanger}},\ }\bibfield  {title} {\bibinfo {title}
  {Current-driven spin dynamics of artificially constructed quantum magnets},\
  }\href {https://doi.org/10.1126/science.1228519} {\bibfield  {journal}
  {\bibinfo  {journal} {Science}\ }\textbf {\bibinfo {volume} {339}},\ \bibinfo
  {pages} {55} (\bibinfo {year} {2013})}\BibitemShut {NoStop}%
\bibitem [{\citenamefont {Chen}\ \emph
  {et~al.}(2023{\natexlab{b}})\citenamefont {Chen}, \citenamefont {Bae},\ and\
  \citenamefont {Heinrich}}]{Chen2022}%
  \BibitemOpen
  \bibfield  {author} {\bibinfo {author} {\bibfnamefont {Y.}~\bibnamefont
  {Chen}}, \bibinfo {author} {\bibfnamefont {Y.}~\bibnamefont {Bae}},\ and\
  \bibinfo {author} {\bibfnamefont {A.~J.}\ \bibnamefont {Heinrich}},\
  }\bibfield  {title} {\bibinfo {title} {Harnessing the quantum behavior of
  spins on surfaces},\ }\href
  {https://doi.org/https://doi.org/10.1002/adma.202107534} {\bibfield
  {journal} {\bibinfo  {journal} {Adv. Mater.}\ }\textbf {\bibinfo {volume}
  {35}},\ \bibinfo {pages} {2107534} (\bibinfo {year}
  {2023}{\natexlab{b}})}\BibitemShut {NoStop}%
\bibitem [{\citenamefont {Kahn}(1993)}]{Kahn1993}%
  \BibitemOpen
  \bibfield  {author} {\bibinfo {author} {\bibfnamefont {O.}~\bibnamefont
  {Kahn}},\ }\href@noop {} {\emph {\bibinfo {title} {Molecular Magnetism}}}\
  (\bibinfo  {publisher} {VCH Publishers},\ \bibinfo {address} {New York, NY},\
  \bibinfo {year} {1993})\ \bibinfo {note} {{C}h.~11}\BibitemShut {NoStop}%
\bibitem [{\citenamefont {Amato-Grill}\ \emph {et~al.}(2019)\citenamefont
  {Amato-Grill}, \citenamefont {Jepsen}, \citenamefont {Dimitrova},
  \citenamefont {Lunden},\ and\ \citenamefont {Ketterle}}]{AmatoGrill2019}%
  \BibitemOpen
  \bibfield  {author} {\bibinfo {author} {\bibfnamefont {J.}~\bibnamefont
  {Amato-Grill}}, \bibinfo {author} {\bibfnamefont {N.}~\bibnamefont {Jepsen}},
  \bibinfo {author} {\bibfnamefont {I.}~\bibnamefont {Dimitrova}}, \bibinfo
  {author} {\bibfnamefont {W.}~\bibnamefont {Lunden}},\ and\ \bibinfo {author}
  {\bibfnamefont {W.}~\bibnamefont {Ketterle}},\ }\bibfield  {title} {\bibinfo
  {title} {Interaction spectroscopy of a two-component {M}ott insulator},\
  }\href {https://doi.org/10.1103/PhysRevA.99.033612} {\bibfield  {journal}
  {\bibinfo  {journal} {Phys. Rev. A}\ }\textbf {\bibinfo {volume} {99}},\
  \bibinfo {pages} {033612} (\bibinfo {year} {2019})}\BibitemShut {NoStop}%
\bibitem [{\citenamefont {Jepsen}\ \emph {et~al.}(2020)\citenamefont {Jepsen},
  \citenamefont {Amato-Grill}, \citenamefont {Dimitrova}, \citenamefont {Ho},
  \citenamefont {Demler},\ and\ \citenamefont {Ketterle}}]{Jepsen2020}%
  \BibitemOpen
  \bibfield  {author} {\bibinfo {author} {\bibfnamefont {P.~N.}\ \bibnamefont
  {Jepsen}}, \bibinfo {author} {\bibfnamefont {J.}~\bibnamefont {Amato-Grill}},
  \bibinfo {author} {\bibfnamefont {I.}~\bibnamefont {Dimitrova}}, \bibinfo
  {author} {\bibfnamefont {W.~W.}\ \bibnamefont {Ho}}, \bibinfo {author}
  {\bibfnamefont {E.}~\bibnamefont {Demler}},\ and\ \bibinfo {author}
  {\bibfnamefont {W.}~\bibnamefont {Ketterle}},\ }\bibfield  {title} {\bibinfo
  {title} {Spin transport in a tunable {H}eisenberg model realized with
  ultracold atoms},\ }\href {https://doi.org/10.1038/s41586-020-3033-y}
  {\bibfield  {journal} {\bibinfo  {journal} {Nature}\ }\textbf {\bibinfo
  {volume} {588}},\ \bibinfo {pages} {403} (\bibinfo {year}
  {2020})}\BibitemShut {NoStop}%
\bibitem [{\citenamefont {Jepsen}\ \emph {et~al.}(2021)\citenamefont {Jepsen},
  \citenamefont {Ho}, \citenamefont {Amato-Grill}, \citenamefont {Dimitrova},
  \citenamefont {Demler},\ and\ \citenamefont {Ketterle}}]{Jepsen2021}%
  \BibitemOpen
  \bibfield  {author} {\bibinfo {author} {\bibfnamefont {P.~N.}\ \bibnamefont
  {Jepsen}}, \bibinfo {author} {\bibfnamefont {W.~W.}\ \bibnamefont {Ho}},
  \bibinfo {author} {\bibfnamefont {J.}~\bibnamefont {Amato-Grill}}, \bibinfo
  {author} {\bibfnamefont {I.}~\bibnamefont {Dimitrova}}, \bibinfo {author}
  {\bibfnamefont {E.}~\bibnamefont {Demler}},\ and\ \bibinfo {author}
  {\bibfnamefont {W.}~\bibnamefont {Ketterle}},\ }\bibfield  {title} {\bibinfo
  {title} {Transverse spin dynamics in the anisotropic {H}eisenberg model
  realized with ultracold atoms},\ }\href
  {https://doi.org/10.1103/PhysRevX.11.041054} {\bibfield  {journal} {\bibinfo
  {journal} {Phys. Rev. X}\ }\textbf {\bibinfo {volume} {11}},\ \bibinfo
  {pages} {041054} (\bibinfo {year} {2021})}\BibitemShut {NoStop}%
\bibitem [{\citenamefont {Jaksch}\ \emph {et~al.}(1998)\citenamefont {Jaksch},
  \citenamefont {Bruder}, \citenamefont {Cirac}, \citenamefont {Gardiner},\
  and\ \citenamefont {Zoller}}]{Jaksch1998}%
  \BibitemOpen
  \bibfield  {author} {\bibinfo {author} {\bibfnamefont {D.}~\bibnamefont
  {Jaksch}}, \bibinfo {author} {\bibfnamefont {C.}~\bibnamefont {Bruder}},
  \bibinfo {author} {\bibfnamefont {J.~I.}\ \bibnamefont {Cirac}}, \bibinfo
  {author} {\bibfnamefont {C.~W.}\ \bibnamefont {Gardiner}},\ and\ \bibinfo
  {author} {\bibfnamefont {P.}~\bibnamefont {Zoller}},\ }\bibfield  {title}
  {\bibinfo {title} {Cold bosonic atoms in optical lattices},\ }\href
  {https://doi.org/10.1103/PhysRevLett.81.3108} {\bibfield  {journal} {\bibinfo
   {journal} {Phys. Rev. Lett.}\ }\textbf {\bibinfo {volume} {81}},\ \bibinfo
  {pages} {3108} (\bibinfo {year} {1998})}\BibitemShut {NoStop}%
\bibitem [{\citenamefont {Duan}\ \emph {et~al.}(2003)\citenamefont {Duan},
  \citenamefont {Demler},\ and\ \citenamefont {Lukin}}]{Duan2003}%
  \BibitemOpen
  \bibfield  {author} {\bibinfo {author} {\bibfnamefont {L.-M.}\ \bibnamefont
  {Duan}}, \bibinfo {author} {\bibfnamefont {E.}~\bibnamefont {Demler}},\ and\
  \bibinfo {author} {\bibfnamefont {M.~D.}\ \bibnamefont {Lukin}},\ }\bibfield
  {title} {\bibinfo {title} {Controlling spin exchange interactions of
  ultracold atoms in optical lattices},\ }\href
  {https://doi.org/10.1103/PhysRevLett.91.090402} {\bibfield  {journal}
  {\bibinfo  {journal} {Phys. Rev. Lett.}\ }\textbf {\bibinfo {volume} {91}},\
  \bibinfo {pages} {090402} (\bibinfo {year} {2003})}\BibitemShut {NoStop}%
\bibitem [{\citenamefont {Kuklov}\ and\ \citenamefont
  {Svistunov}(2003)}]{Kuklov2003}%
  \BibitemOpen
  \bibfield  {author} {\bibinfo {author} {\bibfnamefont {A.~B.}\ \bibnamefont
  {Kuklov}}\ and\ \bibinfo {author} {\bibfnamefont {B.~V.}\ \bibnamefont
  {Svistunov}},\ }\bibfield  {title} {\bibinfo {title} {Counterflow
  superfluidity of two-species ultracold atoms in a commensurate optical
  lattice},\ }\href {https://doi.org/10.1103/PhysRevLett.90.100401} {\bibfield
  {journal} {\bibinfo  {journal} {Phys. Rev. Lett.}\ }\textbf {\bibinfo
  {volume} {90}},\ \bibinfo {pages} {100401} (\bibinfo {year}
  {2003})}\BibitemShut {NoStop}%
\bibitem [{\citenamefont {Hild}\ \emph {et~al.}(2014)\citenamefont {Hild},
  \citenamefont {Fukuhara}, \citenamefont {Schau{\ss{}}}, \citenamefont
  {Zeiher}, \citenamefont {Knap}, \citenamefont {Demler}, \citenamefont
  {Bloch},\ and\ \citenamefont {Gross}}]{Hild2014}%
  \BibitemOpen
  \bibfield  {author} {\bibinfo {author} {\bibfnamefont {S.}~\bibnamefont
  {Hild}}, \bibinfo {author} {\bibfnamefont {T.}~\bibnamefont {Fukuhara}},
  \bibinfo {author} {\bibfnamefont {P.}~\bibnamefont {Schau{\ss{}}}}, \bibinfo
  {author} {\bibfnamefont {J.}~\bibnamefont {Zeiher}}, \bibinfo {author}
  {\bibfnamefont {M.}~\bibnamefont {Knap}}, \bibinfo {author} {\bibfnamefont
  {E.}~\bibnamefont {Demler}}, \bibinfo {author} {\bibfnamefont
  {I.}~\bibnamefont {Bloch}},\ and\ \bibinfo {author} {\bibfnamefont
  {C.}~\bibnamefont {Gross}},\ }\bibfield  {title} {\bibinfo {title}
  {Far-from-equilibrium spin transport in {H}eisenberg quantum magnets},\
  }\href {https://doi.org/10.1103/PhysRevLett.113.147205} {\bibfield  {journal}
  {\bibinfo  {journal} {Phys. Rev. Lett.}\ }\textbf {\bibinfo {volume} {113}},\
  \bibinfo {pages} {147205} (\bibinfo {year} {2014})}\BibitemShut {NoStop}%
\bibitem [{\citenamefont {Trotzky}\ \emph {et~al.}(2015)\citenamefont
  {Trotzky}, \citenamefont {Beattie}, \citenamefont {Luciuk}, \citenamefont
  {Smale}, \citenamefont {Bardon}, \citenamefont {Enss}, \citenamefont
  {Taylor}, \citenamefont {Zhang},\ and\ \citenamefont
  {Thywissen}}]{Trotzky2015}%
  \BibitemOpen
  \bibfield  {author} {\bibinfo {author} {\bibfnamefont {S.}~\bibnamefont
  {Trotzky}}, \bibinfo {author} {\bibfnamefont {S.}~\bibnamefont {Beattie}},
  \bibinfo {author} {\bibfnamefont {C.}~\bibnamefont {Luciuk}}, \bibinfo
  {author} {\bibfnamefont {S.}~\bibnamefont {Smale}}, \bibinfo {author}
  {\bibfnamefont {A.~B.}\ \bibnamefont {Bardon}}, \bibinfo {author}
  {\bibfnamefont {T.}~\bibnamefont {Enss}}, \bibinfo {author} {\bibfnamefont
  {E.}~\bibnamefont {Taylor}}, \bibinfo {author} {\bibfnamefont
  {S.}~\bibnamefont {Zhang}},\ and\ \bibinfo {author} {\bibfnamefont {J.~H.}\
  \bibnamefont {Thywissen}},\ }\bibfield  {title} {\bibinfo {title}
  {Observation of the {L}eggett-{R}ice effect in a unitary {F}ermi gas},\
  }\href {https://doi.org/10.1103/PhysRevLett.114.015301} {\bibfield  {journal}
  {\bibinfo  {journal} {Phys. Rev. Lett.}\ }\textbf {\bibinfo {volume} {114}},\
  \bibinfo {pages} {015301} (\bibinfo {year} {2015})}\BibitemShut {NoStop}%
\bibitem [{\citenamefont {Gorshkov}\ \emph
  {et~al.}(2011{\natexlab{a}})\citenamefont {Gorshkov}, \citenamefont
  {Manmana}, \citenamefont {Chen}, \citenamefont {Ye}, \citenamefont {Demler},
  \citenamefont {Lukin},\ and\ \citenamefont {Rey}}]{Gorshkov2011}%
  \BibitemOpen
  \bibfield  {author} {\bibinfo {author} {\bibfnamefont {A.~V.}\ \bibnamefont
  {Gorshkov}}, \bibinfo {author} {\bibfnamefont {S.~R.}\ \bibnamefont
  {Manmana}}, \bibinfo {author} {\bibfnamefont {G.}~\bibnamefont {Chen}},
  \bibinfo {author} {\bibfnamefont {J.}~\bibnamefont {Ye}}, \bibinfo {author}
  {\bibfnamefont {E.}~\bibnamefont {Demler}}, \bibinfo {author} {\bibfnamefont
  {M.~D.}\ \bibnamefont {Lukin}},\ and\ \bibinfo {author} {\bibfnamefont
  {A.~M.}\ \bibnamefont {Rey}},\ }\bibfield  {title} {\bibinfo {title} {Tunable
  superfluidity and quantum magnetism with ultracold polar molecules},\ }\href
  {https://doi.org/10.1103/PhysRevLett.107.115301} {\bibfield  {journal}
  {\bibinfo  {journal} {Phys. Rev. Lett.}\ }\textbf {\bibinfo {volume} {107}},\
  \bibinfo {pages} {115301} (\bibinfo {year} {2011}{\natexlab{a}})}\BibitemShut
  {NoStop}%
\bibitem [{\citenamefont {Gorshkov}\ \emph
  {et~al.}(2011{\natexlab{b}})\citenamefont {Gorshkov}, \citenamefont
  {Manmana}, \citenamefont {Chen}, \citenamefont {Demler}, \citenamefont
  {Lukin},\ and\ \citenamefont {Rey}}]{Gorshkov2011_2}%
  \BibitemOpen
  \bibfield  {author} {\bibinfo {author} {\bibfnamefont {A.~V.}\ \bibnamefont
  {Gorshkov}}, \bibinfo {author} {\bibfnamefont {S.~R.}\ \bibnamefont
  {Manmana}}, \bibinfo {author} {\bibfnamefont {G.}~\bibnamefont {Chen}},
  \bibinfo {author} {\bibfnamefont {E.}~\bibnamefont {Demler}}, \bibinfo
  {author} {\bibfnamefont {M.~D.}\ \bibnamefont {Lukin}},\ and\ \bibinfo
  {author} {\bibfnamefont {A.~M.}\ \bibnamefont {Rey}},\ }\bibfield  {title}
  {\bibinfo {title} {Quantum magnetism with polar alkali-metal dimers},\ }\href
  {https://doi.org/10.1103/PhysRevA.84.033619} {\bibfield  {journal} {\bibinfo
  {journal} {Phys. Rev. A}\ }\textbf {\bibinfo {volume} {84}},\ \bibinfo
  {pages} {033619} (\bibinfo {year} {2011}{\natexlab{b}})}\BibitemShut
  {NoStop}%
\bibitem [{\citenamefont {Christakis}\ \emph {et~al.}(2023)\citenamefont
  {Christakis}, \citenamefont {Rosenberg}, \citenamefont {Raj}, \citenamefont
  {Chi}, \citenamefont {Morningstar}, \citenamefont {Huse}, \citenamefont
  {Yan},\ and\ \citenamefont {Bakr}}]{Christakis2023}%
  \BibitemOpen
  \bibfield  {author} {\bibinfo {author} {\bibfnamefont {L.}~\bibnamefont
  {Christakis}}, \bibinfo {author} {\bibfnamefont {J.~S.}\ \bibnamefont
  {Rosenberg}}, \bibinfo {author} {\bibfnamefont {R.}~\bibnamefont {Raj}},
  \bibinfo {author} {\bibfnamefont {S.}~\bibnamefont {Chi}}, \bibinfo {author}
  {\bibfnamefont {A.}~\bibnamefont {Morningstar}}, \bibinfo {author}
  {\bibfnamefont {D.~A.}\ \bibnamefont {Huse}}, \bibinfo {author}
  {\bibfnamefont {Z.~Z.}\ \bibnamefont {Yan}},\ and\ \bibinfo {author}
  {\bibfnamefont {W.~S.}\ \bibnamefont {Bakr}},\ }\bibfield  {title} {\bibinfo
  {title} {Probing site-resolved correlations in a spin system of ultracold
  molecules},\ }\href {https://doi.org/10.1038/s41586-022-05558-4} {\bibfield
  {journal} {\bibinfo  {journal} {Nature}\ }\textbf {\bibinfo {volume} {614}},\
  \bibinfo {pages} {64} (\bibinfo {year} {2023})}\BibitemShut {NoStop}%
\bibitem [{\citenamefont {Miller}\ \emph {et~al.}(2024)\citenamefont {Miller},
  \citenamefont {Carroll}, \citenamefont {Lin}, \citenamefont {Hirzler},
  \citenamefont {Gao}, \citenamefont {Zhou}, \citenamefont {Lukin},\ and\
  \citenamefont {Ye}}]{Miller2024}%
  \BibitemOpen
  \bibfield  {author} {\bibinfo {author} {\bibfnamefont {C.}~\bibnamefont
  {Miller}}, \bibinfo {author} {\bibfnamefont {A.~N.}\ \bibnamefont {Carroll}},
  \bibinfo {author} {\bibfnamefont {J.}~\bibnamefont {Lin}}, \bibinfo {author}
  {\bibfnamefont {H.}~\bibnamefont {Hirzler}}, \bibinfo {author} {\bibfnamefont
  {H.}~\bibnamefont {Gao}}, \bibinfo {author} {\bibfnamefont {H.}~\bibnamefont
  {Zhou}}, \bibinfo {author} {\bibfnamefont {M.~D.}\ \bibnamefont {Lukin}},\
  and\ \bibinfo {author} {\bibfnamefont {J.}~\bibnamefont {Ye}},\ }\bibfield
  {title} {\bibinfo {title} {Two-axis twisting using floquet-engineered {XYZ}
  spin models with polar molecules},\ }\href
  {https://doi.org/10.1038/s41586-024-07883-2} {\bibfield  {journal} {\bibinfo
  {journal} {Nature}\ }\textbf {\bibinfo {volume} {633}},\ \bibinfo {pages}
  {332} (\bibinfo {year} {2024})}\BibitemShut {NoStop}%
\bibitem [{\citenamefont {Kranzl}\ \emph {et~al.}(2023)\citenamefont {Kranzl},
  \citenamefont {Birnkammer}, \citenamefont {Joshi}, \citenamefont
  {Bastianello}, \citenamefont {Blatt}, \citenamefont {Knap},\ and\
  \citenamefont {Roos}}]{Kranzl2023}%
  \BibitemOpen
  \bibfield  {author} {\bibinfo {author} {\bibfnamefont {F.}~\bibnamefont
  {Kranzl}}, \bibinfo {author} {\bibfnamefont {S.}~\bibnamefont {Birnkammer}},
  \bibinfo {author} {\bibfnamefont {M.~K.}\ \bibnamefont {Joshi}}, \bibinfo
  {author} {\bibfnamefont {A.}~\bibnamefont {Bastianello}}, \bibinfo {author}
  {\bibfnamefont {R.}~\bibnamefont {Blatt}}, \bibinfo {author} {\bibfnamefont
  {M.}~\bibnamefont {Knap}},\ and\ \bibinfo {author} {\bibfnamefont {C.~F.}\
  \bibnamefont {Roos}},\ }\bibfield  {title} {\bibinfo {title} {Observation of
  magnon bound states in the long-range, anisotropic {H}eisenberg model},\
  }\href {https://doi.org/10.1103/PhysRevX.13.031017} {\bibfield  {journal}
  {\bibinfo  {journal} {Phys. Rev. X}\ }\textbf {\bibinfo {volume} {13}},\
  \bibinfo {pages} {031017} (\bibinfo {year} {2023})}\BibitemShut {NoStop}%
\bibitem [{\citenamefont {Nielsen}\ and\ \citenamefont
  {Chuang}(2010)}]{NielsenChuang2010}%
  \BibitemOpen
  \bibfield  {author} {\bibinfo {author} {\bibfnamefont {M.~A.}\ \bibnamefont
  {Nielsen}}\ and\ \bibinfo {author} {\bibfnamefont {I.~L.}\ \bibnamefont
  {Chuang}},\ }\href@noop {} {\emph {\bibinfo {title} {Quantum Computation and
  Quantum Information}}},\ \bibinfo {edition} {10th}\ ed.\ (\bibinfo
  {publisher} {Cambridge University Press},\ \bibinfo {address} {Cambridge},\
  \bibinfo {year} {2010})\ \bibinfo {note} {{C}h.~4}\BibitemShut {NoStop}%
\bibitem [{\citenamefont {Preskill}(2018)}]{Preskill2018}%
  \BibitemOpen
  \bibfield  {author} {\bibinfo {author} {\bibfnamefont {J.}~\bibnamefont
  {Preskill}},\ }\bibfield  {title} {\bibinfo {title} {Quantum computing in the
  {NISQ} era and beyond},\ }\href {https://doi.org/10.22331/q-2018-08-06-79}
  {\bibfield  {journal} {\bibinfo  {journal} {Quantum}\ }\textbf {\bibinfo
  {volume} {2}},\ \bibinfo {pages} {79} (\bibinfo {year} {2018})}\BibitemShut
  {NoStop}%
\bibitem [{\citenamefont {Acharya}\ \emph {et~al.}(2025)\citenamefont {Acharya}
  \emph {et~al.}}]{Acharya2025}%
  \BibitemOpen
  \bibfield  {author} {\bibinfo {author} {\bibfnamefont {R.}~\bibnamefont
  {Acharya}} \emph {et~al.},\ }\bibfield  {title} {\bibinfo {title} {Quantum
  error correction below the surface code threshold},\ }\href
  {https://doi.org/10.1038/s41586-024-08449-y} {\bibfield  {journal} {\bibinfo
  {journal} {Nature}\ }\textbf {\bibinfo {volume} {638}},\ \bibinfo {pages}
  {920} (\bibinfo {year} {2025})}\BibitemShut {NoStop}%
\bibitem [{\citenamefont {Rosenberg}\ \emph {et~al.}(2024)\citenamefont
  {Rosenberg} \emph {et~al.}}]{Rosenberg2024}%
  \BibitemOpen
  \bibfield  {author} {\bibinfo {author} {\bibfnamefont {E.}~\bibnamefont
  {Rosenberg}} \emph {et~al.},\ }\bibfield  {title} {\bibinfo {title} {Dynamics
  of magnetization at infinite temperature in a {H}eisenberg spin chain},\
  }\href {https://doi.org/10.1126/science.adi7877} {\bibfield  {journal}
  {\bibinfo  {journal} {Science}\ }\textbf {\bibinfo {volume} {384}},\ \bibinfo
  {pages} {48} (\bibinfo {year} {2024})}\BibitemShut {NoStop}%
\bibitem [{\citenamefont {Jensen}\ and\ \citenamefont
  {Mackintosh}(1991)}]{Jensen1991}%
  \BibitemOpen
  \bibfield  {author} {\bibinfo {author} {\bibfnamefont {J.}~\bibnamefont
  {Jensen}}\ and\ \bibinfo {author} {\bibfnamefont {A.~R.}\ \bibnamefont
  {Mackintosh}},\ }\href@noop {} {\emph {\bibinfo {title} {Rare Earth
  Magnetism: {S}tructures and Excitations}}},\ International Series of
  Monographs on Physics\ (\bibinfo  {publisher} {Clarendon Press},\ \bibinfo
  {address} {Oxford},\ \bibinfo {year} {1991})\ \bibinfo {note} {{C}hs.~1, 2
  and~6}\BibitemShut {NoStop}%
\bibitem [{\citenamefont {Tindall}\ \emph {et~al.}(1991)\citenamefont
  {Tindall}, \citenamefont {Steinitz}, \citenamefont {Kahrizi}, \citenamefont
  {Noakes},\ and\ \citenamefont {Ali}}]{Tindall1991}%
  \BibitemOpen
  \bibfield  {author} {\bibinfo {author} {\bibfnamefont {D.~A.}\ \bibnamefont
  {Tindall}}, \bibinfo {author} {\bibfnamefont {M.~O.}\ \bibnamefont
  {Steinitz}}, \bibinfo {author} {\bibfnamefont {M.}~\bibnamefont {Kahrizi}},
  \bibinfo {author} {\bibfnamefont {D.~R.}\ \bibnamefont {Noakes}},\ and\
  \bibinfo {author} {\bibfnamefont {N.}~\bibnamefont {Ali}},\ }\bibfield
  {title} {\bibinfo {title} {Investigation of the helimagnetic phases of
  holmium in a c‐axis magnetic field},\ }\href
  {https://doi.org/10.1063/1.347913} {\bibfield  {journal} {\bibinfo  {journal}
  {J. Appl. Phys.}\ }\textbf {\bibinfo {volume} {69}},\ \bibinfo {pages} {5691}
  (\bibinfo {year} {1991})}\BibitemShut {NoStop}%
\bibitem [{\citenamefont {Herz}\ and\ \citenamefont
  {Kronmüller}(1978)}]{Herz1978}%
  \BibitemOpen
  \bibfield  {author} {\bibinfo {author} {\bibfnamefont {R.}~\bibnamefont
  {Herz}}\ and\ \bibinfo {author} {\bibfnamefont {H.}~\bibnamefont
  {Kronmüller}},\ }\bibfield  {title} {\bibinfo {title} {Field-induced phase
  transitions in the helical state of dysprosium},\ }\href
  {https://doi.org/https://doi.org/10.1002/pssa.2210470215} {\bibfield
  {journal} {\bibinfo  {journal} {Phys. Status Solidi A}\ }\textbf {\bibinfo
  {volume} {47}},\ \bibinfo {pages} {451} (\bibinfo {year} {1978})}\BibitemShut
  {NoStop}%
\bibitem [{\citenamefont {Palmer}\ \emph {et~al.}(1982)\citenamefont {Palmer},
  \citenamefont {Baruchel}, \citenamefont {Farrant}, \citenamefont {Jones},\
  and\ \citenamefont {Schlenker}}]{Palmer1982}%
  \BibitemOpen
  \bibfield  {author} {\bibinfo {author} {\bibfnamefont {S.~B.}\ \bibnamefont
  {Palmer}}, \bibinfo {author} {\bibfnamefont {J.}~\bibnamefont {Baruchel}},
  \bibinfo {author} {\bibfnamefont {S.}~\bibnamefont {Farrant}}, \bibinfo
  {author} {\bibfnamefont {D.}~\bibnamefont {Jones}},\ and\ \bibinfo {author}
  {\bibfnamefont {M.}~\bibnamefont {Schlenker}},\ }\bibinfo {title}
  {Observation of spiral spin antiferromagnetic domains in single crystal
  terbium},\ in\ \href {https://doi.org/10.1007/978-1-4613-3406-4_88} {\emph
  {\bibinfo {booktitle} {The Rare Earths in Modern Science and Technology: Vol.
  3}}},\ \bibinfo {editor} {edited by\ \bibinfo {editor} {\bibfnamefont
  {G.~J.}\ \bibnamefont {McCarthy}}, \bibinfo {editor} {\bibfnamefont {H.~B.}\
  \bibnamefont {Silber}}, \bibinfo {editor} {\bibfnamefont {J.~J.}\
  \bibnamefont {Rhyne}},\ and\ \bibinfo {editor} {\bibfnamefont {F.~M.}\
  \bibnamefont {Kalina}}}\ (\bibinfo  {publisher} {Springer US},\ \bibinfo
  {address} {Boston, MA},\ \bibinfo {year} {1982})\ p.\ \bibinfo {pages}
  {413}\BibitemShut {NoStop}%
\bibitem [{\citenamefont {Blundell}(2001)}]{Blundell2001}%
  \BibitemOpen
  \bibfield  {author} {\bibinfo {author} {\bibfnamefont {S.}~\bibnamefont
  {Blundell}},\ }\href@noop {} {\emph {\bibinfo {title} {Magnetism in Condensed
  Matter}}},\ Oxford Master Series in Condensed Matter Physics\ (\bibinfo
  {publisher} {Oxford University Press},\ \bibinfo {address} {Oxford},\
  \bibinfo {year} {2001})\ \bibinfo {note} {{C}h.~5}\BibitemShut {NoStop}%
\bibitem [{\citenamefont {Podlesnyak}\ and\ \citenamefont
  {Prokhnenko}(2026)}]{Podlesnyak2026}%
  \BibitemOpen
  \bibfield  {author} {\bibinfo {author} {\bibfnamefont {A.}~\bibnamefont
  {Podlesnyak}}\ and\ \bibinfo {author} {\bibfnamefont {O.}~\bibnamefont
  {Prokhnenko}},\ }\bibfield  {title} {\bibinfo {title} {From quantum spin
  chains to classical helimagnets in natural magnetic minerals},\ }\href
  {https://doi.org/10.1142/S0217984926300097} {\bibfield  {journal} {\bibinfo
  {journal} {Mod. Phys. Lett. B}\ } (\bibinfo {year} {2026})}\BibitemShut
  {NoStop}%
\bibitem [{\citenamefont {Nikitin}\ \emph {et~al.}(2023)\citenamefont
  {Nikitin}, \citenamefont {Xie}, \citenamefont {Gazizulina}, \citenamefont
  {Ouladdiaf}, \citenamefont {Rodr{\'\i}guez~Velamaz{\'a}n}, \citenamefont
  {D{\'\i}az-Ortega}, \citenamefont {Nojiri}, \citenamefont {Anovitz},
  \citenamefont {dos Santos}, \citenamefont {Prokhnenko},\ and\ \citenamefont
  {Podlesnyak}}]{Nikitin2023}%
  \BibitemOpen
  \bibfield  {author} {\bibinfo {author} {\bibfnamefont {S.~E.}\ \bibnamefont
  {Nikitin}}, \bibinfo {author} {\bibfnamefont {T.}~\bibnamefont {Xie}},
  \bibinfo {author} {\bibfnamefont {A.}~\bibnamefont {Gazizulina}}, \bibinfo
  {author} {\bibfnamefont {B.}~\bibnamefont {Ouladdiaf}}, \bibinfo {author}
  {\bibfnamefont {J.~A.}\ \bibnamefont {Rodr{\'\i}guez~Velamaz{\'a}n}},
  \bibinfo {author} {\bibfnamefont {I.~F.}\ \bibnamefont {D{\'\i}az-Ortega}},
  \bibinfo {author} {\bibfnamefont {H.}~\bibnamefont {Nojiri}}, \bibinfo
  {author} {\bibfnamefont {L.~M.}\ \bibnamefont {Anovitz}}, \bibinfo {author}
  {\bibfnamefont {A.~M.}\ \bibnamefont {dos Santos}}, \bibinfo {author}
  {\bibfnamefont {O.}~\bibnamefont {Prokhnenko}},\ and\ \bibinfo {author}
  {\bibfnamefont {A.}~\bibnamefont {Podlesnyak}},\ }\bibfield  {title}
  {\bibinfo {title} {Helical spin dynamics in commensurate magnets: {A} study
  on brochantite, {Cu$_4$SO$_4$(OH)$_6$}},\ }\href
  {https://doi.org/10.1103/PhysRevResearch.5.033111} {\bibfield  {journal}
  {\bibinfo  {journal} {Phys. Rev. Res.}\ }\textbf {\bibinfo {volume} {5}},\
  \bibinfo {pages} {033111} (\bibinfo {year} {2023})}\BibitemShut {NoStop}%
\bibitem [{\citenamefont {Schliemann}\ and\ \citenamefont
  {Mertens}(1998)}]{Schliemann1998}%
  \BibitemOpen
  \bibfield  {author} {\bibinfo {author} {\bibfnamefont {J.}~\bibnamefont
  {Schliemann}}\ and\ \bibinfo {author} {\bibfnamefont {F.~G.}\ \bibnamefont
  {Mertens}},\ }\bibfield  {title} {\bibinfo {title} {Semiclassical description
  of {H}eisenberg models via spin-coherent states},\ }\href
  {https://doi.org/10.1088/0953-8984/10/5/016} {\bibfield  {journal} {\bibinfo
  {journal} {J. Phys.: Cond. Mat.}\ }\textbf {\bibinfo {volume} {10}},\
  \bibinfo {pages} {1091} (\bibinfo {year} {1998})}\BibitemShut {NoStop}%
\bibitem [{\citenamefont {Kim}\ and\ \citenamefont
  {Tserkovnyak}(2016)}]{Kim2016}%
  \BibitemOpen
  \bibfield  {author} {\bibinfo {author} {\bibfnamefont {S.~K.}\ \bibnamefont
  {Kim}}\ and\ \bibinfo {author} {\bibfnamefont {Y.}~\bibnamefont
  {Tserkovnyak}},\ }\bibfield  {title} {\bibinfo {title} {Topological effects
  on quantum phase slips in superfluid spin transport},\ }\href
  {https://doi.org/10.1103/PhysRevLett.116.127201} {\bibfield  {journal}
  {\bibinfo  {journal} {Phys. Rev. Lett.}\ }\textbf {\bibinfo {volume} {116}},\
  \bibinfo {pages} {127201} (\bibinfo {year} {2016})}\BibitemShut {NoStop}%
\bibitem [{\citenamefont {Tserkovnyak}\ \emph {et~al.}(2020)\citenamefont
  {Tserkovnyak}, \citenamefont {Zou}, \citenamefont {Kim},\ and\ \citenamefont
  {Takei}}]{Tserkovnyak2020}%
  \BibitemOpen
  \bibfield  {author} {\bibinfo {author} {\bibfnamefont {Y.}~\bibnamefont
  {Tserkovnyak}}, \bibinfo {author} {\bibfnamefont {J.}~\bibnamefont {Zou}},
  \bibinfo {author} {\bibfnamefont {S.~K.}\ \bibnamefont {Kim}},\ and\ \bibinfo
  {author} {\bibfnamefont {S.}~\bibnamefont {Takei}},\ }\bibfield  {title}
  {\bibinfo {title} {Quantum hydrodynamics of spin winding},\ }\href
  {https://doi.org/10.1103/PhysRevB.102.224433} {\bibfield  {journal} {\bibinfo
   {journal} {Phys. Rev. B}\ }\textbf {\bibinfo {volume} {102}},\ \bibinfo
  {pages} {224433} (\bibinfo {year} {2020})}\BibitemShut {NoStop}%
\bibitem [{\citenamefont {Takashima}\ \emph {et~al.}(2016)\citenamefont
  {Takashima}, \citenamefont {Ishizuka},\ and\ \citenamefont
  {Balents}}]{Takashima2016}%
  \BibitemOpen
  \bibfield  {author} {\bibinfo {author} {\bibfnamefont {R.}~\bibnamefont
  {Takashima}}, \bibinfo {author} {\bibfnamefont {H.}~\bibnamefont
  {Ishizuka}},\ and\ \bibinfo {author} {\bibfnamefont {L.}~\bibnamefont
  {Balents}},\ }\bibfield  {title} {\bibinfo {title} {Quantum skyrmions in
  two-dimensional chiral magnets},\ }\href
  {https://doi.org/10.1103/PhysRevB.94.134415} {\bibfield  {journal} {\bibinfo
  {journal} {Phys. Rev. B}\ }\textbf {\bibinfo {volume} {94}},\ \bibinfo
  {pages} {1} (\bibinfo {year} {2016})}\BibitemShut {NoStop}%
\bibitem [{\citenamefont {Sotnikov}\ \emph {et~al.}(2023)\citenamefont
  {Sotnikov}, \citenamefont {Stepanov}, \citenamefont {Katsnelson},
  \citenamefont {Mila},\ and\ \citenamefont {Mazurenko}}]{Sotnikov2022}%
  \BibitemOpen
  \bibfield  {author} {\bibinfo {author} {\bibfnamefont {O.~M.}\ \bibnamefont
  {Sotnikov}}, \bibinfo {author} {\bibfnamefont {E.~A.}\ \bibnamefont
  {Stepanov}}, \bibinfo {author} {\bibfnamefont {M.~I.}\ \bibnamefont
  {Katsnelson}}, \bibinfo {author} {\bibfnamefont {F.}~\bibnamefont {Mila}},\
  and\ \bibinfo {author} {\bibfnamefont {V.~V.}\ \bibnamefont {Mazurenko}},\
  }\bibfield  {title} {\bibinfo {title} {Emergence of classical magnetic order
  from {A}nderson towers: Quantum {D}arwinism in action},\ }\href
  {https://doi.org/10.1103/PhysRevX.13.041027} {\bibfield  {journal} {\bibinfo
  {journal} {Phys. Rev. X}\ }\textbf {\bibinfo {volume} {13}},\ \bibinfo
  {pages} {041027} (\bibinfo {year} {2023})}\BibitemShut {NoStop}%
\bibitem [{\citenamefont {Haller}\ \emph {et~al.}(2022)\citenamefont {Haller},
  \citenamefont {Groenendijk}, \citenamefont {Habibi}, \citenamefont
  {Michels},\ and\ \citenamefont {Schmidt}}]{Haller2022}%
  \BibitemOpen
  \bibfield  {author} {\bibinfo {author} {\bibfnamefont {A.}~\bibnamefont
  {Haller}}, \bibinfo {author} {\bibfnamefont {S.}~\bibnamefont {Groenendijk}},
  \bibinfo {author} {\bibfnamefont {A.}~\bibnamefont {Habibi}}, \bibinfo
  {author} {\bibfnamefont {A.}~\bibnamefont {Michels}},\ and\ \bibinfo {author}
  {\bibfnamefont {T.~L.}\ \bibnamefont {Schmidt}},\ }\bibfield  {title}
  {\bibinfo {title} {Quantum skyrmion lattices in {H}eisenberg ferromagnets},\
  }\href {https://doi.org/10.1103/PhysRevResearch.4.043113} {\bibfield
  {journal} {\bibinfo  {journal} {Phys. Rev. Res.}\ }\textbf {\bibinfo {volume}
  {4}},\ \bibinfo {pages} {043113} (\bibinfo {year} {2022})}\BibitemShut
  {NoStop}%
\bibitem [{\citenamefont {Joshi}\ \emph {et~al.}(2023)\citenamefont {Joshi},
  \citenamefont {Peters},\ and\ \citenamefont {Posske}}]{Joshi2023}%
  \BibitemOpen
  \bibfield  {author} {\bibinfo {author} {\bibfnamefont {A.}~\bibnamefont
  {Joshi}}, \bibinfo {author} {\bibfnamefont {R.}~\bibnamefont {Peters}},\ and\
  \bibinfo {author} {\bibfnamefont {T.}~\bibnamefont {Posske}},\ }\bibfield
  {title} {\bibinfo {title} {Ground state properties of quantum skyrmions
  described by neural network quantum states},\ }\href
  {https://doi.org/10.1103/PhysRevB.108.094410} {\bibfield  {journal} {\bibinfo
   {journal} {Phys. Rev. B}\ }\textbf {\bibinfo {volume} {108}},\ \bibinfo
  {pages} {094410} (\bibinfo {year} {2023})}\BibitemShut {NoStop}%
\bibitem [{\citenamefont {Joshi}\ \emph {et~al.}(2024)\citenamefont {Joshi},
  \citenamefont {Peters},\ and\ \citenamefont {Posske}}]{Joshi2024}%
  \BibitemOpen
  \bibfield  {author} {\bibinfo {author} {\bibfnamefont {A.}~\bibnamefont
  {Joshi}}, \bibinfo {author} {\bibfnamefont {R.}~\bibnamefont {Peters}},\ and\
  \bibinfo {author} {\bibfnamefont {T.}~\bibnamefont {Posske}},\ }\bibfield
  {title} {\bibinfo {title} {Quantum skyrmion dynamics studied by neural
  network quantum states},\ }\href
  {https://doi.org/10.1103/PhysRevB.110.104411} {\bibfield  {journal} {\bibinfo
   {journal} {Phys. Rev. B}\ }\textbf {\bibinfo {volume} {110}},\ \bibinfo
  {pages} {104411} (\bibinfo {year} {2024})}\BibitemShut {NoStop}%
\bibitem [{\citenamefont {Zheng}\ \emph {et~al.}(2025)\citenamefont {Zheng},
  \citenamefont {Liang}, \citenamefont {Chen},\ and\ \citenamefont
  {Zhang}}]{Zheng2025}%
  \BibitemOpen
  \bibfield  {author} {\bibinfo {author} {\bibfnamefont {M.}~\bibnamefont
  {Zheng}}, \bibinfo {author} {\bibfnamefont {C.}~\bibnamefont {Liang}},
  \bibinfo {author} {\bibfnamefont {S.}~\bibnamefont {Chen}},\ and\ \bibinfo
  {author} {\bibfnamefont {X.}~\bibnamefont {Zhang}},\ }\bibfield  {title}
  {\bibinfo {title} {Exact spin helix eigenstates in the anisotropic spin-$s$
  heisenberg model with arbitrary dimensions},\ }\href
  {https://doi.org/10.1103/6dbn-n6rv} {\bibfield  {journal} {\bibinfo
  {journal} {Phys. Rev. B}\ }\textbf {\bibinfo {volume} {112}},\ \bibinfo
  {pages} {165102} (\bibinfo {year} {2025})}\BibitemShut {NoStop}%
\bibitem [{\citenamefont {Bhowmick}\ and\ \citenamefont
  {Ho}(2025)}]{Bhowmick2025_2}%
  \BibitemOpen
  \bibfield  {author} {\bibinfo {author} {\bibfnamefont {D.}~\bibnamefont
  {Bhowmick}}\ and\ \bibinfo {author} {\bibfnamefont {W.~W.}\ \bibnamefont
  {Ho}},\ }\href {https://arxiv.org/abs/2507.14895} {\bibinfo {title}
  {{Granovskii-Zhedanov} scars of {XYZ} models: {M}odern algebraic perspectives
  and realization in higher dimensional lattices}} (\bibinfo {year} {2025}),\
  \Eprint {https://arxiv.org/abs/2507.14895} {arXiv:2507.14895 [quant-ph]}
  \BibitemShut {NoStop}%
\bibitem [{\citenamefont {Palle}\ and\ \citenamefont
  {Benton}(2021)}]{Palle2021}%
  \BibitemOpen
  \bibfield  {author} {\bibinfo {author} {\bibfnamefont {G.}~\bibnamefont
  {Palle}}\ and\ \bibinfo {author} {\bibfnamefont {O.}~\bibnamefont {Benton}},\
  }\bibfield  {title} {\bibinfo {title} {Exactly solvable spin-$\frac{1}{2}$
  {XYZ} models with highly degenerate partially ordered ground states},\ }\href
  {https://doi.org/10.1103/PhysRevB.103.214428} {\bibfield  {journal} {\bibinfo
   {journal} {Phys. Rev. B}\ }\textbf {\bibinfo {volume} {103}},\ \bibinfo
  {pages} {214428} (\bibinfo {year} {2021})}\BibitemShut {NoStop}%
\bibitem [{\citenamefont {Dmitriev}\ and\ \citenamefont
  {Krivnov}(2021)}]{Dmitriev2021}%
  \BibitemOpen
  \bibfield  {author} {\bibinfo {author} {\bibfnamefont {D.~V.}\ \bibnamefont
  {Dmitriev}}\ and\ \bibinfo {author} {\bibfnamefont {V.~Y.}\ \bibnamefont
  {Krivnov}},\ }\bibfield  {title} {\bibinfo {title} {Two-dimensional spin
  models with macroscopic degeneracy},\ }\href
  {https://doi.org/10.1088/1361-648X/ac18f4} {\bibfield  {journal} {\bibinfo
  {journal} {J. Phys.: Cond. Mat.}\ }\textbf {\bibinfo {volume} {33}},\
  \bibinfo {pages} {435802} (\bibinfo {year} {2021})}\BibitemShut {NoStop}%
\bibitem [{\citenamefont {Nussinov}\ and\ \citenamefont
  {Ortiz}(2023)}]{Nussinov2023}%
  \BibitemOpen
  \bibfield  {author} {\bibinfo {author} {\bibfnamefont {Z.}~\bibnamefont
  {Nussinov}}\ and\ \bibinfo {author} {\bibfnamefont {G.}~\bibnamefont
  {Ortiz}},\ }\bibfield  {title} {\bibinfo {title} {Theorem on extensive
  spectral degeneracy for systems with rigid higher symmetries in general
  dimensions},\ }\href {https://doi.org/10.1103/PhysRevB.107.045109} {\bibfield
   {journal} {\bibinfo  {journal} {Phys. Rev. B}\ }\textbf {\bibinfo {volume}
  {107}},\ \bibinfo {pages} {045109} (\bibinfo {year} {2023})}\BibitemShut
  {NoStop}%
\bibitem [{\citenamefont {Fendley}(2019)}]{Fendley2019}%
  \BibitemOpen
  \bibfield  {author} {\bibinfo {author} {\bibfnamefont {P.}~\bibnamefont
  {Fendley}},\ }\bibfield  {title} {\bibinfo {title} {Free fermions in
  disguise},\ }\href {https://doi.org/10.1088/1751-8121/ab305d} {\bibfield
  {journal} {\bibinfo  {journal} {J. Phys. A: Math. Theor.}\ }\textbf {\bibinfo
  {volume} {52}},\ \bibinfo {pages} {335002} (\bibinfo {year}
  {2019})}\BibitemShut {NoStop}%
\bibitem [{\citenamefont {Zadnik}\ and\ \citenamefont
  {Fagotti}(2021)}]{Zadnik2021-1}%
  \BibitemOpen
  \bibfield  {author} {\bibinfo {author} {\bibfnamefont {L.}~\bibnamefont
  {Zadnik}}\ and\ \bibinfo {author} {\bibfnamefont {M.}~\bibnamefont
  {Fagotti}},\ }\bibfield  {title} {\bibinfo {title} {{The folded spin-1/2 XXZ
  model: I. Diagonalisation, jamming, and ground state properties}},\ }\href
  {https://doi.org/10.21468/SciPostPhysCore.4.2.010} {\bibfield  {journal}
  {\bibinfo  {journal} {SciPost Phys. Core}\ }\textbf {\bibinfo {volume} {4}},\
  \bibinfo {pages} {010} (\bibinfo {year} {2021})}\BibitemShut {NoStop}%
\bibitem [{\citenamefont {Zadnik}\ \emph {et~al.}(2021)\citenamefont {Zadnik},
  \citenamefont {Bidzhiev},\ and\ \citenamefont {Fagotti}}]{Zadnik2021-2}%
  \BibitemOpen
  \bibfield  {author} {\bibinfo {author} {\bibfnamefont {L.}~\bibnamefont
  {Zadnik}}, \bibinfo {author} {\bibfnamefont {K.}~\bibnamefont {Bidzhiev}},\
  and\ \bibinfo {author} {\bibfnamefont {M.}~\bibnamefont {Fagotti}},\
  }\bibfield  {title} {\bibinfo {title} {{The folded spin-1/2 XXZ model: II.
  Thermodynamics and hydrodynamics with a minimal set of charges}},\ }\href
  {https://doi.org/10.21468/SciPostPhys.10.5.099} {\bibfield  {journal}
  {\bibinfo  {journal} {SciPost Phys.}\ }\textbf {\bibinfo {volume} {10}},\
  \bibinfo {pages} {099} (\bibinfo {year} {2021})}\BibitemShut {NoStop}%
\bibitem [{\citenamefont {Pozsgay}\ \emph {et~al.}(2021)\citenamefont
  {Pozsgay}, \citenamefont {Gombor}, \citenamefont {Hutsalyuk}, \citenamefont
  {Jiang}, \citenamefont {Pristy\'ak},\ and\ \citenamefont
  {Vernier}}]{Pozsgay2021}%
  \BibitemOpen
  \bibfield  {author} {\bibinfo {author} {\bibfnamefont {B.}~\bibnamefont
  {Pozsgay}}, \bibinfo {author} {\bibfnamefont {T.}~\bibnamefont {Gombor}},
  \bibinfo {author} {\bibfnamefont {A.}~\bibnamefont {Hutsalyuk}}, \bibinfo
  {author} {\bibfnamefont {Y.}~\bibnamefont {Jiang}}, \bibinfo {author}
  {\bibfnamefont {L.}~\bibnamefont {Pristy\'ak}},\ and\ \bibinfo {author}
  {\bibfnamefont {E.}~\bibnamefont {Vernier}},\ }\bibfield  {title} {\bibinfo
  {title} {Integrable spin chain with {H}ilbert space fragmentation and
  solvable real-time dynamics},\ }\href
  {https://doi.org/10.1103/PhysRevE.104.044106} {\bibfield  {journal} {\bibinfo
   {journal} {Phys. Rev. E}\ }\textbf {\bibinfo {volume} {104}},\ \bibinfo
  {pages} {044106} (\bibinfo {year} {2021})}\BibitemShut {NoStop}%
\bibitem [{\citenamefont {Jonay}\ \emph {et~al.}(2026)\citenamefont {Jonay},
  \citenamefont {Kim}, \citenamefont {Pollmann},\ and\ \citenamefont
  {Altland}}]{Jonay2026}%
  \BibitemOpen
  \bibfield  {author} {\bibinfo {author} {\bibfnamefont {C.}~\bibnamefont
  {Jonay}}, \bibinfo {author} {\bibfnamefont {K.~W.}\ \bibnamefont {Kim}},
  \bibinfo {author} {\bibfnamefont {F.}~\bibnamefont {Pollmann}},\ and\
  \bibinfo {author} {\bibfnamefont {A.}~\bibnamefont {Altland}},\ }\href
  {https://arxiv.org/abs/2607.09504} {\bibinfo {title} {Quantum chaos with a
  macroscopic zero-mode sector}} (\bibinfo {year} {2026}),\ \Eprint
  {https://arxiv.org/abs/2607.09504} {arXiv:2607.09504 [cond-mat.str-el]}
  \BibitemShut {NoStop}%
\bibitem [{\citenamefont {Miao}\ \emph {et~al.}(2026)\citenamefont {Miao},
  \citenamefont {Li}, \citenamefont {Katsura},\ and\ \citenamefont
  {Yamazaki}}]{Miao2025}%
  \BibitemOpen
  \bibfield  {author} {\bibinfo {author} {\bibfnamefont {Y.}~\bibnamefont
  {Miao}}, \bibinfo {author} {\bibfnamefont {L.}~\bibnamefont {Li}}, \bibinfo
  {author} {\bibfnamefont {H.}~\bibnamefont {Katsura}},\ and\ \bibinfo {author}
  {\bibfnamefont {M.}~\bibnamefont {Yamazaki}},\ }\bibfield  {title} {\bibinfo
  {title} {Exact {Q}uantum {M}any-{B}ody {S}cars in 2{D} {Q}uantum {G}auge
  {M}odels},\ }\href {https://doi.org/10.22331/q-2026-07-18-2164} {\bibfield
  {journal} {\bibinfo  {journal} {{Quantum}}\ }\textbf {\bibinfo {volume}
  {10}},\ \bibinfo {pages} {2164} (\bibinfo {year} {2026})}\BibitemShut
  {NoStop}%
\bibitem [{\citenamefont {Lieb}(1973)}]{Lieb1973}%
  \BibitemOpen
  \bibfield  {author} {\bibinfo {author} {\bibfnamefont {E.~H.}\ \bibnamefont
  {Lieb}},\ }\bibfield  {title} {\bibinfo {title} {The classical limit of
  quantum spin systems},\ }\href {https://doi.org/10.1007/BF01646493}
  {\bibfield  {journal} {\bibinfo  {journal} {Commun. Math. Phys.}\ }\textbf
  {\bibinfo {volume} {31}},\ \bibinfo {pages} {327} (\bibinfo {year}
  {1973})}\BibitemShut {NoStop}%
\bibitem [{\citenamefont {Dzyaloshinsky}(1958)}]{Dzyaloshinsky1958}%
  \BibitemOpen
  \bibfield  {author} {\bibinfo {author} {\bibfnamefont {I.}~\bibnamefont
  {Dzyaloshinsky}},\ }\bibfield  {title} {\bibinfo {title} {A thermodynamic
  theory of “weak” ferromagnetism of antiferromagnetics},\ }\href
  {https://doi.org/https://doi.org/10.1016/0022-3697(58)90076-3} {\bibfield
  {journal} {\bibinfo  {journal} {J. Phys. Chem. Solids}\ }\textbf {\bibinfo
  {volume} {4}},\ \bibinfo {pages} {241} (\bibinfo {year} {1958})}\BibitemShut
  {NoStop}%
\bibitem [{\citenamefont {Moriya}(1960)}]{Moriya1960}%
  \BibitemOpen
  \bibfield  {author} {\bibinfo {author} {\bibfnamefont {T.}~\bibnamefont
  {Moriya}},\ }\bibfield  {title} {\bibinfo {title} {Anisotropic superexchange
  interaction and weak ferromagnetism},\ }\href
  {https://doi.org/10.1103/PhysRev.120.91} {\bibfield  {journal} {\bibinfo
  {journal} {Phys. Rev.}\ }\textbf {\bibinfo {volume} {120}},\ \bibinfo {pages}
  {91} (\bibinfo {year} {1960})}\BibitemShut {NoStop}%
\bibitem [{\citenamefont {Fuchs}\ and\ \citenamefont
  {Schweigert}(1997)}]{Fuchs1997}%
  \BibitemOpen
  \bibfield  {author} {\bibinfo {author} {\bibfnamefont {J.}~\bibnamefont
  {Fuchs}}\ and\ \bibinfo {author} {\bibfnamefont {C.}~\bibnamefont
  {Schweigert}},\ }\href@noop {} {\emph {\bibinfo {title} {Symmetries, {L}ie
  Algebras and Representations: A Graduate Course for Physicists}}},\ \bibinfo
  {edition} {1st}\ ed.,\ Cambridge Monographs on Mathematical Physics\
  (\bibinfo  {publisher} {Cambridge University Press},\ \bibinfo {address}
  {Cambridge, UK; New York, NY},\ \bibinfo {year} {1997})\ \bibinfo {note}
  {{C}h.~2}\BibitemShut {NoStop}%
\bibitem [{\citenamefont {Faddeev}(1996)}]{Faddeev1996}%
  \BibitemOpen
  \bibfield  {author} {\bibinfo {author} {\bibfnamefont {L.~D.}\ \bibnamefont
  {Faddeev}},\ }\href@noop {} {\bibinfo {title} {How algebraic {B}ethe ansatz
  works for integrable model}} (\bibinfo {year} {1996}),\ \Eprint
  {https://arxiv.org/abs/hep-th/9605187} {arXiv:hep-th/9605187} \BibitemShut
  {NoStop}%
\bibitem [{\citenamefont {Bengtsson}\ and\ \citenamefont
  {Zyczkowski}(2006)}]{Bengtsson2006}%
  \BibitemOpen
  \bibfield  {author} {\bibinfo {author} {\bibfnamefont {I.}~\bibnamefont
  {Bengtsson}}\ and\ \bibinfo {author} {\bibfnamefont {K.}~\bibnamefont
  {Zyczkowski}},\ }\href@noop {} {\emph {\bibinfo {title} {Geometry of Quantum
  States: An Introduction to Quantum Entanglement}}}\ (\bibinfo  {publisher}
  {Cambridge University Press},\ \bibinfo {address} {Cambridge},\ \bibinfo
  {year} {2006})\ \bibinfo {note} {{C}h.~4}\BibitemShut {NoStop}%
\bibitem [{\citenamefont {Perelomov}(1972)}]{Perelomov1972}%
  \BibitemOpen
  \bibfield  {author} {\bibinfo {author} {\bibfnamefont {A.~M.}\ \bibnamefont
  {Perelomov}},\ }\bibfield  {title} {\bibinfo {title} {Coherent states for
  arbitrary {L}ie group},\ }\href {https://doi.org/10.1007/BF01645091}
  {\bibfield  {journal} {\bibinfo  {journal} {Commun. Math. Phys.}\ }\textbf
  {\bibinfo {volume} {26}},\ \bibinfo {pages} {222} (\bibinfo {year}
  {1972})}\BibitemShut {NoStop}%
\bibitem [{\citenamefont {Gilmore}(1972)}]{Gilmore1972}%
  \BibitemOpen
  \bibfield  {author} {\bibinfo {author} {\bibfnamefont {R.}~\bibnamefont
  {Gilmore}},\ }\bibfield  {title} {\bibinfo {title} {Geometry of symmetrized
  states},\ }\href
  {https://doi.org/https://doi.org/10.1016/0003-4916(72)90147-9} {\bibfield
  {journal} {\bibinfo  {journal} {Ann. Phys.}\ }\textbf {\bibinfo {volume}
  {74}},\ \bibinfo {pages} {391} (\bibinfo {year} {1972})}\BibitemShut
  {NoStop}%
\bibitem [{\citenamefont {Zhang}\ \emph {et~al.}(1990)\citenamefont {Zhang},
  \citenamefont {Feng},\ and\ \citenamefont {Gilmore}}]{Zhang1990}%
  \BibitemOpen
  \bibfield  {author} {\bibinfo {author} {\bibfnamefont {W.-M.}\ \bibnamefont
  {Zhang}}, \bibinfo {author} {\bibfnamefont {D.~H.}\ \bibnamefont {Feng}},\
  and\ \bibinfo {author} {\bibfnamefont {R.}~\bibnamefont {Gilmore}},\
  }\bibfield  {title} {\bibinfo {title} {Coherent states: {T}heory and some
  applications},\ }\href {https://doi.org/10.1103/RevModPhys.62.867} {\bibfield
   {journal} {\bibinfo  {journal} {Rev. Mod. Phys.}\ }\textbf {\bibinfo
  {volume} {62}},\ \bibinfo {pages} {867} (\bibinfo {year} {1990})}\BibitemShut
  {NoStop}%
\bibitem [{\citenamefont {Sakurai}\ and\ \citenamefont
  {Napolitano}(2020)}]{Sakurai2020}%
  \BibitemOpen
  \bibfield  {author} {\bibinfo {author} {\bibfnamefont {J.~J.}\ \bibnamefont
  {Sakurai}}\ and\ \bibinfo {author} {\bibfnamefont {J.}~\bibnamefont
  {Napolitano}},\ }\href {https://doi.org/10.1017/9781108587280} {\emph
  {\bibinfo {title} {Modern Quantum Mechanics}}},\ \bibinfo {edition} {3rd}\
  ed.\ (\bibinfo  {publisher} {Cambridge University Press},\ \bibinfo {address}
  {Cambridge},\ \bibinfo {year} {2020})\ \bibinfo {note} {{C}h.~3}\BibitemShut
  {NoStop}%
\bibitem [{\citenamefont {Radcliffe}(1971)}]{Radcliffe1971}%
  \BibitemOpen
  \bibfield  {author} {\bibinfo {author} {\bibfnamefont {J.~M.}\ \bibnamefont
  {Radcliffe}},\ }\bibfield  {title} {\bibinfo {title} {Some properties of
  coherent spin states},\ }\href {https://doi.org/10.1088/0305-4470/4/3/009}
  {\bibfield  {journal} {\bibinfo  {journal} {J. Phys. A: Gen. Phys.}\ }\textbf
  {\bibinfo {volume} {4}},\ \bibinfo {pages} {313} (\bibinfo {year}
  {1971})}\BibitemShut {NoStop}%
\bibitem [{\citenamefont {Perk}\ and\ \citenamefont {Capel}(1976)}]{Perk1976}%
  \BibitemOpen
  \bibfield  {author} {\bibinfo {author} {\bibfnamefont {J.}~\bibnamefont
  {Perk}}\ and\ \bibinfo {author} {\bibfnamefont {H.}~\bibnamefont {Capel}},\
  }\bibfield  {title} {\bibinfo {title} {Antisymmetric exchange, canting and
  spiral structure},\ }\href
  {https://doi.org/https://doi.org/10.1016/0375-9601(76)90515-6} {\bibfield
  {journal} {\bibinfo  {journal} {Phys. Lett. A}\ }\textbf {\bibinfo {volume}
  {58}},\ \bibinfo {pages} {115} (\bibinfo {year} {1976})}\BibitemShut
  {NoStop}%
\bibitem [{\citenamefont {Alcaraz}\ and\ \citenamefont
  {Wreszinski}(1990)}]{Alcaraz1990}%
  \BibitemOpen
  \bibfield  {author} {\bibinfo {author} {\bibfnamefont {F.~C.}\ \bibnamefont
  {Alcaraz}}\ and\ \bibinfo {author} {\bibfnamefont {W.~F.}\ \bibnamefont
  {Wreszinski}},\ }\bibfield  {title} {\bibinfo {title} {The {H}eisenberg {XXZ}
  hamiltonian with {D}zyaloshinsky--{M}oriya interactions},\ }\href
  {https://doi.org/10.1007/BF01020284} {\bibfield  {journal} {\bibinfo
  {journal} {J. Stat. Phys.}\ }\textbf {\bibinfo {volume} {58}},\ \bibinfo
  {pages} {45} (\bibinfo {year} {1990})}\BibitemShut {NoStop}%
\bibitem [{\citenamefont {Chandrasekharan}\ and\ \citenamefont
  {Wiese}(1997)}]{Chandrasekharan1997}%
  \BibitemOpen
  \bibfield  {author} {\bibinfo {author} {\bibfnamefont {S.}~\bibnamefont
  {Chandrasekharan}}\ and\ \bibinfo {author} {\bibfnamefont {U.-J.}\
  \bibnamefont {Wiese}},\ }\bibfield  {title} {\bibinfo {title} {Quantum link
  models: {A} discrete approach to gauge theories},\ }\href
  {https://doi.org/https://doi.org/10.1016/S0550-3213(97)80041-7} {\bibfield
  {journal} {\bibinfo  {journal} {Nucl. Phys. B}\ }\textbf {\bibinfo {volume}
  {492}},\ \bibinfo {pages} {455} (\bibinfo {year} {1997})}\BibitemShut
  {NoStop}%
\bibitem [{\citenamefont {Kim}\ \emph {et~al.}(2013)\citenamefont {Kim},
  \citenamefont {Lee}, \citenamefont {Lee},\ and\ \citenamefont
  {Stiles}}]{Kim2013}%
  \BibitemOpen
  \bibfield  {author} {\bibinfo {author} {\bibfnamefont {K.-W.}\ \bibnamefont
  {Kim}}, \bibinfo {author} {\bibfnamefont {H.-W.}\ \bibnamefont {Lee}},
  \bibinfo {author} {\bibfnamefont {K.-J.}\ \bibnamefont {Lee}},\ and\ \bibinfo
  {author} {\bibfnamefont {M.~D.}\ \bibnamefont {Stiles}},\ }\bibfield  {title}
  {\bibinfo {title} {Chirality from interfacial spin-orbit coupling effects in
  magnetic bilayers},\ }\href {https://doi.org/10.1103/PhysRevLett.111.216601}
  {\bibfield  {journal} {\bibinfo  {journal} {Phys. Rev. Lett.}\ }\textbf
  {\bibinfo {volume} {111}},\ \bibinfo {pages} {216601} (\bibinfo {year}
  {2013})}\BibitemShut {NoStop}%
\bibitem [{\citenamefont {Shanavas}\ and\ \citenamefont
  {Satpathy}(2014)}]{Shanavas2014}%
  \BibitemOpen
  \bibfield  {author} {\bibinfo {author} {\bibfnamefont {K.~V.}\ \bibnamefont
  {Shanavas}}\ and\ \bibinfo {author} {\bibfnamefont {S.}~\bibnamefont
  {Satpathy}},\ }\bibfield  {title} {\bibinfo {title} {Electric field tuning of
  the {R}ashba effect in the polar perovskite structures},\ }\href
  {https://doi.org/10.1103/PhysRevLett.112.086802} {\bibfield  {journal}
  {\bibinfo  {journal} {Phys. Rev. Lett.}\ }\textbf {\bibinfo {volume} {112}},\
  \bibinfo {pages} {086802} (\bibinfo {year} {2014})}\BibitemShut {NoStop}%
\bibitem [{\citenamefont {Zhang}\ \emph {et~al.}(2018)\citenamefont {Zhang},
  \citenamefont {Zhong}, \citenamefont {Zang}, \citenamefont {Zhang},
  \citenamefont {Yu}, \citenamefont {Han}, \citenamefont {Liu}, \citenamefont
  {Yan}, \citenamefont {Kang},\ and\ \citenamefont {Mei}}]{Zhang2018}%
  \BibitemOpen
  \bibfield  {author} {\bibinfo {author} {\bibfnamefont {W.}~\bibnamefont
  {Zhang}}, \bibinfo {author} {\bibfnamefont {H.}~\bibnamefont {Zhong}},
  \bibinfo {author} {\bibfnamefont {R.}~\bibnamefont {Zang}}, \bibinfo {author}
  {\bibfnamefont {Y.}~\bibnamefont {Zhang}}, \bibinfo {author} {\bibfnamefont
  {S.}~\bibnamefont {Yu}}, \bibinfo {author} {\bibfnamefont {G.}~\bibnamefont
  {Han}}, \bibinfo {author} {\bibfnamefont {G.}~\bibnamefont {Liu}}, \bibinfo
  {author} {\bibfnamefont {S.}~\bibnamefont {Yan}}, \bibinfo {author}
  {\bibfnamefont {S.}~\bibnamefont {Kang}},\ and\ \bibinfo {author}
  {\bibfnamefont {L.}~\bibnamefont {Mei}},\ }\bibfield  {title} {\bibinfo
  {title} {Electrical field enhanced interfacial {D}zyaloshinskii-{M}oriya
  interaction in {MgO}/{Fe}/{Pt} system},\ }\href
  {https://doi.org/10.1063/1.5050447} {\bibfield  {journal} {\bibinfo
  {journal} {Appl. Phys. Lett.}\ }\textbf {\bibinfo {volume} {113}},\ \bibinfo
  {pages} {122406} (\bibinfo {year} {2018})}\BibitemShut {NoStop}%
\bibitem [{\citenamefont {Euler}(1741)}]{Euler1741}%
  \BibitemOpen
  \bibfield  {author} {\bibinfo {author} {\bibfnamefont {L.}~\bibnamefont
  {Euler}},\ }\bibfield  {title} {\bibinfo {title} {Solutio problematis ad
  geometriam situs pertinentis},\ }\href@noop {} {\bibfield  {journal}
  {\bibinfo  {journal} {Comment. acad. sci. Petropolitanae}\ }\textbf {\bibinfo
  {volume} {8}},\ \bibinfo {pages} {128} (\bibinfo {year} {1741})}\BibitemShut
  {NoStop}%
\bibitem [{\citenamefont {Hierholzer}(1873)}]{Hierholzer1873}%
  \BibitemOpen
  \bibfield  {author} {\bibinfo {author} {\bibfnamefont {C.}~\bibnamefont
  {Hierholzer}},\ }\bibfield  {title} {\bibinfo {title} {{Über die
  Möglichkeit, einen Linienzug ohne Wiederholung und ohne Unterbrechung zu
  umfahren}},\ }\href {https://doi.org/10.1007/BF01442866} {\bibfield
  {journal} {\bibinfo  {journal} {Math. Ann.}\ }\textbf {\bibinfo {volume}
  {6}},\ \bibinfo {pages} {30} (\bibinfo {year} {1873})}\BibitemShut {NoStop}%
\bibitem [{\citenamefont {Gibbons}(1985)}]{Gibbons1985}%
  \BibitemOpen
  \bibfield  {author} {\bibinfo {author} {\bibfnamefont {A.}~\bibnamefont
  {Gibbons}},\ }\href@noop {} {\emph {\bibinfo {title} {Algorithmic graph
  theory}}}\ (\bibinfo  {publisher} {Cambridge University Press},\ \bibinfo
  {address} {Cambridge},\ \bibinfo {year} {1985})\ \bibinfo {note}
  {{C}h.~6}\BibitemShut {NoStop}%
\bibitem [{\citenamefont {Fehribach}(2009)}]{Fehribach2009}%
  \BibitemOpen
  \bibfield  {author} {\bibinfo {author} {\bibfnamefont {J.~D.}\ \bibnamefont
  {Fehribach}},\ }\bibfield  {title} {\bibinfo {title} {Vector-space methods
  and {K}irchhoff graphs for reaction networks},\ }\href@noop {} {\bibfield
  {journal} {\bibinfo  {journal} {SIAM J. Appl. Math.}\ }\textbf {\bibinfo
  {volume} {70}},\ \bibinfo {pages} {543} (\bibinfo {year} {2009})}\BibitemShut
  {NoStop}%
\bibitem [{\citenamefont {Fishtik}\ \emph {et~al.}(2004)\citenamefont
  {Fishtik}, \citenamefont {Callaghan},\ and\ \citenamefont
  {Datta}}]{Fishtik2004}%
  \BibitemOpen
  \bibfield  {author} {\bibinfo {author} {\bibfnamefont {I.}~\bibnamefont
  {Fishtik}}, \bibinfo {author} {\bibfnamefont {C.~A.}\ \bibnamefont
  {Callaghan}},\ and\ \bibinfo {author} {\bibfnamefont {R.}~\bibnamefont
  {Datta}},\ }\bibfield  {title} {\bibinfo {title} {Reaction route graphs. {I}.
  {T}heory and algorithm},\ }\href {https://doi.org/10.1021/jp0374004}
  {\bibfield  {journal} {\bibinfo  {journal} {J. Phys. Chem. B}\ }\textbf
  {\bibinfo {volume} {108}},\ \bibinfo {pages} {5671} (\bibinfo {year}
  {2004})}\BibitemShut {NoStop}%
\bibitem [{\citenamefont {Abramowitz}\ and\ \citenamefont
  {Stegun}(1972{\natexlab{a}})}]{Abramowitz1972_Ch4}%
  \BibitemOpen
  \bibinfo {editor} {\bibfnamefont {M.}~\bibnamefont {Abramowitz}}\ and\
  \bibinfo {editor} {\bibfnamefont {I.~A.}\ \bibnamefont {Stegun}},\ eds.,\
  \href@noop {} {\emph {\bibinfo {title} {Handbook of Mathematical Functions
  with Formulas, Graphs, and Mathematical Tables}}},\ \bibinfo {edition}
  {10th}\ ed.,\ \bibinfo {series} {Applied Mathematics Series}\ No.~\bibinfo
  {number} {55}\ (\bibinfo  {publisher} {Natl. Bur. Stand. (U.S.)},\ \bibinfo
  {address} {Washington, D.C.},\ \bibinfo {year} {1972})\ \bibinfo {note}
  {{C}h.~4}\BibitemShut {NoStop}%
\bibitem [{\citenamefont {Coxeter}(1989)}]{Coxeter1989}%
  \BibitemOpen
  \bibfield  {author} {\bibinfo {author} {\bibfnamefont {H.~S.~M.}\
  \bibnamefont {Coxeter}},\ }\href@noop {} {\emph {\bibinfo {title}
  {Introduction to Geometry}}},\ \bibinfo {edition} {2nd}\ ed.,\ Wiley Classics
  Library\ (\bibinfo  {publisher} {John Wiley \& Sons},\ \bibinfo {address}
  {New York, NY},\ \bibinfo {year} {1989})\ \bibinfo {note} {{C}hs.~16
  and~17}\BibitemShut {NoStop}%
\bibitem [{\citenamefont {Dyson}(1956)}]{Dyson1956}%
  \BibitemOpen
  \bibfield  {author} {\bibinfo {author} {\bibfnamefont {F.~J.}\ \bibnamefont
  {Dyson}},\ }\bibfield  {title} {\bibinfo {title} {General theory of spin-wave
  interactions},\ }\href {https://doi.org/10.1103/PhysRev.102.1217} {\bibfield
  {journal} {\bibinfo  {journal} {Phys. Rev.}\ }\textbf {\bibinfo {volume}
  {102}},\ \bibinfo {pages} {1217} (\bibinfo {year} {1956})}\BibitemShut
  {NoStop}%
\bibitem [{\citenamefont {Glauber}(1963)}]{Glauber1963}%
  \BibitemOpen
  \bibfield  {author} {\bibinfo {author} {\bibfnamefont {R.~J.}\ \bibnamefont
  {Glauber}},\ }\bibfield  {title} {\bibinfo {title} {Coherent and incoherent
  states of the radiation field},\ }\href
  {https://doi.org/10.1103/PhysRev.131.2766} {\bibfield  {journal} {\bibinfo
  {journal} {Phys. Rev.}\ }\textbf {\bibinfo {volume} {131}},\ \bibinfo {pages}
  {2766} (\bibinfo {year} {1963})}\BibitemShut {NoStop}%
\bibitem [{\citenamefont {Perelomov}(1986)}]{Perelomov1986}%
  \BibitemOpen
  \bibfield  {author} {\bibinfo {author} {\bibfnamefont {A.}~\bibnamefont
  {Perelomov}},\ }\href {https://doi.org/10.1007/978-3-642-61629-7} {\emph
  {\bibinfo {title} {Generalized Coherent States and Their Applications}}},\
  Theoretical and Mathematical Physics\ (\bibinfo  {publisher}
  {Springer-Verlag},\ \bibinfo {year} {1986})\ \bibinfo {note}
  {{C}h.~4}\BibitemShut {NoStop}%
\bibitem [{\citenamefont {Changlani}\ \emph {et~al.}(2019)\citenamefont
  {Changlani}, \citenamefont {Pujari}, \citenamefont {Chung},\ and\
  \citenamefont {Clark}}]{Changlani2019}%
  \BibitemOpen
  \bibfield  {author} {\bibinfo {author} {\bibfnamefont {H.~J.}\ \bibnamefont
  {Changlani}}, \bibinfo {author} {\bibfnamefont {S.}~\bibnamefont {Pujari}},
  \bibinfo {author} {\bibfnamefont {C.-M.}\ \bibnamefont {Chung}},\ and\
  \bibinfo {author} {\bibfnamefont {B.~K.}\ \bibnamefont {Clark}},\ }\bibfield
  {title} {\bibinfo {title} {Resonating quantum three-coloring wave functions
  for the kagome quantum antiferromagnet},\ }\href
  {https://doi.org/10.1103/PhysRevB.99.104433} {\bibfield  {journal} {\bibinfo
  {journal} {Phys. Rev. B}\ }\textbf {\bibinfo {volume} {99}},\ \bibinfo
  {pages} {104433} (\bibinfo {year} {2019})}\BibitemShut {NoStop}%
\bibitem [{\citenamefont {Moudgalya}\ \emph {et~al.}(2020)\citenamefont
  {Moudgalya}, \citenamefont {Regnault},\ and\ \citenamefont
  {Bernevig}}]{Moudgalya2020}%
  \BibitemOpen
  \bibfield  {author} {\bibinfo {author} {\bibfnamefont {S.}~\bibnamefont
  {Moudgalya}}, \bibinfo {author} {\bibfnamefont {N.}~\bibnamefont
  {Regnault}},\ and\ \bibinfo {author} {\bibfnamefont {B.~A.}\ \bibnamefont
  {Bernevig}},\ }\bibfield  {title} {\bibinfo {title}
  {$\ensuremath{\eta}$-pairing in {H}ubbard models: {F}rom spectrum generating
  algebras to quantum many-body scars},\ }\href
  {https://doi.org/10.1103/PhysRevB.102.085140} {\bibfield  {journal} {\bibinfo
   {journal} {Phys. Rev. B}\ }\textbf {\bibinfo {volume} {102}},\ \bibinfo
  {pages} {085140} (\bibinfo {year} {2020})}\BibitemShut {NoStop}%
\bibitem [{\citenamefont {Moudgalya}\ and\ \citenamefont
  {Motrunich}(2022)}]{Moudgalya2022-2}%
  \BibitemOpen
  \bibfield  {author} {\bibinfo {author} {\bibfnamefont {S.}~\bibnamefont
  {Moudgalya}}\ and\ \bibinfo {author} {\bibfnamefont {O.~I.}\ \bibnamefont
  {Motrunich}},\ }\bibfield  {title} {\bibinfo {title} {Hilbert space
  fragmentation and commutant algebras},\ }\href
  {https://doi.org/10.1103/PhysRevX.12.011050} {\bibfield  {journal} {\bibinfo
  {journal} {Phys. Rev. X}\ }\textbf {\bibinfo {volume} {12}},\ \bibinfo
  {pages} {011050} (\bibinfo {year} {2022})}\BibitemShut {NoStop}%
\bibitem [{\citenamefont {Kaneko}\ \emph {et~al.}(2024)\citenamefont {Kaneko},
  \citenamefont {Kunimi},\ and\ \citenamefont {Danshita}}]{Kaneko2024}%
  \BibitemOpen
  \bibfield  {author} {\bibinfo {author} {\bibfnamefont {R.}~\bibnamefont
  {Kaneko}}, \bibinfo {author} {\bibfnamefont {M.}~\bibnamefont {Kunimi}},\
  and\ \bibinfo {author} {\bibfnamefont {I.}~\bibnamefont {Danshita}},\
  }\bibfield  {title} {\bibinfo {title} {Quantum many-body scars in the
  {B}ose-{H}ubbard model with a three-body constraint},\ }\href
  {https://doi.org/10.1103/PhysRevA.109.L011301} {\bibfield  {journal}
  {\bibinfo  {journal} {Phys. Rev. A}\ }\textbf {\bibinfo {volume} {109}},\
  \bibinfo {pages} {L011301} (\bibinfo {year} {2024})}\BibitemShut {NoStop}%
\bibitem [{\citenamefont {Kim}\ and\ \citenamefont
  {Tchernyshyov}(2023)}]{Kim2023}%
  \BibitemOpen
  \bibfield  {author} {\bibinfo {author} {\bibfnamefont {S.~K.}\ \bibnamefont
  {Kim}}\ and\ \bibinfo {author} {\bibfnamefont {O.}~\bibnamefont
  {Tchernyshyov}},\ }\bibfield  {title} {\bibinfo {title} {Mechanics of a
  ferromagnetic domain wall},\ }\href
  {https://doi.org/10.1088/1361-648X/acb5d8} {\bibfield  {journal} {\bibinfo
  {journal} {J. Phys.: Condens. Matter}\ }\textbf {\bibinfo {volume} {35}},\
  \bibinfo {pages} {134002} (\bibinfo {year} {2023})}\BibitemShut {NoStop}%
\bibitem [{\citenamefont {Landau}\ and\ \citenamefont
  {Lifshitz}(1935)}]{Landau1935}%
  \BibitemOpen
  \bibfield  {author} {\bibinfo {author} {\bibfnamefont {L.~D.}\ \bibnamefont
  {Landau}}\ and\ \bibinfo {author} {\bibfnamefont {E.}~\bibnamefont
  {Lifshitz}},\ }\bibfield  {title} {\bibinfo {title} {{On the Theory of the
  Dispersion of Magnetic Permeability in Ferromagnetic Bodies}},\ }\href
  {https://doi.org/10.1016/b978-0-08-010586-4.50023-7} {\bibfield  {journal}
  {\bibinfo  {journal} {Phys. Z. Sowjetunion}\ }\textbf {\bibinfo {volume}
  {8}},\ \bibinfo {pages} {153} (\bibinfo {year} {1935})}\BibitemShut {NoStop}%
\bibitem [{\citenamefont {Abramowitz}\ and\ \citenamefont
  {Stegun}(1972{\natexlab{b}})}]{Abramowitz1972_Ch16_17}%
  \BibitemOpen
  \bibinfo {editor} {\bibfnamefont {M.}~\bibnamefont {Abramowitz}}\ and\
  \bibinfo {editor} {\bibfnamefont {I.~A.}\ \bibnamefont {Stegun}},\ eds.,\
  \href@noop {} {\emph {\bibinfo {title} {Handbook of Mathematical Functions
  with Formulas, Graphs, and Mathematical Tables}}},\ \bibinfo {edition}
  {10th}\ ed.,\ \bibinfo {series} {Applied Mathematics Series}\ No.~\bibinfo
  {number} {55}\ (\bibinfo  {publisher} {Natl. Bur. Stand. (U.S.)},\ \bibinfo
  {address} {Washington, D.C.},\ \bibinfo {year} {1972})\ \bibinfo {note}
  {{C}hs.~16 and~17}\BibitemShut {NoStop}%
\bibitem [{\citenamefont {Messiah}(1995)}]{Messiah1995}%
  \BibitemOpen
  \bibfield  {author} {\bibinfo {author} {\bibfnamefont {A.}~\bibnamefont
  {Messiah}},\ }\href@noop {} {\emph {\bibinfo {title} {M{\'e}canique
  quantique}}},\ \bibinfo {edition} {2nd}\ ed.,\ Vol.~\bibinfo {volume} {1}\
  (\bibinfo  {publisher} {Dunod},\ \bibinfo {address} {Paris},\ \bibinfo {year}
  {1995})\ \bibinfo {note} {{C}h.~7}\BibitemShut {NoStop}%
\bibitem [{\citenamefont {Reed}\ and\ \citenamefont
  {Simon}(1972)}]{SimonReed1972}%
  \BibitemOpen
  \bibfield  {author} {\bibinfo {author} {\bibfnamefont {M.}~\bibnamefont
  {Reed}}\ and\ \bibinfo {author} {\bibfnamefont {B.}~\bibnamefont {Simon}},\
  }\href {https://doi.org/10.1016/B978-0-12-585001-8.X5001-6} {\emph {\bibinfo
  {title} {Methods of Modern Mathematical Physics, Vol. {I}: Functional
  Analysis}}}\ (\bibinfo  {publisher} {Academic Press},\ \bibinfo {year}
  {1972})\ \bibinfo {note} {{C}h.~7}\BibitemShut {NoStop}%
\bibitem [{\citenamefont {Comtet}(1974)}]{Comtet1974}%
  \BibitemOpen
  \bibfield  {author} {\bibinfo {author} {\bibfnamefont {L.}~\bibnamefont
  {Comtet}},\ }\href {https://doi.org/10.1007/978-94-010-2196-8} {\emph
  {\bibinfo {title} {Advanced Combinatorics}}},\ \bibinfo {edition} {1st}\ ed.\
  (\bibinfo  {publisher} {D. Reidel Publishing Company},\ \bibinfo {address}
  {Dordrecht},\ \bibinfo {year} {1974})\ \bibinfo {note} {{C}h.~1}\BibitemShut
  {NoStop}%
\bibitem [{\citenamefont {Karabach}\ \emph {et~al.}(1997)\citenamefont
  {Karabach}, \citenamefont {Müller}, \citenamefont {Gould},\ and\
  \citenamefont {Tobochnik}}]{Karabach1997}%
  \BibitemOpen
  \bibfield  {author} {\bibinfo {author} {\bibfnamefont {M.}~\bibnamefont
  {Karabach}}, \bibinfo {author} {\bibfnamefont {G.}~\bibnamefont {Müller}},
  \bibinfo {author} {\bibfnamefont {H.}~\bibnamefont {Gould}},\ and\ \bibinfo
  {author} {\bibfnamefont {J.}~\bibnamefont {Tobochnik}},\ }\bibfield  {title}
  {\bibinfo {title} {Introduction to the {B}ethe ansatz {I}},\ }\href
  {https://doi.org/10.1063/1.4822511} {\bibfield  {journal} {\bibinfo
  {journal} {Comp. Phys.}\ }\textbf {\bibinfo {volume} {11}},\ \bibinfo {pages}
  {36} (\bibinfo {year} {1997})}\BibitemShut {NoStop}%
\bibitem [{\citenamefont {Cao}\ \emph {et~al.}(2013)\citenamefont {Cao},
  \citenamefont {Yang}, \citenamefont {Shi},\ and\ \citenamefont
  {Wang}}]{Cao2013}%
  \BibitemOpen
  \bibfield  {author} {\bibinfo {author} {\bibfnamefont {J.}~\bibnamefont
  {Cao}}, \bibinfo {author} {\bibfnamefont {W.~L.}\ \bibnamefont {Yang}},
  \bibinfo {author} {\bibfnamefont {K.}~\bibnamefont {Shi}},\ and\ \bibinfo
  {author} {\bibfnamefont {Y.}~\bibnamefont {Wang}},\ }\bibfield  {title}
  {\bibinfo {title} {Off-diagonal bethe ansatz solutions of the anisotropic
  spin-12 chains with arbitrary boundary fields},\ }\href
  {https://doi.org/10.1016/j.nuclphysb.2013.10.001} {\bibfield  {journal}
  {\bibinfo  {journal} {Nucl. Phys. B}\ }\textbf {\bibinfo {volume} {877}},\
  \bibinfo {pages} {152} (\bibinfo {year} {2013})}\BibitemShut {NoStop}%
\bibitem [{\citenamefont {Deguchi}\ \emph {et~al.}(2001)\citenamefont
  {Deguchi}, \citenamefont {Fabricius},\ and\ \citenamefont
  {McCoy}}]{Deguchi2001}%
  \BibitemOpen
  \bibfield  {author} {\bibinfo {author} {\bibfnamefont {T.}~\bibnamefont
  {Deguchi}}, \bibinfo {author} {\bibfnamefont {K.}~\bibnamefont {Fabricius}},\
  and\ \bibinfo {author} {\bibfnamefont {B.~M.}\ \bibnamefont {McCoy}},\
  }\bibfield  {title} {\bibinfo {title} {The $sl_2$ loop algebra symmetry of
  the six-vertex model at roots of unity},\ }\href
  {https://doi.org/10.1023/A:1004894701900} {\bibfield  {journal} {\bibinfo
  {journal} {J. Stat. Phys.}\ }\textbf {\bibinfo {volume} {102}},\ \bibinfo
  {pages} {701} (\bibinfo {year} {2001})}\BibitemShut {NoStop}%
\bibitem [{\citenamefont {Miao}\ \emph {et~al.}(2021)\citenamefont {Miao},
  \citenamefont {Lamers},\ and\ \citenamefont {Pasquier}}]{Miao2021}%
  \BibitemOpen
  \bibfield  {author} {\bibinfo {author} {\bibfnamefont {Y.}~\bibnamefont
  {Miao}}, \bibinfo {author} {\bibfnamefont {J.}~\bibnamefont {Lamers}},\ and\
  \bibinfo {author} {\bibfnamefont {V.}~\bibnamefont {Pasquier}},\ }\bibfield
  {title} {\bibinfo {title} {{On the {Q} operator and the spectrum of the {XXZ}
  model at root of unity}},\ }\href
  {https://doi.org/10.21468/SciPostPhys.11.3.067} {\bibfield  {journal}
  {\bibinfo  {journal} {SciPost Phys.}\ }\textbf {\bibinfo {volume} {11}},\
  \bibinfo {pages} {067} (\bibinfo {year} {2021})}\BibitemShut {NoStop}%
\bibitem [{\citenamefont {Posske}\ and\ \citenamefont
  {Thorwart}(2019)}]{Posske2019}%
  \BibitemOpen
  \bibfield  {author} {\bibinfo {author} {\bibfnamefont {T.}~\bibnamefont
  {Posske}}\ and\ \bibinfo {author} {\bibfnamefont {M.}~\bibnamefont
  {Thorwart}},\ }\bibfield  {title} {\bibinfo {title} {Winding up quantum spin
  helices: How avoided level crossings exile classical topological
  protection},\ }\href {https://doi.org/10.1103/PhysRevLett.122.097204}
  {\bibfield  {journal} {\bibinfo  {journal} {Phys. Rev. Lett.}\ }\textbf
  {\bibinfo {volume} {122}},\ \bibinfo {pages} {097204} (\bibinfo {year}
  {2019})}\BibitemShut {NoStop}%
\bibitem [{\citenamefont {Tripathi}\ \emph {et~al.}(2025)\citenamefont
  {Tripathi}, \citenamefont {Gerken}, \citenamefont {Schmitteckert},
  \citenamefont {Thorwart}, \citenamefont {Trif},\ and\ \citenamefont
  {Posske}}]{Tripathi2025}%
  \BibitemOpen
  \bibfield  {author} {\bibinfo {author} {\bibfnamefont {A.}~\bibnamefont
  {Tripathi}}, \bibinfo {author} {\bibfnamefont {F.}~\bibnamefont {Gerken}},
  \bibinfo {author} {\bibfnamefont {P.}~\bibnamefont {Schmitteckert}}, \bibinfo
  {author} {\bibfnamefont {M.}~\bibnamefont {Thorwart}}, \bibinfo {author}
  {\bibfnamefont {M.}~\bibnamefont {Trif}},\ and\ \bibinfo {author}
  {\bibfnamefont {T.}~\bibnamefont {Posske}},\ }\bibfield  {title} {\bibinfo
  {title} {Generalized {J}osephson effect with arbitrary periodicity in quantum
  magnets},\ }\href {https://doi.org/10.1103/PhysRevResearch.7.013272}
  {\bibfield  {journal} {\bibinfo  {journal} {Phys. Rev. Res.}\ }\textbf
  {\bibinfo {volume} {7}},\ \bibinfo {pages} {013272} (\bibinfo {year}
  {2025})}\BibitemShut {NoStop}%
\bibitem [{\citenamefont {Vedmedenko}\ and\ \citenamefont
  {Altwein}(2014)}]{Vedmedenko2014}%
  \BibitemOpen
  \bibfield  {author} {\bibinfo {author} {\bibfnamefont {E.~Y.}\ \bibnamefont
  {Vedmedenko}}\ and\ \bibinfo {author} {\bibfnamefont {D.}~\bibnamefont
  {Altwein}},\ }\bibfield  {title} {\bibinfo {title} {Topologically protected
  magnetic helix for all-spin-based applications},\ }\href
  {https://doi.org/10.1103/PhysRevLett.112.017206} {\bibfield  {journal}
  {\bibinfo  {journal} {Phys. Rev. Lett.}\ }\textbf {\bibinfo {volume} {112}},\
  \bibinfo {pages} {017206} (\bibinfo {year} {2014})}\BibitemShut {NoStop}%
\bibitem [{\citenamefont {Kulish}\ and\ \citenamefont
  {Sklyanin}(1991)}]{Kulish1991}%
  \BibitemOpen
  \bibfield  {author} {\bibinfo {author} {\bibfnamefont {P.~P.}\ \bibnamefont
  {Kulish}}\ and\ \bibinfo {author} {\bibfnamefont {E.~K.}\ \bibnamefont
  {Sklyanin}},\ }\bibfield  {title} {\bibinfo {title} {The general $u_q[sl(2)]$
  invariant {XXZ} integrable quantum spin chain},\ }\href
  {https://doi.org/10.1088/0305-4470/24/8/009} {\bibfield  {journal} {\bibinfo
  {journal} {J. Phys. A: Math. Gen.}\ }\textbf {\bibinfo {volume} {24}},\
  \bibinfo {pages} {L435} (\bibinfo {year} {1991})}\BibitemShut {NoStop}%
\bibitem [{\citenamefont {Kassel}(1995)}]{kassel1995}%
  \BibitemOpen
  \bibfield  {author} {\bibinfo {author} {\bibfnamefont {C.}~\bibnamefont
  {Kassel}},\ }\href {https://doi.org/10.1007/978-1-4612-0783-2} {\emph
  {\bibinfo {title} {Quantum Groups}}},\ \bibinfo {series} {Graduate Texts in
  Mathematics}, Vol.\ \bibinfo {volume} {155}\ (\bibinfo  {publisher}
  {Springer},\ \bibinfo {address} {New York, NY},\ \bibinfo {year} {1995})\
  \bibinfo {note} {{C}h.~6}\BibitemShut {NoStop}%
\bibitem [{\citenamefont {Chen}\ \emph {et~al.}(2013)\citenamefont {Chen},
  \citenamefont {Gu}, \citenamefont {Liu},\ and\ \citenamefont
  {Wen}}]{Chen2013}%
  \BibitemOpen
  \bibfield  {author} {\bibinfo {author} {\bibfnamefont {X.}~\bibnamefont
  {Chen}}, \bibinfo {author} {\bibfnamefont {Z.-C.}\ \bibnamefont {Gu}},
  \bibinfo {author} {\bibfnamefont {Z.-X.}\ \bibnamefont {Liu}},\ and\ \bibinfo
  {author} {\bibfnamefont {X.-G.}\ \bibnamefont {Wen}},\ }\bibfield  {title}
  {\bibinfo {title} {Symmetry protected topological orders and the group
  cohomology of their symmetry group},\ }\href
  {https://doi.org/10.1103/PhysRevB.87.155114} {\bibfield  {journal} {\bibinfo
  {journal} {Phys. Rev. B}\ }\textbf {\bibinfo {volume} {87}},\ \bibinfo
  {pages} {155114} (\bibinfo {year} {2013})}\BibitemShut {NoStop}%
\bibitem [{\citenamefont {Wen}(2013)}]{Wen2013}%
  \BibitemOpen
  \bibfield  {author} {\bibinfo {author} {\bibfnamefont {X.-G.}\ \bibnamefont
  {Wen}},\ }\bibfield  {title} {\bibinfo {title} {Classifying gauge anomalies
  through symmetry-protected trivial orders and classifying gravitational
  anomalies through topological orders},\ }\href
  {https://doi.org/10.1103/PhysRevD.88.045013} {\bibfield  {journal} {\bibinfo
  {journal} {Phys. Rev. D}\ }\textbf {\bibinfo {volume} {88}},\ \bibinfo
  {pages} {045013} (\bibinfo {year} {2013})}\BibitemShut {NoStop}%
\bibitem [{\citenamefont {Altland}\ and\ \citenamefont
  {Simons}(2010)}]{AltlandSimons2010}%
  \BibitemOpen
  \bibfield  {author} {\bibinfo {author} {\bibfnamefont {A.}~\bibnamefont
  {Altland}}\ and\ \bibinfo {author} {\bibfnamefont {B.~D.}\ \bibnamefont
  {Simons}},\ }\href {https://doi.org/10.1017/CBO9780511789984} {\emph
  {\bibinfo {title} {Condensed Matter Field Theory}}},\ \bibinfo {edition}
  {2nd}\ ed.\ (\bibinfo  {publisher} {Cambridge University Press},\ \bibinfo
  {address} {Cambridge},\ \bibinfo {year} {2010})\ \bibinfo {note}
  {{C}h.~9}\BibitemShut {NoStop}%
\bibitem [{\citenamefont {Affleck}\ \emph {et~al.}(1987)\citenamefont
  {Affleck}, \citenamefont {Kennedy}, \citenamefont {Lieb},\ and\ \citenamefont
  {Tasaki}}]{Affleck1987}%
  \BibitemOpen
  \bibfield  {author} {\bibinfo {author} {\bibfnamefont {I.}~\bibnamefont
  {Affleck}}, \bibinfo {author} {\bibfnamefont {T.}~\bibnamefont {Kennedy}},
  \bibinfo {author} {\bibfnamefont {E.~H.}\ \bibnamefont {Lieb}},\ and\
  \bibinfo {author} {\bibfnamefont {H.}~\bibnamefont {Tasaki}},\ }\bibfield
  {title} {\bibinfo {title} {Rigorous results on valence-bond ground states in
  antiferromagnets},\ }\href {https://doi.org/10.1103/PhysRevLett.59.799}
  {\bibfield  {journal} {\bibinfo  {journal} {Phys. Rev. Lett.}\ }\textbf
  {\bibinfo {volume} {59}},\ \bibinfo {pages} {799} (\bibinfo {year}
  {1987})}\BibitemShut {NoStop}%
\bibitem [{\citenamefont {Mishra}\ \emph {et~al.}(2015)\citenamefont {Mishra},
  \citenamefont {Greschner},\ and\ \citenamefont {Santos}}]{Mishra2015}%
  \BibitemOpen
  \bibfield  {author} {\bibinfo {author} {\bibfnamefont {T.}~\bibnamefont
  {Mishra}}, \bibinfo {author} {\bibfnamefont {S.}~\bibnamefont {Greschner}},\
  and\ \bibinfo {author} {\bibfnamefont {L.}~\bibnamefont {Santos}},\
  }\bibfield  {title} {\bibinfo {title} {Polar molecules in frustrated
  triangular ladders},\ }\href {https://doi.org/10.1103/PhysRevA.91.043614}
  {\bibfield  {journal} {\bibinfo  {journal} {Phys. Rev. A}\ }\textbf {\bibinfo
  {volume} {91}},\ \bibinfo {pages} {043614} (\bibinfo {year}
  {2015})}\BibitemShut {NoStop}%
\bibitem [{\citenamefont {Dasgupta}\ and\ \citenamefont
  {Santos}(2026)}]{Dasgupta2026}%
  \BibitemOpen
  \bibfield  {author} {\bibinfo {author} {\bibfnamefont {A.}~\bibnamefont
  {Dasgupta}}\ and\ \bibinfo {author} {\bibfnamefont {L.}~\bibnamefont
  {Santos}},\ }\href {https://arxiv.org/abs/2608.20173} {\bibinfo {title}
  {Anyon condensates of dipoles in triangular ladders}} (\bibinfo {year}
  {2026}),\ \Eprint {https://arxiv.org/abs/2608.20173} {arXiv:2608.20173
  [cond-mat.quant-gas]} \BibitemShut {NoStop}%
\bibitem [{\citenamefont {L{ü}scher}(1976)}]{Luescher1976}%
  \BibitemOpen
  \bibfield  {author} {\bibinfo {author} {\bibfnamefont {M.}~\bibnamefont
  {L{ü}scher}},\ }\bibfield  {title} {\bibinfo {title} {Dynamical charges in
  the quantized renormalized massive {T}hirring model},\ }\href
  {https://doi.org/https://doi.org/10.1016/0550-3213(76)90410-7} {\bibfield
  {journal} {\bibinfo  {journal} {Nucl. Phys. B}\ }\textbf {\bibinfo {volume}
  {117}},\ \bibinfo {pages} {475} (\bibinfo {year} {1976})}\BibitemShut
  {NoStop}%
\bibitem [{\citenamefont {Lusztig}(1988)}]{Lusztig1988}%
  \BibitemOpen
  \bibfield  {author} {\bibinfo {author} {\bibfnamefont {G.}~\bibnamefont
  {Lusztig}},\ }\bibfield  {title} {\bibinfo {title} {Quantum deformations of
  certain simple modules over enveloping algebras},\ }\href
  {https://doi.org/https://doi.org/10.1016/0001-8708(88)90056-4} {\bibfield
  {journal} {\bibinfo  {journal} {Adv. Math.}\ }\textbf {\bibinfo {volume}
  {70}},\ \bibinfo {pages} {237} (\bibinfo {year} {1988})}\BibitemShut
  {NoStop}%
\bibitem [{\citenamefont {Kato}(1966)}]{Kato1966}%
  \BibitemOpen
  \bibfield  {author} {\bibinfo {author} {\bibfnamefont {T.}~\bibnamefont
  {Kato}},\ }\href {https://doi.org/10.1007/978-3-662-12678-3} {\emph {\bibinfo
  {title} {Perturbation Theory for Linear Operators}}},\ \bibinfo {series}
  {Grundlehren der mathematischen {W}issenschaften}, Vol.\ \bibinfo {volume}
  {132}\ (\bibinfo  {publisher} {Springer},\ \bibinfo {address} {Berlin,
  Heidelberg},\ \bibinfo {year} {1966})\ \bibinfo {note} {{C}h.~7}\BibitemShut
  {NoStop}%
\bibitem [{\citenamefont {Rellich}(1942)}]{Rellich1942}%
  \BibitemOpen
  \bibfield  {author} {\bibinfo {author} {\bibfnamefont {F.}~\bibnamefont
  {Rellich}},\ }\bibfield  {title} {\bibinfo {title} {St{ö}rungstheorie der
  {S}pektralzerlegung. {V}.},\ }\href
  {https://doi.org/https://doi.org/10.1007/BF01487382} {\bibfield  {journal}
  {\bibinfo  {journal} {Math. Ann.}\ }\textbf {\bibinfo {volume} {118}},\
  \bibinfo {pages} {462} (\bibinfo {year} {1942})}\BibitemShut {NoStop}%
\bibitem [{\citenamefont {Kosevich}\ \emph {et~al.}(1990)\citenamefont
  {Kosevich}, \citenamefont {Ivanov},\ and\ \citenamefont
  {Kovalev}}]{Kosevich1990}%
  \BibitemOpen
  \bibfield  {author} {\bibinfo {author} {\bibfnamefont {A.}~\bibnamefont
  {Kosevich}}, \bibinfo {author} {\bibfnamefont {B.}~\bibnamefont {Ivanov}},\
  and\ \bibinfo {author} {\bibfnamefont {A.}~\bibnamefont {Kovalev}},\
  }\bibfield  {title} {\bibinfo {title} {Magnetic solitons},\ }\href
  {https://doi.org/https://doi.org/10.1016/0370-1573(90)90130-T} {\bibfield
  {journal} {\bibinfo  {journal} {Phys. Rep.}\ }\textbf {\bibinfo {volume}
  {194}},\ \bibinfo {pages} {117} (\bibinfo {year} {1990})}\BibitemShut
  {NoStop}%
\bibitem [{\citenamefont {Kim}\ and\ \citenamefont
  {Tchernyshyov}(2013)}]{Kimoleg2013}%
  \BibitemOpen
  \bibfield  {author} {\bibinfo {author} {\bibfnamefont {S.~K.}\ \bibnamefont
  {Kim}}\ and\ \bibinfo {author} {\bibfnamefont {O.}~\bibnamefont
  {Tchernyshyov}},\ }\bibfield  {title} {\bibinfo {title} {Pinning of a {B}loch
  point by an atomic lattice},\ }\href
  {https://doi.org/10.1103/PhysRevB.88.174402} {\bibfield  {journal} {\bibinfo
  {journal} {Phys. Rev. B}\ }\textbf {\bibinfo {volume} {88}},\ \bibinfo
  {pages} {174402} (\bibinfo {year} {2013})}\BibitemShut {NoStop}%
\bibitem [{\citenamefont {Alcaraz}\ \emph {et~al.}(1987)\citenamefont
  {Alcaraz}, \citenamefont {Barber}, \citenamefont {Batchelor}, \citenamefont
  {Baxter},\ and\ \citenamefont {Quispel}}]{Alcaraz1987}%
  \BibitemOpen
  \bibfield  {author} {\bibinfo {author} {\bibfnamefont {F.~C.}\ \bibnamefont
  {Alcaraz}}, \bibinfo {author} {\bibfnamefont {M.~N.}\ \bibnamefont {Barber}},
  \bibinfo {author} {\bibfnamefont {M.~T.}\ \bibnamefont {Batchelor}}, \bibinfo
  {author} {\bibfnamefont {R.~J.}\ \bibnamefont {Baxter}},\ and\ \bibinfo
  {author} {\bibfnamefont {G.~R.~W.}\ \bibnamefont {Quispel}},\ }\bibfield
  {title} {\bibinfo {title} {Surface exponents of the quantum {XXZ},
  {A}shkin-{T}eller and {P}otts models},\ }\href
  {https://doi.org/10.1088/0305-4470/20/18/038} {\bibfield  {journal} {\bibinfo
   {journal} {J. Phys. A: Math. Gen.}\ }\textbf {\bibinfo {volume} {20}},\
  \bibinfo {pages} {6397} (\bibinfo {year} {1987})}\BibitemShut {NoStop}%
\bibitem [{\citenamefont {Korff}\ and\ \citenamefont
  {Weston}(2007)}]{Korff2007}%
  \BibitemOpen
  \bibfield  {author} {\bibinfo {author} {\bibfnamefont {C.}~\bibnamefont
  {Korff}}\ and\ \bibinfo {author} {\bibfnamefont {R.}~\bibnamefont {Weston}},\
  }\bibfield  {title} {\bibinfo {title} {{PT} symmetry on the lattice: the
  quantum group invariant {XXZ} spin chain},\ }\href
  {https://doi.org/10.1088/1751-8113/40/30/016} {\bibfield  {journal} {\bibinfo
   {journal} {J. Phys. A: Math. Theor.}\ }\textbf {\bibinfo {volume} {40}},\
  \bibinfo {pages} {8845} (\bibinfo {year} {2007})}\BibitemShut {NoStop}%
\bibitem [{\citenamefont {Matsui}(1996)}]{Matsui1996}%
  \BibitemOpen
  \bibfield  {author} {\bibinfo {author} {\bibfnamefont {T.}~\bibnamefont
  {Matsui}},\ }\bibfield  {title} {\bibinfo {title} {On ground states of the
  one-dimensional ferromagnetic {XXZ} model},\ }\href
  {https://doi.org/10.1007/BF00312671} {\bibfield  {journal} {\bibinfo
  {journal} {Lett. Math. Phys.}\ }\textbf {\bibinfo {volume} {37}},\ \bibinfo
  {pages} {397} (\bibinfo {year} {1996})}\BibitemShut {NoStop}%
\bibitem [{\citenamefont {Koma}\ and\ \citenamefont
  {Nachtergaele}(1998)}]{Koma1998}%
  \BibitemOpen
  \bibfield  {author} {\bibinfo {author} {\bibfnamefont {T.}~\bibnamefont
  {Koma}}\ and\ \bibinfo {author} {\bibfnamefont {B.}~\bibnamefont
  {Nachtergaele}},\ }\bibfield  {title} {\bibinfo {title} {The complete set of
  ground states of the ferromagnetic {XXZ} chains},\ }\href
  {https://doi.org/10.4310/ATMP.1998.v2.n3.a4} {\bibfield  {journal} {\bibinfo
  {journal} {Adv. Theor. Math. Phys.}\ }\textbf {\bibinfo {volume} {2}},\
  \bibinfo {pages} {533} (\bibinfo {year} {1998})}\BibitemShut {NoStop}%
\bibitem [{\citenamefont {Bratteli}\ \emph {et~al.}(1978)\citenamefont
  {Bratteli}, \citenamefont {Kishimoto},\ and\ \citenamefont
  {Robinson}}]{Bratteli1978}%
  \BibitemOpen
  \bibfield  {author} {\bibinfo {author} {\bibfnamefont {O.}~\bibnamefont
  {Bratteli}}, \bibinfo {author} {\bibfnamefont {A.}~\bibnamefont
  {Kishimoto}},\ and\ \bibinfo {author} {\bibfnamefont {D.~W.}\ \bibnamefont
  {Robinson}},\ }\bibfield  {title} {\bibinfo {title} {Ground states of quantum
  spin systems},\ }\href {https://doi.org/10.1007/BF01940760} {\bibfield
  {journal} {\bibinfo  {journal} {Commun. Math. Phys.}\ }\textbf {\bibinfo
  {volume} {64}},\ \bibinfo {pages} {41} (\bibinfo {year} {1978})}\BibitemShut
  {NoStop}%
\bibitem [{\citenamefont {Koma}\ \emph {et~al.}(2001)\citenamefont {Koma},
  \citenamefont {Nachtergaele},\ and\ \citenamefont {Starr}}]{Koma2001}%
  \BibitemOpen
  \bibfield  {author} {\bibinfo {author} {\bibfnamefont {T.}~\bibnamefont
  {Koma}}, \bibinfo {author} {\bibfnamefont {B.}~\bibnamefont {Nachtergaele}},\
  and\ \bibinfo {author} {\bibfnamefont {S.}~\bibnamefont {Starr}},\ }\bibfield
   {title} {\bibinfo {title} {The spectral gap for the ferromagnetic spin-{J}
  {XXZ} chain},\ }\href {https://doi.org/10.4310/ATMP.2001.v5.n6.a3} {\bibfield
   {journal} {\bibinfo  {journal} {Adv. Theor. Math. Phys.}\ }\textbf {\bibinfo
  {volume} {5}},\ \bibinfo {pages} {1047} (\bibinfo {year} {2001})}\BibitemShut
  {NoStop}%
\bibitem [{\citenamefont {Qu}\ \emph {et~al.}(2025)\citenamefont {Qu},
  \citenamefont {Zou}, \citenamefont {Loss},\ and\ \citenamefont
  {Hirosawa}}]{Qu2025}%
  \BibitemOpen
  \bibfield  {author} {\bibinfo {author} {\bibfnamefont {G.}~\bibnamefont
  {Qu}}, \bibinfo {author} {\bibfnamefont {J.}~\bibnamefont {Zou}}, \bibinfo
  {author} {\bibfnamefont {D.}~\bibnamefont {Loss}},\ and\ \bibinfo {author}
  {\bibfnamefont {T.}~\bibnamefont {Hirosawa}},\ }\bibfield  {title} {\bibinfo
  {title} {Density matrix renormalization group study of domain wall qubits},\
  }\href {https://doi.org/10.1103/mpgp-pqk2} {\bibfield  {journal} {\bibinfo
  {journal} {Phys. Rev. B}\ }\textbf {\bibinfo {volume} {112}},\ \bibinfo
  {pages} {054432} (\bibinfo {year} {2025})}\BibitemShut {NoStop}%
\bibitem [{\citenamefont {Temperley}\ and\ \citenamefont
  {Lieb}(1971)}]{TemperleyLieb1971}%
  \BibitemOpen
  \bibfield  {author} {\bibinfo {author} {\bibfnamefont {H.~N.~V.}\
  \bibnamefont {Temperley}}\ and\ \bibinfo {author} {\bibfnamefont {E.~H.}\
  \bibnamefont {Lieb}},\ }\bibfield  {title} {\bibinfo {title} {Relations
  between the `percolation' and `colouring' problem and other graph-theoretical
  problems associated with regular planar lattices: some exact results for the
  `percolation' problem},\ }\href {https://doi.org/10.1098/rspa.1971.0067}
  {\bibfield  {journal} {\bibinfo  {journal} {Proc. Roy. Soc. Lond. A Math.
  Phys.}\ }\textbf {\bibinfo {volume} {322}},\ \bibinfo {pages} {251} (\bibinfo
  {year} {1971})}\BibitemShut {NoStop}%
\bibitem [{\citenamefont {Jones}(1985)}]{Jones1985}%
  \BibitemOpen
  \bibfield  {author} {\bibinfo {author} {\bibfnamefont {V.~F.~R.}\
  \bibnamefont {Jones}},\ }\bibfield  {title} {\bibinfo {title} {A polynomial
  invariant for knots via von {N}eumann algebras},\ }\href
  {https://api.semanticscholar.org/CorpusID:122980094} {\bibfield  {journal}
  {\bibinfo  {journal} {B. Am. Math. Soc.}\ }\textbf {\bibinfo {volume} {12}},\
  \bibinfo {pages} {103} (\bibinfo {year} {1985})}\BibitemShut {NoStop}%
\bibitem [{\citenamefont {Witten}(1989)}]{Witten1989}%
  \BibitemOpen
  \bibfield  {author} {\bibinfo {author} {\bibfnamefont {E.}~\bibnamefont
  {Witten}},\ }\bibfield  {title} {\bibinfo {title} {Quantum field theory and
  the {J}ones polynomial},\ }\href {https://doi.org/10.1007/BF01217730}
  {\bibfield  {journal} {\bibinfo  {journal} {Commun. Math. Phys.}\ }\textbf
  {\bibinfo {volume} {121}},\ \bibinfo {pages} {351} (\bibinfo {year}
  {1989})}\BibitemShut {NoStop}%
\bibitem [{\citenamefont {Batchelor}\ and\ \citenamefont
  {Barber}(1990)}]{Batchelor1990}%
  \BibitemOpen
  \bibfield  {author} {\bibinfo {author} {\bibfnamefont {M.~T.}\ \bibnamefont
  {Batchelor}}\ and\ \bibinfo {author} {\bibfnamefont {M.~N.}\ \bibnamefont
  {Barber}},\ }\bibfield  {title} {\bibinfo {title} {Spin-s quantum chains and
  {T}emperley-{L}ieb algebras},\ }\href
  {https://doi.org/10.1088/0305-4470/23/1/004} {\bibfield  {journal} {\bibinfo
  {journal} {J. Phys. A: Math. Gen.}\ }\textbf {\bibinfo {volume} {23}},\
  \bibinfo {pages} {L15} (\bibinfo {year} {1990})}\BibitemShut {NoStop}%
\bibitem [{\citenamefont {Nijenhuis}\ and\ \citenamefont
  {Richardson}(1967)}]{NijenhuisRichardson1967}%
  \BibitemOpen
  \bibfield  {author} {\bibinfo {author} {\bibfnamefont {A.}~\bibnamefont
  {Nijenhuis}}\ and\ \bibinfo {author} {\bibfnamefont {R.~W.}\ \bibnamefont
  {Richardson}},\ }\bibfield  {title} {\bibinfo {title} {Deformations of {L}ie
  algebra structures},\ }\href@noop {} {\bibfield  {journal} {\bibinfo
  {journal} {J. Math. Mech.}\ }\textbf {\bibinfo {volume} {17}},\ \bibinfo
  {pages} {89} (\bibinfo {year} {1967})}\BibitemShut {NoStop}%
\bibitem [{\citenamefont {Nett}(2015)}]{Nett2015}%
  \BibitemOpen
  \bibfield  {author} {\bibinfo {author} {\bibfnamefont {D.}~\bibnamefont
  {Nett}},\ }\emph {\bibinfo {title} {New {R}-matrices for small quantum
  groups}},\ \href {https://ediss.sub.uni-hamburg.de/handle/ediss/6358} {Ph.D.
  thesis},\ \bibinfo  {school} {{Universität Hamburg}}, \bibinfo {address}
  {Hamburg} (\bibinfo {year} {2015})\BibitemShut {NoStop}%
\bibitem [{\citenamefont {Deguchi}(2007)}]{Deguchi2007}%
  \BibitemOpen
  \bibfield  {author} {\bibinfo {author} {\bibfnamefont {T.}~\bibnamefont
  {Deguchi}},\ }\bibfield  {title} {\bibinfo {title} {Regular {XXZ} {B}ethe
  states at roots of unity as highest weight vectors of the $sl_2$ loop
  algebra},\ }\href {https://doi.org/10.1088/1751-8113/40/27/005} {\bibfield
  {journal} {\bibinfo  {journal} {J. Phys. A: Math. Theor.}\ }\textbf {\bibinfo
  {volume} {40}},\ \bibinfo {pages} {7473} (\bibinfo {year}
  {2007})}\BibitemShut {NoStop}%
\bibitem [{\citenamefont {Shiraishi}\ and\ \citenamefont
  {Tasaki}(2026)}]{Shiraishi2026}%
  \BibitemOpen
  \bibfield  {author} {\bibinfo {author} {\bibfnamefont {N.}~\bibnamefont
  {Shiraishi}}\ and\ \bibinfo {author} {\bibfnamefont {H.}~\bibnamefont
  {Tasaki}},\ }\bibfield  {title} {\bibinfo {title} {The $s= \frac{1}{2}$ {XY}
  and {XYZ} models on the two- or higher-dimensional hypercubic lattice do not
  possess nontrivial local conserved quantities},\ }\bibfield  {journal}
  {\bibinfo  {journal} {Ann. Henri Poincar{\'e}}\ }\href
  {https://doi.org/10.1007/s00023-026-01699-8} {10.1007/s00023-026-01699-8}
  (\bibinfo {year} {2026})\BibitemShut {NoStop}%
\bibitem [{\citenamefont {Fradkin}(1989)}]{Fradkin1989}%
  \BibitemOpen
  \bibfield  {author} {\bibinfo {author} {\bibfnamefont {E.}~\bibnamefont
  {Fradkin}},\ }\bibfield  {title} {\bibinfo {title} {{J}ordan-{W}igner
  transformation for quantum-spin systems in two dimensions and fractional
  statistics},\ }\href {https://doi.org/10.1103/PhysRevLett.63.322} {\bibfield
  {journal} {\bibinfo  {journal} {Phys. Rev. Lett.}\ }\textbf {\bibinfo
  {volume} {63}},\ \bibinfo {pages} {322} (\bibinfo {year} {1989})}\BibitemShut
  {NoStop}%
\bibitem [{\citenamefont {Batista}\ and\ \citenamefont
  {Ortiz}(2004)}]{Batista2004}%
  \BibitemOpen
  \bibfield  {author} {\bibinfo {author} {\bibfnamefont {C.~D.}\ \bibnamefont
  {Batista}}\ and\ \bibinfo {author} {\bibfnamefont {G.}~\bibnamefont
  {Ortiz}},\ }\bibfield  {title} {\bibinfo {title} {Algebraic approach to
  interacting quantum systems},\ }\href
  {https://doi.org/10.1080/00018730310001642086} {\bibfield  {journal}
  {\bibinfo  {journal} {Adv. Phys.}\ }\textbf {\bibinfo {volume} {53}},\
  \bibinfo {pages} {1} (\bibinfo {year} {2004})}\BibitemShut {NoStop}%
\bibitem [{\citenamefont {Momoi}\ and\ \citenamefont
  {Suzuki}(1992)}]{Momoi1992}%
  \BibitemOpen
  \bibfield  {author} {\bibinfo {author} {\bibfnamefont {T.}~\bibnamefont
  {Momoi}}\ and\ \bibinfo {author} {\bibfnamefont {M.}~\bibnamefont {Suzuki}},\
  }\bibfield  {title} {\bibinfo {title} {Ground-state properties and phase
  diagram of the quantum {XXZ} antiferromagnet on a triangular lattice},\
  }\href {https://doi.org/10.1143/JPSJ.61.3732} {\bibfield  {journal} {\bibinfo
   {journal} {J. Phys. Soc. Jpn.}\ }\textbf {\bibinfo {volume} {61}},\ \bibinfo
  {pages} {3732} (\bibinfo {year} {1992})}\BibitemShut {NoStop}%
\bibitem [{\citenamefont {Alcaraz}\ and\ \citenamefont
  {Malvezzi}(1997)}]{Alcaraz1997}%
  \BibitemOpen
  \bibfield  {author} {\bibinfo {author} {\bibfnamefont {F.~C.}\ \bibnamefont
  {Alcaraz}}\ and\ \bibinfo {author} {\bibfnamefont {A.~L.}\ \bibnamefont
  {Malvezzi}},\ }\bibfield  {title} {\bibinfo {title} {Critical behaviour of
  mixed {H}eisenberg chains},\ }\href
  {https://doi.org/10.1088/0305-4470/30/3/003} {\bibfield  {journal} {\bibinfo
  {journal} {J. Phys. A: Math. Gen.}\ }\textbf {\bibinfo {volume} {30}},\
  \bibinfo {pages} {767} (\bibinfo {year} {1997})}\BibitemShut {NoStop}%
\bibitem [{\citenamefont {Sutherland}\ and\ \citenamefont
  {Shastry}(1983)}]{Sutherland1983}%
  \BibitemOpen
  \bibfield  {author} {\bibinfo {author} {\bibfnamefont {B.}~\bibnamefont
  {Sutherland}}\ and\ \bibinfo {author} {\bibfnamefont {B.~S.}\ \bibnamefont
  {Shastry}},\ }\bibfield  {title} {\bibinfo {title} {Exact solution of a large
  class of interacting quantum systems exhibiting ground state singularities},\
  }\href {https://doi.org/10.1007/BF01009806} {\bibfield  {journal} {\bibinfo
  {journal} {J. Stat. Phys.}\ }\textbf {\bibinfo {volume} {33}},\ \bibinfo
  {pages} {477} (\bibinfo {year} {1983})}\BibitemShut {NoStop}%
\bibitem [{\citenamefont {M{\'e}ndez-C{\'o}rdoba}\ \emph
  {et~al.}(2026)\citenamefont {M{\'e}ndez-C{\'o}rdoba}, \citenamefont
  {Tindall}, \citenamefont {Jaksch},\ and\ \citenamefont
  {Schlawin}}]{MendezCordoba2025}%
  \BibitemOpen
  \bibfield  {author} {\bibinfo {author} {\bibfnamefont {F.~P.~M.}\
  \bibnamefont {M{\'e}ndez-C{\'o}rdoba}}, \bibinfo {author} {\bibfnamefont
  {J.}~\bibnamefont {Tindall}}, \bibinfo {author} {\bibfnamefont
  {D.}~\bibnamefont {Jaksch}},\ and\ \bibinfo {author} {\bibfnamefont
  {F.}~\bibnamefont {Schlawin}},\ }\bibfield  {title} {\bibinfo {title}
  {Magnetization of electronic ground states in frustrated superstable
  graphs},\ }\href {https://doi.org/10.1103/wqwf-3cbl} {\bibfield  {journal}
  {\bibinfo  {journal} {Phys. Rev. Lett.}\ }\textbf {\bibinfo {volume} {137}},\
  \bibinfo {pages} {076501} (\bibinfo {year} {2026})}\BibitemShut {NoStop}%
\bibitem [{\citenamefont {Kramers}(1930)}]{Kramers1930}%
  \BibitemOpen
  \bibfield  {author} {\bibinfo {author} {\bibfnamefont {H.~A.}\ \bibnamefont
  {Kramers}},\ }\bibfield  {title} {\bibinfo {title} {Théorie générale de la
  rotation paramagnétique dans les cristaux},\ }\href@noop {} {\bibfield
  {journal} {\bibinfo  {journal} {Proc. Koninkl. Akad. Wetensch. Amsterdam}\
  }\textbf {\bibinfo {volume} {33}},\ \bibinfo {pages} {959} (\bibinfo {year}
  {1930})}\BibitemShut {NoStop}%
\bibitem [{\citenamefont {Wigner}(1932)}]{Wigner1932}%
  \BibitemOpen
  \bibfield  {author} {\bibinfo {author} {\bibfnamefont {E.}~\bibnamefont
  {Wigner}},\ }\bibfield  {title} {\bibinfo {title} {{Ü}ber die {O}peration
  der {Z}eitumkehr in der {Q}uantenmechanik},\ }\href
  {http://eudml.org/doc/59401} {\bibfield  {journal} {\bibinfo  {journal}
  {Nachr. Ges. Wiss. Göttingen, Math.-Phys. Kl.}\ }\textbf {\bibinfo {volume}
  {1932}},\ \bibinfo {pages} {546} (\bibinfo {year} {1932})}\BibitemShut
  {NoStop}%
\bibitem [{\citenamefont {Lieb}\ and\ \citenamefont
  {Mattis}(1962)}]{LiebMattis1962}%
  \BibitemOpen
  \bibfield  {author} {\bibinfo {author} {\bibfnamefont {E.}~\bibnamefont
  {Lieb}}\ and\ \bibinfo {author} {\bibfnamefont {D.}~\bibnamefont {Mattis}},\
  }\bibfield  {title} {\bibinfo {title} {Ordering energy levels of interacting
  spin systems},\ }\href {https://doi.org/10.1063/1.1724276} {\bibfield
  {journal} {\bibinfo  {journal} {J. Math. Phys.}\ }\textbf {\bibinfo {volume}
  {3}},\ \bibinfo {pages} {749} (\bibinfo {year} {1962})}\BibitemShut {NoStop}%
\bibitem [{\citenamefont {Karle}\ \emph {et~al.}(2021)\citenamefont {Karle},
  \citenamefont {Serbyn},\ and\ \citenamefont {Michailidis}}]{Karle2021}%
  \BibitemOpen
  \bibfield  {author} {\bibinfo {author} {\bibfnamefont {V.}~\bibnamefont
  {Karle}}, \bibinfo {author} {\bibfnamefont {M.}~\bibnamefont {Serbyn}},\ and\
  \bibinfo {author} {\bibfnamefont {A.~A.}\ \bibnamefont {Michailidis}},\
  }\bibfield  {title} {\bibinfo {title} {Area-law entangled eigenstates from
  nullspaces of local {H}amiltonians},\ }\href
  {https://doi.org/10.1103/PhysRevLett.127.060602} {\bibfield  {journal}
  {\bibinfo  {journal} {Phys. Rev. Lett.}\ }\textbf {\bibinfo {volume} {127}},\
  \bibinfo {pages} {060602} (\bibinfo {year} {2021})}\BibitemShut {NoStop}%
\bibitem [{\citenamefont {Heilmann}\ and\ \citenamefont
  {Lieb}(1971)}]{HeilmannLieb1971}%
  \BibitemOpen
  \bibfield  {author} {\bibinfo {author} {\bibfnamefont {O.~J.}\ \bibnamefont
  {Heilmann}}\ and\ \bibinfo {author} {\bibfnamefont {E.~H.}\ \bibnamefont
  {Lieb}},\ }\bibfield  {title} {\bibinfo {title} {Violation of the noncrossing
  rule: The {H}ubbard {H}amiltonian for benzene},\ }\href
  {https://doi.org/https://doi.org/10.1111/j.1749-6632.1971.tb34956.x}
  {\bibfield  {journal} {\bibinfo  {journal} {Ann. N.Y. Acad. Sci.}\ }\textbf
  {\bibinfo {volume} {172}},\ \bibinfo {pages} {584} (\bibinfo {year}
  {1971})}\BibitemShut {NoStop}%
\bibitem [{\citenamefont {Yuzbashyan}\ \emph {et~al.}(2002)\citenamefont
  {Yuzbashyan}, \citenamefont {Altshuler},\ and\ \citenamefont
  {Shastry}}]{Yuzbashyan2002}%
  \BibitemOpen
  \bibfield  {author} {\bibinfo {author} {\bibfnamefont {E.~A.}\ \bibnamefont
  {Yuzbashyan}}, \bibinfo {author} {\bibfnamefont {B.~L.}\ \bibnamefont
  {Altshuler}},\ and\ \bibinfo {author} {\bibfnamefont {B.~S.}\ \bibnamefont
  {Shastry}},\ }\bibfield  {title} {\bibinfo {title} {The origin of
  degeneracies and crossings in the 1d {H}ubbard model},\ }\href
  {https://doi.org/10.1088/0305-4470/35/34/319} {\bibfield  {journal} {\bibinfo
   {journal} {J. Phys. A: Math. Gen.}\ }\textbf {\bibinfo {volume} {35}},\
  \bibinfo {pages} {7525} (\bibinfo {year} {2002})}\BibitemShut {NoStop}%
\bibitem [{\citenamefont {Takano}\ \emph {et~al.}(1996)\citenamefont {Takano},
  \citenamefont {Kubo},\ and\ \citenamefont {Sakamoto}}]{Takano1996}%
  \BibitemOpen
  \bibfield  {author} {\bibinfo {author} {\bibfnamefont {K.}~\bibnamefont
  {Takano}}, \bibinfo {author} {\bibfnamefont {K.}~\bibnamefont {Kubo}},\ and\
  \bibinfo {author} {\bibfnamefont {H.}~\bibnamefont {Sakamoto}},\ }\bibfield
  {title} {\bibinfo {title} {Ground states with cluster structures in a
  frustrated {H}eisenberg chain},\ }\href
  {https://doi.org/10.1088/0953-8984/8/35/009} {\bibfield  {journal} {\bibinfo
  {journal} {J. Phys.: Cond. Mat.}\ }\textbf {\bibinfo {volume} {8}},\ \bibinfo
  {pages} {6405} (\bibinfo {year} {1996})}\BibitemShut {NoStop}%
\bibitem [{\citenamefont {Ishii}\ \emph {et~al.}(2000)\citenamefont {Ishii},
  \citenamefont {Tanaka}, \citenamefont {Hori}, \citenamefont {Uekusa},
  \citenamefont {Ohashi}, \citenamefont {Tatani}, \citenamefont {Narumi},\ and\
  \citenamefont {Kindo}}]{Ishii2000}%
  \BibitemOpen
  \bibfield  {author} {\bibinfo {author} {\bibfnamefont {M.}~\bibnamefont
  {Ishii}}, \bibinfo {author} {\bibfnamefont {H.}~\bibnamefont {Tanaka}},
  \bibinfo {author} {\bibfnamefont {M.}~\bibnamefont {Hori}}, \bibinfo {author}
  {\bibfnamefont {H.}~\bibnamefont {Uekusa}}, \bibinfo {author} {\bibfnamefont
  {Y.}~\bibnamefont {Ohashi}}, \bibinfo {author} {\bibfnamefont
  {K.}~\bibnamefont {Tatani}}, \bibinfo {author} {\bibfnamefont
  {Y.}~\bibnamefont {Narumi}},\ and\ \bibinfo {author} {\bibfnamefont
  {K.}~\bibnamefont {Kindo}},\ }\bibfield  {title} {\bibinfo {title} {Gapped
  ground state in the spin-$\frac{1}{2}$ trimer chain system $\text{Cu}_3
  \text{Cl}_6 (\text{H}_2 \text{O})_2 \cdot 2 \text{H}_8 \text{C}_4
  \text{SO}_2$},\ }\href {https://doi.org/10.1143/JPSJ.69.340} {\bibfield
  {journal} {\bibinfo  {journal} {J. Phys. Soc. Jpn.}\ }\textbf {\bibinfo
  {volume} {69}},\ \bibinfo {pages} {340} (\bibinfo {year} {2000})}\BibitemShut
  {NoStop}%
\bibitem [{\citenamefont {Nachtergaele}\ \emph {et~al.}(2022)\citenamefont
  {Nachtergaele}, \citenamefont {Sims},\ and\ \citenamefont
  {Young}}]{Nachtergaele2022}%
  \BibitemOpen
  \bibfield  {author} {\bibinfo {author} {\bibfnamefont {B.}~\bibnamefont
  {Nachtergaele}}, \bibinfo {author} {\bibfnamefont {R.}~\bibnamefont {Sims}},\
  and\ \bibinfo {author} {\bibfnamefont {A.}~\bibnamefont {Young}},\ }\bibfield
   {title} {\bibinfo {title} {Quasi-locality bounds for quantum lattice
  systems. {P}art {II}. {P}erturbations of frustration-free spin models with
  gapped ground states},\ }\href {https://doi.org/10.1007/s00023-021-01086-5}
  {\bibfield  {journal} {\bibinfo  {journal} {Ann. Henri Poincar{\'e}}\
  }\textbf {\bibinfo {volume} {23}},\ \bibinfo {pages} {393} (\bibinfo {year}
  {2022})}\BibitemShut {NoStop}%
\bibitem [{\citenamefont {Bravyi}(2006)}]{Bravyi2006}%
  \BibitemOpen
  \bibfield  {author} {\bibinfo {author} {\bibfnamefont {S.}~\bibnamefont
  {Bravyi}},\ }\href {https://arxiv.org/abs/quant-ph/0602108} {\bibinfo {title}
  {Efficient algorithm for a quantum analogue of {2-SAT}}} (\bibinfo {year}
  {2006}),\ \Eprint {https://arxiv.org/abs/quant-ph/0602108}
  {arXiv:quant-ph/0602108 [quant-ph]} \BibitemShut {NoStop}%
\bibitem [{\citenamefont {de~Beaudrap}\ \emph {et~al.}(2010)\citenamefont
  {de~Beaudrap}, \citenamefont {Ohliger}, \citenamefont {Osborne},\ and\
  \citenamefont {Eisert}}]{Beaudrap2010}%
  \BibitemOpen
  \bibfield  {author} {\bibinfo {author} {\bibfnamefont {N.}~\bibnamefont
  {de~Beaudrap}}, \bibinfo {author} {\bibfnamefont {M.}~\bibnamefont
  {Ohliger}}, \bibinfo {author} {\bibfnamefont {T.~J.}\ \bibnamefont
  {Osborne}},\ and\ \bibinfo {author} {\bibfnamefont {J.}~\bibnamefont
  {Eisert}},\ }\bibfield  {title} {\bibinfo {title} {Solving frustration-free
  spin systems},\ }\href {https://doi.org/10.1103/PhysRevLett.105.060504}
  {\bibfield  {journal} {\bibinfo  {journal} {Phys. Rev. Lett.}\ }\textbf
  {\bibinfo {volume} {105}},\ \bibinfo {pages} {060504} (\bibinfo {year}
  {2010})}\BibitemShut {NoStop}%
\bibitem [{\citenamefont {Chen}\ \emph {et~al.}(2011)\citenamefont {Chen},
  \citenamefont {Chen}, \citenamefont {Duan}, \citenamefont {Ji},\ and\
  \citenamefont {Zeng}}]{Chen2011}%
  \BibitemOpen
  \bibfield  {author} {\bibinfo {author} {\bibfnamefont {J.}~\bibnamefont
  {Chen}}, \bibinfo {author} {\bibfnamefont {X.}~\bibnamefont {Chen}}, \bibinfo
  {author} {\bibfnamefont {R.}~\bibnamefont {Duan}}, \bibinfo {author}
  {\bibfnamefont {Z.}~\bibnamefont {Ji}},\ and\ \bibinfo {author}
  {\bibfnamefont {B.}~\bibnamefont {Zeng}},\ }\bibfield  {title} {\bibinfo
  {title} {No-go theorem for one-way quantum computing on naturally occurring
  two-level systems},\ }\href {https://doi.org/10.1103/PhysRevA.83.050301}
  {\bibfield  {journal} {\bibinfo  {journal} {Phys. Rev. A}\ }\textbf {\bibinfo
  {volume} {83}},\ \bibinfo {pages} {050301(R)} (\bibinfo {year}
  {2011})}\BibitemShut {NoStop}%
\bibitem [{\citenamefont {Ji}\ \emph {et~al.}(2011)\citenamefont {Ji},
  \citenamefont {Wei},\ and\ \citenamefont {Zeng}}]{Ji2011}%
  \BibitemOpen
  \bibfield  {author} {\bibinfo {author} {\bibfnamefont {Z.}~\bibnamefont
  {Ji}}, \bibinfo {author} {\bibfnamefont {Z.}~\bibnamefont {Wei}},\ and\
  \bibinfo {author} {\bibfnamefont {B.}~\bibnamefont {Zeng}},\ }\bibfield
  {title} {\bibinfo {title} {Complete characterization of the ground-space
  structure of two-body frustration-free hamiltonians for qubits},\ }\href
  {https://doi.org/10.1103/PhysRevA.84.042338} {\bibfield  {journal} {\bibinfo
  {journal} {Phys. Rev. A}\ }\textbf {\bibinfo {volume} {84}},\ \bibinfo
  {pages} {042338} (\bibinfo {year} {2011})}\BibitemShut {NoStop}%
\bibitem [{\citenamefont {Balents}(2010)}]{Balents2010}%
  \BibitemOpen
  \bibfield  {author} {\bibinfo {author} {\bibfnamefont {L.}~\bibnamefont
  {Balents}},\ }\bibfield  {title} {\bibinfo {title} {Spin liquids in
  frustrated magnets},\ }\href {https://doi.org/10.1038/nature08917} {\bibfield
   {journal} {\bibinfo  {journal} {Nature}\ }\textbf {\bibinfo {volume}
  {464}},\ \bibinfo {pages} {199} (\bibinfo {year} {2010})}\BibitemShut
  {NoStop}%
\bibitem [{\citenamefont {Majumdar}\ and\ \citenamefont
  {Ghosh}(1969)}]{MajumdarGhosh1969}%
  \BibitemOpen
  \bibfield  {author} {\bibinfo {author} {\bibfnamefont {C.~K.}\ \bibnamefont
  {Majumdar}}\ and\ \bibinfo {author} {\bibfnamefont {D.~K.}\ \bibnamefont
  {Ghosh}},\ }\bibfield  {title} {\bibinfo {title} {On
  next‐nearest‐neighbor interaction in linear chain. {I}},\ }\href
  {https://doi.org/10.1063/1.1664978} {\bibfield  {journal} {\bibinfo
  {journal} {J. Math. Phys.}\ }\textbf {\bibinfo {volume} {10}},\ \bibinfo
  {pages} {1388} (\bibinfo {year} {1969})}\BibitemShut {NoStop}%
\bibitem [{\citenamefont {Majumdar}(1970)}]{Majumdar1970}%
  \BibitemOpen
  \bibfield  {author} {\bibinfo {author} {\bibfnamefont {C.~K.}\ \bibnamefont
  {Majumdar}},\ }\bibfield  {title} {\bibinfo {title} {Antiferromagnetic model
  with known ground state},\ }\href {https://doi.org/10.1088/0022-3719/3/4/019}
  {\bibfield  {journal} {\bibinfo  {journal} {J. Phys. C: Solid State Phys.}\
  }\textbf {\bibinfo {volume} {3}},\ \bibinfo {pages} {911} (\bibinfo {year}
  {1970})}\BibitemShut {NoStop}%
\bibitem [{\citenamefont {Baxter}(1970)}]{Baxter1970}%
  \BibitemOpen
  \bibfield  {author} {\bibinfo {author} {\bibfnamefont {R.~J.}\ \bibnamefont
  {Baxter}},\ }\bibfield  {title} {\bibinfo {title} {Colorings of a hexagonal
  lattice},\ }\href {https://doi.org/10.1063/1.1665210} {\bibfield  {journal}
  {\bibinfo  {journal} {J. Math. Phys.}\ }\textbf {\bibinfo {volume} {11}},\
  \bibinfo {pages} {784} (\bibinfo {year} {1970})}\BibitemShut {NoStop}%
\bibitem [{\citenamefont {Leung}\ and\ \citenamefont
  {Elser}(1993)}]{Leung1993}%
  \BibitemOpen
  \bibfield  {author} {\bibinfo {author} {\bibfnamefont {P.~W.}\ \bibnamefont
  {Leung}}\ and\ \bibinfo {author} {\bibfnamefont {V.}~\bibnamefont {Elser}},\
  }\bibfield  {title} {\bibinfo {title} {Numerical studies of a 36-site
  kagom\'e antiferromagnet},\ }\href {https://doi.org/10.1103/PhysRevB.47.5459}
  {\bibfield  {journal} {\bibinfo  {journal} {Phys. Rev. B}\ }\textbf {\bibinfo
  {volume} {47}},\ \bibinfo {pages} {5459} (\bibinfo {year}
  {1993})}\BibitemShut {NoStop}%
\bibitem [{\citenamefont {L\"auchli}\ \emph {et~al.}(2011)\citenamefont
  {L\"auchli}, \citenamefont {Sudan},\ and\ \citenamefont
  {S\o{}rensen}}]{Lauchli2011}%
  \BibitemOpen
  \bibfield  {author} {\bibinfo {author} {\bibfnamefont {A.~M.}\ \bibnamefont
  {L\"auchli}}, \bibinfo {author} {\bibfnamefont {J.}~\bibnamefont {Sudan}},\
  and\ \bibinfo {author} {\bibfnamefont {E.~S.}\ \bibnamefont {S\o{}rensen}},\
  }\bibfield  {title} {\bibinfo {title} {Ground-state energy and spin gap of
  spin-$\frac{1}{2}$ {K}agom\'e-{H}eisenberg antiferromagnetic clusters:
  Large-scale exact diagonalization results},\ }\href
  {https://doi.org/10.1103/PhysRevB.83.212401} {\bibfield  {journal} {\bibinfo
  {journal} {Phys. Rev. B}\ }\textbf {\bibinfo {volume} {83}},\ \bibinfo
  {pages} {212401} (\bibinfo {year} {2011})}\BibitemShut {NoStop}%
\bibitem [{\citenamefont {von Delft}\ and\ \citenamefont
  {Schoeller}(1998)}]{Delft1998}%
  \BibitemOpen
  \bibfield  {author} {\bibinfo {author} {\bibfnamefont {J.}~\bibnamefont {von
  Delft}}\ and\ \bibinfo {author} {\bibfnamefont {H.}~\bibnamefont
  {Schoeller}},\ }\bibfield  {title} {\bibinfo {title} {Bosonization for
  beginners — refermionization for experts},\ }\href
  {https://onlinelibrary.wiley.com/doi/abs/10.1002/andp.19985100401} {\bibfield
   {journal} {\bibinfo  {journal} {Ann. Phys.}\ }\textbf {\bibinfo {volume}
  {510}},\ \bibinfo {pages} {225} (\bibinfo {year} {1998})}\BibitemShut
  {NoStop}%
\bibitem [{\citenamefont {Zhang}\ and\ \citenamefont {Song}(2026)}]{Zhang2026}%
  \BibitemOpen
  \bibfield  {author} {\bibinfo {author} {\bibfnamefont {H.~P.}\ \bibnamefont
  {Zhang}}\ and\ \bibinfo {author} {\bibfnamefont {Z.}~\bibnamefont {Song}},\
  }\href {https://arxiv.org/abs/2609.29728} {\bibinfo {title} {Exact phase
  diagram of the {XXZ} {H}eisenberg chain in a staggered magnetic field}}
  (\bibinfo {year} {2026}),\ \Eprint {https://arxiv.org/abs/2609.29728}
  {arXiv:2609.29728 [cond-mat.str-el]} \BibitemShut {NoStop}%
\bibitem [{\citenamefont {Cejnar}\ \emph {et~al.}(2021)\citenamefont {Cejnar},
  \citenamefont {Stránský}, \citenamefont {Macek},\ and\ \citenamefont
  {Kloc}}]{Cejnar2021}%
  \BibitemOpen
  \bibfield  {author} {\bibinfo {author} {\bibfnamefont {P.}~\bibnamefont
  {Cejnar}}, \bibinfo {author} {\bibfnamefont {P.}~\bibnamefont {Stránský}},
  \bibinfo {author} {\bibfnamefont {M.}~\bibnamefont {Macek}},\ and\ \bibinfo
  {author} {\bibfnamefont {M.}~\bibnamefont {Kloc}},\ }\bibfield  {title}
  {\bibinfo {title} {Excited-state quantum phase transitions},\ }\href
  {https://doi.org/10.1088/1751-8121/abdfe8} {\bibfield  {journal} {\bibinfo
  {journal} {J. Phys. A: Math. Theor.}\ }\textbf {\bibinfo {volume} {54}},\
  \bibinfo {pages} {133001} (\bibinfo {year} {2021})}\BibitemShut {NoStop}%
\bibitem [{\citenamefont {Luo}\ \emph {et~al.}(2025)\citenamefont {Luo},
  \citenamefont {Zhang}, \citenamefont {Chu}, \citenamefont {Maruko},
  \citenamefont {Rey},\ and\ \citenamefont {Thompson}}]{Luo2025}%
  \BibitemOpen
  \bibfield  {author} {\bibinfo {author} {\bibfnamefont {C.}~\bibnamefont
  {Luo}}, \bibinfo {author} {\bibfnamefont {H.}~\bibnamefont {Zhang}}, \bibinfo
  {author} {\bibfnamefont {A.}~\bibnamefont {Chu}}, \bibinfo {author}
  {\bibfnamefont {C.}~\bibnamefont {Maruko}}, \bibinfo {author} {\bibfnamefont
  {A.~M.}\ \bibnamefont {Rey}},\ and\ \bibinfo {author} {\bibfnamefont {J.~K.}\
  \bibnamefont {Thompson}},\ }\bibfield  {title} {\bibinfo {title} {Hamiltonian
  engineering of collective {XYZ} spin models in an optical cavity},\ }\href
  {https://doi.org/10.1038/s41567-025-02866-0} {\bibfield  {journal} {\bibinfo
  {journal} {Nat. Phys.}\ }\textbf {\bibinfo {volume} {21}},\ \bibinfo {pages}
  {916} (\bibinfo {year} {2025})}\BibitemShut {NoStop}%
\bibitem [{\citenamefont {Struck}\ \emph {et~al.}(2011)\citenamefont {Struck},
  \citenamefont {Ölschläger}, \citenamefont {Targat}, \citenamefont
  {Soltan-Panahi}, \citenamefont {Eckardt}, \citenamefont {Lewenstein},
  \citenamefont {Windpassinger},\ and\ \citenamefont {Sengstock}}]{Struck2011}%
  \BibitemOpen
  \bibfield  {author} {\bibinfo {author} {\bibfnamefont {J.}~\bibnamefont
  {Struck}}, \bibinfo {author} {\bibfnamefont {C.}~\bibnamefont
  {Ölschläger}}, \bibinfo {author} {\bibfnamefont {R.~L.}\ \bibnamefont
  {Targat}}, \bibinfo {author} {\bibfnamefont {P.}~\bibnamefont
  {Soltan-Panahi}}, \bibinfo {author} {\bibfnamefont {A.}~\bibnamefont
  {Eckardt}}, \bibinfo {author} {\bibfnamefont {M.}~\bibnamefont {Lewenstein}},
  \bibinfo {author} {\bibfnamefont {P.}~\bibnamefont {Windpassinger}},\ and\
  \bibinfo {author} {\bibfnamefont {K.}~\bibnamefont {Sengstock}},\ }\bibfield
  {title} {\bibinfo {title} {Quantum simulation of frustrated classical
  magnetism in triangular optical lattices},\ }\href
  {https://doi.org/10.1126/science.1207239} {\bibfield  {journal} {\bibinfo
  {journal} {Science}\ }\textbf {\bibinfo {volume} {333}},\ \bibinfo {pages}
  {996} (\bibinfo {year} {2011})}\BibitemShut {NoStop}%
\bibitem [{\citenamefont {Mongkolkiattichai}\ \emph {et~al.}(2023)\citenamefont
  {Mongkolkiattichai}, \citenamefont {Liu}, \citenamefont {Garwood},
  \citenamefont {Yang},\ and\ \citenamefont {Schauss}}]{Mongkolkiattichai2023}%
  \BibitemOpen
  \bibfield  {author} {\bibinfo {author} {\bibfnamefont {J.}~\bibnamefont
  {Mongkolkiattichai}}, \bibinfo {author} {\bibfnamefont {L.}~\bibnamefont
  {Liu}}, \bibinfo {author} {\bibfnamefont {D.}~\bibnamefont {Garwood}},
  \bibinfo {author} {\bibfnamefont {J.}~\bibnamefont {Yang}},\ and\ \bibinfo
  {author} {\bibfnamefont {P.}~\bibnamefont {Schauss}},\ }\bibfield  {title}
  {\bibinfo {title} {Quantum gas microscopy of fermionic triangular-lattice
  {M}ott insulators},\ }\href {https://doi.org/10.1103/PhysRevA.108.L061301}
  {\bibfield  {journal} {\bibinfo  {journal} {Phys. Rev. A}\ }\textbf {\bibinfo
  {volume} {108}},\ \bibinfo {pages} {L061301} (\bibinfo {year}
  {2023})}\BibitemShut {NoStop}%
\bibitem [{\citenamefont {Dom\'{\i}nguez-Castro}\ \emph
  {et~al.}(2024)\citenamefont {Dom\'{\i}nguez-Castro}, \citenamefont
  {Bilitewski}, \citenamefont {Wellnitz}, \citenamefont {Rey},\ and\
  \citenamefont {Santos}}]{DominguezCastro2024}%
  \BibitemOpen
  \bibfield  {author} {\bibinfo {author} {\bibfnamefont {G.~A.}\ \bibnamefont
  {Dom\'{\i}nguez-Castro}}, \bibinfo {author} {\bibfnamefont {T.}~\bibnamefont
  {Bilitewski}}, \bibinfo {author} {\bibfnamefont {D.}~\bibnamefont
  {Wellnitz}}, \bibinfo {author} {\bibfnamefont {A.~M.}\ \bibnamefont {Rey}},\
  and\ \bibinfo {author} {\bibfnamefont {L.}~\bibnamefont {Santos}},\
  }\bibfield  {title} {\bibinfo {title} {Relaxation in dipolar spin ladders:
  {F}rom pair production to false-vacuum decay},\ }\href
  {https://doi.org/10.1103/PhysRevA.110.L021302} {\bibfield  {journal}
  {\bibinfo  {journal} {Phys. Rev. A}\ }\textbf {\bibinfo {volume} {110}},\
  \bibinfo {pages} {L021302} (\bibinfo {year} {2024})}\BibitemShut {NoStop}%
\bibitem [{\citenamefont {Broholm}\ \emph {et~al.}(2020)\citenamefont
  {Broholm}, \citenamefont {Cava}, \citenamefont {Kivelson}, \citenamefont
  {Nocera}, \citenamefont {Norman},\ and\ \citenamefont
  {Senthil}}]{Broholm2020}%
  \BibitemOpen
  \bibfield  {author} {\bibinfo {author} {\bibfnamefont {C.}~\bibnamefont
  {Broholm}}, \bibinfo {author} {\bibfnamefont {R.~J.}\ \bibnamefont {Cava}},
  \bibinfo {author} {\bibfnamefont {S.~A.}\ \bibnamefont {Kivelson}}, \bibinfo
  {author} {\bibfnamefont {D.~G.}\ \bibnamefont {Nocera}}, \bibinfo {author}
  {\bibfnamefont {M.~R.}\ \bibnamefont {Norman}},\ and\ \bibinfo {author}
  {\bibfnamefont {T.}~\bibnamefont {Senthil}},\ }\bibfield  {title} {\bibinfo
  {title} {Quantum spin liquids},\ }\href
  {https://doi.org/10.1126/science.aay0668} {\bibfield  {journal} {\bibinfo
  {journal} {Science}\ }\textbf {\bibinfo {volume} {367}},\ \bibinfo {pages}
  {eaay0668} (\bibinfo {year} {2020})}\BibitemShut {NoStop}%
\bibitem [{\citenamefont {Mihail}\ and\ \citenamefont
  {Winkler}(1996)}]{Mihail1996}%
  \BibitemOpen
  \bibfield  {author} {\bibinfo {author} {\bibfnamefont {M.}~\bibnamefont
  {Mihail}}\ and\ \bibinfo {author} {\bibfnamefont {P.}~\bibnamefont
  {Winkler}},\ }\bibfield  {title} {\bibinfo {title} {On the number of
  {E}ulerian orientations of a graph},\ }\href
  {https://doi.org/10.1007/BF01940872} {\bibfield  {journal} {\bibinfo
  {journal} {Algorithmica}\ }\textbf {\bibinfo {volume} {16}},\ \bibinfo
  {pages} {402} (\bibinfo {year} {1996})}\BibitemShut {NoStop}%
\bibitem [{\citenamefont {R\"ontgen}\ \emph {et~al.}(2021)\citenamefont
  {R\"ontgen}, \citenamefont {Pyzh}, \citenamefont {Morfonios}, \citenamefont
  {Palaiodimopoulos}, \citenamefont {Diakonos},\ and\ \citenamefont
  {Schmelcher}}]{Roentgen2021}%
  \BibitemOpen
  \bibfield  {author} {\bibinfo {author} {\bibfnamefont {M.}~\bibnamefont
  {R\"ontgen}}, \bibinfo {author} {\bibfnamefont {M.}~\bibnamefont {Pyzh}},
  \bibinfo {author} {\bibfnamefont {C.~V.}\ \bibnamefont {Morfonios}}, \bibinfo
  {author} {\bibfnamefont {N.~E.}\ \bibnamefont {Palaiodimopoulos}}, \bibinfo
  {author} {\bibfnamefont {F.~K.}\ \bibnamefont {Diakonos}},\ and\ \bibinfo
  {author} {\bibfnamefont {P.}~\bibnamefont {Schmelcher}},\ }\bibfield  {title}
  {\bibinfo {title} {Latent symmetry induced degeneracies},\ }\href
  {https://doi.org/10.1103/PhysRevLett.126.180601} {\bibfield  {journal}
  {\bibinfo  {journal} {Phys. Rev. Lett.}\ }\textbf {\bibinfo {volume} {126}},\
  \bibinfo {pages} {180601} (\bibinfo {year} {2021})}\BibitemShut {NoStop}%
\bibitem [{\citenamefont {Auerbach}(1994)}]{Auerbach1994}%
  \BibitemOpen
  \bibfield  {author} {\bibinfo {author} {\bibfnamefont {A.}~\bibnamefont
  {Auerbach}},\ }\href {https://doi.org/10.1007/978-1-4612-0869-3} {\emph
  {\bibinfo {title} {Interacting Electrons and Quantum Magnetism}}}\ (\bibinfo
  {publisher} {Springer-Verlag},\ \bibinfo {address} {New York, NY},\ \bibinfo
  {year} {1994})\ \bibinfo {note} {{C}h.~10}\BibitemShut {NoStop}%
\bibitem [{\citenamefont {Sornsaeng}\ \emph {et~al.}(2026)\citenamefont
  {Sornsaeng}, \citenamefont {Arad},\ and\ \citenamefont
  {Poletti}}]{Sornsaeng2025}%
  \BibitemOpen
  \bibfield  {author} {\bibinfo {author} {\bibfnamefont {A.}~\bibnamefont
  {Sornsaeng}}, \bibinfo {author} {\bibfnamefont {I.}~\bibnamefont {Arad}},\
  and\ \bibinfo {author} {\bibfnamefont {D.}~\bibnamefont {Poletti}},\
  }\bibfield  {title} {\bibinfo {title} {Exploring the performance of
  superposition of product states: From one-dimensional to three-dimensional
  quantum spin systems},\ }\href {https://doi.org/10.1103/2p2k-3j2s} {\bibfield
   {journal} {\bibinfo  {journal} {Phys. Rev. E}\ }\textbf {\bibinfo {volume}
  {113}},\ \bibinfo {pages} {035309} (\bibinfo {year} {2026})}\BibitemShut
  {NoStop}%
\bibitem [{\citenamefont {Saito}\ and\ \citenamefont
  {Hotta}(2024)}]{Saito2024}%
  \BibitemOpen
  \bibfield  {author} {\bibinfo {author} {\bibfnamefont {H.}~\bibnamefont
  {Saito}}\ and\ \bibinfo {author} {\bibfnamefont {C.}~\bibnamefont {Hotta}},\
  }\bibfield  {title} {\bibinfo {title} {Exact matrix product states at the
  quantum {L}ifshitz tricritical point in a spin-$1/2$ zigzag-chain
  antiferromagnet with anisotropic $\mathrm{\ensuremath{\Gamma}}$ term},\
  }\href {https://doi.org/10.1103/PhysRevLett.132.166701} {\bibfield  {journal}
  {\bibinfo  {journal} {Phys. Rev. Lett.}\ }\textbf {\bibinfo {volume} {132}},\
  \bibinfo {pages} {166701} (\bibinfo {year} {2024})}\BibitemShut {NoStop}%
\bibitem [{\citenamefont {Gehrmann}\ and\ \citenamefont
  {Essler}(2026)}]{Gehrmann2026}%
  \BibitemOpen
  \bibfield  {author} {\bibinfo {author} {\bibfnamefont {S.}~\bibnamefont
  {Gehrmann}}\ and\ \bibinfo {author} {\bibfnamefont {F.~H.~L.}\ \bibnamefont
  {Essler}},\ }\href {https://arxiv.org/abs/2605.03020} {\bibinfo {title}
  {Exact quantum many-body scars by a generalized matrix-product ansatz}}
  (\bibinfo {year} {2026}),\ \Eprint {https://arxiv.org/abs/2605.03020}
  {arXiv:2605.03020 [quant-ph]} \BibitemShut {NoStop}%
\bibitem [{\citenamefont {Karevski}\ \emph {et~al.}(2013)\citenamefont
  {Karevski}, \citenamefont {Popkov},\ and\ \citenamefont
  {Sch{\"u}tz}}]{Karevski2013}%
  \BibitemOpen
  \bibfield  {author} {\bibinfo {author} {\bibfnamefont {D.}~\bibnamefont
  {Karevski}}, \bibinfo {author} {\bibfnamefont {V.}~\bibnamefont {Popkov}},\
  and\ \bibinfo {author} {\bibfnamefont {G.~M.}\ \bibnamefont {Sch{\"u}tz}},\
  }\bibfield  {title} {\bibinfo {title} {Exact matrix product solution for the
  boundary-driven lindblad {XXZ} chain},\ }\href
  {https://doi.org/10.1103/PhysRevLett.110.047201} {\bibfield  {journal}
  {\bibinfo  {journal} {Phys. Rev. Lett.}\ }\textbf {\bibinfo {volume} {110}},\
  \bibinfo {pages} {047201} (\bibinfo {year} {2013})}\BibitemShut {NoStop}%
\bibitem [{\citenamefont {Popkov}\ \emph {et~al.}(2020)\citenamefont {Popkov},
  \citenamefont {Prosen},\ and\ \citenamefont {Zadnik}}]{Popkov2020}%
  \BibitemOpen
  \bibfield  {author} {\bibinfo {author} {\bibfnamefont {V.}~\bibnamefont
  {Popkov}}, \bibinfo {author} {\bibfnamefont {T.}~\bibnamefont {Prosen}},\
  and\ \bibinfo {author} {\bibfnamefont {L.}~\bibnamefont {Zadnik}},\
  }\bibfield  {title} {\bibinfo {title} {Exact nonequilibrium steady state of
  open {XXZ/XYZ} spin-$1/2$ chain with dirichlet boundary conditions},\ }\href
  {https://doi.org/10.1103/PhysRevLett.124.160403} {\bibfield  {journal}
  {\bibinfo  {journal} {Phys. Rev. Lett.}\ }\textbf {\bibinfo {volume} {124}},\
  \bibinfo {pages} {160403} (\bibinfo {year} {2020})}\BibitemShut {NoStop}%
\bibitem [{\citenamefont {Orbach}(1958)}]{Orbach1958}%
  \BibitemOpen
  \bibfield  {author} {\bibinfo {author} {\bibfnamefont {R.}~\bibnamefont
  {Orbach}},\ }\bibfield  {title} {\bibinfo {title} {Linear antiferromagnetic
  chain with anisotropic coupling},\ }\href
  {https://doi.org/10.1103/PhysRev.112.309} {\bibfield  {journal} {\bibinfo
  {journal} {Phys. Rev.}\ }\textbf {\bibinfo {volume} {112}},\ \bibinfo {pages}
  {309} (\bibinfo {year} {1958})}\BibitemShut {NoStop}%
\bibitem [{\citenamefont {Bethe}(1931)}]{Bethe1931}%
  \BibitemOpen
  \bibfield  {author} {\bibinfo {author} {\bibfnamefont {H.}~\bibnamefont
  {Bethe}},\ }\bibfield  {title} {\bibinfo {title} {{Zur Theorie der
  Metalle}},\ }\href {https://doi.org/10.1007/BF01341708} {\bibfield  {journal}
  {\bibinfo  {journal} {Z. Phys.}\ }\textbf {\bibinfo {volume} {71}},\ \bibinfo
  {pages} {205} (\bibinfo {year} {1931})}\BibitemShut {NoStop}%
\bibitem [{\citenamefont {Pinet}\ and\ \citenamefont
  {Saint-Aubin}(2022)}]{Pinet_2022}%
  \BibitemOpen
  \bibfield  {author} {\bibinfo {author} {\bibfnamefont {T.}~\bibnamefont
  {Pinet}}\ and\ \bibinfo {author} {\bibfnamefont {Y.}~\bibnamefont
  {Saint-Aubin}},\ }\bibfield  {title} {\bibinfo {title} {Spin chains as
  modules over the affine {T}emperley–{L}ieb algebra},\ }\href
  {https://doi.org/10.1007/s10468-022-10171-0} {\bibfield  {journal} {\bibinfo
  {journal} {Algebr. Represent. Theor.}\ }\textbf {\bibinfo {volume} {26}},\
  \bibinfo {pages} {2523} (\bibinfo {year} {2022})}\BibitemShut {NoStop}%
\bibitem [{\citenamefont {Sklyanin}(1988)}]{Sklyanin1988}%
  \BibitemOpen
  \bibfield  {author} {\bibinfo {author} {\bibfnamefont {E.~K.}\ \bibnamefont
  {Sklyanin}},\ }\bibfield  {title} {\bibinfo {title} {Boundary conditions for
  integrable quantum systems},\ }\href
  {https://doi.org/10.1088/0305-4470/21/10/015} {\bibfield  {journal} {\bibinfo
   {journal} {J. Phys. A: Math. Gen.}\ }\textbf {\bibinfo {volume} {21}},\
  \bibinfo {pages} {2375} (\bibinfo {year} {1988})}\BibitemShut {NoStop}%
\bibitem [{\citenamefont {Yang}(1967)}]{Yang1967}%
  \BibitemOpen
  \bibfield  {author} {\bibinfo {author} {\bibfnamefont {C.~N.}\ \bibnamefont
  {Yang}},\ }\bibfield  {title} {\bibinfo {title} {Some exact results for the
  many-body problem in one dimension with repulsive delta-function
  interaction},\ }\href {https://doi.org/10.1103/PhysRevLett.19.1312}
  {\bibfield  {journal} {\bibinfo  {journal} {Phys. Rev. Lett.}\ }\textbf
  {\bibinfo {volume} {19}},\ \bibinfo {pages} {1312} (\bibinfo {year}
  {1967})}\BibitemShut {NoStop}%
\bibitem [{\citenamefont {Nepomechie}(2002)}]{Nepomechie2002}%
  \BibitemOpen
  \bibfield  {author} {\bibinfo {author} {\bibfnamefont {R.~I.}\ \bibnamefont
  {Nepomechie}},\ }\bibfield  {title} {\bibinfo {title} {Solving the open {XXZ}
  spin chain with nondiagonal boundary terms at roots of unity},\ }\href
  {https://doi.org/https://doi.org/10.1016/S0550-3213(01)00585-5} {\bibfield
  {journal} {\bibinfo  {journal} {Nucl. Phys. B}\ }\textbf {\bibinfo {volume}
  {622}},\ \bibinfo {pages} {615} (\bibinfo {year} {2002})}\BibitemShut
  {NoStop}%
\bibitem [{\citenamefont {Nepomechie}\ and\ \citenamefont
  {Ravanini}(2003)}]{Nepomechie2003}%
  \BibitemOpen
  \bibfield  {author} {\bibinfo {author} {\bibfnamefont {R.~I.}\ \bibnamefont
  {Nepomechie}}\ and\ \bibinfo {author} {\bibfnamefont {F.}~\bibnamefont
  {Ravanini}},\ }\bibfield  {title} {\bibinfo {title} {Completeness of the
  {B}ethe ansatz solution of the open {XXZ} chain with nondiagonal boundary
  terms},\ }\href {https://doi.org/10.1088/0305-4470/36/45/003} {\bibfield
  {journal} {\bibinfo  {journal} {J. Phys. A: Math. Gen.}\ }\textbf {\bibinfo
  {volume} {36}},\ \bibinfo {pages} {11391} (\bibinfo {year}
  {2003})}\BibitemShut {NoStop}%
\bibitem [{\citenamefont {Nepomechie}(2003)}]{Nepomechie2004}%
  \BibitemOpen
  \bibfield  {author} {\bibinfo {author} {\bibfnamefont {R.~I.}\ \bibnamefont
  {Nepomechie}},\ }\bibfield  {title} {\bibinfo {title} {Bethe ansatz solution
  of the open {XXZ} chain with nondiagonal boundary terms},\ }\href
  {https://doi.org/10.1088/0305-4470/37/2/012} {\bibfield  {journal} {\bibinfo
  {journal} {J. Phys. A: Math. Gen.}\ }\textbf {\bibinfo {volume} {37}},\
  \bibinfo {pages} {433} (\bibinfo {year} {2003})}\BibitemShut {NoStop}%
\bibitem [{\citenamefont {Wang}\ \emph {et~al.}(2015)\citenamefont {Wang},
  \citenamefont {Yang}, \citenamefont {Cao},\ and\ \citenamefont
  {Shi}}]{Wang2015}%
  \BibitemOpen
  \bibfield  {author} {\bibinfo {author} {\bibfnamefont {Y.}~\bibnamefont
  {Wang}}, \bibinfo {author} {\bibfnamefont {W.-L.}\ \bibnamefont {Yang}},
  \bibinfo {author} {\bibfnamefont {J.}~\bibnamefont {Cao}},\ and\ \bibinfo
  {author} {\bibfnamefont {K.}~\bibnamefont {Shi}},\ }\href
  {https://doi.org/10.1007/978-3-662-46756-5} {\emph {\bibinfo {title}
  {Off-Diagonal {B}ethe Ansatz for Exactly Solvable Models}}}\ (\bibinfo
  {publisher} {Springer},\ \bibinfo {address} {Berlin, Heidelberg},\ \bibinfo
  {year} {2015})\ \bibinfo {note} {{C}h.~5}\BibitemShut {NoStop}%
\bibitem [{\citenamefont {Sklyanin}(1992)}]{Sklyanin1992}%
  \BibitemOpen
  \bibfield  {author} {\bibinfo {author} {\bibfnamefont {E.~K.}\ \bibnamefont
  {Sklyanin}},\ }\bibfield  {title} {\bibinfo {title} {Quantum inverse
  scattering method. {S}elected topics},\ }in\ \href@noop {} {\emph {\bibinfo
  {booktitle} {Quantum Group and Quantum Integrable Systems}}},\ \bibinfo
  {series and number} {Nankai Lectures on Mathematical Physics},\ \bibinfo
  {editor} {edited by\ \bibinfo {editor} {\bibfnamefont {M.-L.}\ \bibnamefont
  {Ge}}}\ (\bibinfo  {publisher} {World Scientific},\ \bibinfo {address}
  {Singapore},\ \bibinfo {year} {1992})\ p.~\bibinfo {pages} {63}\BibitemShut
  {NoStop}%
\bibitem [{\citenamefont {Sklyanin}(1995)}]{Sklyanin1995}%
  \BibitemOpen
  \bibfield  {author} {\bibinfo {author} {\bibfnamefont {E.~K.}\ \bibnamefont
  {Sklyanin}},\ }\bibfield  {title} {\bibinfo {title} {Separation of variables:
  {N}ew trends},\ }\href {https://doi.org/10.1143/PTPS.118.35} {\bibfield
  {journal} {\bibinfo  {journal} {Prog. Theor. Phys. Suppl.}\ }\textbf
  {\bibinfo {volume} {118}},\ \bibinfo {pages} {35} (\bibinfo {year}
  {1995})}\BibitemShut {NoStop}%
\bibitem [{\citenamefont {Frahm}\ \emph {et~al.}(2008)\citenamefont {Frahm},
  \citenamefont {Seel},\ and\ \citenamefont {Wirth}}]{Frahm2008}%
  \BibitemOpen
  \bibfield  {author} {\bibinfo {author} {\bibfnamefont {H.}~\bibnamefont
  {Frahm}}, \bibinfo {author} {\bibfnamefont {A.}~\bibnamefont {Seel}},\ and\
  \bibinfo {author} {\bibfnamefont {T.}~\bibnamefont {Wirth}},\ }\bibfield
  {title} {\bibinfo {title} {Separation of variables in the open {XXX} chain},\
  }\href {https://doi.org/https://doi.org/10.1016/j.nuclphysb.2008.04.008}
  {\bibfield  {journal} {\bibinfo  {journal} {Nucl. Phys. B}\ }\textbf
  {\bibinfo {volume} {802}},\ \bibinfo {pages} {351} (\bibinfo {year}
  {2008})}\BibitemShut {NoStop}%
\bibitem [{\citenamefont {Frahm}\ \emph {et~al.}(2010)\citenamefont {Frahm},
  \citenamefont {Grelik}, \citenamefont {Seel},\ and\ \citenamefont
  {Wirth}}]{Frahm2011}%
  \BibitemOpen
  \bibfield  {author} {\bibinfo {author} {\bibfnamefont {H.}~\bibnamefont
  {Frahm}}, \bibinfo {author} {\bibfnamefont {J.~H.}\ \bibnamefont {Grelik}},
  \bibinfo {author} {\bibfnamefont {A.}~\bibnamefont {Seel}},\ and\ \bibinfo
  {author} {\bibfnamefont {T.}~\bibnamefont {Wirth}},\ }\bibfield  {title}
  {\bibinfo {title} {Functional {B}ethe ansatz methods for the open {XXX}
  chain},\ }\href {https://doi.org/10.1088/1751-8113/44/1/015001} {\bibfield
  {journal} {\bibinfo  {journal} {J. Phys. A: Math. Theor.}\ }\textbf {\bibinfo
  {volume} {44}},\ \bibinfo {pages} {015001} (\bibinfo {year}
  {2010})}\BibitemShut {NoStop}%
\bibitem [{\citenamefont {Niccoli}(2012)}]{Niccoli2012}%
  \BibitemOpen
  \bibfield  {author} {\bibinfo {author} {\bibfnamefont {G.}~\bibnamefont
  {Niccoli}},\ }\bibfield  {title} {\bibinfo {title} {Non-diagonal open
  spin-1/2 {XXZ} quantum chains by separation of variables: complete spectrum
  and matrix elements of some quasi-local operators},\ }\href
  {https://doi.org/10.1088/1742-5468/2012/10/P10025} {\bibfield  {journal}
  {\bibinfo  {journal} {J. Stat. Mech.: Theor. Exp.}\ }\textbf {\bibinfo
  {volume} {2012}},\ \bibinfo {pages} {P10025} (\bibinfo {year}
  {2012})}\BibitemShut {NoStop}%
\bibitem [{\citenamefont {Faldella}\ \emph {et~al.}(2014)\citenamefont
  {Faldella}, \citenamefont {Kitanine},\ and\ \citenamefont
  {Niccoli}}]{Faldella2014}%
  \BibitemOpen
  \bibfield  {author} {\bibinfo {author} {\bibfnamefont {S.}~\bibnamefont
  {Faldella}}, \bibinfo {author} {\bibfnamefont {N.}~\bibnamefont {Kitanine}},\
  and\ \bibinfo {author} {\bibfnamefont {G.}~\bibnamefont {Niccoli}},\
  }\bibfield  {title} {\bibinfo {title} {The complete spectrum and scalar
  products for the open spin-1/2 {XXZ} quantum chains with non-diagonal
  boundary terms},\ }\href {https://doi.org/10.1088/1742-5468/2014/01/P01011}
  {\bibfield  {journal} {\bibinfo  {journal} {J. Stat. Mech.: Theor. Exp.}\
  }\textbf {\bibinfo {volume} {2014}},\ \bibinfo {pages} {P01011} (\bibinfo
  {year} {2014})}\BibitemShut {NoStop}%
\bibitem [{\citenamefont {Kitanine}\ \emph {et~al.}(2014)\citenamefont
  {Kitanine}, \citenamefont {Maillet},\ and\ \citenamefont
  {Niccoli}}]{Kitanine2014}%
  \BibitemOpen
  \bibfield  {author} {\bibinfo {author} {\bibfnamefont {N.}~\bibnamefont
  {Kitanine}}, \bibinfo {author} {\bibfnamefont {J.~M.}\ \bibnamefont
  {Maillet}},\ and\ \bibinfo {author} {\bibfnamefont {G.}~\bibnamefont
  {Niccoli}},\ }\bibfield  {title} {\bibinfo {title} {Open spin chains with
  generic integrable boundaries: {B}axter equation and {B}ethe ansatz
  completeness from separation of variables},\ }\href
  {https://doi.org/10.1088/1742-5468/2014/05/P05015} {\bibfield  {journal}
  {\bibinfo  {journal} {J. Stat. Mech.: Theor. Exp.}\ }\textbf {\bibinfo
  {volume} {2014}},\ \bibinfo {pages} {P05015} (\bibinfo {year}
  {2014})}\BibitemShut {NoStop}%
\bibitem [{\citenamefont {Sutherland}(1986)}]{Sutherland1986}%
  \BibitemOpen
  \bibfield  {author} {\bibinfo {author} {\bibfnamefont {B.}~\bibnamefont
  {Sutherland}},\ }\bibfield  {title} {\bibinfo {title} {Localization of
  electronic wave functions due to local topology},\ }\href
  {https://doi.org/10.1103/PhysRevB.34.5208} {\bibfield  {journal} {\bibinfo
  {journal} {Phys. Rev. B}\ }\textbf {\bibinfo {volume} {34}},\ \bibinfo
  {pages} {5208} (\bibinfo {year} {1986})}\BibitemShut {NoStop}%
\bibitem [{\citenamefont {Lieb}(1989)}]{Lieb1989}%
  \BibitemOpen
  \bibfield  {author} {\bibinfo {author} {\bibfnamefont {E.~H.}\ \bibnamefont
  {Lieb}},\ }\bibfield  {title} {\bibinfo {title} {Two theorems on the
  {Hubbard} model},\ }\href {https://doi.org/10.1103/PhysRevLett.62.1201}
  {\bibfield  {journal} {\bibinfo  {journal} {Phys. Rev. Lett.}\ }\textbf
  {\bibinfo {volume} {62}},\ \bibinfo {pages} {1201} (\bibinfo {year}
  {1989})}\BibitemShut {NoStop}%
\bibitem [{\citenamefont {Schecter}\ and\ \citenamefont
  {Iadecola}(2018)}]{Schecter2018}%
  \BibitemOpen
  \bibfield  {author} {\bibinfo {author} {\bibfnamefont {M.}~\bibnamefont
  {Schecter}}\ and\ \bibinfo {author} {\bibfnamefont {T.}~\bibnamefont
  {Iadecola}},\ }\bibfield  {title} {\bibinfo {title} {Many-body spectral
  reflection symmetry and protected infinite-temperature degeneracy},\ }\href
  {https://doi.org/10.1103/PhysRevB.98.035139} {\bibfield  {journal} {\bibinfo
  {journal} {Phys. Rev. B}\ }\textbf {\bibinfo {volume} {98}},\ \bibinfo
  {pages} {035139} (\bibinfo {year} {2018})}\BibitemShut {NoStop}%
\end{thebibliography}
\end{document}